\documentclass[11pt]{article}

\usepackage[margin=1in]{geometry}
\usepackage{amsmath,amssymb,amsthm,mathtools,bm}
\usepackage{graphicx}
\usepackage[ruled]{algorithm}
\floatname{algorithm}{Procedure}
\usepackage{booktabs,tabularx,placeins,flafter}
\usepackage{caption}
\usepackage{microtype}
\usepackage{enumitem}
\newlist{resultparts}{enumerate}{1}
\setlist[resultparts]{label=\textup{(\alph*)},leftmargin=1.7em,
  labelsep=0.45em,topsep=0.25\baselineskip,itemsep=0.25\baselineskip,
  parsep=\parskip,partopsep=0pt}
\usepackage{xcolor}
\usepackage[authoryear,round]{natbib}
\usepackage[hidelinks]{hyperref}

\newcommand{\assumptionlabel}[1]{%
  \raisebox{1.1em}[0pt][0pt]{\hypertarget{assumption-#1}{}}(#1)}
\newcommand{\assumptionref}[1]{\hyperlink{assumption-#1}{(#1)}}


\allowdisplaybreaks
\title{
How to Fit Predictive Models \\
for Design-Based Inference under Complex Sampling
}
\makeatletter
\newcommand{\authoremail}[2]{%
  \begingroup
  \def\@makefnmark{\textsuperscript{\normalfont #1,\,\@thefnmark}}%
  \thanks{\href{mailto:#2}{\texttt{#2}}}%
  \endgroup}
\makeatother
\author{%
  Alessandro Sinai\authoremail{1}{alesinai@stanford.edu},
  Lihua Lei\authoremail{2}{lihualei@stanford.edu},
  Xiaoman Luo\authoremail{3}{xluo@roblox.com}, and
  Wenjing Zheng\authoremail{3}{wzheng@roblox.com}\\[0.5em]
  {\small $^{1}$Department of Statistics, Stanford University}\\
  {\small $^{2}$Graduate School of Business, Stanford University}\\
  {\small $^{3}$Roblox}%
}
\date{}
\newtheorem{theorem}{Theorem}
\newtheorem{lemma}[theorem]{Lemma}
\newtheorem{corollary}[theorem]{Corollary}
\theoremstyle{definition}
\newtheorem{example}{Example}
\theoremstyle{plain}
\newtheorem*{remark*}{Remark}
\AddToHook{env/remark*/begin}{\pushQED{\qed}}
\AddToHook{env/remark*/end}{\popQED}

\begin{document}

\setcounter{footnote}{1}
\maketitle

\begin{abstract}
In many applications, researchers are interested in estimating statistical quantities that describe the finite population under study. However, the outcomes needed to estimate them, which may include survey responses or expert labels, can be costly or time-consuming to measure. These outcomes may then be observed only for a relatively small sample, which makes it challenging for researchers to obtain accurate statistical estimates. Nonetheless, it is often the case that auxiliary information (e.g., administrative records in traditional surveys or labels generated by large language models in content moderation audits for online platforms) is available for the entire finite population.
We study how to combine the outcomes measured on a sample drawn under a known sampling design with a working model in order to obtain more precise estimates of the parameters of interest.
To this end, we develop a purely design-based asymptotic theory of a generalized difference-type estimator for $M$-estimands under the broad class of strongly Rayleigh sampling designs. Finally, we propose a statistically efficient way to fit the working model by minimizing a design-optimal empirical risk that targets the asymptotic variance of the estimator. 
The precision gains resulting from this fitting criterion, which are especially noticeable under misspecification of the working model, are illustrated with both simulated and real-world data.
\end{abstract}

\section{Introduction}\label{sec:introduction}
A long-standing problem in survey sampling asks how to efficiently estimate a finite population mean from a sample collected according to a known sampling design.
Whenever auxiliary information is available for the whole population, model-assisted estimation provides a classical approach to addressing this problem. In particular, a \textit{working model} is generally introduced to predict the outcomes as accurately as possible, with the aim of reducing the variance of the resulting estimator. Notably,
model-assisted estimators do not rely on the correctness of the model to achieve valid statistical inference, but such working models can be helpful for the stated variance reduction objective whenever they predict the outcomes accurately.
The generalized difference construction \citep{cassel1976generalized} is one of the most common ways to incorporate a working model into an estimator of the finite population mean.
When the working model is linear and its coefficients are estimated by survey-weighted least squares, the generalized difference estimator is generally known as the generalized regression estimator (GREG), and has a well-studied calibration interpretation
\citep{deville1992calibration,fuller2002regression}. The generalized difference estimator can also incorporate predictions from nonlinear working models, including logistic regression for binary outcomes \citep{lehtonen1998logistic}, local polynomial regression \citep{breidt2000local}, and random forests \citep{dagdoug2023forest}. \citet{breidt2017model} provide a comprehensive review of model-assisted estimation with modern prediction techniques. The flexibility that characterizes several of these methods, however, makes overfitting a concern whenever the sampled outcomes are used both to fit the working model and to estimate the mean. More recently, this has motivated the study of cross-fitting procedures for mean estimation in survey settings \citep{kwon2026sreg,an2026agnostic}.

Now suppose, more generally, that the parameter of interest minimizes the finite population average of a smooth convex loss. This broader category includes, among others, the finite population mean we have just discussed, as well as generalized linear model coefficients.
The same idea of leveraging auxiliary information to fit a working model applies in this case.
In particular, by the usual connection between smooth $M$-estimation and $Z$-estimation, such a working model can be used as a regression adjustment in the estimating function associated with the loss defining the $M$-estimand.
The use of auxiliary information in an estimating equation has precedents in survey sampling; see, for instance, \citet{binder1991estimating}, \citet{rao2002estimating}, and \citet{goga2014efficient}. 
Recently, \citet{an2026agnostic} have outlined how their cross-fitting approach for mean estimation can be extended to estimating equations, leaving the theoretical study of this extension to future work.
A similar use of prediction arises in the missing data and causal inference settings. For example, \citet{robins1994estimation} consider the case in which some regression covariates are observed only for a subset of units and use a model for the missing contribution to the estimating equation via inverse-probability weighting. \citet{lumley2011connections} illustrate how such an adjustment relates to calibration in survey settings. For estimating average treatment effects in a randomized trial, there is a substantial literature on regression adjustment methods that apply linear regression techniques to reduce the variance without assuming the true model is linear \citep[e.g.][]{lin2013agnostic,lei2021regression,su2021model,lu2025tyranny}.
More recently, generalized difference-type constructions for
$M$-estimation have been studied in the prediction-powered inference (PPI) framework, which has been extensively developed in the setting in which units are drawn i.i.d. from a superpopulation \citep[e.g.][]{angelopoulos2023prediction,
zrnic2024cross,angelopoulos2026ppiplus,ji2026predictions}.

A central yet understudied question is how to fit the predictive working model under potential misspecification. Model-assisted survey sampling and regression adjustment for average treatment effect estimation typically rely on linear regression or quasi-maximum likelihood estimation, whereas PPI often leverages pretrained AI models or off-the-shelf ML methods. However, many of these methods rely on empirical risk minimization, typically using the default loss functions specified by the software. Are these default loss functions optimal? For example, if the researcher fits a logistic model for a binary outcome, is maximizing the logistic pseudo-likelihood the best option?

To answer this question, we first note that the goal of fitting a predictive working model is to improve the precision of the estimator of the target parameter, with model fit or predictive accuracy serving only as intermediate proxies. As a result, the optimal loss function is tied to the asymptotic variance of the estimator, which depends on the predictive model. This provides a decision-theoretic foundation for training models for the purpose of model-assisted inference. The idea has some antecedents in the literature. For instance, \citet{montanari1998regression} proposes targeting the design variance when fitting a linear regression
adjustment for mean estimation. Additionally, \citet{tan2013simple} uses a variance approximation to fit nonlinear working models under
a rejective sampling design. A closely related idea also appears in the missing data literature under the name of empirical
efficiency maximization \citep{rubin2008empirical,tan2008improved,cao2009improving}. For a more recent proposal in the PPI line of work, see \citet{ye2025finetune}. Nevertheless, we are not aware of any work that develops a general framework extending this idea to $M$-estimands under complex designs.

Our two main contributions are outlined below.
\begin{enumerate}
\item \textbf{Design-based inference under strongly Rayleigh sampling designs.}
We establish asymptotic normality of the generalized difference-type estimator under conditions that (i) allow the working model to be fitted on the same sample used for estimation and (ii) encompass a wide range of sampling designs. To deal with (i), we rely on conditions of \citet{guo2023generalized} on the complexity of the working model class. As for (ii), we build on \citet{michelen2026central} to establish a central limit theorem for the generalized difference-type estimator under the broad category of strongly Rayleigh sampling designs. The resulting theory covers, among others, simple random sampling without replacement, stratified simple random sampling without replacement, independent Poisson sampling, and other unequal-probability designs such as conditional Poisson, Pareto and Sampford sampling \citep{borcea2009negative,branden2012negative}. We also establish consistency of a Horvitz--Thompson--type covariance estimator \citep{horvitz1952generalization} and, for fixed-size designs, of a Sen--Yates--Grundy--type covariance estimator \citep{sen1953variance,yates1953selection}.

\item \textbf{Fitting the working model to target precision under misspecification.}
Whenever the sample size is small relative to the population size, it can be useful to fit a working model on the full sample while restricting the complexity of the model class. Although cross-fitting may be a valid alternative, this approach also reduces the number of outcomes available for each fit, which can be problematic in small samples. We instead work within a restricted class, and we propose a fitting criterion that targets the asymptotic variance of the estimator. This has two important consequences: first, it can produce substantial gains in precision whenever the working model class is misspecified; second, we establish an efficiency guarantee for our estimator within the chosen working model class, which we make precise in Corollary~\ref{cor:erm-no-harm}. In particular, whenever the class contains the zero working model, our fitting criterion provides an asymptotic ``no-harm'' guarantee relative to the unadjusted Horvitz--Thompson estimator, without the need for a separate linear calibration step as in related work \citep{cohen2024noharm,ji2026predictions}. Finally, we show the benefits of using this fitting criterion in several experiments, which include both simulated and real data.
\end{enumerate}

\section{Setup and assumptions}\label{sec:setup-and-assumptions}
\subsection{Finite population and sampling design}
Consider the finite population $U=\{1,\ldots,N\}$.
Let $S\subseteq U$ be a random sample drawn according to a sampling
design $d$. For every possible realized sample $s\subseteq U$, write
$p(s)=P_{d}(S=s)$ to denote the probability of drawing the sample $s$ under
design $d$. In the following, we let $P_{d}$, $E_{d}$, and $V_{d}$ denote probability, expectation, and variance
with respect to the sampling design, which means that the only randomness comes from the sampling design, while the finite population is assumed to be fixed. For unit $i\in U$, define the sample inclusion indicator $\delta_i=\mathbf{1}\{i\in S\}$.
Further, let $\boldsymbol\delta=(\delta_i)_{i\in U}$ be the random vector
of inclusion indicators and, for $A\subseteq U$, let
$\boldsymbol\delta_A=(\delta_i)_{i\in A}$ denote its subvector
indexed by $A$.
The first-order inclusion probability for unit $i \in U$ is then denoted by
$\pi_i=P_{d}(i\in S)=E_{d}[\delta_i]$.
Similarly, for units $i,j\in U$, the second-order inclusion probability is denoted by $\pi_{ij}=P_{d}(i\in S,\ j\in S)=E_{d}[\delta_i\delta_j]$.
Additionally, we let the design covariance between the two inclusion indicators be $\Delta_{ij} =\operatorname{Cov}_{d}(\delta_i,\delta_j) =E_{d}[\delta_i\delta_j]-E_{d}[\delta_i]E_{d}[\delta_j] =\pi_{ij}-\pi_i\pi_j.$ Finally, we denote the expected sample size by $n$.
Under a fixed-size
design, such as simple random sampling without replacement (SRSWOR), the sample size $|S|=n$ is deterministic, while under a random-size design, such as Poisson sampling, $|S|$ is random and
$n=E_{d}[|S|]=\sum_{i\in U}\pi_i$.
For our asymptotic analysis, as is generally the case in design-based settings, we consider a sequence of finite populations with $N$ diverging. In addition, we assume that $n/N \to \lambda >0$. We also impose a few regularity conditions on the sampling design. In particular, with the statements below intended to hold for every $N$, it is assumed that:
\begin{description}
\item[\assumptionlabel{D1}] There exists a constant $0<c<1/2$, independent of $N$, such that
$c\leq\pi_i\leq1-c$ for every $i$.

\item[\assumptionlabel{D2}] There exists a constant $c_2>0$, independent of $N$, such that
$\pi_{ij}\geq c_2$ for all distinct $i,j$.

\item[\assumptionlabel{D3}] The law of $\boldsymbol\delta$ is strongly Rayleigh, meaning that its probability generating polynomial $F_N(z_1,\ldots,z_N)
 =E_d\!\left[\prod_{i\in U}z_i^{\delta_i}\right]
 =\sum_{s\subseteq U}p(s)\prod_{i\in s}z_i$
is real stable, or equivalently, it is nonzero whenever
$\operatorname{Im}(z_i)>0$ for every $i\in U.$\footnote{The definition of strongly Rayleigh mirrors Definition~2.9 and Definition~2.10 in \citet{borcea2009negative} after adapting the notation to our design-based setting.}
\end{description}
Further, we state the following condition separately for convenience, although, as noted below, it is a direct consequence of \assumptionref{D3}:
\begin{description}
\item[\assumptionlabel{D4*}] The inclusion indicators are negatively associated in the following sense:
for disjoint sets $A,B\subseteq U$ and real-valued functions
$u:\{0,1\}^{A}\to\mathbb R$ and $v:\{0,1\}^{B}\to\mathbb R$
that are nondecreasing in each coordinate, $\operatorname{Cov}_d\{u(\boldsymbol\delta_A),v(\boldsymbol\delta_B)\}
 \leq0$.
\end{description}
A few comments on the assumptions above are in order. First, we remark that conditions \assumptionref{D1} and \assumptionref{D2} bound the first- and second-order inclusion
probabilities away from zero, and they are very common in the survey sampling literature. Second, the class of strongly Rayleigh designs in \assumptionref{D3}
encompasses a wide range of commonly adopted sampling designs, including independent Poisson sampling, SRSWOR, stratified SRSWOR,
conditional Poisson sampling, Pareto sampling, and Sampford sampling, as shown in \citet{branden2012negative}. Further, all determinantal sampling designs in the sense of
\citet{loonis2019determinantal} also satisfy \assumptionref{D3}, as shown in
Proposition~3.5 of \citet{borcea2009negative}. Finally, as noted above, condition \assumptionref{D4*} follows from \assumptionref{D3}
by Proposition~3 in \citet{branden2012negative}, which is in turn based on the results in
\citet{borcea2009negative}. Nonetheless, we report it separately because \assumptionref{D4*} can be easier to work with directly in some instances.

\subsection{The loss defining the \texorpdfstring{$M$}{M}-estimand}
We now introduce the loss defining our target estimand. For every unit $i\in U$, let $y_i\in\mathcal Y$ be the outcome and let $\boldsymbol x_i\in\mathcal X\subseteq
\mathbb R^p$ be a vector of auxiliary variables. 
We assume that the
auxiliary variables are known for all units in the population $U$,
whereas the $y_i$'s are observed only for sampled units, i.e., when $\delta_i=1$. Additionally, whenever $\delta_i=1$, we allow for a vector of additional covariates $\boldsymbol z_i\in\mathcal Z\subseteq\mathbb R^r$ to be observed together with $y_i$.
We then let $\widetilde{\boldsymbol x}_i=(\boldsymbol x_i^{\mathsf T},\boldsymbol z_i^{\mathsf T})^{\mathsf T}$ and $\widetilde{\mathcal X}=\mathcal X\times\mathcal Z$. Whenever there are no covariates $\boldsymbol z_i$, we clearly have $\widetilde{\boldsymbol x}_i=\boldsymbol x_i$.
Denoting by $\Theta\subseteq\mathbb R^q$ an open and convex parameter
space, with $q$ fixed, we let $\ell_{\boldsymbol\theta}:\widetilde{\mathcal X}\times\mathcal Y\to\mathbb R$, for each $\boldsymbol\theta\in\Theta$,
be the loss that defines the target estimand. Further, for every
$(\widetilde{\boldsymbol x},y)\in\widetilde{\mathcal X}\times\mathcal Y$, we assume that
$\boldsymbol\theta\mapsto\ell_{\boldsymbol\theta}(\widetilde{\boldsymbol x},y)$
is convex and twice continuously differentiable on $\Theta$. Assuming that the population minimum is attained, we can then define the
finite population $M$-estimand by
\begin{equation}\label{eq:finite-population-m-estimand}
 \boldsymbol\theta_N
 \in\underset{\boldsymbol\theta\in\Theta}{\operatorname{argmin}}
 \frac1N\sum_{i\in U}\ell_{\boldsymbol\theta}(\widetilde{\boldsymbol x}_i,y_i).
\end{equation}
Further, we denote the finite population averages of the unit-level gradients and Hessians of the loss by
\begin{equation}\label{eq:finite-population-estimating-function-and-hessian}
 \boldsymbol\Psi_N(\boldsymbol\theta)
 =\frac1N\sum_{i\in U}\nabla\ell_{\boldsymbol\theta}(\widetilde{\boldsymbol x}_i,y_i),
 \qquad
 \boldsymbol H_{\boldsymbol\theta}
 =\frac1N\sum_{i\in U}\nabla^2\ell_{\boldsymbol\theta}(\widetilde{\boldsymbol x}_i,y_i).
\end{equation}
For convenience, we hereafter refer to the two quantities above as the finite population estimating function and Hessian, respectively.
In the following, we impose some regularity conditions on the loss.\footnote{Throughout, $\|\cdot\|$ denotes the Euclidean norm for vectors and
the spectral norm for matrices, and $\|\cdot\|_F$ denotes
the Frobenius norm.}

\begin{description}
\item[\assumptionlabel{M1}] There exists $\rho>0$ such that, for all sufficiently
large $N$, $\mathcal B_N
 =\{\boldsymbol\theta\in\mathbb R^q:
             \|\boldsymbol\theta-\boldsymbol\theta_N\|\leq\rho\}
 \subseteq\Theta$.

\item[\assumptionlabel{M2}] The finite population Hessian
$\boldsymbol H_{\boldsymbol\theta_N}$ satisfies
$\boldsymbol H_{\boldsymbol\theta_N}\to\boldsymbol H$,
where $\boldsymbol H$ is a deterministic symmetric positive
definite matrix.

\item[\assumptionlabel{M3}] The unit-level Hessians satisfy
$\frac1N\max_{i\in U}
 \bigl\|\nabla^2\ell_{\boldsymbol\theta_N}
                     (\widetilde{\boldsymbol x}_i,y_i)\bigr\|_F
 \to0$.

\item[\assumptionlabel{M4}] For every positive deterministic sequence $r_N\to0$, we have
$\sup_{\substack{\boldsymbol\theta\in\Theta\\
       \|\boldsymbol\theta-\boldsymbol\theta_N\|\leq r_N}}
 \frac1N\sum_{i\in U}
 \bigl\|
   \nabla^2\ell_{\boldsymbol\theta}(\widetilde{\boldsymbol x}_i,y_i)
   -\nabla^2\ell_{\boldsymbol\theta_N}(\widetilde{\boldsymbol x}_i,y_i)
 \bigr\|_F
 \to0$.
\end{description}
We note that by \assumptionref{M2}, the finite population Hessian is positive definite for sufficiently large $N$. Combined with the convexity of the loss, this implies that for such $N$ the population minimizer $\boldsymbol\theta_N$ is unique. Additionally, since $\Theta$ is open, the minimizer is interior and thus satisfies the finite population estimating equation
$\boldsymbol\Psi_N(\boldsymbol\theta_N)=\boldsymbol0$.
Conversely, convexity ensures that any solution of the previous equation is a population minimizer. We use the characterization of the $M$-estimand as the solution to the above estimating equation extensively
throughout this work.\footnote{When characterized as the solution
to a system of estimating equations, the target is often called a
$Z$-estimand. See, for instance, \citet{vandervaart1998asymptotic}.}
To briefly comment on the assumptions, we remark that conditions \assumptionref{M1} and \assumptionref{M2} are standard.
\assumptionref{M3} requires the largest unit contribution to the
population Hessian at $\boldsymbol\theta_N$ to vanish in Frobenius norm. For instance,
in the case of ordinary least squares, this condition reduces to
$N^{-1}\max_{i\in U}\|\widetilde{\boldsymbol x}_i\|^2\to0$,
which, under \assumptionref{M2}, is equivalent to the familiar condition
that the maximum population leverage tends to zero.\footnote{To see
this, let $\boldsymbol X_N$ be the population covariate matrix with
rows $\widetilde{\boldsymbol x}_i^{\mathsf T}$. For ordinary least squares,
$\boldsymbol H_{\boldsymbol\theta_N}
 =N^{-1}\boldsymbol X_N^{\mathsf T}\boldsymbol X_N$, so the leverage
of unit $i$ is
$h_{N,i}
 =\widetilde{\boldsymbol x}_i^{\mathsf T}
  (\boldsymbol X_N^{\mathsf T}\boldsymbol X_N)^{-1}\widetilde{\boldsymbol x}_i
 =\frac1N\widetilde{\boldsymbol x}_i^{\mathsf T}
  \boldsymbol H_{\boldsymbol\theta_N}^{-1}\widetilde{\boldsymbol x}_i.$
It follows that $\frac{\|\widetilde{\boldsymbol x}_i\|^2}
      {N\lambda_{\max}(\boldsymbol H_{\boldsymbol\theta_N})}
 \leq h_{N,i}
 \leq
 \frac{\|\widetilde{\boldsymbol x}_i\|^2}
      {N\lambda_{\min}(\boldsymbol H_{\boldsymbol\theta_N})}$.
By \assumptionref{M2}, the eigenvalues of $\boldsymbol H_{\boldsymbol\theta_N}$
are eventually bounded above and away from zero. Thus, taking the maximum
over $i\in U$ yields $\max_{i\in U}h_{N,i}\to0$ if and only
if $N^{-1}\max_{i\in U}\|\widetilde{\boldsymbol x}_i\|^2\to0$. The maximum leverage condition is quite common throughout the ordinary least squares literature. For a finite population setting
see, for instance, Corollary~2(i) in \citet{lei2021regression}.}
Finally, a closely related version of \assumptionref{M4} is found, for example, in the smoothness condition of
\citet{qu2025randomization}. However, our assumption is weaker since the supremum is taken
outside the population average, as opposed to the counterpart in their Condition 2, where the supremum and the population average are reversed.

Many finite population parameters which are commonly studied in survey settings are special cases
of \eqref{eq:finite-population-m-estimand}. We provide some examples below.

\begin{example}[Finite population mean]\label{ex:population-mean}
For a scalar parameter $\theta \in \mathbb R$, consider the squared loss $\ell_\theta(\widetilde{\boldsymbol x},y)=\frac12(y-\theta)^2$.
For this loss, the finite population estimating function and Hessian become $\Psi_N(\theta)=\theta-\frac1N\sum_{i\in U}y_i$
and $H_\theta=1$, respectively.
It follows that the $M$-estimand reduces to
$\theta_N=\frac1N\sum_{i\in U}y_i$,
which is the finite population mean.

\end{example}

\begin{example}[Joint estimation of the finite population mean and variance]\label{ex:population-dispersion}
Let $\mu_N=\frac1N\sum_{i\in U}y_i$ and
$v_N=\frac1N\sum_{i\in U}(y_i-\mu_N)^2$
be the finite population mean and variance, respectively, and assume that $v_N>0$. Further, let
$\boldsymbol\theta=(\eta,\lambda)^{\mathsf T}$ and
$\Theta=\mathbb R\times(0,\infty)$. Consider the Gaussian negative
log-likelihood in its natural parametrization, namely $\ell_{\boldsymbol\theta}(\widetilde{\boldsymbol x},y)
=\frac{\lambda y^2}{2}-\eta y
 +\frac{\eta^2}{2\lambda}-\frac12\log\lambda$.
The finite population estimating function and Hessian are then $\boldsymbol\Psi_N(\boldsymbol\theta)
=\begin{pmatrix}
\eta/\lambda-\mu_N\\[2pt]
\displaystyle\frac{1}{2N}\sum_{i\in U}y_i^2
 -\frac{\eta^2}{2\lambda^2}-\frac{1}{2\lambda}
\end{pmatrix}$ and
$\boldsymbol H_{\boldsymbol\theta}
=\begin{pmatrix}
\lambda^{-1}&-\eta\lambda^{-2}\\
-\eta\lambda^{-2}&\eta^2\lambda^{-3}+\tfrac12\lambda^{-2}
\end{pmatrix}$, respectively.
The loss is strictly convex, since its Hessian is positive definite
for every $\lambda>0$, with determinant $1/(2\lambda^3)$. Thus, the finite population minimizer of the loss is unique and equal to
$\boldsymbol\theta_N
=\begin{pmatrix}\mu_N/v_N\\1/v_N\end{pmatrix}$.
The finite population mean and variance are then recovered as
$\mu_N=\eta_N/\lambda_N$ and $v_N=1/\lambda_N$.

\end{example}

\begin{example}[Finite population generalized linear model coefficients with a canonical link]
\label{ex:population-glm}
Let $q=p+r$, and consider a generalized linear model (GLM) with
conditional probability density (or mass) function
$p_{\boldsymbol\theta}(y\mid\widetilde{\boldsymbol x})
 =\exp\!\left\{
   \frac{y\widetilde{\boldsymbol x}^{\mathsf T}\boldsymbol\theta
             -B(\widetilde{\boldsymbol x}^{\mathsf T}\boldsymbol\theta)}{\phi}
   +c(y,\phi)\right\}$,
where the common dispersion parameter $\phi>0$ is held fixed,
and $B$ is twice continuously differentiable with $B''(t)>0$
on the open natural parameter interval $\mathcal I$.
Let $\Theta\subseteq\mathbb R^{q}$ be
nonempty, open, and convex, with
$\widetilde{\boldsymbol x}_i^{\mathsf T}\boldsymbol\theta\in\mathcal I$
for every $\widetilde{\boldsymbol x}_i \in \widetilde{\mathcal X}$ and $\boldsymbol\theta\in\Theta$.
Multiplying the negative
log-likelihood by $\phi$ and omitting terms independent of the
parameter yields the loss
$\ell_{\boldsymbol\theta}(\widetilde{\boldsymbol x},y)
=B(\widetilde{\boldsymbol x}^{\mathsf T}\boldsymbol\theta)
-y\widetilde{\boldsymbol x}^{\mathsf T}\boldsymbol\theta$.
The finite population estimating function and Hessian are then
$\boldsymbol\Psi_N(\boldsymbol\theta)
=\frac1N\sum_{i\in U}\widetilde{\boldsymbol x}_i
\{B'(\widetilde{\boldsymbol x}_i^{\mathsf T}\boldsymbol\theta)-y_i\}$ and
$\boldsymbol H_{\boldsymbol\theta}
=\frac1N\sum_{i\in U}\widetilde{\boldsymbol x}_i\widetilde{\boldsymbol x}_i^{\mathsf T}
B''(\widetilde{\boldsymbol x}_i^{\mathsf T}\boldsymbol\theta)$, respectively.
Assume that $\sum_{i\in U}\widetilde{\boldsymbol x}_i\widetilde{\boldsymbol x}_i^{\mathsf T}\succ0$
and that the population loss attains its minimum in
$\Theta$\footnote{The existence of such a minimum requires different conditions depending on the response family.
Consider, for instance, Gaussian linear regression and Bernoulli logistic regression, taking
$\Theta=\mathbb R^{q}$. In the Gaussian case, the condition $\sum_{i\in U}\widetilde{\boldsymbol x}_i\widetilde{\boldsymbol x}_i^{\mathsf T}\succ0$ suffices. In the Bernoulli case, under $\sum_{i\in U}\widetilde{\boldsymbol x}_i\widetilde{\boldsymbol x}_i^{\mathsf T}\succ0$,
a finite minimizer exists if and only if there is no nonzero
$\boldsymbol v\in\mathbb R^{q}$ satisfying
$(2y_i-1)\widetilde{\boldsymbol x}_i^{\mathsf T}\boldsymbol v\geq0$
for every $i\in U$. Such a condition excludes complete and quasi-complete
separation; for a complete discussion of the logistic case, see \citet{albert1984existence}.}.
Since $B''>0$, the former condition implies
$\boldsymbol H_{\boldsymbol\theta}\succ0$ for every
$\boldsymbol\theta\in\Theta$. It follows that the minimizer is unique
and satisfies the finite population estimating equation
$\boldsymbol\Psi_N(\boldsymbol\theta_N)=\boldsymbol0$.
We remark that this estimand coincides with the vector of coefficients obtained by fitting
the generalized linear model to the entire finite
population via maximum likelihood. For instance, taking $B(t)=t^2/2$,
$B(t)=\log\{1+\exp(t)\}$, and $B(t)=\exp(t)$ recovers
Gaussian linear regression, Bernoulli logistic regression,
and Poisson regression with a log link, respectively.
\end{example}

\begin{example}[Finite population Tobit regression coefficients and scale]
\label{ex:population-tobit}
Consider the Gaussian Tobit
model $y_i^*\mid\widetilde{\boldsymbol x}_i
 \sim\mathcal N(\widetilde{\boldsymbol x}_i^{\mathsf T}\boldsymbol\beta,\sigma^2)$, where $y_i=\max\{0,y_i^*\}$ are censored outcomes,
with both the regression coefficients $\boldsymbol\beta$ and
the scale $\sigma>0$ unknown. Using the parametrization of
\citet{olsen1978uniqueness}, we define the quantities
$\boldsymbol\eta=\boldsymbol\beta/\sigma$, $\tau=1/\sigma$, $\boldsymbol\theta=(\boldsymbol\eta^{\mathsf T},\tau)^{\mathsf T}$, with parameter space
$\Theta=\mathbb R^{p+r}\times(0,\infty)$,
so that $q=p+r+1$. Up to a term independent of the parameter,
the negative log-likelihood for $y\geq0$ is then
$\ell_{\boldsymbol\theta}(\widetilde{\boldsymbol x},y)
 =\mathbf{1}\{y>0\}
       \left\{-\log\tau
              +\frac12(\tau y-\widetilde{\boldsymbol x}^{\mathsf T}\boldsymbol\eta)^2\right\}
  -\mathbf{1}\{y=0\}\log\Phi(-\widetilde{\boldsymbol x}^{\mathsf T}\boldsymbol\eta)$,
where $\Phi$ and $\phi$ denote the standard normal distribution
and density functions. Defining $d_i=\mathbf{1}\{y_i>0\}$,
$t_i=\widetilde{\boldsymbol x}_i^{\mathsf T}\boldsymbol\eta$,
$\lambda(t)=\frac{\phi(t)}{\Phi(-t)}$, and
 $w(t)=\lambda'(t)=\lambda(t)\{\lambda(t)-t\}$,
the finite population estimating function and Hessian are $\boldsymbol\Psi_N(\boldsymbol\theta)
 =\frac1N\sum_{i\in U}
 \begin{pmatrix}
  \widetilde{\boldsymbol x}_i\{d_i(t_i-\tau y_i)+(1-d_i)\lambda(t_i)\}\\[2pt]
  d_i\{y_i(\tau y_i-t_i)-\tau^{-1}\}
 \end{pmatrix}$ and $\boldsymbol H_{\boldsymbol\theta}
 =\frac1N\sum_{i\in U}
 \begin{pmatrix}
  \{d_i+(1-d_i)w(t_i)\}\widetilde{\boldsymbol x}_i\widetilde{\boldsymbol x}_i^{\mathsf T}
       &-d_i y_i\widetilde{\boldsymbol x}_i\\
  -d_i y_i\widetilde{\boldsymbol x}_i^{\mathsf T}
       &d_i(y_i^2+\tau^{-2})
 \end{pmatrix}$, respectively.
The loss is convex and twice continuously differentiable
throughout $\Theta$, and a sufficient set of conditions for a
unique finite interior minimizer is given by
$\sum_{i:y_i>0}\widetilde{\boldsymbol x}_i\widetilde{\boldsymbol x}_i^{\mathsf T}\succ0$ and $\min_{\boldsymbol b\in\mathbb R^{p+r}}
       \sum_{i:y_i>0}(y_i-\widetilde{\boldsymbol x}_i^{\mathsf T}\boldsymbol b)^2>0$. The former condition yields
$\boldsymbol H_{\boldsymbol\theta}\succ0$ for every
$\boldsymbol\theta\in\Theta$, while the latter condition rules out a
linear interpolation of all the uncensored outcomes. These two conditions jointly imply
that the population loss attains its minimum in $\Theta$.\footnote{It is easy to check that these conditions are sufficient for the existence and uniqueness criterion in \citet[Theorem~1]{silvapulle1986existence}, applied to the Gaussian model with left censoring at zero.} Writing this minimizer as
$\boldsymbol\theta_N=(\boldsymbol\eta_N^{\mathsf T},\tau_N)^{\mathsf T}$,
the finite population Tobit coefficients and scale are then recovered as
$\boldsymbol\beta_N=\boldsymbol\eta_N/\tau_N$, and $\sigma_N=1/\tau_N$.
\end{example}

The estimands above often arise in survey settings. To begin with, the finite population mean and variance defined in Example~\ref{ex:population-mean} and Example~\ref{ex:population-dispersion} are of interest in numerous surveys. For instance, \citet{heathcote2010unequal}
use data from the Current Population Survey to study how average
hourly wages and the variance of log hourly wages have changed over time.
The regression coefficients in Example~\ref{ex:population-glm} are of
interest when the aim is to relate a survey outcome to respondent
characteristics. For example, \citet{binder1984categorical} make use of data
from the Canada Health Survey to fit a logistic regression for whether
a respondent used physician services in the previous year, with age,
income, and other respondent characteristics as covariates. The Tobit model in Example~\ref{ex:population-tobit} arises naturally, for instance,
in household expenditure surveys. In particular, if $y_i$ is household
$i$'s expenditure on a given good during the survey period, we have that
$y_i=0$ for households that did not purchase that good. The Tobit model can
then be used to study how household characteristics relate both to the probability that expenditure is positive and to expected expenditure among households that purchase the specific good.
\citet{tobin1958estimation} uses this specific model to study durable goods spending
relative to income in the Survey of Consumer Finances, and
\citet{blaylock1986demand} apply it to food expenditures in the context of the U.S.\
Continuing Consumer Expenditure Survey.

\section{The generalized difference estimating equations}
\label{sec:gd-estimating-equations}

Since the outcomes $y_i$ and (possibly) the covariates $\boldsymbol z_i$ are observed only for the sampled units, the
finite population estimating function $\boldsymbol\Psi_N(\boldsymbol\theta)$ in
\eqref{eq:finite-population-estimating-function-and-hessian} cannot be evaluated directly. A natural
approach is to estimate each of its components by inverse-probability weighting,
which then leads to the Horvitz--Thompson-type estimating function
\begin{equation}\label{eq:ht-estimating-function}
\widehat{\boldsymbol\Psi}_{\mathrm{HT}}(\boldsymbol\theta)
=\frac1N\sum_{i\in U}\frac{\delta_i}{\pi_i}
\nabla\ell_{\boldsymbol\theta}(\widetilde{\boldsymbol x}_i,y_i).
\end{equation}
This allows us to obtain $\widehat{\boldsymbol\theta}_{\mathrm{HT}}$ by solving
$\widehat{\boldsymbol\Psi}_{\mathrm{HT}}(\boldsymbol\theta)=\boldsymbol 0$.
Although this is a valid construction, and it accounts for the sampling design through inverse-probability weighting, it is potentially inefficient, since it does
not exploit the auxiliary variables observed outside the sample. To
incorporate the auxiliary information that is available for the entire finite population, we introduce a \textit{generalized difference} construction for the finite population estimating function. This terminology is motivated by the fact that the estimator we study is closely related to what is commonly known as the generalized difference estimator for the mean in model-assisted survey sampling \citep{cassel1976generalized}. To introduce our estimator, suppose that we have access to a class
$\mathcal F\subseteq\{\boldsymbol f:\mathcal X\to\mathbb R^q\}$
of working models to predict the gradient of the loss based on $\boldsymbol x_i$. We can then estimate the finite population estimating function by averaging these predictions over $U$ and adding a
Horvitz--Thompson estimate for the average difference between the actual
and predicted gradients, which functions as a debiasing term. This yields the generalized difference estimating
function
\begin{equation}\label{eq:gd-estimating-function}
\widehat{\boldsymbol\Psi}_{\mathrm{GD}}(\boldsymbol\theta;\boldsymbol f)
=\frac1N\sum_{i\in U}
\boldsymbol f(\boldsymbol x_i)
+\frac1N\sum_{i\in U}\frac{\delta_i}{\pi_i}
\left\{
\nabla\ell_{\boldsymbol\theta}(\widetilde{\boldsymbol x}_i,y_i)
-\boldsymbol f(\boldsymbol x_i)
\right\}.
\end{equation}
The advantage of the construction above when compared to \eqref{eq:ht-estimating-function} is that the first term incorporates the auxiliary information available for the
whole finite population, which can significantly reduce the variance of the final estimator whenever $\boldsymbol f$ accurately predicts the gradient of the loss. An appealing property of the generalized difference estimating function is that, for each fixed $\boldsymbol\theta$ and each working model $\boldsymbol f$ that is nonrandom under the sampling design, it is design-unbiased for the finite population estimating function, meaning $E_d\!\left[
\widehat{\boldsymbol\Psi}_{\mathrm{GD}}(\boldsymbol\theta;\boldsymbol f)
\right]
=\boldsymbol\Psi_N(\boldsymbol\theta)$.
Since the final estimand $\boldsymbol\theta_N$ satisfies the finite population estimating equation
$\boldsymbol\Psi_N(\boldsymbol\theta_N)=\boldsymbol0$, we can then obtain an estimate by
replacing the finite population estimating function with its generalized difference estimate
and solving the resulting equation. In notation, for a given working model
$\boldsymbol f\in\mathcal F$, we let
$\widehat{\boldsymbol\theta}_{\mathrm{GD}}(\boldsymbol f)\in\Theta$ denote the
\textit{generalized difference (GD) estimator} for $\boldsymbol\theta_N$,
and we define it as a solution, whenever one exists, to
\begin{equation}\label{eq:gd-estimator}
\widehat{\boldsymbol\Psi}_{\mathrm{GD}}
\bigl(\widehat{\boldsymbol\theta}_{\mathrm{GD}}(\boldsymbol f);
\boldsymbol f\bigr)=\boldsymbol0.
\end{equation}
The estimator that satisfies \eqref{eq:gd-estimator} is the main focus of this paper.

\subsection{Separable estimating functions}
\label{subsec:separable-estimating-functions}

Before discussing large sample properties of the estimator in \eqref{eq:gd-estimator} and describing our proposed method for fitting the working model, we show that several $M$-estimation problems admit a particularly simple representation of the associated estimating function, which motivates considering a slightly modified estimator. Specifically, suppose that for each $i \in U$ the gradient of the loss can be written as
\begin{equation}\label{eq:separable-gradient-decomposition}
 \nabla\ell_{\boldsymbol\theta}(\widetilde{\boldsymbol x}_i,y_i)
 =\boldsymbol a_{\boldsymbol\theta}(\boldsymbol x_i)
       -\boldsymbol b(\widetilde{\boldsymbol x}_i,y_i),
\end{equation}
where $\boldsymbol b$ does not depend on $\boldsymbol\theta$,
and $\boldsymbol a_{\boldsymbol\theta}(\boldsymbol x_i)$ can be
computed for every $i\in U$ at any specified value of $\boldsymbol\theta$. When the gradient of the loss admits such a decomposition for every unit in the population,
we refer to the finite population estimating function obtained by averaging
these gradients as
\textit{separable}, following \citet{chakrabortty2016robust}, who uses
the same term for a special case of this decomposition in the context
of semi-supervised estimation.
It is then clear that $N^{-1}\sum_{i\in U}\boldsymbol a_{\boldsymbol\theta}(\boldsymbol x_i)$
is known for each $\boldsymbol\theta$, and only the population
average of $\boldsymbol b$ needs to be estimated.
A natural first choice is to estimate the population average of
$\boldsymbol b$ by inverse-probability weighting, which yields
the separable Horvitz--Thompson-type estimating function
\begin{equation}\label{eq:separable-ht-estimating-function}
\widehat{\boldsymbol\Psi}_{\mathrm{HT,sep}}(\boldsymbol\theta)
=\frac1N\sum_{i\in U}\boldsymbol a_{\boldsymbol\theta}(\boldsymbol x_i)
 -\frac1N\sum_{i\in U}\frac{\delta_i}{\pi_i}
       \boldsymbol b(\widetilde{\boldsymbol x}_i,y_i).
\end{equation}
 The corresponding estimator $\widehat{\boldsymbol\theta}_{\mathrm{HT,sep}}$ then solves
$\widehat{\boldsymbol\Psi}_{\mathrm{HT,sep}}(\boldsymbol\theta)=\boldsymbol 0$.
Once again, to exploit the auxiliary covariates when estimating the population
average of $\boldsymbol b$, let $\mathcal G\subseteq
\{\boldsymbol g:\mathcal X\to\mathbb R^q\}$ be a
class of working models for $\boldsymbol b(\widetilde{\boldsymbol x},y)$, and for a given $\boldsymbol g\in\mathcal G$, define the separable generalized difference estimating function
\begin{equation}\label{eq:separable-gd-estimating-function}
\begin{aligned}
 \widehat{\boldsymbol\Psi}_{\mathrm{GD,sep}}
          (\boldsymbol\theta;\boldsymbol g)
 &=\frac1N\sum_{i\in U}
             \boldsymbol a_{\boldsymbol\theta}(\boldsymbol x_i)
       -\frac1N\sum_{i\in U}\boldsymbol g(\boldsymbol x_i)-\frac1N\sum_{i\in U}\frac{\delta_i}{\pi_i}
       \{\boldsymbol b(\widetilde{\boldsymbol x}_i,y_i)
                         -\boldsymbol g(\boldsymbol x_i)\}.
\end{aligned}
\end{equation}
In the expression above, unlike in the general estimating function in \eqref{eq:gd-estimating-function}, we have a known component $\boldsymbol a_{\boldsymbol\theta}(\boldsymbol x_i)$ which is averaged over the entire finite population.
As in \eqref{eq:gd-estimator}, the
proposed estimator for $\boldsymbol \theta_N$ is the corresponding \textit{separable generalized difference (GD) estimator} obtained by solving the following system of equations
\begin{equation}\label{eq:separable-gd-estimator}
 \widehat{\boldsymbol\Psi}_{\mathrm{GD,sep}}
 \bigl(\widehat{\boldsymbol\theta}_{\mathrm{GD,sep}}
                  (\boldsymbol g);
                  \boldsymbol g\bigr)
 =\boldsymbol0.
\end{equation}

We now illustrate this decomposition using the examples in Section~\ref{sec:setup-and-assumptions}. First, for the finite population mean in
Example~\ref{ex:population-mean}, we have
$a_\theta(\boldsymbol x)=\theta$ and
$b(\widetilde{\boldsymbol x},y)=y$. Second, for joint estimation of the mean and
variance in Example~\ref{ex:population-dispersion}, with
$\boldsymbol\theta=(\eta,\lambda)^{\mathsf T}$, the desired decomposition is given by
$\boldsymbol a_{\boldsymbol\theta}(\boldsymbol x)
 =\begin{pmatrix}
     \eta/\lambda\\[2pt]
     -\eta^2/(2\lambda^2)-1/(2\lambda)
   \end{pmatrix}$ and
$\boldsymbol b(\widetilde{\boldsymbol x},y)
 =\begin{pmatrix}y\\[2pt]-y^2/2\end{pmatrix}$.
Third, the GLMs with canonical link in Example~\ref{ex:population-glm} admit this decomposition when the GLM is specified as $p_{\boldsymbol\theta}(y\mid\boldsymbol x)$, with regressors observed for every unit in $U$. In this case, we have
$\boldsymbol a_{\boldsymbol\theta}(\boldsymbol x)
 =\boldsymbol x B'(\boldsymbol x^{\mathsf T}\boldsymbol\theta)$ and
$\boldsymbol b(\widetilde{\boldsymbol x},y)=\boldsymbol x y$. 

Additionally, we note in passing that the formulation in \eqref{eq:separable-gd-estimating-function} recovers the usual generalized difference estimator when the target is the finite population mean. In particular,
\eqref{eq:separable-gd-estimating-function} becomes $\widehat\Psi_{\mathrm{GD,sep}}(\theta; g)
 =\theta-\frac1N\sum_{i\in U}g(\boldsymbol x_i)
        -\frac1N\sum_{i\in S}\frac1{\pi_i}
                    \{y_i- g(\boldsymbol x_i)\}$,
and solving the estimating equation yields
$\widehat\theta_{\mathrm{GD,sep}}(g)
 =\frac1N\sum_{i\in U} g(\boldsymbol x_i)
       +\frac1N\sum_{i\in S}\frac1{\pi_i}
                    \{y_i-g(\boldsymbol x_i)\}$, which is the usual generalized difference estimator for the mean. Letting $g\equiv0$ yields the usual Horvitz--Thompson estimator for the mean,
$\widehat\theta_{\mathrm{HT,sep}}=N^{-1}\sum_{i\in S}y_i/\pi_i$.

Finally, we highlight that for a working model
that is nonrandom with respect to the sampling design,
we again have the desirable design unbiasedness property for the finite population estimating function, namely
$E_d\{\widehat{\boldsymbol\Psi}_{\mathrm{GD,sep}}
(\boldsymbol\theta;\boldsymbol g)\}
=\boldsymbol\Psi_N(\boldsymbol\theta)$.
Another desirable property stemming from the construction in \eqref{eq:separable-gd-estimating-function} is that
\begin{equation}\label{eq:separable-gd-hessian}
 \nabla_{\boldsymbol\theta}
 \widehat{\boldsymbol\Psi}_{\mathrm{GD,sep}}
       (\boldsymbol\theta;\boldsymbol g)
 =\frac1N\sum_{i\in U}
       \nabla_{\boldsymbol\theta}
                \boldsymbol a_{\boldsymbol\theta}(\boldsymbol x_i)
 =\boldsymbol H_{\boldsymbol\theta},
\end{equation}
and the quantity above can be computed from the known covariates $(\boldsymbol x_i)_{i\in U}$ at each
specified value of $\boldsymbol\theta$. This identity need not hold for the formulation in \eqref{eq:gd-estimating-function}, and, as we show in Appendix~\ref{app:separable-estimating-functions}, this specific property allows us to weaken some of the assumptions when establishing the asymptotic theory for separable estimating functions. Hereafter, we use \eqref{eq:separable-gd-estimating-function} with the resulting estimator in \eqref{eq:separable-gd-estimator} when the gradients admit the decomposition in \eqref{eq:separable-gradient-decomposition}, and \eqref{eq:gd-estimating-function} with the resulting estimator in \eqref{eq:gd-estimator}, otherwise. In addition, we derive the asymptotic theory separately for the two constructions, although the derivations for the separable case heavily rely on the ones we obtain for the general case, except in a few places where the property in \eqref{eq:separable-gd-hessian} leads to convenient simplifications.

Next, we turn to establishing the main large sample results for the general estimator in \eqref{eq:gd-estimator}, while we devote Appendix~\ref{app:separable-estimating-functions} to the corresponding theory for the separable case.

\section{Design-based inference under stability of the fitted working model}
\label{sec:design-based-inference-under-stability}
In this section, we leave the choice of the fitting criterion for the working model open and establish asymptotic normality and consistency of covariance estimation under a stability condition on the fitted model. In Section~\ref{sec:design-optimal-fitting}, we then use the expression for the asymptotic covariance that we obtain here to guide the choice of the fitting criterion.

\subsection{Asymptotic normality of the generalized difference estimator}
\label{subsec:gd-asymptotic-normality}

We introduce some useful shorthand notation before stating the large sample properties of the estimator in \eqref{eq:gd-estimator}. In particular, consider a collection $\boldsymbol v=(\boldsymbol v_i)_{i\in U}$, where each $\boldsymbol v_i$ can be a scalar, a vector or a matrix. We then let $P_N\boldsymbol v=N^{-1}\sum_{i\in U}\boldsymbol v_i$ denote the
population average of such a collection.
Further, we let its inverse-probability-weighted estimate be
$P_N^\pi\boldsymbol v=N^{-1}\sum_{i\in U}\delta_i\boldsymbol v_i/\pi_i$.
Finally, we define the finite population $L^2$ norm
$\|\boldsymbol v\|_N=(P_N\|\boldsymbol v\|^2)^{1/2}
 =(N^{-1}\sum_{i\in U}\|\boldsymbol v_i\|^2)^{1/2}$.
For a working model $\boldsymbol f$, we apply this notation to the
collection of predictions $(\boldsymbol f(\boldsymbol x_i))_{i\in U}$, so that,
for instance,
$\|\boldsymbol f\|_N
=\{N^{-1}\sum_{i\in U}\|\boldsymbol f(\boldsymbol x_i)\|^2\}^{1/2}$. 

So far, we have assumed that the working model is nonrandom with respect to the sampling design. However, we wish to establish asymptotic guarantees for working models that are fitted using the collected sample, from which we also obtain the final estimator. In order to safely use the sample for both of these goals, we need to impose some assumptions on the class to which the fitted model belongs. To this end, for each $N$, let $\widehat{\boldsymbol f}_N$ denote the
measurable model fitted using $(\boldsymbol x_i)_{i\in U}$ and $(\boldsymbol z_i,y_i)_{i\in S}$, and let
$\mathcal N(\mathcal F_N,\|\cdot\|_N,s)$ denote the covering number\footnote{The covering number
$\mathcal N(\mathcal F_N,\|\cdot\|_N,s)$ is the smallest number of
balls of radius $s$, centered at elements of $\mathcal F_N$, whose
union contains $\mathcal F_N$.} of a nonempty working model class $\mathcal F_N$. We then assume the following.

\begin{description}
\item[\assumptionlabel{F1}] There exists a sequence of nonempty deterministic classes $\{\mathcal F_N\}_{N \geq 1}$
satisfying
\[
 \int_0^1\sup_N
 \sqrt{\log\{\mathcal N(\mathcal F_N,\|\cdot\|_N,s)\}}\,ds<\infty,
\]
such that for the sequence of random functions $\{\widehat{\boldsymbol f}_N\}_{N \geq 1}$, we have
$P_d(\widehat{\boldsymbol f}_N\in\mathcal F_N)\to1$.
\item[\assumptionlabel{S}]
There exists a deterministic sequence
$\{\boldsymbol f_N^\circ\}_{N\geq1}$ such that the random functions $\widehat{\boldsymbol f}_N$ in \assumptionref{F1} satisfy
$\|\widehat{\boldsymbol f}_N-\boldsymbol f_N^\circ\|_N=o_{P_d}(1)$.
\end{description}
Conditions \assumptionref{F1} and \assumptionref{S} are the vector-valued counterparts of the typically simple realizations and
finite population $L^2$ stability conditions of
\citet{guo2023generalized}, respectively. 
The former condition limits the
complexity of the possible fitted models, while the latter requires
the fitted model to approach a deterministic sequence under the
sampling design.
For examples of fitted working models satisfying \assumptionref{F1}, including linear
and logistic regression, see \citet{guo2023generalized}.
After introducing our proposed fitting criterion in Section~\ref{sec:design-optimal-fitting}, we show an alternative route to establishing the large sample properties of the estimator via empirical risk minimization without assuming \assumptionref{S} a priori.

Before stating the main central limit theorem, we additionally require two conditions on the residuals associated with the deterministic sequence in \assumptionref{S}. To this end, for any deterministic collection of vectors
$\boldsymbol v=(\boldsymbol v_i)_{i\in U}$, with $\boldsymbol v_i \in \mathbb R^q$, we define the design covariance of
$\sqrt nP_N^\pi\boldsymbol v$ by
\begin{equation}\label{eq:scaled-ht-mean-covariance}
 \boldsymbol\Sigma_N(\boldsymbol v)
 =\frac n{N^2}\sum_{i,j\in U}
       \frac{\Delta_{ij}}{\pi_i\pi_j}
       \boldsymbol v_i\boldsymbol v_j^{\mathsf T}.
\end{equation}
For a random collection $\boldsymbol v$, we similarly use $\boldsymbol\Sigma_N(\boldsymbol v)$ to denote the right-hand side of \eqref{eq:scaled-ht-mean-covariance} evaluated at the realized collection.
For a model $\boldsymbol f$ and a parameter
$\boldsymbol\theta$, let
$\boldsymbol r(\boldsymbol f,\boldsymbol\theta)
 =(\boldsymbol r_i(\boldsymbol f,\boldsymbol\theta))_{i\in U}$
be the collection of residuals, where
$\boldsymbol r_i(\boldsymbol f,\boldsymbol\theta)
 =\nabla\ell_{\boldsymbol\theta}(\widetilde{\boldsymbol x}_i,y_i)
      -\boldsymbol f(\boldsymbol x_i)$.
With this notation, we are ready to impose the following conditions on the deterministic residuals.
\begin{description}
\item[\assumptionlabel{R1}] The residuals computed at $\boldsymbol f_N^\circ$ and
$\boldsymbol\theta_N$ satisfy
$\frac1N\max_{i\in U}
 \|\boldsymbol r_i(\boldsymbol f_N^\circ,\boldsymbol\theta_N)\|^2
 \to0$.

\item[\assumptionlabel{R2}] The design covariance
$\boldsymbol\Sigma_N\{\boldsymbol r(\boldsymbol f_N^\circ,\boldsymbol\theta_N)\} \to \boldsymbol\Sigma$, where $\boldsymbol\Sigma$ is a finite, deterministic covariance matrix.
\end{description}
Here, condition \assumptionref{R1} allows us to control the largest deterministic residual on the $\sqrt{N}$ scale, while \assumptionref{R2} specifies the limiting design covariance of the appropriately scaled sum of deterministic residuals. The result below establishes asymptotic normality.

\begin{theorem}[Asymptotic linearity and normality]
\label{thm:appendix-estimator-clt}
Suppose \assumptionref{D1}, \assumptionref{D3}, \assumptionref{M1}--\assumptionref{M4}, \assumptionref{F1}, \assumptionref{S}, \assumptionref{R1}, and \assumptionref{R2}
hold. The estimating equation
\eqref{eq:gd-estimator} with $\widehat{\boldsymbol f}_N$ has a unique
solution with probability tending to one, and its solution\footnote{Here, one may take a measurable choice of such a solution whenever one exists and, otherwise, use any fixed point of $\Theta$.}
$\widehat{\boldsymbol\theta}_{\mathrm{GD}}
\coloneqq\widehat{\boldsymbol\theta}_{\mathrm{GD}}(\widehat{\boldsymbol f}_N)$ satisfies
\begin{equation}\label{eq:gd-linearization}
 \sqrt n(\widehat{\boldsymbol\theta}_{\mathrm{GD}}-\boldsymbol\theta_N)
 =-\boldsymbol H_{\boldsymbol\theta_N}^{-1}
    \sqrt n(P_N^\pi-P_N)
    \boldsymbol r(\boldsymbol f_N^\circ,\boldsymbol\theta_N)
    +o_{P_d}(1).
\end{equation}
In particular,
\begin{equation}\label{eq:gd-clt}
 \sqrt n(\widehat{\boldsymbol\theta}_{\mathrm{GD}}-\boldsymbol\theta_N)
 \overset{d}{\longrightarrow}\mathcal N_q\!\left(\boldsymbol0,
                      \boldsymbol H^{-1}\boldsymbol\Sigma\boldsymbol H^{-1}\right).
\end{equation}

\end{theorem}
As is clear from the linear expansion in \eqref{eq:gd-linearization}, one of the main steps en route to establishing asymptotic normality for our estimator consists in showing that $\sqrt n(P_N^\pi-P_N)
\boldsymbol r(\boldsymbol f_N^\circ,\boldsymbol\theta_N)$ is asymptotically normal. We do so by adapting the normal approximation results of \citet{michelen2026central} to weighted sums of inclusion indicators whose joint law satisfies the strongly Rayleigh property. In particular, this allows us to show asymptotic normality of the generalized difference estimator under the wide variety of sampling designs covered by \assumptionref{D3}.

\subsection{Covariance estimation for the generalized difference estimator}
\label{subsec:gd-covariance-estimation}
To estimate the limiting covariance in
\eqref{eq:gd-clt}, we evaluate the residuals at
$\widehat{\boldsymbol f}_N$ and $\widehat{\boldsymbol\theta}_{\mathrm{GD}}$.
A natural estimator is given by
\begin{equation}\label{eq:gd-covariance-estimator}
 \widehat{\boldsymbol V}^{\mathrm{GD}}_{N}
 =\left(P_N^\pi\nabla^2\ell_{\widehat{\boldsymbol\theta}_{\mathrm{GD}}}\right)^{-1}
   \widehat{\boldsymbol\Sigma}_{N}
       \{\boldsymbol r(\widehat{\boldsymbol f}_N,\widehat{\boldsymbol\theta}_{\mathrm{GD}})\}
   \left(P_N^\pi\nabla^2\ell_{\widehat{\boldsymbol\theta}_{\mathrm{GD}}}\right)^{-1},
\end{equation}
which has the classical ``sandwich'' form for survey estimating equations; see, for instance, \citet{binder1983variances}.
In particular, the two outer factors estimate
$\boldsymbol H_{\boldsymbol\theta_N}^{-1}$, and the middle factor estimates
$\boldsymbol\Sigma_N\{\boldsymbol r(\boldsymbol f_N^\circ,\boldsymbol\theta_N)\}$.
We consider two possible estimators for this last quantity, depending on whether we operate under a fixed-size or a random-size design. Starting with the random-size designs, whenever \assumptionref{D2} holds, we can use the classical Horvitz--Thompson covariance estimator. In particular, for  any deterministic collection of vectors $\boldsymbol v=(\boldsymbol v_i)_{i\in U}$, with $\boldsymbol v_i \in \mathbb R^q$, we let
\begin{equation}\label{eq:ht-covariance-estimator}
 \widehat{\boldsymbol\Sigma}_{N,\mathrm{HT}}(\boldsymbol v)
 =\frac n{N^2}\sum_{i,j\in U}
       \frac{\delta_i \delta_j}{\pi_{ij}}\frac{\Delta_{ij}}{\pi_i \pi_j}
       \boldsymbol v_{i}\boldsymbol v_j^{\mathsf T}.
\end{equation}
Clearly, the estimator is design unbiased for \eqref{eq:scaled-ht-mean-covariance} in the case of fixed $\boldsymbol v$, since
each pair of units has joint inclusion probability $\pi_{ij}$.
The proposed estimator for random-size designs is then $\widehat{\boldsymbol\Sigma}_{N,\mathrm{HT}}
 \{\boldsymbol r(\widehat{\boldsymbol f}_N,\widehat{\boldsymbol\theta}_{\mathrm{GD}})\}$.

A limitation of $\widehat{\boldsymbol\Sigma}_{N,\mathrm{HT}}(\boldsymbol v)$ is that it need not be positive semidefinite \citep{matei2005evaluation}. However, when it comes to fixed-size designs, we can leverage one of their properties to obtain a different estimator that does not share this issue. In particular, since for fixed-size designs it holds that $\sum_{j\in U}\delta_j=n$ with probability one, taking the covariance of both sides of this identity with $\delta_i$ we obtain
\begin{equation}\label{eq:fixed-size-covariance-row-sums}
 \sum_{j\in U}\Delta_{ij}
 =\operatorname{Cov}_d\!\left(\delta_i,\sum_{j\in U}\delta_j\right)=0.
\end{equation}

Using this property, together with symmetry of $\Delta_{ij}$, we obtain for any collection of vectors $\boldsymbol u = (\boldsymbol u_i)_{i\in U}$,
\begin{equation}\label{eq:syg-matrix-identity}
 \sum_{i,j\in U}\Delta_{ij}\boldsymbol u_i\boldsymbol u_j^{\mathsf T}
 =-\frac12\sum_{\substack{i,j\in U\\i\ne j}}\Delta_{ij}
       (\boldsymbol u_i-\boldsymbol u_j)
       (\boldsymbol u_i-\boldsymbol u_j)^{\mathsf T}.
\end{equation}
By the identity above with $\boldsymbol u_i=\boldsymbol v_i/\pi_i$, we notice that \eqref{eq:scaled-ht-mean-covariance} can be rewritten as
\begin{equation}\label{eq:syg-covariance}
 \boldsymbol\Sigma_{N}(\boldsymbol v)
 =-\frac n{2N^2}
   \sum_{\substack{i,j\in U\\i\ne j}}
       \Delta_{ij}
       \left(\frac{\boldsymbol v_i}{\pi_i}
                  -\frac{\boldsymbol v_j}{\pi_j}\right)
       \left(\frac{\boldsymbol v_i}{\pi_i}
                  -\frac{\boldsymbol v_j}{\pi_j}\right)^{\mathsf T},
\end{equation}
which can be estimated unbiasedly for fixed $\boldsymbol v$ by
\begin{equation}\label{eq:syg-covariance-estimator}
 \widehat{\boldsymbol\Sigma}_{N,\mathrm{SYG}}(\boldsymbol v)
 =-\frac n{2N^2}
   \sum_{\substack{i,j\in U\\i\ne j}}
       \frac{\delta_i \delta_j}{\pi_{ij}}\Delta_{ij}
       \left(\frac{\boldsymbol v_i}{\pi_i}
                  -\frac{\boldsymbol v_j}{\pi_j}\right)
       \left(\frac{\boldsymbol v_i}{\pi_i}
                  -\frac{\boldsymbol v_j}{\pi_j}\right)^{\mathsf T}.
\end{equation}
The proposed estimator for fixed-size designs is then $\widehat{\boldsymbol\Sigma}_{N,\mathrm{SYG}}
 \{\boldsymbol r(\widehat{\boldsymbol f}_N,\widehat{\boldsymbol\theta}_{\mathrm{GD}})\}$. This estimator has the same form as the classical Sen--Yates--Grundy estimator
\citep{sen1953variance,yates1953selection}. We note that, under \assumptionref{D4*}, we have
$\pi_{ij}\leq\pi_i\pi_j$ for distinct units, which implies that $\widehat{\boldsymbol\Sigma}_{N,\mathrm{SYG}}(\boldsymbol v)$ is positive semidefinite for every sample.

An additional advantage of $\widehat{\boldsymbol\Sigma}_{N,\mathrm{SYG}}$ is that it allows us to establish covariance consistency under the assumptions of Theorem~\ref{thm:appendix-estimator-clt}
and \assumptionref{D2} for fixed-size designs. On the other hand, when using
$\widehat{\boldsymbol\Sigma}_{N,\mathrm{HT}}$, we also impose the following
condition on the deterministic residuals.
\begin{description}
\item[\assumptionlabel{R3}] The population average of squared deterministic residuals satisfies
\begin{equation}\label{eq:ht-residual-second-moment}
 P_N\|\boldsymbol r(\boldsymbol f_N^\circ,\boldsymbol\theta_N)\|^2
 =O(1).
\end{equation}
\end{description}
Let $\widehat{\boldsymbol V}^{\mathrm{GD}}_{N,\mathrm{HT}}$ and
$\widehat{\boldsymbol V}^{\mathrm{GD}}_{N,\mathrm{SYG}}$ denote the estimators obtained by substituting
$\widehat{\boldsymbol\Sigma}_{N,\mathrm{HT}}$ and $\widehat{\boldsymbol\Sigma}_{N,\mathrm{SYG}}$,
respectively, into \eqref{eq:gd-covariance-estimator}. We establish consistency of these estimators in the following theorem.

\begin{theorem}[Consistency of the covariance estimators]
\label{thm:appendix-covariance-consistency}
Suppose \assumptionref{D2} and the assumptions of
Theorem~\ref{thm:appendix-estimator-clt} hold. For fixed-size designs,
\begin{equation}\label{eq:gd-syg-covariance-consistency}
 \widehat{\boldsymbol V}^{\mathrm{GD}}_{N,\mathrm{SYG}}
 \overset{P_d}{\longrightarrow}\boldsymbol H^{-1}\boldsymbol\Sigma\boldsymbol H^{-1}.
\end{equation}
For a general sampling design, possibly of random size, if \assumptionref{R3}
also holds, then
\begin{equation}\label{eq:gd-ht-covariance-consistency}
 \widehat{\boldsymbol V}^{\mathrm{GD}}_{N,\mathrm{HT}}
 \overset{P_d}{\longrightarrow}\boldsymbol H^{-1}\boldsymbol\Sigma\boldsymbol H^{-1}.
\end{equation}
\end{theorem}
Having established the desired asymptotic normality and covariance consistency results, we may now use these to guide the choice of the criterion for fitting the working model.

\section{Fitting the working model by minimizing the design-optimal empirical risk}
\label{sec:design-optimal-fitting}

\subsection{The design-optimal risk}
\label{subsec:design-optimal-risk}
In Section~\ref{sec:design-based-inference-under-stability}, we have seen conditions under which we
can fit the working model on the same sample used to estimate the finite
population parameter. One of these conditions requires restricting the
complexity of the working model class, as in \assumptionref{F1}. However, within such a class,
we may be unable to obtain accurate predictions for every unit. Thus, we now ask how to choose among the available working models, given
that our objective is to estimate $\boldsymbol\theta_N$ as precisely as
possible. A natural object to target when fitting the model is (a function of) the asymptotic covariance of the estimator. Looking at the linear expansion in \eqref{eq:gd-linearization}, we note that the design covariance of the leading term is $\boldsymbol H_{\boldsymbol\theta_N}^{-1}
 \boldsymbol\Sigma_N
   \{\boldsymbol r(\boldsymbol f_N^\circ,\boldsymbol\theta_N)\}
 \boldsymbol H_{\boldsymbol\theta_N}^{-1}$. If we attribute equal importance to the estimates of each component of $\boldsymbol{\theta}_N$, a reasonable fitting criterion is the sum of the componentwise asymptotic variances, or, equivalently, the trace of the asymptotic covariance matrix of the estimator. After replacing $\boldsymbol f_N^\circ$ with $\boldsymbol f$ in $\boldsymbol H_{\boldsymbol\theta_N}^{-1}
 \boldsymbol\Sigma_N
   \{\boldsymbol r(\boldsymbol f_N^\circ,\boldsymbol\theta_N)\}
 \boldsymbol H_{\boldsymbol\theta_N}^{-1}$ and taking the trace, we then obtain
 \begin{equation}\label{eq:gd-design-optimal-risk}
 R^{\mathrm{GD}}(\boldsymbol f)
 =\operatorname{tr}\!\left[
   \boldsymbol H_{\boldsymbol\theta_N}^{-1}
   \boldsymbol\Sigma_N\{\boldsymbol r(\boldsymbol f, \boldsymbol{\theta}_N)\}
   \boldsymbol H_{\boldsymbol\theta_N}^{-1}\right].
\end{equation}
 We call the quantity above \textit{design-optimal risk}, and we note that
it is closely related to the A-optimality criterion in optimal
design \citep{pukelsheim2006optimal,wangma2021optimal}. The design-optimal risk has quite an intuitive interpretation: the sampling design determines how the gradient residuals contribute to sampling variability, while the inverse Hessian translates errors made in predicting the gradient into first-order parameter errors.\footnote{Whenever the estimands are obtained through a
smooth transformation $T$ of $\boldsymbol\theta_N$, as in
Examples~\ref{ex:population-dispersion} and~\ref{ex:population-tobit},
the delta method suggests multiplying the matrix inside the trace
in \eqref{eq:gd-design-optimal-risk} on the left by the Jacobian
$DT(\boldsymbol\theta_N)$ and on the right by $\{DT(\boldsymbol\theta_N)\}^{\mathsf T}$.
Although we do not pursue this extension either theoretically or
in our simulations, we expect our results to extend readily to these
reparametrizations under suitable regularity conditions.}
We also remark that whenever the Hessian is a scalar multiple of the identity\footnote{This is the case, for instance, whenever the estimand is a scalar.}, it simply contributes
a common multiplicative factor to  the risk and, thus, it can be disregarded when minimizing the risk.

\subsection{The design-optimal empirical risk}
\label{subsec:design-optimal-empirical-risk}
Clearly, the design-optimal risk in \eqref{eq:gd-design-optimal-risk} cannot be used directly as a fitting criterion since it depends on (i) unobserved outcomes and (ii) the unknown finite population estimand $\boldsymbol\theta_N$.
We start by noting that we can deal with (ii) by simply computing a preliminary estimate of $\boldsymbol\theta_N$ which does not incorporate any model $\boldsymbol f$. A natural choice is $\widetilde{\boldsymbol\theta}=\widehat{\boldsymbol\theta}_{\mathrm{HT}}$, obtained by setting \eqref{eq:ht-estimating-function} equal to zero. We can then plug $\widetilde{\boldsymbol\theta}$ into the expression \eqref{eq:gd-design-optimal-risk} in place of $\boldsymbol\theta_N$. Once we have such a preliminary estimate, we can address (i) by estimating $\boldsymbol H_{\widetilde{\boldsymbol\theta}}$ and $\boldsymbol\Sigma_N\{\boldsymbol r(\boldsymbol f, \widetilde{\boldsymbol\theta})\}$. For the former quantity, we can use inverse-probability weighting to obtain the estimate $P_N^\pi\nabla^2\ell_{\widetilde{\boldsymbol\theta}}$. For the latter, we have already seen that \eqref{eq:ht-covariance-estimator} and \eqref{eq:syg-covariance-estimator} can be used for covariance estimation, so we reuse those expressions and compute  $\widehat{\boldsymbol\Sigma}_{N,\mathrm{HT}}\{\boldsymbol r(\boldsymbol f, \widetilde{\boldsymbol\theta})\}$ and $\widehat{\boldsymbol\Sigma}_{N,\mathrm{SYG}}\{\boldsymbol r(\boldsymbol f, \widetilde{\boldsymbol\theta})\}$ for random-size and fixed-size designs, respectively.
With these quantities in hand, we can define the \textit{design-optimal empirical risk} as
\begin{equation}\label{eq:gd-design-optimal-empirical-risk}
 \widehat R^{\mathrm{GD}}(\boldsymbol f)
 =\operatorname{tr}\!\left[\left(P_N^\pi\nabla^2\ell_{\widetilde{\boldsymbol\theta}}\right)^{-1}
   \widehat{\boldsymbol\Sigma}_{N}
              \{\boldsymbol r(\boldsymbol f, \widetilde{\boldsymbol\theta})\}
   \left(P_N^\pi\nabla^2\ell_{\widetilde{\boldsymbol\theta}}\right)^{-1}
 \right],
\end{equation}
where $\widehat{\boldsymbol\Sigma}_{N}\{\boldsymbol r(\boldsymbol f, \widetilde{\boldsymbol\theta})\}$ denotes either of the two estimators above based on whether we operate in a random-size or fixed-size design setting. In particular, we denote the design-optimal empirical risk by $\widehat R_{\mathrm{HT}}^{\mathrm{GD}}(\boldsymbol f)$ and $\widehat R_{\mathrm{SYG}}^{\mathrm{GD}}(\boldsymbol f)$ in the former and latter cases, respectively.
We note that the choice of $\widehat{\boldsymbol\Sigma}_{N,\mathrm{SYG}}\{\boldsymbol r(\boldsymbol f, \widetilde{\boldsymbol\theta})\}$
for fixed-size
designs is especially important here, since, under our assumptions, this matrix is positive semidefinite for every sample, which in turn implies
$\widehat R_{\mathrm{SYG}}^{\mathrm{GD}}(\boldsymbol f)\geq0$ for every $\boldsymbol f$. This turns out to be relevant when fitting the working model, as $\widehat R_{\mathrm{HT}}^{\mathrm{GD}}(\boldsymbol f)$ can be
unbounded below over a working model class with unbounded predictions on the finite population, in which case the
empirical risk would have no minimizer.

\subsection{Inference from minimizing the design-optimal empirical risk}
\label{subsec:design-optimal-erm-inference}

Having introduced a specific fitting criterion for the working model, we also wish to derive the asymptotic theory from the minimization of the proposed design-optimal empirical risk, without having to rely on assumption \assumptionref{S}. In order to obtain the desired asymptotic normality and covariance consistency results, a common route in the literature involves assuming well-separation of the population risk minimizer; see, for instance,
\citet[Theorem~5.7]{vandervaart1998asymptotic} for the classical condition, and
\citet{qu2025randomization} for a design-based version of well-separation. Intuitively, this condition means that for working models in our class that are not ``too close'' (in the appropriate norm) to the population minimizer, their risk cannot be ``too close'' to the one incurred at the population minimizer.
In formulating this condition, we must account for directions that are not identifiable due to the sampling design.
For example, under SRSWOR, adding a constant vector to every
prediction leaves the design-optimal risk unchanged, meaning
$R^{\mathrm{GD}}(\boldsymbol f+\boldsymbol a)
 =R^{\mathrm{GD}}(\boldsymbol f)$ for any $\boldsymbol a\in\mathbb R^q$.
Thus, in this case, whenever both working models belong to the class, their
$\|\cdot\|_N$-distance is $\|\boldsymbol a\|$, despite their
identical risks. It then follows that, under SRSWOR, adding a constant to the minimizer of the design-optimal risk leaves the risk itself unchanged. As a consequence, well-separation in the original norm can
fail for reasons intrinsic to the sampling design. This invariance is clearly desirable, since the final estimator is
also unchanged by such directions, but it requires us to formulate well-separation
after removing these unidentifiable directions.
For that purpose, we define $\boldsymbol C_N$ to be the covariance matrix of
$(\delta_i/\pi_i)_{i\in U}$, given by
\begin{equation}\label{eq:design-covariance-matrix}
 \boldsymbol C_N
 =\left(\frac{\Delta_{ij}}{\pi_i\pi_j}\right)_{i,j\in U}.
\end{equation}
We then define its null space by
$\mathcal K_N=\ker(\boldsymbol C_N)
=\{\boldsymbol v\in\mathbb R^N:\boldsymbol C_N\boldsymbol v=\boldsymbol0\}$, and we let
$\mathcal K_N^\perp$ denote its Euclidean orthogonal complement.\footnote{For more intuition on $\mathcal K_N$, we refer the interested reader to Appendix~\ref{app:design-optimal-erm-results}, where we characterize this null space in detail for several sampling designs of interest.}
Finally, we let $\boldsymbol Q_N$ be the orthogonal projection onto
$\mathcal K_N^\perp$, defined for $\boldsymbol v\in\mathbb R^N$ by
\begin{equation}\label{eq:projection-onto-k-perp}
 \boldsymbol Q_N\boldsymbol v
 =\underset{\boldsymbol u\in\mathcal K_N^\perp}{\operatorname{argmin}}
       \|\boldsymbol v-\boldsymbol u\|^2.
\end{equation}
For a vector-valued model, $\boldsymbol Q_N$ is understood to act on each
coordinate of its predictions over the population.
Having defined the relevant quantities, we are now ready to formulate the well-separation condition for approximate
minimizers in terms of ``projected'' predictions.

\begin{description}
\item[\assumptionlabel{W}] For all sufficiently large $N$, there exists a
$\boldsymbol f_N^*\in\mathcal F_N$ such that
$\boldsymbol f_N^*
 \in\underset{\boldsymbol f\in\mathcal F_N}{\operatorname{argmin}}
        R^{\mathrm{GD}}(\boldsymbol f).$
Additionally, for every $\epsilon>0$, there exist $\eta_\epsilon>0$ and
$N_\epsilon$ such that, for all $N\geq N_\epsilon$,
\[
 \inf_{\substack{\boldsymbol f\in\mathcal F_N:\\
       \|\boldsymbol Q_N(
           \boldsymbol f-\boldsymbol f_N^*)\|_N\geq\epsilon}}
 \bigl\{R^{\mathrm{GD}}(\boldsymbol f)
                         -R^{\mathrm{GD}}(\boldsymbol f_N^*)\bigr\}
 \geq\eta_\epsilon.
\]
\end{description}

Although the condition above need not always hold for arbitrary working model classes and sampling designs, Theorem~\ref{thm:appendix-convex-well-separation} in the Appendix provides sufficient conditions under which a convex class of working models satisfies \assumptionref{W}. 

We next turn to uniform convergence of the design-optimal empirical risk $\widehat R^{\mathrm{GD}}(\boldsymbol f)$ to the design-optimal risk $R^{\mathrm{GD}}(\boldsymbol f)$ over the working model class. To this end, we
impose two bounds on the residuals uniformly over the working model class.

\begin{description}
\item[\assumptionlabel{U1}] The average of squared residuals satisfies $\sup_{\boldsymbol f\in\mathcal F_N}
 P_N\|\boldsymbol r(\boldsymbol f, \boldsymbol\theta_N)\|^2=O(1)$.

\item[\assumptionlabel{U2}] The residuals satisfy
$\frac1N\sup_{\boldsymbol f\in\mathcal F_N}
 \max_{i\in U}\|\boldsymbol r_i(\boldsymbol f, \boldsymbol\theta_N)\|^2
 \to0.$
\end{description}
It is easy to see that the conditions above are the counterparts (uniformly over the working model class) of \assumptionref{R3} and \assumptionref{R1}, respectively. Finally, we require a condition on the preliminary estimate.

\begin{description}
\item[\assumptionlabel{P}] The preliminary estimate $\widetilde{\boldsymbol\theta}$ takes values in $\Theta$ and
satisfies  $\sqrt n\,
 \|\widetilde{\boldsymbol\theta}-\boldsymbol\theta_N\|
 =O_{P_d}(1)$.
\end{description}
This condition is clearly satisfied by any $\sqrt{n}$-consistent preliminary estimate. It follows from Theorem~\ref{thm:appendix-estimator-clt} applied with the model class containing only the zero working model, under assumptions \assumptionref{R1} and \assumptionref{R2} imposed on the gradients, that the preliminary estimate $\widetilde{\boldsymbol\theta}=\widehat{\boldsymbol\theta}_{\mathrm{HT}}$ satisfies this requirement. We weaken this assumption by only requiring consistency when we discuss separable estimating functions in Appendix~\ref{app:separable-estimating-functions}.

With these new assumptions, we can establish asymptotic normality and covariance consistency from design-optimal empirical risk minimization, without assuming \assumptionref{S} a priori.

\begin{theorem}[Asymptotic normality and covariance estimation from design-optimal empirical risk minimization]
\label{thm:erm-inference}
Suppose \assumptionref{D1}--\assumptionref{D4*}, \assumptionref{M1}--\assumptionref{M4}, \assumptionref{F1}, \assumptionref{U1}, \assumptionref{U2}, \assumptionref{W}, \assumptionref{P}, and \assumptionref{R2} hold, with $\boldsymbol r(\boldsymbol f_N^*,\boldsymbol\theta_N)$ replacing $\boldsymbol r(\boldsymbol f_N^\circ,\boldsymbol\theta_N)$ throughout the theorem. Further,
for $\xi_N=o_{P_d}(1)$, the fitted model, on the event
$\{\widehat{\boldsymbol f}_N\in\mathcal F_N\}$, is an approximate minimizer in the sense that
$\widehat R^{\mathrm{GD}}(\widehat{\boldsymbol f}_N)
 \leq\inf_{\boldsymbol f\in\mathcal F_N}
       \widehat R^{\mathrm{GD}}(\boldsymbol f)+\xi_N.$
Then the estimator from
Procedure~\ref{alg:gd-risk-fitting} satisfies the asymptotic linearity
and normality conclusions in Theorem~\ref{thm:appendix-estimator-clt}.
The covariance consistency claims of
Theorem~\ref{thm:appendix-covariance-consistency} also hold.
\end{theorem}

As stated below, Theorem~\ref{thm:erm-inference} also allows us to compare the estimator obtained from our fitting criterion with the generalized difference estimator of the same form resulting from any deterministic working model that can be approximated arbitrarily closely in $\|\cdot\|_N$ by models in $\mathcal F_N$.

\begin{corollary}[Asymptotic optimality within the working model class]
\label{cor:erm-no-harm}
\leavevmode
\begin{resultparts}
\item Suppose the assumptions of Theorem~\ref{thm:erm-inference} hold. Let $\boldsymbol f_N^\circ$ be any deterministic sequence of working models such that
$\inf_{\boldsymbol f\in\mathcal F_N}\|\boldsymbol f-\boldsymbol f_N^\circ\|_N=0$
for each $N$.
Suppose further that \assumptionref{R2} holds for this sequence, with
$\boldsymbol\Sigma_N\{\boldsymbol r(\boldsymbol f_N^\circ,\boldsymbol\theta_N)\}\to\boldsymbol\Sigma^\circ$. Then the trace of the asymptotic covariance
of our estimator is no larger than that of
$\widehat{\boldsymbol\theta}_{\mathrm{GD}}(\boldsymbol f_N^\circ)$, that is,
\begin{equation}\label{eq:erm-optimality}
  \operatorname{tr}(\boldsymbol H^{-1}\boldsymbol\Sigma\boldsymbol H^{-1})
  \leq
  \operatorname{tr}(\boldsymbol H^{-1}\boldsymbol\Sigma^\circ\boldsymbol H^{-1}).
\end{equation}
\item In particular, if $\inf_{\boldsymbol f\in\mathcal F_N}\|\boldsymbol f\|_N=0$ for each $N$ and \assumptionref{R2} holds for the zero working model, with
$\boldsymbol\Sigma_N(\nabla\ell_{\boldsymbol\theta_N})\to\boldsymbol\Sigma_{\mathrm{HT}}$,
then the trace of the asymptotic covariance of our estimator is no larger than
that of the unadjusted Horvitz--Thompson estimator defined by
$\widehat{\boldsymbol\Psi}_{\mathrm{HT}}
(\widehat{\boldsymbol\theta}_{\mathrm{HT}})=\boldsymbol 0$, that is,
\begin{equation}\label{eq:erm-ht-comparison}
  \operatorname{tr}(\boldsymbol H^{-1}\boldsymbol\Sigma\boldsymbol H^{-1})
  \leq
  \operatorname{tr}(\boldsymbol H^{-1}\boldsymbol\Sigma_{\mathrm{HT}}\boldsymbol H^{-1}).
\end{equation}
\end{resultparts}
\end{corollary}
The second statement in the result above is particularly important, since it allows us to state that, whenever the zero working model can be approximated arbitrarily closely by models in $\mathcal F_N$ and the relevant assumptions hold, our final estimator is no less efficient, in the ``design-optimal sense'' above, than the estimator which makes no use of the working model. In particular, this ``no-harm'' result is achieved by aligning the fitting criterion of the working model with the quantity we wish to minimize, instead of performing a subsequent linear calibration step as in \citet{cohen2024noharm} and \citet{ji2026predictions}.

Below, we summarize the complete inferential procedure.
\begin{algorithm}[H]
\caption{$M$-estimation with design-optimal fitting for general estimating functions}
\label{alg:gd-risk-fitting}
\begin{enumerate}
 \item Compute a preliminary estimate $\widetilde{\boldsymbol\theta}$ satisfying \assumptionref{P}, for instance by taking $\widetilde{\boldsymbol\theta}=\widehat{\boldsymbol\theta}_{\mathrm{HT}}$.
 \item Using
 $\widetilde{\boldsymbol\theta}$, fit $\widehat{\boldsymbol f}_N$
 by minimizing $\widehat R^{\mathrm{GD}}(\boldsymbol f)$ in
 \eqref{eq:gd-design-optimal-empirical-risk} over $\mathcal F_N$.
 \item Holding $\widehat{\boldsymbol f}_N$ fixed, solve
 \eqref{eq:gd-estimator} to obtain $\widehat{\boldsymbol\theta}_{\mathrm{GD}}$.
 \item Compute $\widehat{\boldsymbol V}^{\mathrm{GD}}_{N,\mathrm{HT}}$ and $\widehat{\boldsymbol V}^{\mathrm{GD}}_{N,\mathrm{SYG}}$ using
 \eqref{eq:gd-covariance-estimator} for random-size and fixed-size designs, respectively.
 For $0<\alpha<1$, let $z_{1-\alpha/2}$ be the $1-\alpha/2$ quantile of the standard normal
 distribution, and, for each coordinate $k=1,\ldots,q$, report the marginal Wald confidence interval at nominal level $100(1-\alpha)\%$
 \[
 \left[
   (\widehat{\boldsymbol\theta}_{\mathrm{GD}})_k
   -z_{1-\alpha/2}\sqrt{\frac{(\widehat{\boldsymbol V}^{\mathrm{GD}}_{N,\mathrm{HT}})_{kk}}{n}},
   \;(\widehat{\boldsymbol\theta}_{\mathrm{GD}})_k
   +z_{1-\alpha/2}\sqrt{\frac{(\widehat{\boldsymbol V}^{\mathrm{GD}}_{N,\mathrm{HT}})_{kk}}{n}}
 \right]
 \]
 for random-size designs whenever $(\widehat{\boldsymbol V}^{\mathrm{GD}}_{N,\mathrm{HT}})_{kk}$ is nonnegative, or
 \[
 \left[
   (\widehat{\boldsymbol\theta}_{\mathrm{GD}})_k
   -z_{1-\alpha/2}\sqrt{\frac{(\widehat{\boldsymbol V}^{\mathrm{GD}}_{N,\mathrm{SYG}})_{kk}}{n}},
   \;(\widehat{\boldsymbol\theta}_{\mathrm{GD}})_k
   +z_{1-\alpha/2}\sqrt{\frac{(\widehat{\boldsymbol V}^{\mathrm{GD}}_{N,\mathrm{SYG}})_{kk}}{n}}
 \right]
 \]
 for fixed-size designs. Then, for each coordinate $k$ such that $(\boldsymbol H^{-1}\boldsymbol\Sigma\boldsymbol H^{-1})_{kk}>0$, the interval has asymptotic design coverage $1-\alpha$.
\end{enumerate}
\end{algorithm}

\section{Experiments}
We now illustrate how the criterion for fitting the working model affects the efficiency of the final estimator. We do so by considering some of the $M$-estimands we introduced in Section~\ref{sec:setup-and-assumptions}. We first consider two experiments with simulated data, followed by two experiments with real-world data.
\label{sec:experiments}
\subsection{Finite population mean estimation}\label{subsec:sim-mean} We start with estimation of the mean of a binary outcome. To this end, we consider a simulated population in which the probability that $y_i=1$ is a U-shaped function of $x_i$, and fit a logistic working model with a linear term in $x$. This is clearly an example of misspecification since this working model will not be able to accurately fit both arms of the U-shaped curve.
In the simulations, we generate a finite population of $N=5000$ units such that, for each $i\in U$,
$x_i\overset{\mathrm{iid}}{\sim}\operatorname{Unif}(0,1)$,
 $y_i\mid x_i\sim\operatorname{Bernoulli}
       \!\left\{\frac34(2x_i-1)^2\right\}$, where the outcomes are conditionally independent.
The estimand is the finite
population mean $\theta_N=N^{-1}\sum_{i\in U}y_i$.
For the mean, we have seen that the gradient $\nabla\ell_\theta(x_i,y_i)=\theta-y_i$ admits the decomposition in \eqref{eq:separable-gradient-decomposition}, so we use  the estimator that arises from solving \eqref{eq:separable-gd-estimator}. 
In particular, for a fitted working model $\widehat g_N$, solving \eqref{eq:separable-gd-estimator} yields
$\widehat\theta_{\mathrm{GD,sep}}(\widehat g_N)
 =\frac1N\sum_{i\in U}\widehat g_N(x_i)
  +\frac1N\sum_{i\in S}\frac{y_i-\widehat g_N(x_i)}{\pi_i}
$, which coincides with the usual generalized difference estimator for the mean.
We then use the criterion specified in Procedure~\ref{alg:separable-risk-fitting} in Appendix~\ref{app:separable-estimating-functions} to fit $\widehat g_N$. 
In this example, we minimize our design-optimal empirical risk over logistic working models of the form
$g_{\boldsymbol\beta}(x)=\operatorname{expit}(\beta_0+\beta_1x)$,
where $\boldsymbol\beta=(\beta_0,\beta_1)^{\mathsf T}$. For each fitting method, we write $\widehat g_N=g_{\widehat{\boldsymbol\beta}}$, where $\widehat{\boldsymbol\beta}$ denotes the coefficients fitted on the sample.
We remark that, in applying Procedure~\ref{alg:separable-risk-fitting},
we do not need a preliminary estimate since $H_\theta=1$
in this case. 

We compare the efficiency of several estimators. First, letting $\widehat g_N\equiv0$ provides our baseline $\widehat\theta_{\mathrm{HT,sep}}$, which can also be obtained by setting \eqref{eq:separable-ht-estimating-function} to zero and solving the resulting equation. Then, we consider the same separable generalized difference estimator for the mean stated above with three different fitting methods for $\widehat g_N$: (i) the logistic generalized regression estimator (LGREG) of \citet{lehtonen1998logistic}, (ii) the generalized difference estimator with the working model fitted by ordinary nonlinear least squares (NLS), and (iii) the generalized difference estimator with the working model fitted by minimizing our proposed design-optimal empirical risk, which we refer to as design-optimal fitting. We remark that our estimator differs from (i) and (ii) only in how $\widehat g_N$ is fitted, and not in its form. In particular, for LGREG in (i), we fit the logistic working model by maximizing the inverse-probability-weighted log-likelihood. For (ii), we use unweighted nonlinear least squares, meaning that the fitting method does not take into account the sampling design, which leads us to expect that the procedure will struggle to capture how the misspecification and sampling design jointly affect the efficiency of the final estimator. 

\begin{figure}[!htbp]
\centering
\includegraphics[width=\textwidth]{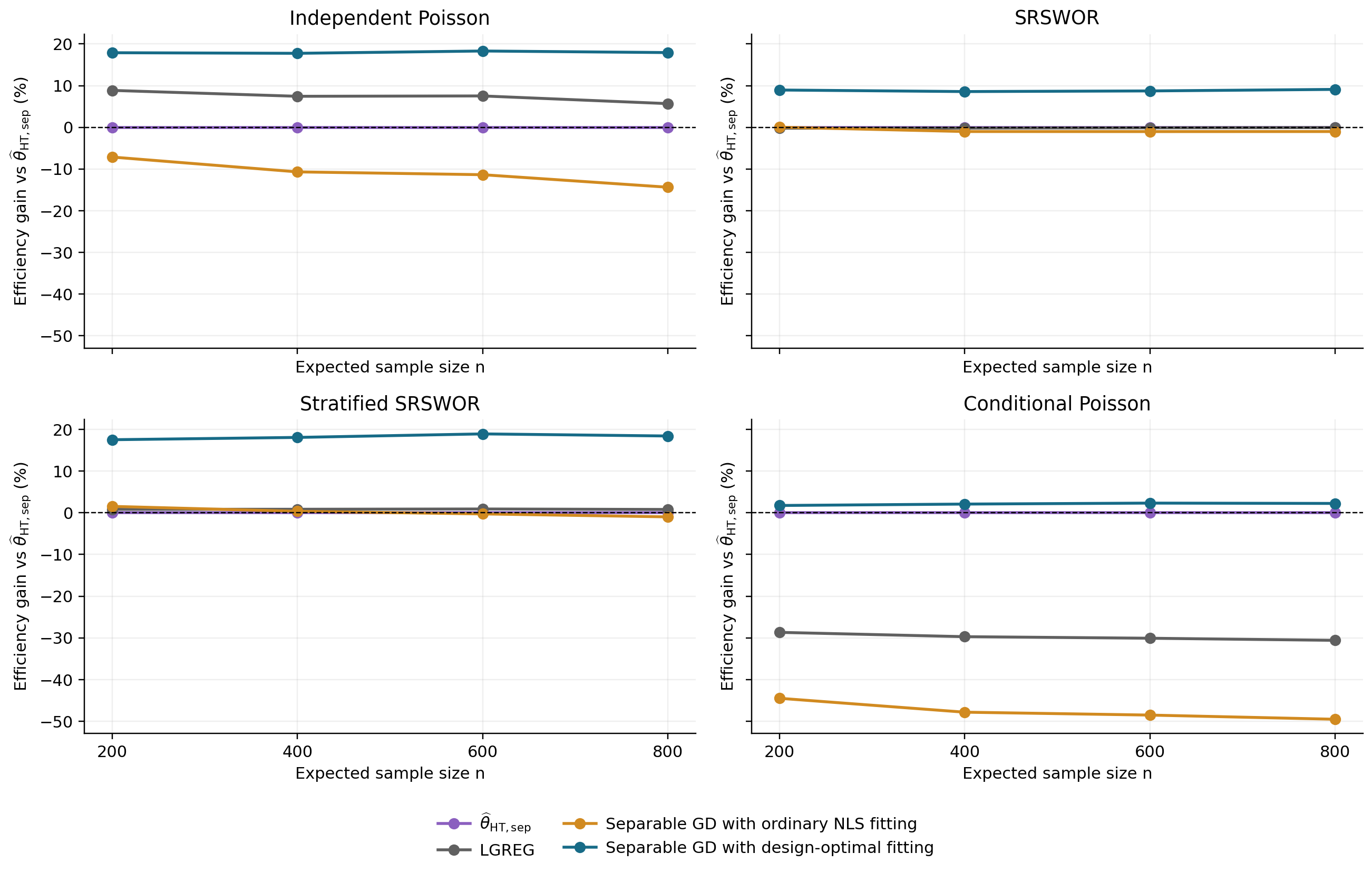}
\caption{Percentage reduction in mean squared error relative to
$\widehat\theta_{\mathrm{HT,sep}}$ for estimation of
$\theta_N$ using $\widehat\theta_{\mathrm{HT,sep}}$, the LGREG estimator, the separable GD estimator with ordinary NLS fitting, and the separable GD estimator with design-optimal fitting.
For each method, the quantity we plot is
$100\{1-\operatorname{MSE}(\text{method})/
\operatorname{MSE}(\widehat\theta_{\mathrm{HT,sep}})\}$. The mean squared errors are
computed over $50{,}000$ repeated samples from the same finite population.}
\label{fig:loss-matters-efficiency}
\end{figure}

When it comes to the sampling designs, we consider the four designs in Table~\ref{tab:loss-matters-designs}, which include one random-size design (independent Poisson sampling) and three fixed-size designs (SRSWOR, stratified SRSWOR and conditional Poisson sampling). 
In Figure~\ref{fig:loss-matters-efficiency}, we report the percentage reduction in mean squared error relative to $\widehat\theta_{\mathrm{HT,sep}}$ over $50{,}000$ samples for each $n\in\{200,400,600,800\}$ and each design. To interpret these results, we first note that weighted logistic likelihood targets the constant $1/4$ under the specified data-generating model.\footnote{To see this, first note that the inverse-probability-weighted negative log-likelihood is,
up to a positive factor independent of $\boldsymbol\beta$,
 $\widehat L_N(\boldsymbol\beta)
 =\frac1N\sum_{i\in U}\frac{\delta_i}{\pi_i}
 \left[
   \log\{1+\exp(\beta_0+\beta_1x_i)\}
   -y_i(\beta_0+\beta_1x_i)
 \right],$
and its design expectation is
$E_d\{\widehat L_N(\boldsymbol\beta)\}
 =\frac1N\sum_{i\in U}
 \left[
   \log\{1+\exp(\beta_0+\beta_1x_i)\}
   -y_i(\beta_0+\beta_1x_i)
 \right].$
Then, averaging this criterion over the superpopulation model
yields $L(\boldsymbol\beta)
 =E\left[
   \log\{1+\exp(\beta_0+\beta_1X)\}
   -Y(\beta_0+\beta_1X)
 \right]$,
where $E$ denotes expectation under the superpopulation. Now let $p(x)=\frac34(2x-1)^2$. Then, differentiating, we have
$\nabla L(\boldsymbol\beta)
 =E\left[
   \{g_{\boldsymbol\beta}(X)-p(X)\}
   \begin{pmatrix}1\\X\end{pmatrix}
 \right].$
Substituting $\boldsymbol\beta^\star=(-\log3,0)^{\mathsf T}$ in the above, we obtain, after some calculations,
$\nabla L(\boldsymbol\beta^\star)
 =
 \begin{pmatrix}
   \frac14-E\{p(X)\}\\[2pt]
   \frac14E(X)-E\{Xp(X)\}
 \end{pmatrix}
 =
 \begin{pmatrix}
   0\\
   \frac18-\frac18
 \end{pmatrix}
 =\boldsymbol0.$
Moreover, for every nonzero
$\boldsymbol v=(v_0,v_1)^{\mathsf T}$, we can check that
$\boldsymbol v^{\mathsf T}\nabla^2L(\boldsymbol\beta)\boldsymbol v
 =
 E\left[
   g_{\boldsymbol\beta}(X)\{1-g_{\boldsymbol\beta}(X)\}
   (v_0+v_1X)^2
 \right]>0.$
As a consequence, $L$ is strictly convex and
has $\boldsymbol\beta^\star$ as its unique minimizer. It then follows that weighted likelihood targets the constant $g_{\boldsymbol\beta^\star}(X)=1/4$ (in the superpopulation sense).
Clearly, for the realized finite population and its samples, the fitted
slope need not be exactly zero.} With this in mind, we first explain what appears to be the most surprising result, namely the difference in efficiency between LGREG and $\widehat\theta_{\mathrm{HT,sep}}$ under independent and conditional Poisson sampling, despite the two designs having the same first-order inclusion probabilities. This will also partially explain why the efficiency gain from design-optimal fitting over $\widehat\theta_{\mathrm{HT,sep}}$ is smaller under conditional Poisson sampling. Below, let
$P_N^\pi\boldsymbol 1_N=\frac1N\sum_{i\in S}\frac1{\pi_i}$,
where $\boldsymbol 1_N=(1)_{i\in U}$. To understand the difference in efficiency, first replace the fitted logistic working model $\widehat g_N$ by the constant $c=1/4$ corresponding to the
limiting target.
This substitution yields
$\widehat\theta_{\mathrm{GD,sep}}(c)
 =\widehat\theta_{\mathrm{HT,sep}}+c(1-P_N^\pi\boldsymbol 1_N)$, where
 $\widehat\theta_{\mathrm{HT,sep}}
 =\frac1N\sum_{i\in S}\frac{y_i}{\pi_i}$.
Consequently, the difference between the design variance of the LGREG estimator and $V_d(\widehat\theta_{\mathrm{HT,sep}})$ is well approximated by
\begin{equation}\label{eq:constant-fit-variance-comparison}
\begin{aligned}
 V_d\{\widehat\theta_{\mathrm{GD,sep}}(c)\}
 -V_d(\widehat\theta_{\mathrm{HT,sep}})
 &=
 c^2V_d(P_N^\pi\boldsymbol 1_N)
 -2c\operatorname{Cov}_d(\widehat\theta_{\mathrm{HT,sep}},P_N^\pi\boldsymbol 1_N).
\end{aligned}
\end{equation}
In the above, we see that, for $c>0$, the constant adjustment reduces the design variance precisely when $2\operatorname{Cov}_d(\widehat\theta_{\mathrm{HT,sep}},P_N^\pi\boldsymbol 1_N)>cV_d(P_N^\pi\boldsymbol 1_N)$. We can now compare the two sides of this inequality under independent and conditional Poisson sampling.
Starting with the latter design, the covariance is negative
for the population and allocation considered in Table~\ref{tab:loss-matters-designs}. To see why, for $h=1,2$,
let $\pi^{(h)}$ denote the (constant) inclusion probability in subgroup
$\mathcal D_h$, let
$\bar y_h=|\mathcal D_h|^{-1}\sum_{i\in\mathcal D_h}y_i$ be the mean of that subgroup, and let
$K=|S\cap\mathcal D_2|$ be the number of sampled units in the second subgroup. Since the total sample size is
fixed, we can write $|S\cap\mathcal D_1|=n-K$ for the number of sampled units in the first subgroup. Having defined these quantities, it is easy to see that we can equivalently write
$P_N^\pi\boldsymbol 1_N=\frac1N\left\{
       \frac{n-K}{\pi^{(1)}}+\frac{K}{\pi^{(2)}}\right\}$.
Further, conditional on $K$, sampling is uniform within each subgroup,
which yields
$E_d(\widehat\theta_{\mathrm{HT,sep}}\mid K)
 =\frac1N\left\{
       \frac{(n-K)\bar y_1}{\pi^{(1)}}
       +\frac{K\bar y_2}{\pi^{(2)}}\right\}$.
Applying the law of total covariance
then yields
$\operatorname{Cov}_d(\widehat\theta_{\mathrm{HT,sep}},P_N^\pi\boldsymbol 1_N)
 =
 \frac{V_d(K)}{N^2}
 \left(\frac{\bar y_2}{\pi^{(2)}}
              -\frac{\bar y_1}{\pi^{(1)}}\right)
 \left(\frac1{\pi^{(2)}}-\frac1{\pi^{(1)}}\right)$.
But here $\pi^{(2)}=3\pi^{(1)}$, while the two subgroup means are close
to their superpopulation values $1/16$ and $7/16$,
respectively. Thus, we expect the first factor in parentheses to be positive and the second to be negative. Intuitively, sampling more units from $\mathcal D_2$ raises
$E_d(\widehat\theta_{\mathrm{HT,sep}}\mid K)$ because their
higher proportion of outcomes equal to $1$ more than compensates for their smaller
sampling weights. At the same time, this reduces $P_N^\pi\boldsymbol 1_N$, since
these units replace units with larger sampling weights.
The adjustment $c(1-P_N^\pi\boldsymbol 1_N)$ therefore ``reinforces'' fluctuations in $\widehat\theta_{\mathrm{HT,sep}}$. Thus, for $c>0$, both terms on the right-hand
side of \eqref{eq:constant-fit-variance-comparison} are positive,
and the constant adjustment increases variance. On the other hand, under independent Poisson sampling, by independence
of the inclusion indicators, we have
$\operatorname{Cov}_d(\widehat\theta_{\mathrm{HT,sep}},P_N^\pi\boldsymbol 1_N)
 =\frac1{N^2}\sum_{i\in U}
       \frac{y_i}{\pi_i^2}V_d(\delta_i)=\frac1{N^2}\sum_{i\in U}
       \frac{1-\pi_i}{\pi_i}y_i
 \geq0$,
where the inequality follows from $y_i\geq0$, since outcomes are binary. In the simulations, we then see that for $c=1/4$, the covariance is large enough to reduce the design variance in \eqref{eq:constant-fit-variance-comparison} at all the sample sizes we considered. These calculations explain
the contrasting behavior of LGREG relative to $\widehat\theta_{\mathrm{HT,sep}}$, also showing that, although independent and conditional Poisson sampling have the same
first-order inclusion probabilities, fixing the sample size, which in turn changes the second-order probabilities, can significantly affect the efficiency of LGREG relative to an estimator that uses no covariates at all. In contrast, our procedure fits the working model by targeting the design
variance of the resulting estimator under each sampling design, with the reduction in mean squared error relative to $\widehat\theta_{\mathrm{HT,sep}}$ ranging from $17.7\%$ to $18.3\%$ under independent Poisson sampling and from $1.8\%$ to $2.3\%$ under conditional Poisson sampling. 

Under SRSWOR and stratified SRSWOR, comparing our design-optimal fitting with ordinary
nonlinear least squares (NLS) shows an important distinction between prediction error and
estimation variance. To see this under SRSWOR, letting
$r_i=y_i-g_{\boldsymbol\beta}(x_i)$ be the prediction residuals, and letting $\bar r_S$ and
$s_{r,S}^2$ denote the sample residual mean and variance,
respectively, we have that the NLS criterion satisfies $\frac1n\sum_{i\in S}r_i^2
 =\frac{n-1}{n}s_{r,S}^2+\bar r_S^2$.
Under the same design, the design-optimal empirical risk we minimize is
$\widehat R^{\mathrm{sep}}_{\mathrm{SYG}}(g_{\boldsymbol\beta})
 =(1-n/N)s_{r,S}^2$.
Thus, NLS penalizes the variation as well as the average of the residuals, even though a constant shift in predictions is irrelevant for the generalized difference estimator under SRSWOR. Such a distinction can be substantial since the logistic class is not
closed under additive shifts.
It then follows that the design-optimal empirical risk can favor a curve with a larger
mean squared prediction error in cases when its residuals exhibit less variation. 
In particular, under SRSWOR, fitting the model by minimizing the design-optimal empirical risk reduces the mean squared error relative to $\widehat\theta_{\mathrm{HT,sep}}$ by $8.6\%$ to $9.1\%$ across the four sample sizes.

Now let us move on to stratified SRSWOR, where the comparison between NLS and design-optimal fitting also depends on how the two fitting criteria weight the strata. Let $S_h=S\cap U_h$ denote the sample from stratum $h$ and let $n_h=|S_h|$ denote its size. Further, let
$\bar r_{S_h}$ and $s_{r,S_h}^2$ denote the corresponding residual
mean and variance, respectively. In this case, ordinary NLS minimizes
$\frac1n\sum_{i\in S}r_i^2
 =
 \sum_{h=1}^2\frac{n_h}{n}
 \left\{
   \frac{n_h-1}{n_h}s_{r,S_h}^2+\bar r_{S_h}^2
 \right\}$,
whereas the design-optimal empirical risk is given by
$\widehat R^{\mathrm{sep}}_{\mathrm{SYG}}(g_{\boldsymbol\beta})
 =n\sum_{h=1}^2\left(\frac{|U_h|}{N}\right)^2
       \frac{1-n_h/|U_h|}{n_h}s_{r,S_h}^2.$ It is then clear that the two criteria differ not only in their treatment of
stratum residual means, but also in their weighting of within-stratum
variation. Indeed, note that although adding a constant to the
predictions within either stratum leaves the
generalized difference estimator unchanged,
NLS penalizes the resulting stratum residual means. This is not the case for the design-optimal empirical risk, where the residual variation is penalized according to its final contribution to the variance. Under stratified SRSWOR, the corresponding reductions in mean squared error range from $17.5\%$ to $18.9\%$. We provide additional details related to the fitting procedure, together with examples of fitted curves obtained with the different fitting criteria and coverage information in 
Appendix~\ref{app:sim-mean}.

\begin{table}[H]
\centering
\caption{Sampling designs for the finite population mean simulation.}
\label{tab:loss-matters-designs}
\begingroup
\small
\renewcommand{\arraystretch}{1.15}
\begin{tabularx}{\textwidth}{@{}p{0.23\textwidth}X@{}}
\toprule
Design & Specification \\
\midrule
Independent Poisson
& Independent Poisson sampling with expected sample size $n$ and first-order
  inclusion probabilities
  $\pi_i=n/(|\mathcal D_1|+3|\mathcal D_2|)$ for
  $i\in\mathcal D_1$ and
  $\pi_i=3n/(|\mathcal D_1|+3|\mathcal D_2|)$ for
  $i\in\mathcal D_2$, where  $\mathcal D_1=\{i\in U:1/4\leq x_i\leq3/4\}$ and
 $\mathcal D_2=U\setminus\mathcal D_1$. \\
\addlinespace
SRSWOR
& Simple random sampling without replacement (SRSWOR) of size $n$, with first-order
  inclusion probabilities $\pi_i=n/N$ for every $i\in U$. \\
\addlinespace
Stratified SRSWOR
& Independent simple random samples without replacement of sizes
  $0.7n$ and $0.3n$ from the strata
  $U_1=\{i\in U:x_i\leq3/4\}$ and $U_2=U\setminus U_1$,
  respectively, with first-order inclusion probabilities
  $\pi_i=0.7n/|U_1|$ for $i\in U_1$ and
  $\pi_i=0.3n/|U_2|$ for $i\in U_2$. \\
\addlinespace
Conditional Poisson\newline (rejective)
& Conditional Poisson sampling of size $n$, with first-order
  inclusion probabilities
  $\pi_i=n/(|\mathcal D_1|+3|\mathcal D_2|)$ for
  $i\in\mathcal D_1$ and
  $\pi_i=3n/(|\mathcal D_1|+3|\mathcal D_2|)$ for
  $i\in\mathcal D_2$, where  $\mathcal D_1=\{i\in U:1/4\leq x_i\leq3/4\}$ and
 $\mathcal D_2=U\setminus\mathcal D_1$. \\
\bottomrule
\end{tabularx}
\endgroup
\end{table}

\FloatBarrier
\subsection{Estimation of finite population logistic regression coefficients}
\label{subsec:sim-logistic}

Our next simulation is motivated by the use of expert audits in content moderation on online platforms. For instance, suppose that a platform has
$N=5000$ accounts, of which a sample is selected for expert review. We assume that the platform can run a low-cost language model on every account to obtain a binary flag $C_i \in \{0,1\}$ and also uses a machine learning model to obtain a continuous screening score $X_i \in (0,1)$ for each account in the finite population. For a sample of accounts collected according to a known design, it also runs a second, more costly language model to obtain a second flag $E_i \in \{0,1\}$ and asks an expert to determine whether the account violates the policy ($y_i=1$) for each unit in that sample. In the notation of Section~\ref{sec:setup-and-assumptions}, the covariates observed for every account are then $\boldsymbol x_i=(C_i,X_i)^{\mathsf T}$, and the covariate observed only for sampled accounts is $z_i=E_i$, so that $\widetilde{\boldsymbol x}_i=(C_i,X_i,E_i)^{\mathsf T}$. We are then interested in how the odds of a confirmed violation vary with each of the two binary flags $C_i$ and $E_i$. To generate the accounts, we first draw $y_i \overset{\mathrm{iid}}{\sim}\operatorname{Bernoulli}(0.35)$ for each $i\in U$. Then, given $y_i$, we draw $C_i$ and $E_i$ independently, with
\[
\begin{aligned}
 \Pr(C_i=1\mid y_i=1)&=0.65, &\qquad \Pr(C_i=1\mid y_i=0)&=0.20,\\
 \Pr(E_i=1\mid y_i=1)&=0.70, &\qquad \Pr(E_i=1\mid y_i=0)&=0.30.
\end{aligned}
\]
Letting $p_{\boldsymbol\theta}(c,e)=\operatorname{expit}(\theta_0+\theta_C c+\theta_E e)$, by Bayes' rule and the conditional independence of $C_i$ and $E_i$ given $y_i$, we can also write down the conditional superpopulation model
$y_i\mid C_i,E_i\sim\operatorname{Bernoulli}\{p_{\boldsymbol\beta}(C_i,E_i)\}$, where $\boldsymbol\beta=
 \bigl(\log(21/208),\log(52/7),\log(49/9)\bigr)^{\mathsf T}$. To state the distribution of $X_i$, we introduce an unobserved variable $V_i \in \{0,1\}$. We set
$V_i=0$ for nonviolating accounts (i.e., whenever $y_i=0$). For violating accounts, we draw
$V_i\sim\operatorname{Bernoulli}(0.85)$ independently of $C_i,E_i$.
We then generate the $X_i$ conditional on $(C_i,V_i)$
as follows
\[
 X_i\mid C_i,V_i\ \sim \begin{cases}
  \operatorname{Beta}(10,40), & V_i=0,\ C_i=0,\\
  \operatorname{Beta}(30,20), & V_i=0,\ C_i=1,\\
  \operatorname{Beta}(8.4,3.6), & V_i=1.
 \end{cases}
\]
The above implies that, for accounts that do not receive the $C_i$ flag, the mean of $X_i$ is $0.20$ when $V_i=0$
and $0.70$ when $V_i=1$. For accounts that are flagged by $C_i$, the corresponding means
are $0.60$ and $0.70$ instead. Intuitively, this means that $X_i$ provides more information about violation status when $C_i = 0$ than when $C_i=1$. As mentioned above, our estimand is then the vector of coefficients $\boldsymbol\theta_N=(\theta_{0,N},\theta_{C,N},\theta_{E,N})^{\mathsf T}$ obtained by fitting the logistic regression of $y_i$ on $(C_i,E_i)$ to the entire finite population of accounts. To apply Example~\ref{ex:population-glm}, we form the regressor vector $(1,C_i,E_i)^{\mathsf T}$ from the full covariate vector $\widetilde{\boldsymbol x}_i=(C_i,X_i,E_i)^{\mathsf T}$. Thus, we have $\nabla\ell_{\boldsymbol\theta}(\widetilde{\boldsymbol x}_i,y_i)
 =(1,C_i,E_i)^{\mathsf T}\{p_{\boldsymbol\theta}(C_i,E_i)-y_i\}$,
and $\boldsymbol\theta_N$ solves the finite population estimating equation $\boldsymbol\Psi_N(\boldsymbol\theta_N)=\boldsymbol0$. We note that since the term $p_{\boldsymbol\theta}(C_i,E_i)$ in $\nabla\ell_{\boldsymbol\theta}(\widetilde{\boldsymbol x}_i,y_i)
 =(1,C_i,E_i)^{\mathsf T}\{p_{\boldsymbol\theta}(C_i,E_i)-y_i\}$ depends on the flag $E_i$, which is only observed in the sample, the estimating function is not separable in the sense of \eqref{eq:separable-gradient-decomposition}. 
 Hence, we follow the steps outlined in Procedure~\ref{alg:gd-risk-fitting}. 
 
 The baseline we compare our procedure with is the survey-weighted logistic regression estimate $\widehat{\boldsymbol\theta}_{\mathrm{HT}}$, which solves $\widehat{\boldsymbol\Psi}_{\mathrm{HT}}(\boldsymbol\theta)=\boldsymbol 0$. We also use this estimate as the preliminary estimate $\widetilde{\boldsymbol\theta}$, as specified in Procedure~\ref{alg:gd-risk-fitting}, to fit the working model $\widehat{\boldsymbol f}_N$. In particular, we compare two ways of fitting the working model given the preliminary estimate: the first uses ordinary mean squared error (MSE) to target $\nabla\ell_{\widetilde{\boldsymbol\theta}}(\widetilde{\boldsymbol x}_i,y_i)$, with each sampled account having equal weight in this criterion; the second uses the design-optimal empirical risk specified in Procedure~\ref{alg:gd-risk-fitting}. For each criterion, we fit the working model by gradient boosting with \(50\) rounds and a learning rate of \(0.05\), and we consider maximum tree depths equal to one and two. Here, since we are targeting the gradient $\nabla\ell_{\widetilde{\boldsymbol\theta}}(\widetilde{\boldsymbol x}_i,y_i)$, which is vector-valued, we fit each tree in a boosting round with a three-dimensional prediction in each leaf, with every split in that tree using the same variable and threshold for all three components of the gradient.
We also note that another possible approach would be to fit different trees for each dimension, but, given the limited sample size, we opt for the former approach here. We provide more details on the fitting procedure in Appendix~\ref{app:sim-logistic}. For each design in Table~\ref{tab:logistic-boost-designs} and each $n\in\{200,400,600,800\}$, we then draw $50{,}000$ samples and compare the methods above on the same draws.

\begin{figure}[!htbp]
\centering
\includegraphics[width=.90\textwidth]{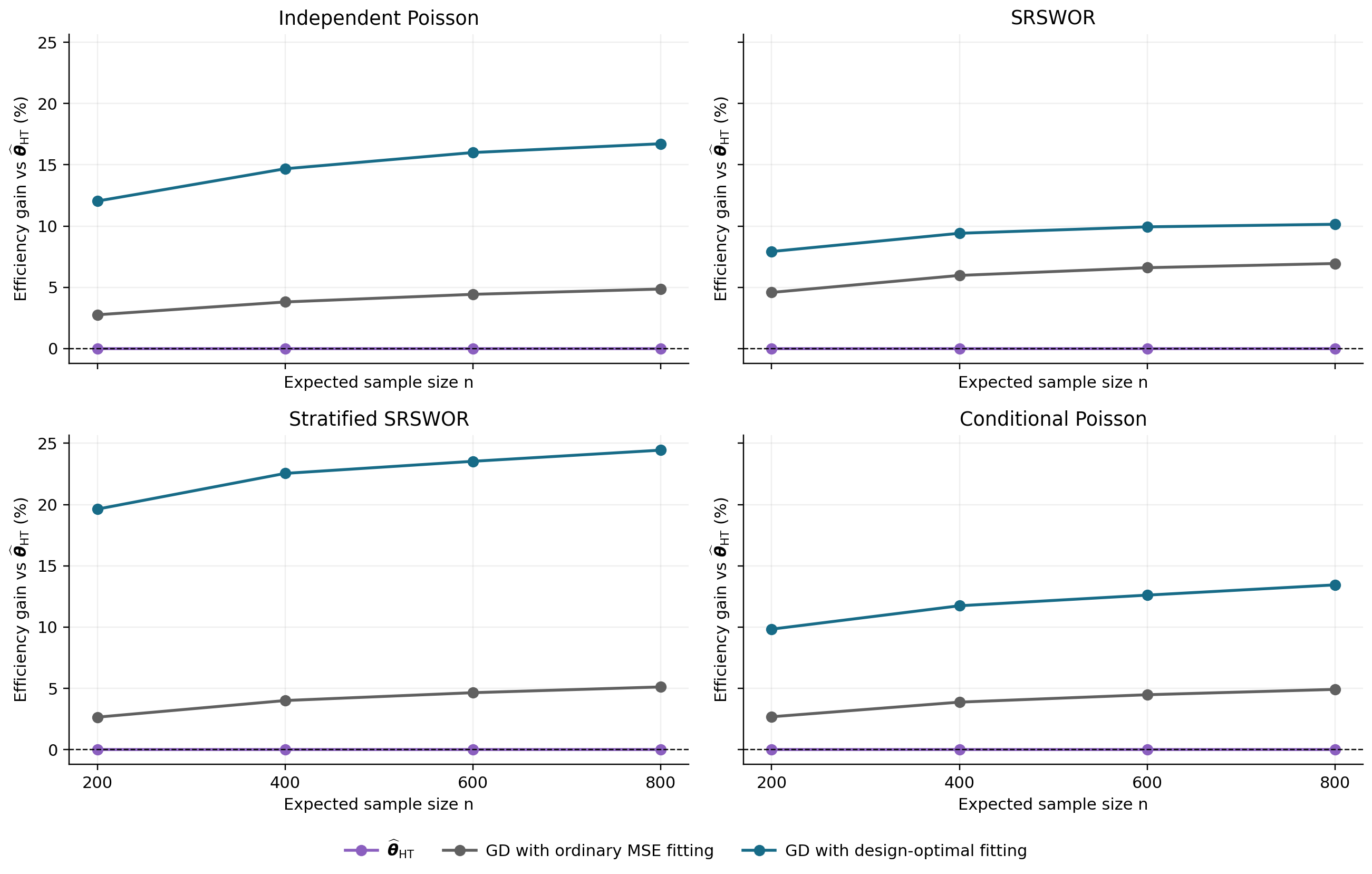}
\caption{Percentage reduction in the sum of MSEs relative to
$\widehat{\boldsymbol\theta}_{\mathrm{HT}}$ for estimation of the three logistic regression coefficients
$\boldsymbol\theta_N$ using $\widehat{\boldsymbol\theta}_{\mathrm{HT}}$, the GD estimator with ordinary MSE fitting (maximum tree depth equal to one), and the GD estimator with design-optimal fitting (maximum tree depth equal to one).
For each method, the quantity we plot is
$100\bigl\{1-\sum_{k\in\{0,C,E\}}\operatorname{MSE}_k(\text{method})/
\sum_{k\in\{0,C,E\}}\operatorname{MSE}_k(\widehat{\boldsymbol\theta}_{\mathrm{HT}})\bigr\}$.
The mean squared errors are computed over $50{,}000$ repeated samples from the same finite population.}
\label{fig:logistic-boost-efficiency}
\end{figure}

\begin{figure}[!htbp]
\centering
\includegraphics[width=.90\textwidth]{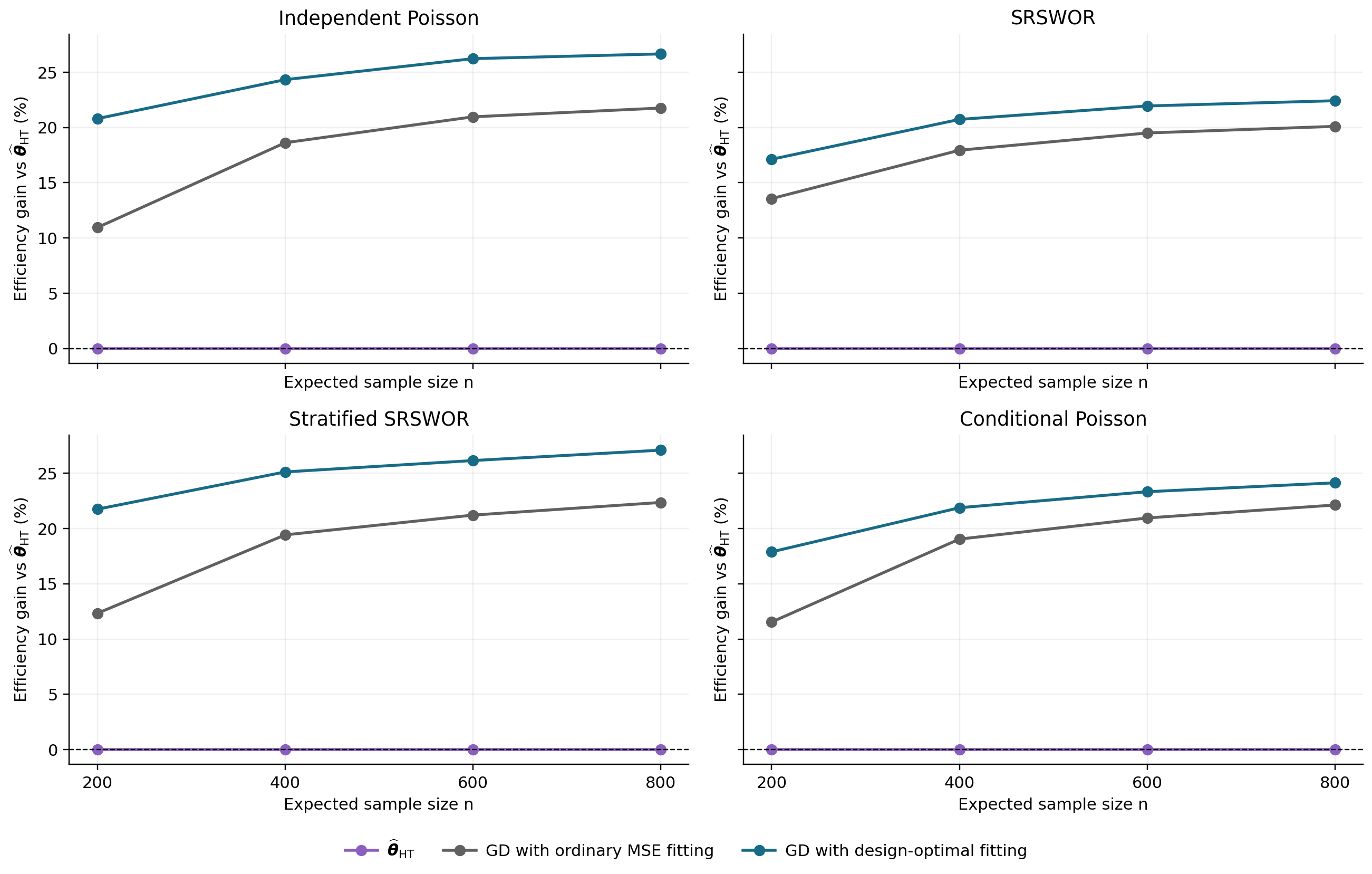}
\caption{Percentage reduction in the sum of MSEs relative to
$\widehat{\boldsymbol\theta}_{\mathrm{HT}}$ for estimation of the three logistic regression coefficients
$\boldsymbol\theta_N$ using $\widehat{\boldsymbol\theta}_{\mathrm{HT}}$, the GD estimator with ordinary MSE fitting (maximum tree depth equal to two), and the GD estimator with design-optimal fitting (maximum tree depth equal to two).
For each method, the quantity we plot is
$100\bigl\{1-\sum_{k\in\{0,C,E\}}\operatorname{MSE}_k(\text{method})/
\sum_{k\in\{0,C,E\}}\operatorname{MSE}_k(\widehat{\boldsymbol\theta}_{\mathrm{HT}})\bigr\}$.
The mean squared errors are computed over $50{,}000$ repeated samples from the same finite population.}
\label{fig:logistic-boost-efficiency-depth2}
\end{figure}

In Figures~\ref{fig:logistic-boost-efficiency} and~\ref{fig:logistic-boost-efficiency-depth2}, we report the percentage reduction in the sum of the mean squared errors for the three coefficients relative to $\widehat{\boldsymbol\theta}_{\mathrm{HT}}$ at maximum tree depths equal to one and two, respectively. We can see that, for every design and sample size, fitting by the design-optimal empirical risk yields the smallest sum of mean squared errors at each of the two depths. In particular, the reductions relative to $\widehat{\boldsymbol\theta}_{\mathrm{HT}}$ in terms of the sum of MSEs range from $7.9\%$ to $24.4\%$ with depth-one trees and from $17.1\%$ to $27.1\%$ with depth-two trees. Further, relative to fitting by ordinary MSE at the same depths, the corresponding reductions range from $3.4\%$ to $20.4\%$ and from $2.6\%$ to $11.1\%$, respectively. We remark that tree depth can matter significantly here because an ensemble of stumps can only fit separate functions of $C_i$ and $X_i$. On the other hand, trees of depth two can split on $C_i$ and then on $X_i$, allowing the effect of the screening score to differ between accounts that were flagged and unflagged by $C_i$. Ultimately, changing tree depth allows us to see in practice how the efficiency gains resulting from our proposed fitting criterion differ under various degrees of misspecification.
For coverage information and a more detailed breakdown of efficiency gains across designs, sample sizes and tree depths, we refer the reader to Appendix~\ref{app:sim-logistic}.

\begin{table}[H]
\centering
\caption{Sampling designs for the finite population logistic regression coefficients simulation.}
\label{tab:logistic-boost-designs}
\begingroup
\small
\renewcommand{\arraystretch}{1.15}
\begin{tabularx}{\textwidth}{@{}p{0.23\textwidth}X@{}}
\toprule
Design & Specification \\
\midrule
Independent Poisson
& Independent Poisson sampling with expected sample size $n$ and first-order
  inclusion probabilities $\pi_i=a_n$ for $i\in U_0$ and
  $\pi_i=2a_n$ for $i\in U_1$, where $a_n=n/(N_0+2N_1)$,
  $U_h=\{i\in U:C_i=h\}$, and $N_h=|U_h|$. Here
  $(N_0,N_1)=(3215,1785)$. \\
\addlinespace
SRSWOR
& Simple random sampling without replacement (SRSWOR) of size $n$, with first-order
  inclusion probabilities $\pi_i=n/N$ for every $i\in U$. \\
\addlinespace
Stratified SRSWOR
& Independent simple random samples without replacement of sizes
  $n_0=n-n_1$ and $n_1=\operatorname{round}(2a_nN_1)$ from the strata
  $U_0$ and $U_1$, respectively, with first-order inclusion probabilities
  $\pi_i=n_0/N_0$ for $i\in U_0$ and $\pi_i=n_1/N_1$ for $i\in U_1$.
  The four values of $n_1$ in order of increasing $n$ are
  $105$, $210$, $316$, and $421$. \\
\addlinespace
Conditional Poisson\newline (rejective)
& Conditional Poisson sampling of size $n$, with first-order
  inclusion probabilities $\pi_i=a_n$ for $i\in U_0$ and
  $\pi_i=2a_n$ for $i\in U_1$, where $a_n=n/(N_0+2N_1)$. \\
\bottomrule
\end{tabularx}
\endgroup
\end{table}

\FloatBarrier
\subsection{Estimating a proportion of California schools}\label{subsec:schools-application}

We now consider a real-world data application in which both the outcomes and the auxiliary information come from school records. Using California's 2000 Academic Performance Index (API) data,
\citet{duchesne2003proportion} studies the performance of the LGREG estimator, as defined in Subsection~\ref{subsec:sim-mean}, under
several sampling designs for estimating the proportion of schools with
a socioeconomically disadvantaged student subgroup that is large enough to receive
its own API growth target. We address an analogous question using the more recent 2012
Base API records from the California Department of Education
\citep{stanford2020dataquest}. Specifically, we study how the choice of the fitting
criterion for the same logistic working model affects the efficiency
of the resulting estimator. For school $i$, we let $y_i=1$ if the state designates this subgroup as numerically significant (\texttt{SD\_SIG} is \texttt{Yes}), and $y_i=0$ otherwise. In our analysis, we keep the $N=9{,}225$ schools with a recorded yes or no designation (i.e., a valid outcome), a Base API score, and a reported percentage of tested students eligible for free or reduced-price meals. Among these schools, $7{,}394$ are such that $y_i=1$, and the resulting finite population proportion is $\theta_N=7{,}394/9{,}225\simeq0.8015$. 
As in \citet{duchesne2003proportion}, the two covariates included in our logistic working model are the logarithm of the school's API score and the fraction of tested students eligible for free or reduced-price meals. Let $x_{i1}$ and $x_{i2}$ denote the former and latter covariates, respectively, after subtracting the mean and scaling each to unit variance over the whole finite population. For every school $i\in U$, we also observe the recorded school type
$x_{i3}$ (elementary, middle or high school) and an indicator $x_{i4}$ of whether the API records designate
it as small. We use $x_{i3}$ and $x_{i4}$ only to define the strata under stratified
SRSWOR, as specified in Table~\ref{tab:schools-designs}. For every design, we fit one working model
$g_{\boldsymbol\beta}(\boldsymbol x_i)=\operatorname{expit}(\beta_0+\beta_1x_{i1}+\beta_2x_{i2})$
to the collected sample of schools. We then compute the separable generalized difference estimator $\widehat\theta_{\mathrm{GD,sep}}(\widehat g_N)$ for the mean. 

As in Subsection~\ref{subsec:sim-mean}, we take $\widehat\theta_{\mathrm{HT,sep}}$ as our baseline and compare the exact same three ways of fitting the working model: survey-weighted Bernoulli
log-likelihood (LGREG), ordinary nonlinear least squares (NLS), and the
design-optimal empirical risk.  For each design in Table~\ref{tab:schools-designs}, we draw $50{,}000$
samples at each $n\in\{1400,1600,1800,2000\}$ and compute all estimates
on the same samples.
Under independent and conditional Poisson sampling, we assign schools
below the statewide API target of 800 three times the inclusion
probability of schools at or above the target. This allocation is
natural if, in addition to estimating the statewide proportion, the survey
aims to obtain a more precise estimate of how often the disadvantaged student
subgroup qualifies for a separate growth target among schools whose
overall API score falls below the threshold of 800.
Under stratified SRSWOR, we follow \citet{duchesne2003proportion} in
creating a separate stratum for small schools and stratifying the remaining
schools by school type. Such a stratification can be relevant since eligibility for a
separate growth target depends in part on the number of students in the
disadvantaged subgroup. In particular, in the 2012 records, only $16.5\%$ of small
schools are such that $y_i=1$, compared with at least $87\%$ in
each of the other three strata. A proportional allocation in the sampling design then keeps the share
of small schools in each sample close to their actual share in the population.

\begin{figure}[!htbp]
\centering
\includegraphics[width=\textwidth]{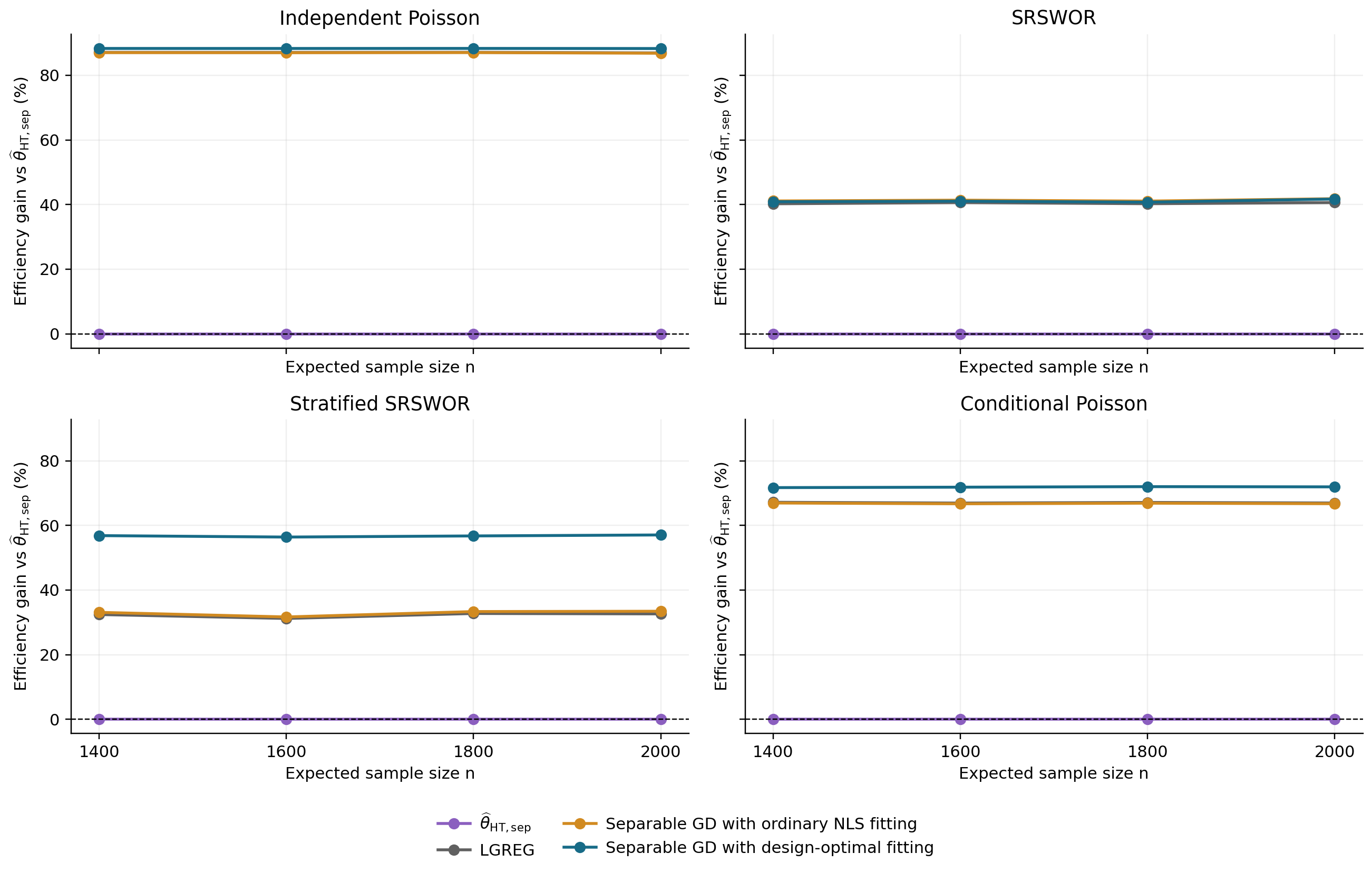}
\caption{Percentage reduction in mean squared error relative to $\widehat\theta_{\mathrm{HT,sep}}$ for estimation of $\theta_N$ using $\widehat\theta_{\mathrm{HT,sep}}$, the LGREG estimator, the separable GD estimator with ordinary NLS fitting, and the separable GD estimator with design-optimal fitting. For each method, the quantity we plot is $100\{1-\operatorname{MSE}(\text{method})/\operatorname{MSE}(\widehat\theta_{\mathrm{HT,sep}})\}$. The mean squared errors are computed over $50{,}000$ repeated samples from the 2012 school population.}
\label{fig:schools-efficiency}
\end{figure}

In Figure~\ref{fig:schools-efficiency}, we report the percentage reduction in MSE relative to $\widehat\theta_{\mathrm{HT,sep}}$.
Under independent and conditional Poisson sampling, the separable generalized difference estimator with design-optimal fitting yields the smallest MSE at all four sample sizes.
Under SRSWOR, all three estimators reduce MSE by about $40\%$ to $42\%$
relative to $\widehat\theta_{\mathrm{HT,sep}}$ at all four sample sizes. Here, the separable generalized difference estimators with design-optimal fitting and
ordinary NLS fitting yield nearly identical MSE reductions, with ordinary NLS ahead
by only $0.10$ to $0.33$ percentage points across the four sample sizes.
These values are consistent with the form of the two fitting criteria
under SRSWOR. 
In this case, as discussed in Subsection~\ref{subsec:sim-mean},
ordinary NLS penalizes both the variation and the average of the
residuals, whereas the design-optimal empirical risk penalizes
only the former. Although this difference between the two fitting
criteria substantially affected the efficiency of the estimator
in the mean estimation simulation, its effect appears to be
negligible in this application.
Under stratified SRSWOR, on the other hand, we observe the largest differences in MSE reduction across the three fitting criteria. In this case, the reduction ranges from $56.4\%$ to $57.0\%$ with design-optimal fitting, compared with $31.7\%$ to $33.4\%$ with ordinary NLS fitting and $31.2\%$ to $32.7\%$ for LGREG. This can be explained by the fact that the outcome proportions differ substantially across the strata. In particular, as mentioned above, $16.5\%$ of the schools flagged as small had a numerically significant subgroup, compared with at least $87\%$ in each of the other three strata. In this case, as illustrated in Subsection~\ref{subsec:sim-mean}, the design-optimal risk penalizes the variation of the residuals based on the final contribution to the variance. By contrast, fitting the working model by ordinary NLS or weighted log-likelihood can favor a curve that better
reproduces the outcome proportions across strata even when it leaves more
variation in the residuals within strata, thus increasing the design variance. We report more detailed MSE and coverage results for all four estimators in Appendix~\ref{app:schools-application}.\par

\begin{table}[H]
\centering
\caption{Sampling designs for the 2012 California schools dataset.}
\label{tab:schools-designs}
\begingroup
\small
\renewcommand{\arraystretch}{1.15}
\begin{tabularx}{\textwidth}{@{}p{0.23\textwidth}X@{}}
\toprule
Design & Specification \\
\midrule
Independent Poisson
& Independent Poisson sampling with expected sample size $n$ and first-order inclusion probabilities $\pi_i=a_n$ for schools with API score at least $800$ and $\pi_i=3a_n$ for schools with API score below $800$, where $a_n=n/(4523+3\cdot4702)$. \\
\addlinespace
SRSWOR
& Simple random sampling without replacement (SRSWOR) of size $n$, with first-order inclusion probabilities $\pi_i=n/N$ for every $i\in U$. \\
\addlinespace
Stratified SRSWOR
& Independent simple random samples without replacement from four strata.
Schools with $x_{i4}=1$ form the small-school stratum ($1{,}161$ schools).
Schools with $x_{i4}=0$ are stratified by $x_{i3}$ into elementary
($5{,}412$), high ($1{,}342$), and middle ($1{,}310$) schools.
For a stratum of size $N_h$, we first allocate $\lfloor nN_h/N\rfloor$
schools and then allocate the remaining units to strata in decreasing order of the
fractional remainders. The first-order inclusion probability in stratum $h$ is then
$n_h/N_h$ for the resulting allocation $n_h$. \\
\addlinespace
Conditional Poisson\newline (rejective)
& Conditional Poisson sampling of size $n$, with the same first-order inclusion probabilities $a_n$ and $3a_n$ as under independent Poisson sampling. \\
\bottomrule
\end{tabularx}
\endgroup
\end{table}

\FloatBarrier
\subsection{Estimating the linear height-diameter relationship for Pasoh Forest Reserve trees}\label{subsec:pasoh-application}

Our second real-world data application involves the relationship between tree height and trunk diameter for a finite population of trees. Both of these measurements are included in several equations for estimating the
aboveground biomass of a tree \citep{ledo2016allometry}.
Tropical forest inventories routinely record diameter but often
measure height for only a sample of trees because height is clearly more difficult to measure, which motivates 
the use of diameter to predict height. We consider the finite population of $N=1{,}161$ trees in the data released by \citet{ledo2016pasoh} from a 50-hectare plot in the Pasoh Forest Reserve in Peninsular Malaysia. 
For tree $i$, we let $y_i$ denote its height in meters and $d_i$ its diameter at breast height in centimeters. Letting $\boldsymbol x_i=(1,\log d_i)^{\mathsf T}$, our estimand is the vector of finite population linear regression coefficients
$\boldsymbol\theta_N=(\theta_{0,N},\theta_{1,N})^{\mathsf T}
    =\underset{\boldsymbol\theta\in\mathbb R^2}{\operatorname{argmin}}\;
      \frac{1}{2N}\sum_{i\in U}(y_i-\boldsymbol x_i^{\mathsf T}\boldsymbol\theta)^2$.
This is also the second regression in Table~1 of \citet{ledo2016allometry}. 
Fitting this regression to all the $1{,}161$ trees included in the finite population yields $\boldsymbol\theta_N\simeq(-1.883,8.170)^{\mathsf T}$. For the squared error loss associated with this regression, the gradient $\nabla\ell_{\boldsymbol\theta}(\boldsymbol x_i,y_i)=\boldsymbol x_i\boldsymbol x_i^{\mathsf T}\boldsymbol\theta-\boldsymbol x_i y_i$ admits the decomposition in \eqref{eq:separable-gradient-decomposition}, with $\boldsymbol a_{\boldsymbol\theta}(\boldsymbol x_i) = \boldsymbol x_i\boldsymbol x_i^{\mathsf T}\boldsymbol\theta$ and
       $\boldsymbol b(\boldsymbol x_i,y_i) = \boldsymbol x_i y_i$. Further, $\boldsymbol H_{\boldsymbol\theta}=N^{-1}\sum_{i\in U}\boldsymbol x_i\boldsymbol x_i^{\mathsf T}$ is known, so we can use Procedure~\ref{alg:separable-risk-fitting} for separable estimating functions without relying on a preliminary estimate. 
       
For every design, we then fit the linear working model $\boldsymbol x_i^{\mathsf T}\boldsymbol\gamma$ for height, which yields $\boldsymbol g_{\boldsymbol\gamma}(\boldsymbol x_i)=\boldsymbol x_i(\boldsymbol x_i^{\mathsf T}\boldsymbol\gamma)$ for predicting $\boldsymbol b(\boldsymbol x_i,y_i)=\boldsymbol x_i y_i$. For a fitted coefficient vector $\widehat{\boldsymbol\gamma}$, solving \eqref{eq:separable-gd-estimator} then yields the estimator
$\widehat{\boldsymbol\theta}_{\mathrm{GD,sep}}(\widehat{\boldsymbol g}_N)
  =\widehat{\boldsymbol\gamma}
   +\left(\frac1N\sum_{j\in U}\boldsymbol x_j\boldsymbol x_j^{\mathsf T}\right)^{-1}\frac1N
      \sum_{i\in S}\frac{\boldsymbol x_i}{\pi_i}
      (y_i-\boldsymbol x_i^{\mathsf T}\widehat{\boldsymbol\gamma})$, where
  $\widehat{\boldsymbol g}_N=\boldsymbol g_{\widehat{\boldsymbol\gamma}}$.
  Taking $\widehat{\boldsymbol g}_N\equiv\boldsymbol 0$ yields our baseline $\widehat{\boldsymbol\theta}_{\mathrm{HT,sep}}$, obtained by setting \eqref{eq:separable-ht-estimating-function} equal to zero. We then compare three ways of fitting the same working model: (i) survey-weighted least squares with weights $1/\pi_i$, (ii) ordinary least squares (OLS), and (iii) the design-optimal empirical risk in Step~2 of Procedure~\ref{alg:separable-risk-fitting}. 
For (i) and (ii),
we obtain $\widehat{\boldsymbol\gamma}$ by minimizing
$\sum_{i\in S}w_i
  (y_i-\boldsymbol x_i^{\mathsf T}\boldsymbol\gamma)^2$
over $\boldsymbol\gamma$, with $w_i=1/\pi_i$ for (i)
and $w_i=1$ for (ii). For design-optimal fitting, we minimize
the empirical risk in Step~2 of Procedure~\ref{alg:separable-risk-fitting}.
Further, in the case of (i) the normal equations imply
$\sum_{i\in S}(\boldsymbol x_i/\pi_i)
(y_i-\boldsymbol x_i^{\mathsf T}\widehat{\boldsymbol\gamma})
=\boldsymbol 0$, so the residual correction vanishes and the generalized
difference estimate coincides with the survey-weighted least squares fit itself. Under SRSWOR, (i) and (ii) are equivalent, and they also coincide with the least squares criterion used by \citet{ledo2016allometry} for the regression of height on log diameter. For each design in Table~\ref{tab:pasoh-designs}, we draw $50{,}000$ samples at each $n\in\{280,380,480,580\}$ and compute all estimates on the same samples. Since only $192$ trees in the finite population have a diameter of at least $20$ cm, we assign these trees twice the inclusion probability of smaller trees under independent and conditional Poisson sampling. Under stratified SRSWOR, we round the expected number of larger trees under this allocation to the nearest integer and draw the remaining trees from the smaller diameter group.

\begin{figure}[!htbp]
\centering
\includegraphics[width=\textwidth]{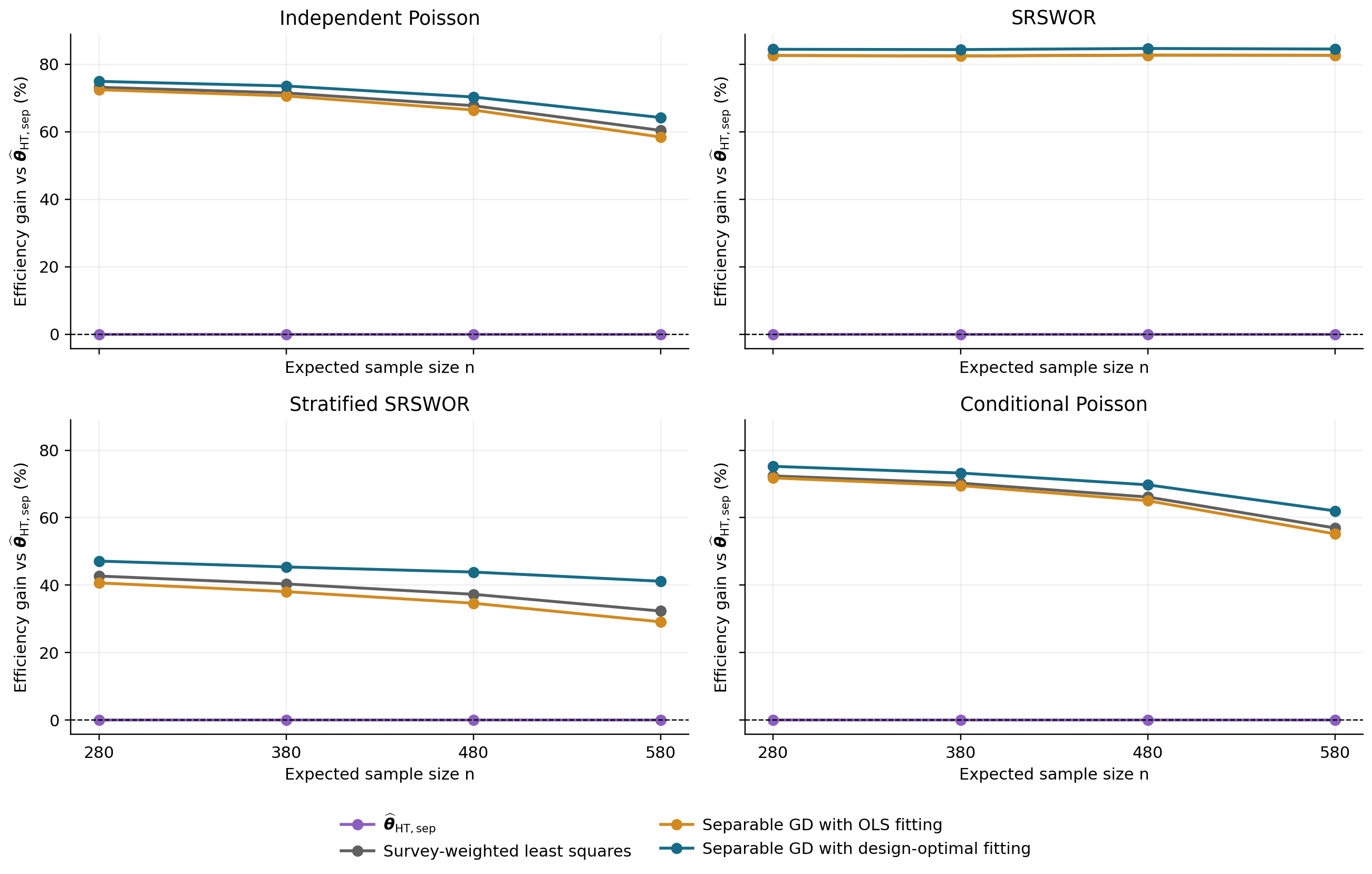}
\caption{Percentage reduction in the sum of MSEs relative to $\widehat{\boldsymbol\theta}_{\mathrm{HT,sep}}$ for estimation of the two linear regression coefficients $\boldsymbol\theta_N$ using $\widehat{\boldsymbol\theta}_{\mathrm{HT,sep}}$, survey-weighted least squares, the separable GD estimator with OLS fitting, and the separable GD estimator with design-optimal fitting. For each method, the quantity we plot is $100\{1-\sum_{k=0}^1\operatorname{MSE}_k(\text{method})/\sum_{k=0}^1\operatorname{MSE}_k(\widehat{\boldsymbol\theta}_{\mathrm{HT,sep}})\}$. The mean squared errors are computed over $50{,}000$ repeated samples from the Pasoh tree population.}
\label{fig:pasoh-efficiency}
\end{figure}

In Figure~\ref{fig:pasoh-efficiency}, we report the percentage reduction in the sum of the MSEs for the intercept and slope relative to $\widehat{\boldsymbol\theta}_{\mathrm{HT,sep}}$. Our separable generalized difference estimator with design-optimal fitting yields the smallest sum of MSEs at all four sample sizes under each design. As mentioned above, under SRSWOR, survey-weighted least squares and the separable generalized difference estimator with OLS coincide on every sample since all units have the same inclusion probability. We note that, as observed in Figure~\ref{fig:pasoh-efficiency}, design-optimal fitting can still improve on this common estimate. In particular, while OLS minimizes squared errors, the design-optimal empirical risk under SRSWOR is proportional to the sum of the sample variances of the two components of $\left(\frac{1}{N}\sum_{j\in U}\boldsymbol x_j\boldsymbol x_j^{\mathsf T}\right)^{-1}
 \boldsymbol x_i(y_i-\boldsymbol x_i^{\mathsf T}\boldsymbol\gamma)$.
We report more detailed MSE and coverage results for all four estimators in Appendix~\ref{app:pasoh-application}.

\begin{table}[H]
\centering
\caption{Sampling designs for the Pasoh Forest Reserve trees dataset.}
\label{tab:pasoh-designs}
\begingroup
\small
\renewcommand{\arraystretch}{1.15}
\begin{tabularx}{\textwidth}{@{}p{0.23\textwidth}X@{}}
\toprule
Design & Specification \\
\midrule
Independent Poisson
& Independent Poisson sampling with expected sample size $n$ and first-order inclusion probabilities $\pi_i=a_n$ for trees with $d_i<20$ and $\pi_i=2a_n$ for trees with $d_i\geq20$, where $a_n=n/(969+2\cdot192)$. \\
\addlinespace
SRSWOR
& Simple random sampling without replacement (SRSWOR) of size $n$, with first-order inclusion probabilities $\pi_i=n/N$ for every $i\in U$. \\
\addlinespace
Stratified SRSWOR
& Independent simple random samples without replacement from two strata.
The units with $d_i<20$ form the first stratum ($N_1=969$), while the ones with
$d_i\geq20$ form the second ($N_2=192$). We first allocate
$\lfloor N_1a_n\rfloor$ units to the first stratum and $\lfloor 2N_2a_n\rfloor$
to the second, and then assign the remaining unit to the stratum with the
larger fractional remainder. The first-order inclusion probability in stratum
$h$ is then $n_h/N_h$ for the resulting stratum allocation $n_h$. \\
\addlinespace
Conditional Poisson\newline (rejective)
& Conditional Poisson sampling of size $n$, with the same first-order inclusion probabilities $a_n$ for trees with $d_i<20$ and $2a_n$ for trees with $d_i\geq20$ as under independent Poisson sampling. \\
\bottomrule
\end{tabularx}
\endgroup
\end{table}

\FloatBarrier
\section*{Declaration of generative AI use}
The authors used OpenAI's ChatGPT and Codex to assist with language
refinement, identifying relevant references, and exploring proof strategies, as well as reviewing and refining the Python code.
All AI-assisted suggestions were reviewed by the authors, who take
full responsibility for the manuscript.

\clearpage

\providecommand{\doi}[1]{\href{https://doi.org/#1}{doi:\nolinkurl{#1}}}
\setlength{\bibsep}{5pt}
\bibliographystyle{plainnat}
\bibliography{references}

@article{albert1984existence,
  author = {Albert, A. and Anderson, J. A.},
  title = {{On the existence of maximum likelihood estimates in logistic regression models}},
  year = {1984},
  journal = {Biometrika},
  volume = {71},
  number = {1},
  pages = {1--10},
  doi = {10.1093/biomet/71.1.1}
}

@misc{an2026agnostic,
  author = {An, Z. and Dagdoug, M. and Haziza, D. and Till{\'e}, Y.},
  title = {{Agnostic model-assisted estimation with machine learning for survey data}},
  year = {2026},
  howpublished = {arXiv preprint},
  archivePrefix = {arXiv},
  eprint = {2609.10904},
  note = {\href{https://arxiv.org/abs/2609.10904}{arXiv:2609.10904}}
}

@article{angelopoulos2023prediction,
  author = {Angelopoulos, A. N. and Bates, S. and Fannjiang, C. and Jordan, M. I. and Zrnic, T.},
  title = {{Prediction-powered inference}},
  year = {2023},
  journal = {Science},
  volume = {382},
  number = {6671},
  pages = {669--674},
  doi = {10.1126/science.adi6000}
}

@article{angelopoulos2026ppiplus,
  author = {Angelopoulos, A. N. and Duchi, J. C. and Zrnic, T.},
  title = {{PPI++: Efficient prediction-powered inference}},
  year = {2026},
  journal = {The Annals of Applied Statistics},
  volume = {20},
  number = {3},
  pages = {2235--2252},
  doi = {10.1214/26-AOAS2215}
}

@article{bertail2019sharp,
  author = {Bertail, P. and Cl{\'e}men{\c c}on, S.},
  title = {{Bernstein-type exponential inequalities in survey sampling: Conditional Poisson sampling schemes}},
  year = {2019},
  journal = {Bernoulli},
  volume = {25},
  number = {4B},
  pages = {3527--3554},
  doi = {10.3150/18-BEJ1101}
}

@article{binder1983variances,
  author = {Binder, D. A.},
  title = {{On the variances of asymptotically normal estimators from complex surveys}},
  year = {1983},
  journal = {International Statistical Review},
  volume = {51},
  number = {3},
  pages = {279--292},
  doi = {10.2307/1402588}
}

@article{binder1984categorical,
  author = {Binder, D. A. and Gratton, M. and Hidiroglou, M. A. and Kumar, S. and Rao, J. N. K.},
  title = {{Analysis of categorical data from surveys with complex designs: Some Canadian experiences}},
  year = {1984},
  journal = {Survey Methodology},
  volume = {10},
  number = {2},
  pages = {141--156},
  note = {\href{https://www150.statcan.gc.ca/n1/pub/12-001-x/1984002/article/14354-eng.pdf}{Full text}}
}

@inproceedings{binder1991estimating,
  author = {Binder, D. A.},
  title = {{Use of estimating functions for interval estimation from complex surveys}},
  year = {1991},
  booktitle = {Proceedings of the Section on Survey Research Methods, American Statistical Association},
  pages = {34--42}
}

@techreport{blaylock1986demand,
  author = {Blaylock, J. R. and Smallwood, D. M.},
  title = {{U.S. Demand for Food: Household Expenditures, Demographics, and Projections}},
  year = {1986},
  type = {Technical Bulletin},
  number = {1713},
  institution = {Economic Research Service, U.S.\ Department of Agriculture},
  doi = {10.22004/ag.econ.157011}
}

@article{borcea2009negative,
  author = {Borcea, J. and Br{\"a}nd{\'e}n, P. and Liggett, T. M.},
  title = {{Negative dependence and the geometry of polynomials}},
  year = {2009},
  journal = {Journal of the American Mathematical Society},
  volume = {22},
  number = {2},
  pages = {521--567},
  doi = {10.1090/S0894-0347-08-00618-8}
}

@article{branden2012negative,
  author = {Br{\"a}nd{\'e}n, P. and Jonasson, J.},
  title = {{Negative dependence in sampling}},
  year = {2012},
  journal = {Scandinavian Journal of Statistics},
  volume = {39},
  number = {4},
  pages = {830--838},
  doi = {10.1111/j.1467-9469.2011.00766.x}
}

@article{breidt2000local,
  author = {Breidt, F. J. and Opsomer, J. D.},
  title = {{Local polynomial regression estimators in survey sampling}},
  year = {2000},
  journal = {The Annals of Statistics},
  volume = {28},
  number = {4},
  pages = {1026--1053},
  doi = {10.1214/aos/1015956706}
}

@article{breidt2017model,
  author = {Breidt, F. J. and Opsomer, J. D.},
  title = {{Model-assisted survey estimation with modern prediction techniques}},
  year = {2017},
  journal = {Statistical Science},
  volume = {32},
  number = {2},
  pages = {190--205},
  doi = {10.1214/16-STS589}
}

@article{cao2009improving,
  author = {Cao, W. and Tsiatis, A. A. and Davidian, M.},
  title = {{Improving efficiency and robustness of the doubly robust estimator for a population mean with incomplete data}},
  year = {2009},
  journal = {Biometrika},
  volume = {96},
  number = {3},
  pages = {723--734},
  doi = {10.1093/biomet/asp033}
}

@article{cassel1976generalized,
  author = {Cassel, C. M. and S\"arndal, C. E. and Wretman, J. H.},
  title = {{Some results on generalized difference estimation and generalized regression estimation for finite populations}},
  year = {1976},
  journal = {Biometrika},
  volume = {63},
  number = {3},
  pages = {615--620}
}

@misc{cesari2026sharp,
  author = {Cesari, T. and Colomboni, R.},
  title = {{Sharp normalized covariance bounds and constant-stretch correlated sampling on the hypersimplex}},
  year = {2026},
  howpublished = {arXiv preprint},
  archivePrefix = {arXiv},
  eprint = {2607.13990v2},
  note = {Version~2, revised September~2026. \href{https://arxiv.org/abs/2607.13990v2}{arXiv:2607.13990v2}}
}

@phdthesis{chakrabortty2016robust,
  author = {Chakrabortty, A.},
  title = {{Robust Semi-Parametric Inference in Semi-Supervised Settings}},
  year = {2016},
  type = {Doctoral dissertation},
  school = {Harvard University},
  note = {\href{https://dash.harvard.edu/entities/publication/73120378-feed-6bd4-e053-0100007fdf3b}{Harvard University repository}}
}

@inproceedings{chen2016xgboost,
  author = {Chen, T. and Guestrin, C.},
  title = {{XGBoost: A scalable tree boosting system}},
  year = {2016},
  booktitle = {Proceedings of the 22nd ACM SIGKDD International Conference on Knowledge Discovery and Data Mining},
  pages = {785--794},
  doi = {10.1145/2939672.2939785}
}

@article{cohen2024noharm,
  author = {Cohen, P. L. and Fogarty, C. B.},
  title = {{No-harm calibration for generalized Oaxaca--Blinder estimators}},
  year = {2024},
  journal = {Biometrika},
  volume = {111},
  number = {1},
  pages = {331--338},
  doi = {10.1093/biomet/asad036}
}

@article{dagdoug2023forest,
  author = {Dagdoug, M. and Goga, C. and Haziza, D.},
  title = {{Model-assisted estimation through random forests in finite population sampling}},
  year = {2023},
  journal = {Journal of the American Statistical Association},
  volume = {118},
  number = {542},
  pages = {1234--1251},
  doi = {10.1080/01621459.2021.1987250}
}

@article{deville1992calibration,
  author = {Deville, J.-C. and S{\"a}rndal, C.-E.},
  title = {{Calibration estimators in survey sampling}},
  year = {1992},
  journal = {Journal of the American Statistical Association},
  volume = {87},
  number = {418},
  pages = {376--382},
  doi = {10.1080/01621459.1992.10475217}
}

@article{duchesne2003proportion,
  author = {Duchesne, P.},
  title = {{Estimation of a proportion with survey data}},
  year = {2003},
  journal = {Journal of Statistics Education},
  volume = {11},
  number = {3},
  doi = {10.1080/10691898.2003.11910725}
}

@article{fuller2002regression,
  author = {Fuller, W. A.},
  title = {{Regression estimation for survey samples}},
  year = {2002},
  journal = {Survey Methodology},
  volume = {28},
  number = {1},
  pages = {5--23},
  note = {\href{https://www150.statcan.gc.ca/n1/pub/12-001-x/2002001/article/6408-eng.pdf}{Full text}}
}

@article{goga2014efficient,
  author = {Goga, C. and Ruiz-Gazen, A.},
  title = {{Efficient estimation of non-linear finite population parameters by using non-parametrics}},
  year = {2014},
  journal = {Journal of the Royal Statistical Society: Series B (Statistical Methodology)},
  volume = {76},
  number = {1},
  pages = {113--140},
  doi = {10.1111/rssb.12024}
}

@article{guo2023generalized,
  author = {Guo, K. and Basse, G.},
  title = {{The generalized Oaxaca--Blinder estimator}},
  year = {2023},
  journal = {Journal of the American Statistical Association},
  volume = {118},
  number = {541},
  pages = {524--536},
  doi = {10.1080/01621459.2021.1941053}
}

@article{hajek1960limiting,
  author = {H\'ajek, J.},
  title = {{Limiting distributions in simple random sampling from a finite population}},
  year = {1960},
  journal = {Publications of the Mathematical Institute of the Hungarian Academy of Sciences},
  volume = {5},
  number = {3},
  pages = {361--374}
}

@article{han2021complex,
  author = {Han, Q. and Wellner, J. A.},
  title = {{Complex sampling designs: Uniform limit theorems and applications}},
  year = {2021},
  journal = {The Annals of Statistics},
  volume = {49},
  number = {1},
  pages = {459--485},
  doi = {10.1214/20-AOS1964}
}

@article{heathcote2010unequal,
  author = {Heathcote, J. and Perri, F. and Violante, G. L.},
  title = {{Unequal we stand: An empirical analysis of economic inequality in the United States, 1967--2006}},
  year = {2010},
  journal = {Review of Economic Dynamics},
  volume = {13},
  number = {1},
  pages = {15--51},
  doi = {10.1016/j.red.2009.10.010}
}

@unpublished{hjort1993asymptotics,
  author = {Hjort, N. L. and Pollard, D.},
  title = {{Asymptotics for minimisers of convex processes}},
  year = {1993},
  note = {Manuscript, May 1993. \href{https://www.stat.yale.edu/~pollard/Papers/convex.pdf}{Full text}}
}

@article{horvitz1952generalization,
  author = {Horvitz, D. G. and Thompson, D. J.},
  title = {{A generalization of sampling without replacement from a finite universe}},
  year = {1952},
  journal = {Journal of the American Statistical Association},
  volume = {47},
  number = {260},
  pages = {663--685},
  doi = {10.1080/01621459.1952.10483446}
}

@article{ji2026predictions,
  author = {Ji, W. and Lei, L. and Zrnic, T.},
  title = {{Predictions as surrogates: Revisiting surrogate outcomes in the age of AI}},
  year = {2026},
  journal = {Biometrika},
  pages = {asag053},
  note = {Advance online publication},
  doi = {10.1093/biomet/asag053}
}

@misc{kwon2026sreg,
  author = {Kwon, Y. and Yang, S. and Kim, J. K.},
  title = {{Sample-split REGression SREG: A robust estimator for high-dimensional survey data}},
  year = {2026},
  howpublished = {arXiv preprint},
  archivePrefix = {arXiv},
  eprint = {2604.07636},
  note = {\href{https://arxiv.org/abs/2604.07636}{arXiv:2604.07636}}
}

@misc{ledo2016pasoh,
  author = {Ledo, A.},
  title = {{Pasoh tree H.xlsx (Version 1)}},
  year = {2016},
  howpublished = {Figshare},
  doi = {10.6084/m9.figshare.3892506.v1}
}

@article{ledo2016allometry,
  author = {Ledo, A. and Cornulier, T. and Illian, J. B. and Iida, Y. and Kassim, A. R. and Burslem, D. F. R. P.},
  title = {{Re-evaluation of individual diameter:height allometric models to improve biomass estimation of tropical trees}},
  year = {2016},
  journal = {Ecological Applications},
  volume = {26},
  number = {8},
  pages = {2376--2382},
  doi = {10.1002/eap.1450}
}

@article{lehtonen1998logistic,
  author = {Lehtonen, R. and Veijanen, A.},
  title = {{Logistic generalized regression estimators}},
  year = {1998},
  journal = {Survey Methodology},
  volume = {24},
  number = {1},
  pages = {51--55},
  note = {\href{https://www150.statcan.gc.ca/n1/pub/12-001-x/1998001/article/3909-eng.pdf}{Full text}}
}

@article{lei2021regression,
  author = {Lei, Lihua and Ding, Peng},
  title = {Regression adjustment in completely randomized experiments with a diverging number of covariates},
  year = {2021},
  journal = {Biometrika},
  volume = {108},
  number = {4},
  pages = {815--828},
  doi = {10.1093/biomet/asaa103}
}

@article{li2017general,
  author = {Li, X. and Ding, P.},
  title = {{General forms of finite population central limit theorems with applications to causal inference}},
  year = {2017},
  journal = {Journal of the American Statistical Association},
  volume = {112},
  number = {520},
  pages = {1759--1769}
}

@article{lin2013agnostic,
  author = {Lin, Winston},
  title = {Agnostic notes on regression adjustments to experimental data: {Reexamining} {Freedman}'s critique},
  journal = {The Annals of Applied Statistics},
  year = {2013},
  volume = {7},
  number = {1},
  pages = {295--318},
  doi = {10.1214/12-AOAS583}
}

@article{loonis2019determinantal,
  author = {Loonis, V. and Mary, X.},
  title = {{Determinantal sampling designs}},
  year = {2019},
  journal = {Journal of Statistical Planning and Inference},
  volume = {199},
  pages = {60--88},
  doi = {10.1016/j.jspi.2018.05.005}
}

@article{lu2025tyranny,
  author = {Lu, Xin and Liu, Hanzhong},
  title = {Tyranny-of-the-minority regression adjustment in randomized experiments},
  journal = {Journal of the American Statistical Association},
  year = {2025},
  volume = {120},
  number = {550},
  pages = {846--858},
  doi = {10.1080/01621459.2024.2366043}
}

@article{lumley2011connections,
  author = {Lumley, T. and Shaw, P. A. and Dai, J. Y.},
  title = {{Connections between survey calibration estimators and semiparametric models for incomplete data}},
  year = {2011},
  journal = {International Statistical Review},
  volume = {79},
  number = {2},
  pages = {200--220},
  doi = {10.1111/j.1751-5823.2011.00138.x}
}

@article{matei2005evaluation,
  author = {Matei, A. and Till{\'e}, Y.},
  title = {{Evaluation of variance approximations and estimators in maximum entropy sampling with unequal probability and fixed sample size}},
  year = {2005},
  journal = {Journal of Official Statistics},
  volume = {21},
  number = {4},
  pages = {543--570},
  note = {\href{https://www.scb.se/contentassets/ca21efb41fee47d293bbee5bf7be7fb3/evaluation-of-variance-approximations-and-estimators-in-maximum-entropy-sampling-with-unequal-probability-and-fixed-sample-size.pdf}{Full text}}
}

@article{michelen2026central,
  author = {Michelen, M. and Sahasrabudhe, J.},
  title = {{Central limit theorems and the geometry of polynomials}},
  year = {2026},
  journal = {Journal of the European Mathematical Society},
  volume = {28},
  number = {5},
  pages = {2261--2305},
  doi = {10.4171/JEMS/1530}
}

@article{montanari1998regression,
  author = {Montanari, G. E.},
  title = {{On regression estimation of finite population means}},
  year = {1998},
  journal = {Survey Methodology},
  volume = {24},
  pages = {69--77}
}

@article{montanari2002asymptotically,
  author = {Montanari, G. E. and Ranalli, M. G.},
  title = {{Asymptotically efficient generalised regression estimators}},
  year = {2002},
  journal = {Journal of Official Statistics},
  volume = {18},
  number = {4},
  pages = {577--589}
}

@article{olsen1978uniqueness,
  author = {Olsen, R. J.},
  title = {{Note on the uniqueness of the maximum likelihood estimator for the Tobit model}},
  year = {1978},
  journal = {Econometrica},
  volume = {46},
  number = {5},
  pages = {1211--1215},
  doi = {10.2307/1911445}
}

@article{patterson2001limit,
  author = {Patterson, R. F. and Smith, W. D. and Taylor, R. L. and Bozorgnia, A.},
  title = {{Limit theorems for negatively dependent random variables}},
  year = {2001},
  journal = {Nonlinear Analysis: Theory, Methods \& Applications},
  volume = {47},
  number = {2},
  pages = {1283--1295},
  doi = {10.1016/S0362-546X(01)00265-6}
}

@misc{popov2026comment,
  author = {Popov, I.},
  title = {{Comment on ``Complex sampling designs: Uniform limit theorems and applications''}},
  year = {2026},
  howpublished = {arXiv preprint},
  archivePrefix = {arXiv},
  eprint = {2612.07735},
  note = {\href{https://arxiv.org/abs/2612.07735}{arXiv:2612.07735}}
}

@book{pukelsheim2006optimal,
  author = {Pukelsheim, F.},
  title = {{Optimal Design of Experiments}},
  year = {2006},
  publisher = {Society for Industrial and Applied Mathematics},
  address = {Philadelphia}
}

@article{qu2025randomization,
  author = {Qu, T. and Du, J. and Li, X.},
  title = {{Randomization-based $Z$-estimation for evaluating average and individual treatment effects}},
  year = {2025},
  journal = {Biometrika},
  volume = {112},
  number = {2},
  pages = {asaf002},
  doi = {10.1093/biomet/asaf002}
}

@article{rao2002estimating,
  author = {Rao, J. N. K. and Yung, W. and Hidiroglou, M. A.},
  title = {{Estimating equations for the analysis of survey data using poststratification information}},
  year = {2002},
  journal = {Sankhy\={a}: The Indian Journal of Statistics, Series A},
  volume = {64},
  number = {2},
  pages = {364--378},
  note = {\href{https://www.jstor.org/stable/25051401}{JSTOR}}
}

@article{robins1994estimation,
  author = {Robins, J. M. and Rotnitzky, A. and Zhao, L. P.},
  title = {{Estimation of regression coefficients when some regressors are not always observed}},
  year = {1994},
  journal = {Journal of the American Statistical Association},
  volume = {89},
  pages = {846--866}
}

@article{rubin2008empirical,
  author = {Rubin, D. B. and van der Laan, M. J.},
  title = {{Empirical efficiency maximization: Improved locally efficient covariate adjustment in randomized experiments and survival analysis}},
  year = {2008},
  journal = {The International Journal of Biostatistics},
  volume = {4},
  number = {1},
  pages = {Article~5},
  doi = {10.2202/1557-4679.1084}
}

@article{sen1953variance,
  author = {Sen, A. R.},
  title = {{On the estimate of the variance in sampling with varying probabilities}},
  year = {1953},
  journal = {Journal of the Indian Society of Agricultural Statistics},
  volume = {5},
  pages = {119--127}
}

@article{silvapulle1986existence,
  author = {Silvapulle, M. J. and Burridge, J.},
  title = {{Existence of maximum likelihood estimates in regression models for grouped and ungrouped data}},
  year = {1986},
  journal = {Journal of the Royal Statistical Society: Series B (Methodological)},
  volume = {48},
  number = {1},
  pages = {100--106},
  doi = {10.1111/j.2517-6161.1986.tb01394.x}
}

@misc{stanford2020dataquest,
  author = {{Stanford Center for Population Health Sciences}},
  title = {{California Department of Education DataQuest}},
  year = {2020},
  howpublished = {Redivis, version 1.0},
  doi = {10.57761/bcy3-3q46}
}

@article{su2021model,
  author = {Su, Fangzhou and Ding, Peng},
  title = {Model-assisted analyses of cluster-randomized experiments},
  journal = {Journal of the Royal Statistical Society Series B: Statistical Methodology},
  year = {2021},
  volume = {83},
  number = {5},
  pages = {994--1015},
  doi = {10.1111/rssb.12468}
}

@inproceedings{sverchkov2004zero,
  author = {Sverchkov, M. and Dorfman, A. H. and Ernst, L. R. and Guciardo, C. J.},
  title = {{Zero-calibrated variance estimators}},
  year = {2004},
  booktitle = {Proceedings of the Section on Survey Research Methods},
  pages = {4454--4461},
  organization = {American Statistical Association}
}

@article{tan2008improved,
  author = {Tan, Z.},
  title = {{Comment: Improved local efficiency and double robustness}},
  year = {2008},
  journal = {The International Journal of Biostatistics},
  volume = {4},
  number = {1},
  pages = {Article~10},
  doi = {10.2202/1557-4679.1109}
}

@article{tan2013simple,
  author = {Tan, Z.},
  title = {{Simple design-efficient calibration estimators for rejective and high-entropy sampling}},
  year = {2013},
  journal = {Biometrika},
  volume = {100},
  pages = {399--415}
}

@article{tobin1958estimation,
  author = {Tobin, J.},
  title = {{Estimation of relationships for limited dependent variables}},
  year = {1958},
  journal = {Econometrica},
  volume = {26},
  number = {1},
  pages = {24--36},
  doi = {10.2307/1907382}
}

@book{vandervaart1998asymptotic,
  author = {van der Vaart, A. W.},
  title = {{Asymptotic Statistics}},
  year = {1998},
  publisher = {Cambridge University Press},
  address = {Cambridge},
  doi = {10.1017/CBO9780511802256}
}

@book{vandervaart2023weak,
  author = {van der Vaart, A. W. and Wellner, J. A.},
  title = {{Weak Convergence and Empirical Processes: With Applications to Statistics}},
  year = {2023},
  edition = {2nd},
  publisher = {Springer},
  address = {Cham},
  doi = {10.1007/978-3-031-29040-4}
}

@book{wainwright2019high,
  author = {Wainwright, M. J.},
  title = {{High-Dimensional Statistics: A Non-Asymptotic Viewpoint}},
  year = {2019},
  publisher = {Cambridge University Press},
  address = {Cambridge},
  doi = {10.1017/9781108627771}
}

@article{wangma2021optimal,
  author = {Wang, H. and Ma, Y.},
  title = {{Optimal subsampling for quantile regression in big data}},
  year = {2021},
  journal = {Biometrika},
  volume = {108},
  number = {1},
  pages = {99--112}
}

@article{yates1953selection,
  author = {Yates, F. and Grundy, P. M.},
  title = {{Selection without replacement from within strata with probability proportional to size}},
  year = {1953},
  journal = {Journal of the Royal Statistical Society: Series B (Methodological)},
  volume = {15},
  number = {2},
  pages = {253--261},
  doi = {10.1111/j.2517-6161.1953.tb00140.x}
}

@misc{ye2025finetune,
  author = {Ye, Z. and Zhao, J. and Wang, L.},
  title = {{Fine-tune, then rectify}},
  year = {2025},
  howpublished = {arXiv preprint},
  archivePrefix = {arXiv},
  eprint = {2511.19486v3},
  note = {Version~3, revised September~2026. \href{https://arxiv.org/abs/2511.19486v3}{arXiv:2511.19486v3}}
}

@article{zrnic2024cross,
  author = {Zrnic, T. and Cand{\`e}s, E. J.},
  title = {{Cross-prediction-powered inference}},
  year = {2024},
  journal = {Proceedings of the National Academy of Sciences},
  volume = {121},
  number = {15},
  pages = {e2322083121},
  doi = {10.1073/pnas.2322083121}
}

\clearpage
\appendix
\numberwithin{theorem}{section}
\numberwithin{equation}{section}
\section{Appendix}\label{app:proofs-and-auxiliary-results}
Appendix~\ref{app:auxiliary-results} collects
the auxiliary results used in the proofs that follow.

Appendix~\ref{app:strongly-rayleigh-clt} proves a central limit theorem for
weighted sums of inclusion indicators under strongly Rayleigh sampling designs.

Appendix~\ref{app:gd-linearity-and-normality} proves the asymptotic linearity and
normality results in Theorem~\ref{thm:appendix-estimator-clt}.

Appendix~\ref{app:gd-covariance-estimation} establishes consistency of
the covariance estimators in
Theorem~\ref{thm:appendix-covariance-consistency}.

Appendix~\ref{app:design-optimal-erm-results} establishes uniform
convergence of the design-optimal empirical risks and proves Theorem~\ref{thm:erm-inference}.

Appendix~\ref{app:separable-estimating-functions} establishes the corresponding results for separable estimating functions.

Appendix~\ref{app:additional-experiment-details} provides additional details for the experiments in Section~\ref{sec:experiments}.

\subsection{Auxiliary results}
\label{app:auxiliary-results}
\subsubsection{Vanishing error process}\label{app:vanishing-error-process}
Using the notation introduced in Subsection~\ref{subsec:gd-asymptotic-normality}, and following the terminology of \citet{han2021complex}, we define the \textit{Horvitz--Thompson empirical process} by
$\mathbb G_{d,N}h=\sqrt n(P_N^\pi-P_N)h$
for any collection of scalars $h=(h_i)_{i\in U}$.
In this part of the appendix, we show that \assumptionref{D1} and \assumptionref{D4*}, together
with \assumptionref{F1} and \assumptionref{S}, imply a vanishing error process, using the
terminology of Assumption~2 in \citet{cohen2024noharm}.
Our arguments closely resemble those in
\citet{guo2023generalized} and \citet{cohen2024noharm}, with
additional bounds accounting for the sampling designs allowed
by our assumptions. We start by bounding the moment generating
function of the process at a nonrandom collection $h$, using the
negative association property stated in \assumptionref{D4*}. The proof follows the arguments
used for Theorems~2 and~3 of \citet{bertail2019sharp}.\footnote{We subsequently found that, in independent work, \citet[Proposition~3]{popov2026comment} derives a conditional version of the bound in Lemma~\ref{lem:appendix-signed-mgf} using essentially the same argument.}
\begin{lemma}
\label{lem:appendix-signed-mgf}
Under \assumptionref{D1} and \assumptionref{D4*}, for nonrandom $h\in\mathbb R^N$ and $t\in\mathbb R$,
\begin{equation}\label{eq:appendix-ht-empirical-process-mgf}
 E_d\exp\{t\mathbb G_{d,N}h\}\leq\exp\left\{\frac{t^2n}{4Nc^2}\|h\|_N^2\right\}.
\end{equation}
\end{lemma}

\begin{proof}
Consider some nonrandom $h\in\mathbb R^N$ and let $a_i=\frac{\sqrt n\,h_i}{N\pi_i}$ and $\mathbb G_{d,N}h=\sum_{i\in U}a_i(\delta_i-\pi_i)$.
Since the coefficients $a_i$ can either be positive or negative, we first split the sum according to the sign in such a way that enables using the negative association property separately, and then combine the resulting bounds. To this end, let $I_+=\{i:a_i\geq0\}$ and $I_- =\{i:a_i<0\}$. Then, we can write
\[
\mathbb G_{d,N}h
=\underbrace{\sum_{i\in I_+}a_i(\delta_i-\pi_i)}_{A}
+\underbrace{\sum_{i\in I_-}a_i(\delta_i-\pi_i)}_{B}.
\]

Consider either group $J=I_+$ or $J=I_-$, and fix some $s\in\mathbb R$.
For $i\in J$, define $g_i(z)=\exp\{s a_i(z-\pi_i)\}$ for $z\in\{0,1\}$. Since the $a_i$ have the same sign within $J$, the functions
$g_i$ are all monotone in the same direction. Thus, for any $k\in J$,
$g_k(\delta_k)$ and $\prod_{i\in J\setminus\{k\}}g_i(\delta_i)$
are also monotone in the same direction and depend on disjoint
sets of indicators. Then,
\[
\begin{aligned}
 E_d\!\left\{\prod_{i\in J}g_i(\delta_i)\right\}
 &=E_d\{g_k(\delta_k)\}
       E_d\!\left\{\prod_{i\in J\setminus\{k\}}g_i(\delta_i)\right\} +\operatorname{Cov}_d\!\left(g_k(\delta_k),
       \prod_{i\in J\setminus\{k\}}g_i(\delta_i)\right) \\
 &\leq E_d\{g_k(\delta_k)\}
       E_d\!\left\{\prod_{i\in J\setminus\{k\}}g_i(\delta_i)\right\},
\end{aligned}
\]
where the last inequality follows by \assumptionref{D4*}.
We remark that \assumptionref{D4*} uses nondecreasing functions but the same statement also holds when both functions are nonincreasing, since
$\operatorname{Cov}_d(u,v)=\operatorname{Cov}_d(-u,-v)$. Iterating the
inequality over $k$ then yields
\begin{equation}\label{eq:appendix-product-bound}
 E_d\exp\!\left\{s\sum_{i\in J}a_i(\delta_i-\pi_i)\right\}
 \leq\prod_{i\in J}E_d\exp\{s a_i(\delta_i-\pi_i)\}.
\end{equation}

Now, since each variable $a_i(\delta_i-\pi_i)$ has mean zero and takes two possible
values, namely $-a_i\pi_i$ and $a_i(1-\pi_i)$, its range lies in
an interval of length $|a_i|$. Hoeffding's lemma then yields
\begin{equation}\label{eq:appendix-hoeffding-mgf}
 E_d\exp\{s a_i(\delta_i-\pi_i)\}
 \leq\exp\{s^2a_i^2/8\}.
\end{equation}
Applying \eqref{eq:appendix-hoeffding-mgf} to each factor in
\eqref{eq:appendix-product-bound}, first with $J=I_+$ and then with
$J=I_-$, gives, for every $s\in\mathbb R$,
\begin{equation} \label{eq:appendix-ht-process-mgf-by-sign}
 E_de^{sA}\leq\exp\!\left\{\frac{s^2}{8}
                                  \sum_{i\in I_+}a_i^2\right\},
 \qquad
 E_de^{sB}\leq\exp\!\left\{\frac{s^2}{8}
                                  \sum_{i\in I_-}a_i^2\right\}.
\end{equation}

Next, using the two bounds above, we obtain
\[
\begin{aligned}
 E_d\exp\{t\mathbb G_{d,N}h\}
 &=E_d(e^{tA}e^{tB})\\
 &\leq(E_de^{2tA})^{1/2}(E_de^{2tB})^{1/2}\qquad\text{\scriptsize (by Cauchy--Schwarz)}\\
 &\leq\exp\!\left\{\frac{t^2}{4}\sum_{i\in I_+}a_i^2
                   +\frac{t^2}{4}\sum_{i\in I_-}a_i^2\right\}\qquad\text{\scriptsize (by \eqref{eq:appendix-ht-process-mgf-by-sign})}\\
 &=\exp\!\left\{\frac{t^2n}{4N^2}
                       \sum_{i\in U}\frac{h_i^2}{\pi_i^2}\right\}\\
 &\leq\exp\!\left\{\frac{t^2n}{4Nc^2}\|h\|_N^2\right\}. \qquad\text{\scriptsize (by \assumptionref{D1})}\\
\end{aligned}
\]
This proves
\eqref{eq:appendix-ht-empirical-process-mgf}.
\end{proof}

We now exploit the bound in \eqref{eq:appendix-ht-empirical-process-mgf} to prove a local maximal inequality that bounds the Horvitz--Thompson empirical process. The statement and proof are analogous to Proposition~1 in \citet{guo2023generalized} after accounting for our sampling design.
\begin{lemma}
\label{lem:appendix-maximal}
Under \assumptionref{D1} and \assumptionref{D4*}, there is a universal constant $K<\infty$
such that, for every nonempty deterministic set
$\mathcal A\subseteq\mathbb R^N$, every fixed $f_0\in\mathcal A$, and
every $r>0$,
\begin{equation}\label{eq:appendix-maximal}
 E_d\sup_{\substack{f\in\mathcal A\\\|f-f_0\|_N\leq r}}
     |\mathbb G_{d,N}(f-f_0)|
 \leq \frac Kc\int_0^r
       \sqrt{\log\mathcal N(\mathcal A,\|\cdot\|_N,s)}\,ds.
\end{equation}
\end{lemma}

\begin{proof}
Applying Lemma~\ref{lem:appendix-signed-mgf} to $f-g$ and using
$n=\sum_{i\in U}\pi_i\leq N$ gives, for $f,g\in\mathcal A$ and
$t\in\mathbb R$,
\[
\begin{aligned}
 E_d\exp\{t(\mathbb G_{d,N}f-\mathbb G_{d,N}g)\}
 &\leq\exp\left\{\frac{t^2n}{4Nc^2}\|f-g\|_N^2\right\}\\
 &\leq\exp\left\{\frac{t^2}{4c^2}\|f-g\|_N^2\right\}.
\end{aligned}
\]
It is then immediate that $\{\mathbb G_{d,N}f:f\in\mathcal A\}$ is
$(1/(\sqrt{2}c))$-sub-Gaussian with respect to the metric
$(f,g)\mapsto\|f-g\|_N$.

To verify separability, fix $N$ and choose a countable dense subset
$\mathcal A_0$ of $\mathcal A\subseteq\mathbb R^N$. For each
$f\in\mathcal A$, choose $f_m\in\mathcal A_0$ such that
$\|f_m-f\|_N\to0$. For every realized sample, we have by Cauchy--Schwarz 
\[
 |\mathbb G_{d,N}f_m-\mathbb G_{d,N}f|
 \leq\sqrt n\left\{\frac1N\sum_{i\in U}
          \left(\frac{\delta_i}{\pi_i}-1\right)^2\right\}^{1/2}
          \|f_m-f\|_N
 \longrightarrow0.
\]
This verifies separability
as defined in \citet[Section~2.3.3]{vandervaart2023weak}.

Since $\mathbb G_{d,N}$ is sub-Gaussian and separable, we can now apply Corollary~2.2.9 of \citet{vandervaart2023weak}, which
allows us to bound the expected modulus of continuity of $\mathbb G_{d,N}$ by an entropy integral.
The corollary provides the bound in terms of the packing number
$D(s,\mathcal A,\|\cdot\|_N)$\footnote{The packing number
$D(s,\mathcal A,\|\cdot\|_N)$ is the largest cardinality of a subset
of $\mathcal A$ whose distinct elements are at distance strictly
greater than $s$ under $\|\cdot\|_N$.}. By the standard relation between
packing and covering numbers,
$D(s,\mathcal A,\|\cdot\|_N)\leq
\mathcal N(\mathcal A,\|\cdot\|_N,s/2)$. Therefore, applying the
corollary and then setting $u=s/2$ yields
\[
\begin{aligned}
 E_d\sup_{\substack{f,f'\in\mathcal A\\\|f-f'\|_N\leq r}}
       |\mathbb G_{d,N}f-\mathbb G_{d,N}f'|
 &\leq \frac{K_0}{c}\int_0^r
       \sqrt{\log D(s,\mathcal A,\|\cdot\|_N)}\,ds\\
 &\leq \frac{K_0}{c}\int_0^r
       \sqrt{\log\mathcal N(\mathcal A,\|\cdot\|_N,s/2)}\,ds\\
 &= \frac{2K_0}{c}\int_0^{r/2}
       \sqrt{\log\mathcal N(\mathcal A,\|\cdot\|_N,u)}\,du\\
 &\leq \frac{2K_0}{c}\int_0^r
       \sqrt{\log\mathcal N(\mathcal A,\|\cdot\|_N,u)}\,du\\
 &= \frac Kc\int_0^r
       \sqrt{\log\mathcal N(\mathcal A,\|\cdot\|_N,u)}\,du,
\end{aligned}
\]
where $K=2K_0$ is a universal constant.
Since $f_0\in\mathcal A$,
\eqref{eq:appendix-maximal} follows.
\end{proof}

Next, we combine the local maximal inequality with stability to show
that fitting the working model has a vanishing effect on the
Horvitz--Thompson empirical process. 

\begin{lemma}
\label{lem:appendix-vep}
Under \assumptionref{D1}, \assumptionref{D4*}, \assumptionref{F1}, and \assumptionref{S},
\[
 \mathbb G_{d,N}(\widehat{\boldsymbol f}_N-\boldsymbol f_N^\circ)
 =o_{P_d}(1).
\]
\end{lemma}

\begin{proof}
Fix a coordinate $a\in\{1,\ldots,q\}$, and write $[\boldsymbol v]_a$
for the $a$-th component of a vector $\boldsymbol v$. For a
vector-valued function $\boldsymbol f$, let
$f_a(\boldsymbol x)=[\boldsymbol f(\boldsymbol x)]_a$ denote its
$a$-th coordinate function. In particular, let $\widehat f_{N,a}(\boldsymbol x)
 =[\widehat{\boldsymbol f}_N(\boldsymbol x)]_a$ and $f_{N,a}^\circ(\boldsymbol x)
 =[\boldsymbol f_N^\circ(\boldsymbol x)]_a$.
Consider the class of scalar functions
$\mathcal A_{N,a}
 =\{f_a:\boldsymbol f\in\mathcal F_N\}
       \cup\{f_{N,a}^\circ\}.$
Note that we take the union with $f_{N,a}^\circ$ because \assumptionref{S} does not require  $\boldsymbol f_N^\circ$ to belong to $\mathcal F_N$. We start by upper bounding the covering number of this class. First, let $M=\mathcal N(\mathcal F_N,\|\cdot\|_N,s)$, and take a cover of
$\mathcal F_N$ with centers $\boldsymbol g_1,\ldots,\boldsymbol g_M$
in $\mathcal F_N$. Then project each of these centers onto coordinate $a$ in order to obtain the
scalar-valued functions $g_{1,a},\ldots,g_{M,a}$. For every
$f_a\in\{f_a:\boldsymbol f\in\mathcal F_N\}$, choose a corresponding
$\boldsymbol f\in\mathcal F_N$. Since $\boldsymbol g_1,\ldots,\boldsymbol g_M$ cover
$\mathcal F_N$, there is some $j$ such that
$\|\boldsymbol f-\boldsymbol g_j\|_N\leq s$. For any two vector-valued functions $\boldsymbol f$ and $\boldsymbol g$, it holds that $\|f_a-g_a\|_N^2
 =\frac1N\sum_{i\in U}|f_a(\boldsymbol x_i)-g_a(\boldsymbol x_i)|^2
 \leq\|\boldsymbol f-\boldsymbol g\|_N^2$,
which implies that $\|f_a-g_{j,a}\|_N\leq s$. Thus, $g_{1,a},\ldots,g_{M,a}$ form an $s$-cover
of $\{f_a:\boldsymbol f\in\mathcal F_N\}$. Since the only other element of
$\mathcal A_{N,a}$ to account for is the adjoined
$f_{N,a}^\circ$, we have that, for
every $s>0$, $\mathcal N(\mathcal A_{N,a},\|\cdot\|_N,s)
 \leq1+\mathcal N(\mathcal F_N,\|\cdot\|_N,s)$.
Again let $M=\mathcal N(\mathcal F_N,\|\cdot\|_N,s)$. Since
$\mathcal F_N$ is nonempty, $M\geq1$ and
$\log M\geq0$. Applying $1+M\leq2M$ and $\sqrt{x+y}\leq\sqrt x+\sqrt y$ with
$x=\log2$ and $y=\log M$ yields
\begin{equation}\label{eq:appendix-coordinate-entropy}
\begin{aligned}
 \sqrt{\log\mathcal N(\mathcal A_{N,a},\|\cdot\|_N,s)}
 &\leq\sqrt{\log\{1+\mathcal N(\mathcal F_N,\|\cdot\|_N,s)\}}\\
 &\leq\sqrt{\log2}
       +\sqrt{\log\mathcal N(\mathcal F_N,\|\cdot\|_N,s)}.
\end{aligned}
\end{equation}

Now fix $\epsilon>0$ and $0<r\leq1$. Consider the events
$\{\widehat{\boldsymbol f}_N\in\mathcal F_N\}$ and
$\{\|\widehat{\boldsymbol f}_N-\boldsymbol f_N^\circ\|_N\leq r\}$.
The former event and the definition of $\mathcal A_{N,a}$ imply
$\widehat f_{N,a}\in\mathcal A_{N,a}$. The latter, together
with the fact that projecting onto coordinate $a$ cannot increase the
norm, implies that $\|\widehat f_{N,a}-f_{N,a}^\circ\|_N
 \leq\|\widehat{\boldsymbol f}_N-\boldsymbol f_N^\circ\|_N
 \leq r$.
Next, define the local supremum $Z_{N,a}(r)=
 \sup_{\substack{f\in\mathcal A_{N,a}\\
                 \|f-f_{N,a}^\circ\|_N\leq r}}
 |\mathbb G_{d,N}(f-f_{N,a}^\circ)|$. When both events above hold, the process at
$\widehat f_{N,a}-f_{N,a}^\circ$ is bounded (in absolute value) by $Z_{N,a}(r)$.
Therefore,
\[ 
\begin{split}
 &\{ |\mathbb G_{d,N}(\widehat f_{N,a}-f_{N,a}^\circ)|>\epsilon\}\subseteq
 \{\widehat{\boldsymbol f}_N\notin\mathcal F_N\}
 \cup\{\|\widehat{\boldsymbol f}_N-\boldsymbol f_N^\circ\|_N>r\}
 \cup\{Z_{N,a}(r)>\epsilon\}.
\end{split}
\]
Using the above inclusion and applying the union bound followed by Markov's inequality yields
\[
\begin{aligned}
 &P_d\{|\mathbb G_{d,N}(\widehat f_{N,a}-f_{N,a}^\circ)|>\epsilon\}\\
 &\leq P_d(\widehat{\boldsymbol f}_N\notin\mathcal F_N)
       +P_d(\|\widehat{\boldsymbol f}_N-\boldsymbol f_N^\circ\|_N>r)
       +P_d\{Z_{N,a}(r)>\epsilon\}\\
 &\leq P_d(\widehat{\boldsymbol f}_N\notin\mathcal F_N)
       +P_d(\|\widehat{\boldsymbol f}_N-\boldsymbol f_N^\circ\|_N>r)
       +\frac1\epsilon E_d[Z_{N,a}(r)].
\end{aligned}
\]
Applying Lemma~\ref{lem:appendix-maximal} to the last summand above and using
\eqref{eq:appendix-coordinate-entropy}, we then obtain

\begin{equation}\label{eq:appendix-vep-localization}
\begin{aligned}
 &P_d\{|\mathbb G_{d,N}(\widehat f_{N,a}-f_{N,a}^\circ)|>\epsilon\}\\
 &\leq P_d(\widehat{\boldsymbol f}_N\notin\mathcal F_N)
       +P_d(\|\widehat{\boldsymbol f}_N-\boldsymbol f_N^\circ\|_N>r)+\frac{K}{c\epsilon}\left[
       r\sqrt{\log2}
       +\int_0^r\sup_T
         \sqrt{\log\mathcal N(\mathcal F_T,\|\cdot\|_T,s)}\,ds
                              \right].
\end{aligned}
\end{equation}
For each fixed $r>0$, the first probability on the right tends to
zero by \assumptionref{F1}, and the second tends to zero by \assumptionref{S}. The expression
in square brackets is independent of $N$, and tends to zero as
$r\downarrow0$ by absolute continuity of the integral, since \assumptionref{F1} gives integrability on $(0,1)$. Thus, taking first the limsup as $N\to\infty$ in
\eqref{eq:appendix-vep-localization} and then letting $r\downarrow0$, we obtain $\mathbb G_{d,N}(\widehat f_{N,a}-f_{N,a}^\circ)=o_{P_d}(1)$. Finally, this conclusion holds for each $a\in\{1,\ldots,q\}$.
Since a vector with Euclidean norm greater than $\epsilon$ has at
least one coordinate with absolute value greater than
$\epsilon/\sqrt q$, another union bound yields
\[
\begin{aligned}
 &P_d\!\left\{
 \|\mathbb G_{d,N}(\widehat{\boldsymbol f}_N-\boldsymbol f_N^\circ)\|
 >\epsilon\right\}\leq\sum_{a=1}^q
 P_d\!\left\{
 \left|\left[\mathbb G_{d,N}
       (\widehat{\boldsymbol f}_N-\boldsymbol f_N^\circ)\right]_a\right|
 >\frac{\epsilon}{\sqrt q}\right\}
 \longrightarrow0,
\end{aligned}
\]
which proves the desired result.
\end{proof}

\subsubsection{Auxiliary bounds}
In this part, we prove a few auxiliary bounds that are then used throughout the rest of the appendix.

\begin{lemma}
\label{lem:appendix-inclusion-covariance-bound}
Under \assumptionref{D3}, for every $i\in U$,
\[
 0\leq\sum_{\substack{j\in U\\j\ne i}}(-\Delta_{ij})
 \leq\pi_i(1-\pi_i)\leq\frac14.
\]
\end{lemma}

\begin{proof}
Let $S$ have the
sampling design under consideration, and, conditionally on
$S=s$, choose an auxiliary subset $T$ uniformly among the
subsets of a second copy of the finite population $U$ having size $N-|s|$. Let
$\tau_j=\mathbf1\{j\in T\}$ be the sampling indicators in this second
copy. Denote this extended design by $d^+$, characterized by the joint law
\[
P_{d^+}(S=s,T=t)=
\begin{cases}
\displaystyle p(s)\binom{N}{N-|s|}^{-1},
& |t|=N-|s|,\\[4pt]
0, & \text{otherwise}.
\end{cases}
\]
Note that this extension satisfies $\sum_{j\in U}\delta_j+\sum_{j\in U}\tau_j=N$ with probability $1$.
This construction is equivalent to the symmetric homogenization construction defined in
\citet[Definition~2.12]{borcea2009negative} after specializing to our sampling notation. By their Theorem~4.2, we have that
the joint law of $(\boldsymbol\delta,\boldsymbol\tau)$ is
strongly Rayleigh, since by \assumptionref{D3} the law of $\boldsymbol \delta$ is strongly Rayleigh. Further, since by their Theorem~4.9 strongly Rayleigh implies negative association, the extended vector $(\boldsymbol\delta,\boldsymbol\tau)$
is also negatively associated. In particular, this means that
$\operatorname{Cov}_{d^+}(\delta_i,\tau_j)\leq0$ for all $i,j$. Further, the marginal law of $\boldsymbol\delta$ is unchanged (since summing over all possible values of $T$ we just get our initial distribution), so
$\operatorname{Cov}_{d^+}(\delta_i,\delta_j)=\Delta_{ij}$.
Starting from $\sum_{j\in U}\delta_j+\sum_{j\in U}\tau_j=N$ w.p.\ $1$, and taking
covariances with $\delta_i$ we then get:
\[
\begin{aligned}
 &\operatorname{Cov}_{d^+}\!\left(\sum_{j\in U}\delta_j,\delta_i\right)
 +\operatorname{Cov}_{d^+}\!\left(\sum_{j\in U}\tau_j,\delta_i\right)=0\\
 \Longleftrightarrow\quad
 &\sum_{j\in U}\Delta_{ij}
 +\sum_{j\in U}\operatorname{Cov}_{d^+}(\tau_j,\delta_i)=0\\
 \Longleftrightarrow\quad
 &\sum_{j\in U}\Delta_{ij}
 =\sum_{j\in U}\bigl[-\operatorname{Cov}_{d^+}(\tau_j,\delta_i)\bigr].
\end{aligned}
\]
Hence, $\sum_{j\in U}\Delta_{ij}\geq0$. Combining this result with the fact that
$\Delta_{ij}\leq0$ for $j\neq i$ by \assumptionref{D4*}, which follows from \assumptionref{D3}, and the fact that $\Delta_{ii}=\pi_i(1-\pi_i)$
we obtain
\begin{equation}\label{eq:appendix-sr-covariance-row-bound}
 0\leq\sum_{\substack{j\in U\\j\ne i}}-\Delta_{ij}
 =\Delta_{ii}-\sum_{j\in U}\Delta_{ij}
 \leq\Delta_{ii}
 =\pi_i(1-\pi_i)
 \leq\frac14.
\end{equation}
\end{proof}

\begin{lemma}
\label{lem:appendix-quadratic-variance-bound}
Under \assumptionref{D4*}, let $b_{ij}$, $i,j\in U$, be deterministic
real coefficients satisfying $b_{ij}=b_{ji}$. Then
\[
 V_d(\sum_{i,j\in U}b_{ij}\delta_i\delta_j)\leq8\sum_{i\in U}
                   \left(\sum_{j\in U}|b_{ij}|\right)^2.
\]
\end{lemma}

\begin{proof}
We start by considering nonnegative coefficients, meaning that $b_{ij} \geq 0$ for  $i,j \in U$. Expanding the
variance yields $V_d(\sum_{i,j\in U}b_{ij}\delta_i\delta_j)
 =\sum_{i,j\in U}\sum_{k,l\in U}b_{ij}b_{kl}
          \operatorname{Cov}_d(\delta_i\delta_j,
                               \delta_k\delta_l)$.
If $\{i,j\}\cap\{k,l\}=\varnothing$, we can apply \assumptionref{D4*} to the products of indicators (which are nondecreasing) to get that the covariances inside the sums are nonpositive.
This applies also when one or both products are diagonal
terms. For arbitrary indices instead, the two products take values
in $\{0,1\}$, and hence $\operatorname{Cov}_d(\delta_i\delta_j,\delta_k\delta_l)
 \leq E_d(\delta_i\delta_j\delta_k\delta_l)\leq1$.
Combining these two facts yields $V_d(\sum_{i,j\in U}b_{ij}\delta_i\delta_j)
 \leq\sum_{i,j,k,l\in U}b_{ij}b_{kl}
       \mathbf1\{\{i,j\}\cap\{k,l\}\ne\varnothing\}$.
To bound the expression on the right-hand side, note that whenever the intersection between the two groups is nonempty, at least one of $i=k$,
$i=l$, $j=k$, or $j=l$ holds. Thus, $\mathbf1\{\{i,j\}\cap\{k,l\}\ne\varnothing\}
 \leq\mathbf1\{i=k\}+\mathbf1\{i=l\}
            +\mathbf1\{j=k\}+\mathbf1\{j=l\}$.
We can then write
\[
\begin{aligned}
 \sum_{i,j,k,l\in U}b_{ij}b_{kl}\mathbf1\{i=k\}
 &=\sum_{i\in U}\left(\sum_{j\in U} b_{ij}\right)
                 \left(\sum_{l\in U} b_{il}\right)
 =\sum_{i\in U}\left(\sum_{j\in U} b_{ij}\right)^2,\\
 \sum_{i,j,k,l\in U}b_{ij}b_{kl}\mathbf1\{i=l\}
 &=\sum_{i\in U}\left(\sum_{j\in U} b_{ij}\right)
                 \left(\sum_{k\in U} b_{ki}\right)
 =\sum_{i\in U}\left(\sum_{j\in U} b_{ij}\right)^2.
\end{aligned}
\]
The terms with $j=k$ and $j=l$ yield the same result by
interchanging the names of the indices. Consequently,
for nonnegative symmetric coefficients we have
\begin{equation}\label{eq:appendix-nonnegative-quadratic-variance}
 V_d(\sum_{i,j\in U}b_{ij}\delta_i\delta_j)
 \leq4\sum_{i\in U}\left(\sum_{j\in U} b_{ij}\right)^2.
\end{equation}
Now let us move to general (possibly negative) symmetric coefficients. For that purpose, let
$b_{ij}^{+}=\max\{b_{ij},0\}$ and
$b_{ij}^{-}=\max\{-b_{ij},0\}$.
Both coefficient arrays are nonnegative and symmetric,
and $\sum_{i,j\in U}b_{ij}\delta_i\delta_j=\sum_{i,j\in U}b_{ij}^{+}\delta_i\delta_j - \sum_{i,j\in U}b_{ij}^{-}\delta_i\delta_j$. We then have
\begin{equation}\label{eq:appendix-signed-quadratic-variance}
\begin{aligned}
 V_d\!\left(\sum_{i,j\in U}b_{ij}\delta_i\delta_j\right)
 &=E_d\!\Bigg[
   \Bigg\{
    \sum_{i,j\in U}b_{ij}^{+}\delta_i\delta_j
      -E_d\!\left[\sum_{i,j\in U}b_{ij}^{+}\delta_i\delta_j\right]\\
 &\qquad-\left(
      \sum_{i,j\in U}b_{ij}^{-}\delta_i\delta_j
      -E_d\!\left[\sum_{i,j\in U}b_{ij}^{-}\delta_i\delta_j\right]
      \right)
   \Bigg\}^{2}
   \Bigg]\\
 &\leq2E_d\!\left[
   \left\{
    \sum_{i,j\in U}b_{ij}^{+}\delta_i\delta_j
    -E_d\!\left[\sum_{i,j\in U}b_{ij}^{+}\delta_i\delta_j\right]
   \right\}^{2}
   \right]\\
 &\quad+2E_d\!\left[
   \left\{
    \sum_{i,j\in U}b_{ij}^{-}\delta_i\delta_j
    -E_d\!\left[\sum_{i,j\in U}b_{ij}^{-}\delta_i\delta_j\right]
   \right\}^{2}
   \right]\\
 &=2V_d\!\left(\sum_{i,j\in U}b_{ij}^{+}\delta_i\delta_j\right)
   +2V_d\!\left(\sum_{i,j\in U}b_{ij}^{-}\delta_i\delta_j\right)\\
 &\leq8\sum_{i\in U}\left\{
          \left(\sum_{j\in U} b_{ij}^{+}\right)^2
          +\left(\sum_{j\in U} b_{ij}^{-}\right)^2
          \right\}\\
 &\leq8\sum_{i\in U}\left(\sum_{j\in U}|b_{ij}|\right)^2,
\end{aligned}
\end{equation}
where the first inequality uses $(a-b)^2 \leq 2a^2+2b^2$, the second uses \eqref{eq:appendix-nonnegative-quadratic-variance} (which can be applied since both positive and negative parts of the coefficients are nonnegative), and the last  uses nonnegativity of both row sums
and $b_{ij}^{+}+b_{ij}^{-}=|b_{ij}|$. This concludes the proof.
\end{proof}

We now establish a few useful bounds on the quantities defined in
\eqref{eq:scaled-ht-mean-covariance},
\eqref{eq:ht-covariance-estimator}, and
\eqref{eq:syg-covariance-estimator}. We note that for a deterministic collection
$\boldsymbol r$, $\widehat{\boldsymbol\Sigma}_{N,\mathrm{HT}}(\boldsymbol r)$ is design unbiased for
$\boldsymbol\Sigma_N(\boldsymbol r)$; for fixed-size designs,
the same is true of $\widehat{\boldsymbol\Sigma}_{N,\mathrm{SYG}}(\boldsymbol r)$ by
\eqref{eq:syg-covariance}. We use
$\widehat{\boldsymbol\Sigma}_N$ whenever a statement applies to
either estimator. 

\begin{lemma}
\label{lem:appendix-loss-quadratic-continuity}
Suppose \assumptionref{D1}--\assumptionref{D3} hold.
For every realized sample and any two collections of vectors
$\boldsymbol r=(\boldsymbol r_i)_{i\in U}$ and
$\boldsymbol s=(\boldsymbol s_i)_{i\in U}$, both covariance estimators satisfy
\begin{equation}\label{eq:appendix-covariance-estimator-continuity}
 \left\|\widehat{\boldsymbol\Sigma}_N(\boldsymbol r)
       -\widehat{\boldsymbol\Sigma}_N(\boldsymbol s)\right\|_F
 \leq\frac{n(1+c_2)}{Nc^2c_2}\|\boldsymbol r-\boldsymbol s\|_N
                    (\|\boldsymbol r\|_N+\|\boldsymbol s\|_N).
\end{equation}
For $\widehat{\boldsymbol\Sigma}_{N,\mathrm{SYG}}$, we also have the sharper bound
\begin{equation}\label{eq:appendix-syg-trace-bound}
\begin{aligned}
 &\left\|\widehat{\boldsymbol\Sigma}_{N,\mathrm{SYG}}(\boldsymbol r)
       -\widehat{\boldsymbol\Sigma}_{N,\mathrm{SYG}}(\boldsymbol s)\right\|_F\\
 &\leq
 \left[\operatorname{tr}\{\widehat{\boldsymbol\Sigma}_{N,\mathrm{SYG}}
                   (\boldsymbol r-\boldsymbol s)\}\right]^{1/2}
 \left(
 \left[\operatorname{tr}\{\widehat{\boldsymbol\Sigma}_{N,\mathrm{SYG}}
                   (\boldsymbol r)\}\right]^{1/2}
 +\left[\operatorname{tr}\{\widehat{\boldsymbol\Sigma}_{N,\mathrm{SYG}}
                   (\boldsymbol s)\}\right]^{1/2}
 \right).
\end{aligned}
\end{equation}
\end{lemma}

\begin{proof}
\textit{Bound for $\widehat{\boldsymbol\Sigma}_{N,\mathrm{HT}}$.} First, we bound the row sums of the absolute values of the coefficients of $\widehat{\boldsymbol\Sigma}_{N,\mathrm{HT}}(\boldsymbol r)$,
\begin{equation}\label{eq:appendix-ht-design-coefficient-row}
\begin{aligned}
 \sum_{j\in U}\frac{|\Delta_{ij}|}{\pi_{ij}\pi_i\pi_j}
 &=\frac{1-\pi_i}{\pi_i^2}
       +\sum_{\substack{j\in U\\j\ne i}}\frac{-\Delta_{ij}}
                              {\pi_{ij}\pi_i\pi_j}
 \qquad\text{\scriptsize (since $\Delta_{ij}\leq0$ for $i\ne j$ under \assumptionref{D4*})}\\
 &\leq\frac1{c^2}
       +\frac1{c_2c^2}\sum_{\substack{j\in U\\j\ne i}}(-\Delta_{ij}) \qquad\text{\scriptsize (by \assumptionref{D1} and \assumptionref{D2})}\\
&\leq\frac1{c^2}\left(1+\frac1{4c_2}\right) \qquad\text{\scriptsize (by Lemma~\ref{lem:appendix-inclusion-covariance-bound})} \\
 &\leq\frac{1+c_2}{c^2c_2}.
\end{aligned}
\end{equation}
Using the above, for any two collections of vectors
$\boldsymbol u=(\boldsymbol u_i)_{i\in U}$ and
$\boldsymbol v=(\boldsymbol v_i)_{i\in U}$ we then have
\begin{equation}\label{eq:appendix-ht-bilinear-bound}
\begin{aligned}
 &\frac n{N^2}\sum_{i,j\in U}
       \frac{|\Delta_{ij}|}{\pi_{ij}\pi_i\pi_j}
       \|\boldsymbol u_i\|\|\boldsymbol v_j\|\\
 &\leq\frac n{N^2}
   \left\{\sum_{i\in U}\|\boldsymbol u_i\|^2
       \sum_{j\in U}\frac{|\Delta_{ij}|}{\pi_{ij}\pi_i\pi_j}\right\}^{1/2}
   \left\{\sum_{j\in U}\|\boldsymbol v_j\|^2
       \sum_{i\in U}\frac{|\Delta_{ij}|}{\pi_{ij}\pi_i\pi_j}\right\}^{1/2}
 \qquad\text{\scriptsize (by Cauchy--Schwarz)}\\
 &\leq\frac{n(1+c_2)}{Nc^2c_2}\|\boldsymbol u\|_N\|\boldsymbol v\|_N.
 \qquad\text{\scriptsize (by \eqref{eq:appendix-ht-design-coefficient-row} and symmetry of $\frac{|\Delta_{ij}|}{\pi_{ij}\pi_i\pi_j}$)}
\end{aligned}
\end{equation}
We are now ready to bound the norm of the difference of the estimators evaluated at the collections of vectors 
$\boldsymbol r=(\boldsymbol r_i)_{i\in U}$ and
$\boldsymbol s=(\boldsymbol s_i)_{i\in U}$
\[
\begin{aligned}
 &\left\|\widehat{\boldsymbol\Sigma}_{N,\mathrm{HT}}(\boldsymbol r)
       -\widehat{\boldsymbol\Sigma}_{N,\mathrm{HT}}(\boldsymbol s)\right\|_F\\
 &=\left\|\frac n{N^2}\sum_{i,j\in U}\delta_i\delta_j
       \frac{\Delta_{ij}}{\pi_{ij}\pi_i\pi_j}
       \{(\boldsymbol r_i-\boldsymbol s_i)\boldsymbol r_j^{\mathsf T}
          +\boldsymbol s_i(\boldsymbol r_j-\boldsymbol s_j)^{\mathsf T}\}
       \right\|_F\\
 &\leq\frac n{N^2}\sum_{i,j\in U}
       \frac{|\Delta_{ij}|}{\pi_{ij}\pi_i\pi_j}
       \{\|\boldsymbol r_i-\boldsymbol s_i\|\|\boldsymbol r_j\|
          +\|\boldsymbol s_i\|\|\boldsymbol r_j-\boldsymbol s_j\|\} \qquad\text{\scriptsize (by the triangle inequality, $\|\boldsymbol a\boldsymbol b^{\mathsf T}\|_F
=\|\boldsymbol a\|\|\boldsymbol b\|$, and $\delta_i\delta_j\leq1$)} \\
 &\leq\frac{n(1+c_2)}{Nc^2c_2}\|\boldsymbol r-\boldsymbol s\|_N
       (\|\boldsymbol r\|_N+\|\boldsymbol s\|_N).
 \qquad\text{\scriptsize (by \eqref{eq:appendix-ht-bilinear-bound} applied twice)}
\end{aligned}
\]
\textit{Bound for $\widehat{\boldsymbol\Sigma}_{N,\mathrm{SYG}}$.}
For any collection $\boldsymbol u$, we have
\begin{equation}\label{eq:appendix-syg-quadratic-bound}
\begin{aligned}
 &\operatorname{tr}\{\widehat{\boldsymbol\Sigma}_{N,\mathrm{SYG}}(\boldsymbol u)\} \\
 &{=}\frac n{2N^2}\sum_{\substack{i,j\in U\\i\ne j}}\delta_i\delta_j
       \frac{-\Delta_{ij}}{\pi_{ij}}
       \left\|\frac{\boldsymbol u_i}{\pi_i}
                    -\frac{\boldsymbol u_j}{\pi_j}\right\|^2\qquad\text{\scriptsize (by taking the trace of
\eqref{eq:syg-covariance-estimator} and using
$\operatorname{tr}(\boldsymbol a\boldsymbol a^{\mathsf T})=\|\boldsymbol a\|^2$)}\\
 &\leq\frac n{N^2c^2c_2}\sum_{\substack{i,j\in U\\i\ne j}}(-\Delta_{ij})
               (\|\boldsymbol u_i\|^2+\|\boldsymbol u_j\|^2)
 \qquad\text{\scriptsize (by \assumptionref{D1}, \assumptionref{D2} and $\|\boldsymbol a-\boldsymbol b\|^2
 \leq2\|\boldsymbol a\|^2+2\|\boldsymbol b\|^2$)}\\
 &=\frac{2n}{N^2c^2c_2}\sum_{i\in U}\|\boldsymbol u_i\|^2
                         \sum_{\substack{j\in U\\j\ne i}}(-\Delta_{ij})
 \qquad\text{\scriptsize (by symmetry of $\Delta_{ij}$)}\\
 &\leq\frac n{2Nc^2c_2}\|\boldsymbol u\|_N^2
 \qquad\text{\scriptsize (by Lemma~\ref{lem:appendix-inclusion-covariance-bound})}\\
 &\leq\frac{n(1+c_2)}{Nc^2c_2}\|\boldsymbol u\|_N^2.
\end{aligned}
\end{equation}
We can now obtain the desired bound
\[
\begin{aligned}
 &\left\|\widehat{\boldsymbol\Sigma}_{N,\mathrm{SYG}}(\boldsymbol r)
       -\widehat{\boldsymbol\Sigma}_{N,\mathrm{SYG}}(\boldsymbol s)\right\|_F\\
 &=\left\|\frac n{2N^2}\sum_{\substack{i,j\in U\\i\ne j}}
       \delta_i\delta_j\frac{-\Delta_{ij}}{\pi_{ij}}
       \left\{
       \left(\frac{\boldsymbol r_i}{\pi_i}
                    -\frac{\boldsymbol r_j}{\pi_j}\right)
       \left(\frac{\boldsymbol r_i}{\pi_i}
                    -\frac{\boldsymbol r_j}{\pi_j}\right)^{\mathsf T}
       -\left(\frac{\boldsymbol s_i}{\pi_i}
                    -\frac{\boldsymbol s_j}{\pi_j}\right)
       \left(\frac{\boldsymbol s_i}{\pi_i}
                    -\frac{\boldsymbol s_j}{\pi_j}\right)^{\mathsf T}
       \right\}\right\|_F\\
 &\leq\frac n{2N^2}\sum_{\substack{i,j\in U\\i\ne j}}
       \delta_i\delta_j\frac{-\Delta_{ij}}{\pi_{ij}}
       \left\|
       \left(\frac{\boldsymbol r_i}{\pi_i}
                    -\frac{\boldsymbol r_j}{\pi_j}\right)
       \left(\frac{\boldsymbol r_i}{\pi_i}
                    -\frac{\boldsymbol r_j}{\pi_j}\right)^{\mathsf T}
       -\left(\frac{\boldsymbol s_i}{\pi_i}
                    -\frac{\boldsymbol s_j}{\pi_j}\right)
       \left(\frac{\boldsymbol s_i}{\pi_i}
                    -\frac{\boldsymbol s_j}{\pi_j}\right)^{\mathsf T}
       \right\|_F\\
 &\leq\frac n{2N^2}\sum_{\substack{i,j\in U\\i\ne j}}
       \delta_i\delta_j\frac{-\Delta_{ij}}{\pi_{ij}}
       \left\|\frac{\boldsymbol r_i-\boldsymbol s_i}{\pi_i}
                    -\frac{\boldsymbol r_j-\boldsymbol s_j}{\pi_j}\right\|
       \left(\left\|\frac{\boldsymbol r_i}{\pi_i}
                    -\frac{\boldsymbol r_j}{\pi_j}\right\|
             +\left\|\frac{\boldsymbol s_i}{\pi_i}
                    -\frac{\boldsymbol s_j}{\pi_j}\right\|\right)\\
 &\leq\left\{
       \frac n{2N^2}\sum_{\substack{i,j\in U\\i\ne j}}
       \delta_i\delta_j\frac{-\Delta_{ij}}{\pi_{ij}}
       \left\|\frac{\boldsymbol r_i-\boldsymbol s_i}{\pi_i}
                    -\frac{\boldsymbol r_j-\boldsymbol s_j}{\pi_j}\right\|^2
       \right\}^{1/2}\\
 &\quad\times
       \left(
       \left\{\frac n{2N^2}\sum_{\substack{i,j\in U\\i\ne j}}
       \delta_i\delta_j\frac{-\Delta_{ij}}{\pi_{ij}}
       \left\|\frac{\boldsymbol r_i}{\pi_i}
                    -\frac{\boldsymbol r_j}{\pi_j}\right\|^2\right\}^{1/2}
       +
       \left\{\frac n{2N^2}\sum_{\substack{i,j\in U\\i\ne j}}
       \delta_i\delta_j\frac{-\Delta_{ij}}{\pi_{ij}}
       \left\|\frac{\boldsymbol s_i}{\pi_i}
                    -\frac{\boldsymbol s_j}{\pi_j}\right\|^2\right\}^{1/2}
       \right)\\
 &=
 \left[\operatorname{tr}\{\widehat{\boldsymbol\Sigma}_{N,\mathrm{SYG}}
                    (\boldsymbol r-\boldsymbol s)\}\right]^{1/2}
 \left(
 \left[\operatorname{tr}\{\widehat{\boldsymbol\Sigma}_{N,\mathrm{SYG}}
                    (\boldsymbol r)\}\right]^{1/2}
 +\left[\operatorname{tr}\{\widehat{\boldsymbol\Sigma}_{N,\mathrm{SYG}}
                    (\boldsymbol s)\}\right]^{1/2}
 \right).
\end{aligned}
\]

In the above, the first inequality uses the triangle inequality and the nonnegativity
of $-\Delta_{ij}$; the second uses
$\|\boldsymbol a\boldsymbol a^{\mathsf T}-\boldsymbol b\boldsymbol b^{\mathsf T}\|_F
 \leq\|\boldsymbol a-\boldsymbol b\|(\|\boldsymbol a\|+\|\boldsymbol b\|)$,
which follows by writing the difference in the Frobenius norm as
$(\boldsymbol a-\boldsymbol b)\boldsymbol a^{\mathsf T}
 +\boldsymbol b(\boldsymbol a-\boldsymbol b)^{\mathsf T}$; the third
inequality follows by weighted Cauchy--Schwarz. Thus, we have proved \eqref{eq:appendix-syg-trace-bound}. Further, applying the upper
bound in \eqref{eq:appendix-syg-quadratic-bound} to each of the
three traces in the last step yields \eqref{eq:appendix-covariance-estimator-continuity}
for $\widehat{\boldsymbol\Sigma}_{N,\mathrm{SYG}}$ as well.
\end{proof}

Next, we bound the mean squared error of $\widehat{\boldsymbol\Sigma}_{N,\mathrm{HT}}(\boldsymbol r)$ and $\widehat{\boldsymbol\Sigma}_{N,\mathrm{SYG}}(\boldsymbol r)$ for a
deterministic collection $\boldsymbol r$.

\begin{lemma}
\label{lem:appendix-covariance-variance}
Suppose \assumptionref{D1}--\assumptionref{D3} hold, and let
$\boldsymbol r=(\boldsymbol r_i)_{i\in U}$ be a deterministic
collection of vectors having the same dimension. We then have
\begin{equation}\label{eq:appendix-ht-covariance-mse-bound}
 E_d\left\|\widehat{\boldsymbol\Sigma}_{N,\mathrm{HT}}(\boldsymbol r)
                  -\boldsymbol\Sigma_N(\boldsymbol r)\right\|_F^2
 \leq\frac{8(1+c_2)^2}{c^4c_2^2}\left(\frac nN\right)^2
       \frac{\max_i\|\boldsymbol r_i\|^2}{N}
       P_N\|\boldsymbol r\|^2.
\end{equation}
For a fixed-size design, we also have
\begin{equation}\label{eq:appendix-syg-covariance-mse-bound}
 E_d\left\|\widehat{\boldsymbol\Sigma}_{N,\mathrm{SYG}}(\boldsymbol r)
                  -\boldsymbol\Sigma_N(\boldsymbol r)\right\|_F^2
 \leq\frac4{c^2c_2^2}\frac nN
       \frac{\max_i\|\boldsymbol r_i\|^2}{N}
       {\operatorname{tr}\{\boldsymbol\Sigma_N(\boldsymbol r)\}}.
\end{equation}
\end{lemma}

\begin{proof}
We first extend Lemma~\ref{lem:appendix-quadratic-variance-bound}
to matrix coefficients. Let $(\boldsymbol B_{ij})_{i,j\in U}$ be a collection of deterministic matrices such that $\boldsymbol B_{ij}=\boldsymbol B_{ji}$. We can write
\begin{equation}\label{eq:appendix-matrix-quadratic-variance}
\begin{aligned}
 E_d\left\|\sum_{i,j\in U}\boldsymbol B_{ij}
                   (\delta_i\delta_j-\pi_{ij})\right\|_F^2
 &=\sum_{a,b=1}^qV_d\!\left\{\sum_{i,j\in U}
                  [\boldsymbol B_{ij}]_{ab}\delta_i\delta_j\right\}\\
 &\leq8\sum_{i\in U}\sum_{a,b=1}^q
             \left(\sum_{j\in U}|[\boldsymbol B_{ij}]_{ab}|\right)^2
 \qquad\text{\scriptsize (by Lemma~\ref{lem:appendix-quadratic-variance-bound})}\\
 &\leq8\sum_{i\in U}\left\{\sum_{j\in U}
           \left(\sum_{a,b=1}^q|[\boldsymbol B_{ij}]_{ab}|^2\right)^{1/2}
                   \right\}^2
 \qquad\text{\scriptsize (by the triangle inequality)}\\
 &=8\sum_{i\in U}\left(\sum_{j\in U}\|\boldsymbol B_{ij}\|_F\right)^2.
\end{aligned}
\end{equation}

We use this bound for both $\widehat{\boldsymbol\Sigma}_{N,\mathrm{HT}}$ and $\widehat{\boldsymbol\Sigma}_{N,\mathrm{SYG}}$ below.

\textit{Bound for $\widehat{\boldsymbol\Sigma}_{N,\mathrm{HT}}$.} First, we note that we can equivalently write
$\widehat{\boldsymbol\Sigma}_{N,\mathrm{HT}}(\boldsymbol r)
=\sum_{i,j\in U}\boldsymbol B_{ij}\delta_i\delta_j$, with coefficients
$\boldsymbol B_{ij}
 =\frac n{N^2}\frac{\Delta_{ij}}{\pi_{ij}\pi_i\pi_j}
       \frac{\boldsymbol r_i\boldsymbol r_j^{\mathsf T}
                   +\boldsymbol r_j\boldsymbol r_i^{\mathsf T}}2$, which satisfy
$\boldsymbol B_{ij}=\boldsymbol B_{ji}$. Next, note that
\begin{equation}\label{eq:appendix-ht-matrix-row-bound}
\begin{aligned}
 \sum_{j\in U}\|\boldsymbol B_{ij}\|_F
 &\leq\frac n{N^2}\sum_{j\in U}
       \frac{|\Delta_{ij}|}{\pi_{ij}\pi_i\pi_j}
       \|\boldsymbol r_i\|\|\boldsymbol r_j\|
 \qquad\text{\scriptsize (by the triangle inequality)}\\
 &\leq\frac n{N^2}\|\boldsymbol r_i\|
       (\max_j\|\boldsymbol r_j\|)
       \sum_{j\in U}\frac{|\Delta_{ij}|}{\pi_{ij}\pi_i\pi_j}\\
 &\leq\frac{n(1+c_2)}{N^2c^2c_2}\|\boldsymbol r_i\|
                         \max_j\|\boldsymbol r_j\|
 \qquad\text{\scriptsize (by \eqref{eq:appendix-ht-design-coefficient-row})}.
\end{aligned}
\end{equation}
Using this result, we obtain
\[
\begin{aligned}
 E_d\left\|\widehat{\boldsymbol\Sigma}_{N,\mathrm{HT}}(\boldsymbol r)
                  -\boldsymbol\Sigma_N(\boldsymbol r)\right\|_F^2
 &\leq8\sum_{i\in U}\left(\sum_{j\in U}\|\boldsymbol B_{ij}\|_F\right)^2\qquad\text{\scriptsize (by \eqref{eq:appendix-matrix-quadratic-variance})}\\
 &\leq\frac{8n^2(1+c_2)^2}{N^4c^4c_2^2}
       (\max_i\|\boldsymbol r_i\|^2)
       \sum_{i\in U}\|\boldsymbol r_i\|^2
 \qquad\text{\scriptsize (by \eqref{eq:appendix-ht-matrix-row-bound})}\\
 &=\frac{8(1+c_2)^2}{c^4c_2^2}\left(\frac nN\right)^2
       \frac{\max_i\|\boldsymbol r_i\|^2}{N}
       P_N\|\boldsymbol r\|^2,
\end{aligned}
\]
which proves \eqref{eq:appendix-ht-covariance-mse-bound}.

\emph{Bound for $\widehat{\boldsymbol\Sigma}_{N,\mathrm{SYG}}$.} As before, note that we can write $\widehat{\boldsymbol\Sigma}_{N,\mathrm{SYG}}(\boldsymbol r)
=\sum_{i,j\in U}\boldsymbol T_{ij}\delta_i\delta_j$, where now
$\boldsymbol T_{ii}=\boldsymbol0$ and,
for $i\ne j$, $\boldsymbol T_{ij}
 =\frac n{2N^2}\frac{-\Delta_{ij}}{\pi_{ij}}
       \left(\frac{\boldsymbol r_i}{\pi_i}
                  -\frac{\boldsymbol r_j}{\pi_j}\right)
       \left(\frac{\boldsymbol r_i}{\pi_i}
                  -\frac{\boldsymbol r_j}{\pi_j}\right)^{\mathsf T}$, which again satisfy
$\boldsymbol T_{ij}=\boldsymbol T_{ji}$.
We can then obtain the bound
\begin{equation}\label{eq:appendix-syg-matrix-row-bound}
\begin{aligned}
 \sum_{j\in U}\|\boldsymbol T_{ij}\|_F 
 &= \sum_{\substack{j\in U\\j\ne i}} \operatorname{tr}(\boldsymbol T_{ij})  \qquad\text{\scriptsize (since $\boldsymbol T_{ij}$ are symmetric PSD due to \assumptionref{D4*} and have rank at most one)}\\
 & = \sum_{\substack{j\in U\\j\ne i}} \frac n{2N^2}\frac{-\Delta_{ij}}{\pi_{ij}}
       \left\|\frac{\boldsymbol r_i}{\pi_i}
                  -\frac{\boldsymbol r_j}{\pi_j}\right\|^2 \\
 &\leq\frac n{2N^2}\sum_{\substack{j\in U\\j\ne i}}
       \frac{-\Delta_{ij}}{\pi_{ij}}
       \left(2\frac{\|\boldsymbol r_i\|^2}{\pi_i^2}+2\frac{\|\boldsymbol r_j\|^2}{\pi_j^2}\right)
 \qquad\text{\scriptsize (by $\|\boldsymbol a-\boldsymbol b\|^2
                    \leq2\|\boldsymbol a\|^2+2\|\boldsymbol b\|^2$)}\\
 &\leq\frac{2n\max_k\|\boldsymbol r_k\|^2}{N^2c^2c_2}
                 \sum_{\substack{j\in U\\j\ne i}}(-\Delta_{ij})
 \qquad\text{\scriptsize (by \assumptionref{D1} and \assumptionref{D2})}\\
 &\leq\frac{n\max_k\|\boldsymbol r_k\|^2}{2N^2c^2c_2}
 \qquad\text{\scriptsize (by Lemma~\ref{lem:appendix-inclusion-covariance-bound})}.
\end{aligned}
\end{equation}
Additionally,
\begin{equation}\label{eq:appendix-syg-matrix-sum-bound}
\begin{aligned}
 \sum_{i,j\in U}\|\boldsymbol T_{ij}\|_F
 &=\sum_{\substack{i,j\in U\\i\ne j}}\operatorname{tr}(\boldsymbol T_{ij})\\
 &\leq\frac1{c_2}\sum_{\substack{i,j\in U\\i\ne j}}
                    \pi_{ij}\operatorname{tr}(\boldsymbol T_{ij})
 \qquad\text{\scriptsize (by \assumptionref{D2})}\\
 &=\frac n{2N^2c_2}\sum_{\substack{i,j\in U\\i\ne j}}(-\Delta_{ij})
       \left\|\frac{\boldsymbol r_i}{\pi_i}
                    -\frac{\boldsymbol r_j}{\pi_j}\right\|^2
 \qquad\text{\scriptsize (by the definition of $\boldsymbol T_{ij}$
 and $\operatorname{tr}(\boldsymbol a\boldsymbol a^{\mathsf T})
 =\|\boldsymbol a\|^2$)}\\
 &=\frac n{N^2c_2}\sum_{i,j\in U}
       \frac{\Delta_{ij}}{\pi_i\pi_j}
       \boldsymbol r_i^{\mathsf T}\boldsymbol r_j
 \qquad\text{\scriptsize (by \eqref{eq:syg-matrix-identity})}\\
 &=\frac1{c_2}\operatorname{tr}\{
                     \boldsymbol\Sigma_N(\boldsymbol r)\}.
\end{aligned}
\end{equation}
Applying \eqref{eq:appendix-matrix-quadratic-variance} once more, and using the two bounds obtained above,
we have
\[
\begin{aligned}
 E_d\left\|\widehat{\boldsymbol\Sigma}_{N,\mathrm{SYG}}(\boldsymbol r)
                  -\boldsymbol\Sigma_N(\boldsymbol r)\right\|_F^2
 &\leq8\sum_{i\in U}\left(\sum_{j\in U}\|\boldsymbol T_{ij}\|_F\right)^2\qquad\text{\scriptsize (by \eqref{eq:appendix-matrix-quadratic-variance})}\\
 &\leq8\left(\max_i\sum_{j\in U}\|\boldsymbol T_{ij}\|_F\right)
                \sum_{i,j\in U}\|\boldsymbol T_{ij}\|_F\\
 &\leq\frac4{c^2c_2^2}\frac nN
       \frac{\max_i\|\boldsymbol r_i\|^2}{N}
       \operatorname{tr}\{\boldsymbol\Sigma_N(\boldsymbol r)\}
 \qquad\text{\scriptsize (by \eqref{eq:appendix-syg-matrix-row-bound} and
                           \eqref{eq:appendix-syg-matrix-sum-bound})},
\end{aligned}
\]
which proves \eqref{eq:appendix-syg-covariance-mse-bound}.
\end{proof}

\subsubsection{Local Hessian convergence}
In this part, we show that the inverse-probability-weighted estimate
$P_N^\pi\nabla^2\ell_{\boldsymbol\theta}$ converges in design probability
to $\boldsymbol H$, uniformly over shrinking neighborhoods of
$\boldsymbol\theta_N$. We use this result when establishing asymptotic
linearity of the generalized difference estimator and in the covariance consistency proof.
\begin{lemma}
\label{lem:appendix-hessian-convergence}
Under \assumptionref{D1}, \assumptionref{D4*}, and \assumptionref{M1}--\assumptionref{M4}, for every deterministic
positive sequence $r_N\to0$,
\begin{equation}\label{eq:appendix-hessian-shrinking}
 \sup_{\substack{\boldsymbol\theta\in\Theta\\
       \|\boldsymbol\theta-\boldsymbol\theta_N\|\leq r_N}}
 \bigl\|P_N^\pi\nabla^2\ell_{\boldsymbol\theta}
                      -\boldsymbol H\bigr\|_F
 =o_{P_d}(1).
\end{equation}
\end{lemma}

\begin{proof}
\emph{Step 1: convergence of $P_N^\pi\nabla^2\ell_{\boldsymbol\theta}$ evaluated at $\boldsymbol\theta_N$.}
First, note that for any deterministic $h\in\mathbb R^N$, the random variable
$\mathbb G_{d,N}h$ has mean zero. Consequently, using the moment generating
function bound in \eqref{eq:appendix-ht-empirical-process-mgf} and the
variance bound for sub-Gaussian random variables of Exercise~2.5(b) in
\citet{wainwright2019high}, we obtain
\begin{equation}\label{eq:appendix-ht-mean-variance-bound}
 E_d\!\left[\{(P_N^\pi-P_N)h\}^2\right]
 =\frac1n V_d(\mathbb G_{d,N}h)
 \leq\frac1{2Nc^2}\|h\|_N^2.
\end{equation}

We can now apply this bound to the scalar collection
$\bigl([\nabla^2\ell_{\boldsymbol\theta_N}(\widetilde{\boldsymbol x}_i,y_i)]_{ab}\bigr)_{i\in U}$ for each pair of
coordinates $a,b$, thus obtaining
\begin{equation}\label{eq:appendix-hessian-variance}
\begin{aligned}
 E_d\bigl\|P_N^\pi\nabla^2\ell_{\boldsymbol\theta_N}
                   -\boldsymbol H_{\boldsymbol\theta_N}\bigr\|_F^2
 &=\sum_{a,b=1}^q E_d\!\left[
       \{(P_N^\pi-P_N)[\nabla^2\ell_{\boldsymbol\theta_N}]_{ab}\}^2
                            \right]\\
 &\leq\frac1{2c^2N}\sum_{a,b=1}^q
                   P_N[\nabla^2\ell_{\boldsymbol\theta_N}]_{ab}^2
 =\frac1{2c^2N}P_N\|\nabla^2\ell_{\boldsymbol\theta_N}\|_F^2\\
 &\leq\frac1{2c^2}
    \left(\frac1N\max_{i\in U}
       \|\nabla^2\ell_{\boldsymbol\theta_N}(\widetilde{\boldsymbol x}_i,y_i)\|_F\right)
    P_N\operatorname{tr}(\nabla^2\ell_{\boldsymbol\theta_N})\\
 &=\frac1{2c^2}
    \left(\frac1N\max_{i\in U}
       \|\nabla^2\ell_{\boldsymbol\theta_N}(\widetilde{\boldsymbol x}_i,y_i)\|_F\right)
    \operatorname{tr}(\boldsymbol H_{\boldsymbol\theta_N})
 \longrightarrow0.
\end{aligned}
\end{equation}
In the above, the first inequality follows from \eqref{eq:appendix-ht-mean-variance-bound};
for the second, each unit-level Hessian is symmetric positive
semidefinite by convexity of the loss, so its Frobenius norm
is bounded by its trace; the last equality is by the definition in
\eqref{eq:finite-population-estimating-function-and-hessian}, and convergence follows from
\assumptionref{M2} and \assumptionref{M3}.
An application of Markov's inequality then implies
\begin{equation}\label{eq:appendix-hessian-at-target}
 \|P_N^\pi\nabla^2\ell_{\boldsymbol\theta_N}
             -\boldsymbol H_{\boldsymbol\theta_N}\|_F
 =o_{P_d}(1).
\end{equation}

\emph{Step 2: convergence in a neighborhood of $\boldsymbol\theta_N$.}
Note that, for every
$\boldsymbol\theta\in\Theta$,
\[
\begin{aligned}
 \bigl\|P_N^\pi\nabla^2\ell_{\boldsymbol\theta}
       -P_N^\pi\nabla^2\ell_{\boldsymbol\theta_N}\bigr\|_F
 &=
 \left\|\frac1N\sum_{i\in U}\frac{\delta_i}{\pi_i}
 \left\{\nabla^2\ell_{\boldsymbol\theta}(\widetilde{\boldsymbol x}_i,y_i)
       -\nabla^2\ell_{\boldsymbol\theta_N}(\widetilde{\boldsymbol x}_i,y_i)
 \right\}\right\|_F\\
 &\leq P_N^\pi
       \bigl\|\nabla^2\ell_{\boldsymbol\theta}
                  -\nabla^2\ell_{\boldsymbol\theta_N}\bigr\|_F
                  \qquad\text{\scriptsize (by the triangle inequality)}\\
 &\leq\frac1c P_N
       \bigl\|\nabla^2\ell_{\boldsymbol\theta}
                  -\nabla^2\ell_{\boldsymbol\theta_N}\bigr\|_F
                  \qquad\text{\scriptsize (by \assumptionref{D1}).}
\end{aligned}
\]
Now let $r_N\to0$ be a deterministic positive sequence. Taking the supremum over
$\{\boldsymbol\theta\in\Theta:
\|\boldsymbol\theta-\boldsymbol\theta_N\|\leq r_N\}$, and
adding and subtracting
$P_N^\pi\nabla^2\ell_{\boldsymbol\theta_N}$ and
$\boldsymbol H_{\boldsymbol\theta_N}$ yields
\begin{equation}\label{eq:appendix-hessian-local-bound}
\begin{aligned}
& \sup_{\substack{\boldsymbol\theta\in\Theta\\
       \|\boldsymbol\theta-\boldsymbol\theta_N\|\leq r_N}}
   \bigl\|P_N^\pi\nabla^2\ell_{\boldsymbol\theta}
                        -\boldsymbol H\bigr\|_F \\
                        &\leq
   \bigl\|P_N^\pi\nabla^2\ell_{\boldsymbol\theta_N}
                 -\boldsymbol H_{\boldsymbol\theta_N}\bigr\|_F
   +\bigl\|\boldsymbol H_{\boldsymbol\theta_N}
                         -\boldsymbol H\bigr\|_F +\frac1c
   \sup_{\substack{\boldsymbol\theta\in\Theta\\
       \|\boldsymbol\theta-\boldsymbol\theta_N\|\leq r_N}}
   P_N\bigl\|\nabla^2\ell_{\boldsymbol\theta}
             -\nabla^2\ell_{\boldsymbol\theta_N}\bigr\|_F \\
 &=o_{P_d}(1),
\end{aligned}
\end{equation}
where convergence follows since the first term on the right-hand side of the inequality is $o_{P_d}(1)$ by Step~1, the second tends to
zero by \assumptionref{M2}, and the third tends to zero by \assumptionref{M4}, applied to
the sequence $r_N$. This proves
\eqref{eq:appendix-hessian-shrinking}.
\end{proof}

\subsection{A central limit theorem under strongly Rayleigh sampling designs}
\label{app:strongly-rayleigh-clt}

In this part of the appendix, we first establish a central limit theorem for weighted sums of sample inclusion indicators
under strongly Rayleigh sampling designs. As we explain in more detail in the remark after the proof, this result generalizes the
finite population central limit theorem of
\citet{hajek1960limiting}, in the form presented in
\citet[Theorem~1]{li2017general}, which specializes to SRSWOR.
We then apply the result to the deterministic residuals
appearing in \assumptionref{R1} and \assumptionref{R2}, both for the general construction
and for the separable construction in
Appendix~\ref{app:separable-estimating-functions}.
The following proof relies on Lemma~10.1 and
Theorem~1.4 of \citet{michelen2026central}, which we state below for simplicity.

\noindent\textbf{Lemma~10.1 of \citet{michelen2026central}.}
\textit{Let $Y\in\mathbb Z^d$ be a finitely supported random variable
with real-stable probability generating function $f_Y$.
If $v=(v_1,\ldots,v_d)\in\mathbb Z_{\geqslant 0}^d$, then the
probability generating function of $\langle v,Y\rangle$ has no zeros
in the sector $S(\pi/\|v\|_\infty)$\footnote{For $0<\delta\leq\pi$, we let
$S(\delta)=\{z\in\mathbb C\setminus\{0\}:|\arg z|<\delta\}$.}.}

\medskip

\noindent\textbf{Theorem~1.4 of \citet{michelen2026central}.}
\textit{Let $X\in\{0,\ldots,n\}$ be a random variable with mean $\mu$,
standard deviation $\sigma$ and probability generating function $f_X$
and set $X^*=(X-\mu)\sigma^{-1}$. If $\delta>0$ is the minimum of
$|\arg(\zeta)|$ over the roots $\zeta$ of $f_X$, then}
\[
 \sup_{t\in\mathbb R}
 \left|\mathbb P(X^*\leqslant t)-\mathbb P(Z\leqslant t)\right|
 =O\!\left(\frac{1}{\delta\sigma}\right),
\]
\textit{where $Z\sim N(0,1)$.}

\begin{theorem}
\label{thm:appendix-sr-clt}
Under \assumptionref{D3}, let $a_1,\ldots,a_N$ be deterministic real numbers,
which may depend on $N$. Suppose that
$V_d(\sum_{i\in U}a_i\delta_i)>0$ for all sufficiently large $N$
and that
\begin{equation}\label{eq:appendix-sr-negligibility}
 \frac{\max_{i\in U}|a_i|^2}
      {V_d(\sum_{i\in U}a_i\delta_i)}
 \longrightarrow0.
\end{equation}
Then, under the sampling design,
\begin{equation}\label{eq:appendix-sr-clt}
 \frac{\sum_{i\in U}a_i(\delta_i-\pi_i)}
      {\sqrt{V_d(\sum_{i\in U}a_i\delta_i)}}
 \overset{d}{\longrightarrow}\mathcal N(0,1).
\end{equation}
\end{theorem}

\begin{proof}
Throughout the proof, fix $N$ large enough that $\sigma^2=V_d\!\left(\sum_{i\in U}a_i\delta_i\right)>0$.

\emph{Step 1: homogenization of the probability generating polynomial.}
Let $d_N=\max\{|s|:p(s)>0\}$ be the largest possible sample size, which is equal to the total degree of the probability generating polynomial $F_N$, as defined in \assumptionref{D3}.
Next, we define the nonnegative integer-valued random variable $\delta_0=d_N-\sum_{i\in U}\delta_i$.
The joint probability generating polynomial of
$(\delta_0,\delta_1,\ldots,\delta_N)$ is
$E_d\!\left[z_0^{\delta_0}\prod_{i\in U}z_i^{\delta_i}\right]
 =\sum_{\substack{s\subseteq U\\p(s)>0}}
       p(s)z_0^{d_N-|s|}\prod_{i\in s}z_i$.
This expression coincides with the homogenization of $F_N$, since each monomial of $F_N$
corresponding to a sample $s$ is multiplied by $z_0^{d_N-|s|}$, implying that the resulting
total degree of each monomial is $d_N$. By \assumptionref{D3}, $F_N$ is real stable,
and its coefficients are nonnegative because they are sampling
probabilities. It follows from Theorem~4.5 in \citet{borcea2009negative}
that its homogenization described above is also real stable.

\emph{Step 2: a normal approximation bound for integer coefficients.}
First, suppose that
each $a_i$ is an integer, and let $M=\max_{i\in U}|a_i|$, which is
positive since $\sum_{i\in U}a_i\delta_i$ has positive variance. 
Consider now the weighted sum
$W=M\delta_0+\sum_{i\in U}(a_i+M)\delta_i
  =\sum_{i\in U}a_i\delta_i+Md_N$, and
take 
$Y=(\delta_0,\delta_1,\ldots,\delta_N)$ and
$v=(M,a_1+M,\ldots,a_N+M)$ in Lemma~10.1 of \citet{michelen2026central}, so that $\langle v,Y\rangle=W$.
By Step~1, $Y$ has a real stable probability generating polynomial.
Further, since the entries of $v$ are nonnegative integers and
$\|v\|_\infty\leq 2M$, the lemma implies that the probability
generating polynomial of $W$ has no zeros in $S(\pi/(2M))$.

Now let $m=\min\{k\geq0:P_d(W=k)>0\}$. The probability generating polynomial of $W$
satisfies
$f_W(z)
 =\sum_{k\geq m}P_d(W=k)z^k
 =z^m\sum_{k\geq0}P_d(W=m+k)z^k
 =z^m f_{W-m}(z)$.
Since $f_{W-m}(0)=P_d(W=m)>0$, the roots of $f_{W-m}$ coincide with
the nonzero roots of $f_W$. Thus, every root of $f_{W-m}$, say $\zeta$,
satisfies $|\arg\zeta|\geq\pi/(2M)$. Additionally, we have $\frac{(W-m)-E_d(W-m)}{\sqrt{V_d(W-m)}}
 =\frac{1}{\sigma}\sum_{i\in U}a_i(\delta_i-\pi_i)$.
We can then apply Theorem~1.4 of \citet{michelen2026central} to $W-m$ and obtain
\begin{equation}\label{eq:appendix-sr-normal-bound}
 \sup_{t\in\mathbb R}
 \left|
   P_d\!\left\{
      \frac{1}{\sigma}\sum_{i\in U}a_i(\delta_i-\pi_i)\leq t
   \right\}-\Phi(t)
 \right|
 \leq\frac{2CM}{\pi\sigma},
\end{equation}
where $\Phi$ is the standard normal distribution function and $C$
is a universal constant.

\emph{Step 3: extension to real coefficients.}
We have shown the desired result for integer coefficients $a_i$, and we now extend it to real coefficients. For that purpose, let $T=\sum_{i\in U}a_i(\delta_i-\pi_i)$.
Further, for each positive integer $k$, let
$a_i^{(k)}=\lfloor k a_i\rfloor/k$ for $i\in U$, and define $T_k=\sum_{i\in U}a_i^{(k)}(\delta_i-\pi_i)$.
Since $|a_i^{(k)}-a_i|\leq 1/k$ and $|\delta_i-\pi_i|\leq1$,
we have, for every sample, $|T_k-T|
 \leq\sum_{i\in U}|a_i^{(k)}-a_i|\,|\delta_i-\pi_i|
 \leq\frac{N}{k}$.
Moreover, letting $\sigma_k=\{V_d(T_k)\}^{1/2}$, since $T_k$ and $T$ both have
design mean zero, by the reverse triangle inequality and the previous bound we have $|\sigma_k-\sigma|
=\left|\|T_k\|_{L^2(P_d)}-\|T\|_{L^2(P_d)}\right|
\leq\|T_k-T\|_{L^2(P_d)}
=\bigl\{E_d[(T_k-T)^2]\bigr\}^{1/2}
\leq N/k$.
It follows that $\sigma_k\to\sigma>0$, and $T_k/\sigma_k\to T/\sigma$
on every sample. For all sufficiently large $k$, we have $\sigma_k>0$, so we may apply Step~2
with integer coefficients $k a_i^{(k)}=\lfloor k a_i\rfloor$, obtaining 
\[
 \sup_{t\in\mathbb R}
 \left|P_d\!\left\{\frac{\sum_{i\in U}a_i^{(k)}(\delta_i-\pi_i)}{\sigma_k}\leq t\right\}-\Phi(t)\right|
 \leq\frac{2C\max_{i\in U}|k a_i^{(k)}|}{\pi k\sigma_k}
 =\frac{2C\max_{i\in U}|a_i^{(k)}|}{\pi\sigma_k}.
\]
In order to pass to real coefficients, note that
since $T_k/\sigma_k\to T/\sigma$ on every sample, convergence in distribution also holds. Fixing a continuity
point $t$ of the distribution function of $T/\sigma$, we then have
$P_d\{T_k/\sigma_k\leq t\}\to P_d\{T/\sigma\leq t\}$.
Taking $k\to\infty$ in the previous bound at $t$, and using
$\max_{i\in U}|a_i^{(k)}|\to M$ and $\sigma_k\to\sigma$, we obtain
\[
 \left|P_d\!\left\{\frac{T}{\sigma}\leq t\right\}-\Phi(t)\right|
 \leq\frac{2CM}{\pi\sigma}.
\]
The same inequality also holds at any discontinuity point, say $x$, by choosing continuity points $t_j\downarrow x$,
and using right-continuity of the distribution function of $T/\sigma$ and continuity of $\Phi$. Finally, taking the supremum over
$t\in\mathbb R$ proves \eqref{eq:appendix-sr-normal-bound} for real
coefficients.

To conclude the proof, \eqref{eq:appendix-sr-negligibility} implies $M/\sigma\to0$
as $N\to\infty$, so \eqref{eq:appendix-sr-normal-bound} yields
\eqref{eq:appendix-sr-clt}.
\end{proof}

\begin{remark*}[Comparison with closely related central limit theorems for sampling]
We first provide a brief comparison of the central limit theorem above with the one stated in Proposition~1 of \citet{branden2012negative}, which concerns negatively associated vectors, and is attributed to
Theorem~2.4 of \citet{patterson2001limit}. To understand their assumptions, let $s_N^2=V_d(\sum_{i\in U}X_{N,i})$ for mean zero, negatively
associated variables $X_{N,1},\ldots,X_{N,N}$. Besides $s_N^2\to\infty$
and the Lindeberg condition, the theorem requires
$\frac1{s_N^2}\sum_{1\leq i<j\leq N}
       \operatorname{Cov}_d(X_{N,i},X_{N,j})\longrightarrow0$, or, in words, the sum of the covariances must be negligible relative to the
variance of the sum. We show here that this requirement can fail under an elementary SRSWOR design where asymptotic normality clearly holds.
To see this, let $N$ be even, take the sample size to be $n=N/2$, and let $y_i=1$ for half
the population and $y_i=0$ for the other half. Setting
$X_{N,i}=y_i(\delta_i-1/2)$, we see that these variables are clearly mean zero and
negatively associated, since each is a nondecreasing function of
its own inclusion indicator. Under this design, we have
$V_d(\delta_i)=1/4$ and
$\operatorname{Cov}_d(\delta_i,\delta_j)=-1/\{4(N-1)\}$ for
$i\neq j$. We can now compute the sum of the covariances in the numerator of $\frac1{s_N^2}\sum_{1\leq i<j\leq N}
       \operatorname{Cov}_d(X_{N,i},X_{N,j})$, which is easily seen to be
$\sum_{1\leq i<j\leq N}\operatorname{Cov}_d(X_{N,i},X_{N,j})
 =-\frac1{4(N-1)}\binom{N/2}{2}
 =-\frac{N(N-2)}{32(N-1)}$. As for the denominator, we have
$
 s_N^2
 =\frac N8+2\sum_{1\leq i<j\leq N}\operatorname{Cov}_d(X_{N,i},X_{N,j})
 =\frac{N^2}{16(N-1)}$.
Consequently,
$\frac1{s_N^2}\sum_{1\leq i<j\leq N}
       \operatorname{Cov}_d(X_{N,i},X_{N,j})
 =-\frac{N-2}{2N}\longrightarrow-\frac12.$
Therefore, although $s_N^2\to\infty$, and the Lindeberg condition holds
because $|X_{N,i}|\leq1/2$, the covariance condition clearly fails.
Hence, this particular central limit theorem for negative association
does not apply to this simple case.

Comparing Proposition~1 of \citet{branden2012negative} with Theorem~\ref{thm:appendix-sr-clt}, we remark that the latter uses the
strongly Rayleigh property of the joint law of the inclusion indicators, and it
allows the covariance contribution to remain nonnegligible, while
also allowing coefficients of either sign without requiring the weighted
summands themselves to be negatively associated. To see that our theorem covers the preceding example where the covariance condition of Proposition~1 of \citet{branden2012negative} fails, note that SRSWOR is strongly Rayleigh and, taking $a_i=y_i$, we have $\frac{\max_{i\in U}|a_i|^2}
      {V_d(\sum_{i\in U}a_i\delta_i)}
 =\frac{16(N-1)}{N^2}\longrightarrow0$.
Thus, Theorem~\ref{thm:appendix-sr-clt} yields the desired central limit theorem.

We now show that our assumption \eqref{eq:appendix-sr-negligibility} is closely related to the one in \citet[Theorem~1]{li2017general}, which provides a central limit theorem for SRSWOR. For a SRSWOR design of size $1\leq n<N$, let
$\bar y_N=\frac1N\sum_{i\in U}y_i$,
 $S_{y,N}^2=\frac1{N-1}\sum_{i\in U}(y_i-\bar y_N)^2$ and
 $m_N=\max_{i\in U}(y_i-\bar y_N)^2$.
Suppose $S_{y,N}^2>0$ and take $a_i=y_i-\bar y_N$. The usual SRSWOR variance
formula yields $V_d\!\left(\sum_{i\in U}a_i\delta_i\right)
 =\frac{n(N-n)}N\,S_{y,N}^2$
and
$\frac{\max_{i\in U}|a_i|^2}
      {V_d(\sum_{i\in U}a_i\delta_i)} =\frac{m_N}{S_{y,N}^2}\left(\frac1n+\frac1{N-n}\right)$.
Then, since
$\frac{m_N}{S_{y,N}^2\min(n,N-n)}
 \leq\frac{m_N}{S_{y,N}^2}\left(\frac1n+\frac1{N-n}\right)
 \leq\frac{2m_N}{S_{y,N}^2\min(n,N-n)}$,
our condition~\eqref{eq:appendix-sr-negligibility} is equivalent to
their condition $m_N/\{S_{y,N}^2\min(n,N-n)\}\to0$.
Moreover, letting $\bar y_S=n^{-1}\sum_{i\in S}y_i$, and using the identities
$\sum_{i\in U} a_i=0$ and $\sum_{i\in U}\delta_i=n$, we have
$\sum_{i\in U}a_i(\delta_i-\pi_i)
 =n(\bar y_S-\bar y_N)$ and $V_d(\bar y_S)=\left(\frac1n-\frac1N\right)S_{y,N}^2$.
Thus, the standardized statistic in
\eqref{eq:appendix-sr-clt} coincides with
$(\bar y_S-\bar y_N)/\sqrt{V_d(\bar y_S)}$.
It follows that Theorem~\ref{thm:appendix-sr-clt} recovers the central
limit theorem of \citet{hajek1960limiting} as stated in Theorem~1
of \citet{li2017general}, with an equivalent negligibility
condition, and extends it from SRSWOR to strongly Rayleigh
sampling designs. Further, we remark that although the rest of this appendix assumes, for convenience, a
nonvanishing sampling fraction (i.e., $n/N \rightarrow \lambda$), neither
Theorem~\ref{thm:appendix-sr-clt} nor its proof requires that particular
restriction or \assumptionref{D1}, so our theorem also covers sampling
fractions tending to zero or one whenever assumption \eqref{eq:appendix-sr-negligibility} holds.

Finally, \citet[Theorem~3.3]{loonis2019determinantal} establish a central
limit theorem for the same weighted sum under determinantal sampling designs,
a special case of strongly Rayleigh designs. In our notation, let
$a_i=w_i y_i$ and $\sigma_N^2=V_d(\sum_{i\in U}a_i\delta_i)$.
\citet{loonis2019determinantal} assume that $\sigma_N^2\to\infty$, that
$\max_{i\in U}|a_i|=o\{(\sigma_N^2)^\epsilon\}$ for every $\epsilon>0$,
and that $\sum_{i\in U}\pi_i w_i|y_i|=O\{(\sigma_N^2)^\delta\}$ for some
$\delta>0$. Taking $\epsilon=1/2$ yields our condition
\eqref{eq:appendix-sr-negligibility}. Thus, for these designs,
Theorem~\ref{thm:appendix-sr-clt} yields the same conclusion under this condition alone, provided that $\sigma_N^2>0$ for all
sufficiently large $N$.

\end{remark*}

We now state a consequence of Theorem~\ref{thm:appendix-sr-clt} which turns out to be useful when proving asymptotic normality of the final estimator.

\begin{corollary}
\label{lem:appendix-fixed-residual-clt}
Under \assumptionref{D1} and \assumptionref{D3}, let
$\boldsymbol v_N=(\boldsymbol v_{N,i})_{i\in U}$ be a
deterministic collection of vectors in $\mathbb R^q$.
Suppose \assumptionref{R1} and \assumptionref{R2} hold with $\boldsymbol v_N$ in place of
$\boldsymbol r(\boldsymbol f_N^\circ,\boldsymbol\theta_N)$.
Then, under the sampling design,
\begin{equation}\label{eq:appendix-fixed-residual-clt}
 \sqrt n(P_N^\pi-P_N)\boldsymbol v_N
 \overset{d}{\longrightarrow}\mathcal N_q(\boldsymbol0,\boldsymbol\Sigma).
\end{equation}
\end{corollary}

\begin{proof}
Fix $\boldsymbol u\in\mathbb R^q$ and let
$a_i=\boldsymbol u^{\mathsf T}\boldsymbol v_{N,i}/\pi_i$ for
$i\in U$. Then we can write
\begin{equation}\label{eq:appendix-residual-linear-form}
\boldsymbol u^{\mathsf T}\sqrt n(P_N^\pi-P_N)\boldsymbol v_N
 =\frac{\sqrt n}{N}\sum_{i\in U}a_i(\delta_i-\pi_i),
\end{equation}
and
\begin{equation}\label{eq:appendix-residual-linear-variance}
\begin{aligned}
 V_d\!\left(\sum_{i\in U}a_i\delta_i\right)
 &=\sum_{i,j\in U}\frac{\Delta_{ij}}{\pi_i\pi_j}
      (\boldsymbol u^{\mathsf T}\boldsymbol v_{N,i})
      (\boldsymbol u^{\mathsf T}\boldsymbol v_{N,j})=\frac{N^2}{n}\,
      \boldsymbol u^{\mathsf T}\boldsymbol\Sigma_N(\boldsymbol v_N)
                        \boldsymbol u,
\end{aligned}
\end{equation}
where the last equality is by the definition in
\eqref{eq:scaled-ht-mean-covariance}.

Suppose first that
$\boldsymbol u^{\mathsf T}\boldsymbol\Sigma\boldsymbol u>0$.
By \assumptionref{R2},
$\boldsymbol u^{\mathsf T}\boldsymbol\Sigma_N(\boldsymbol v_N)
\boldsymbol u$ is positive for all sufficiently large $N$.
By \assumptionref{D1} and Cauchy--Schwarz, we also have
\begin{equation}\label{eq:appendix-residual-coefficient-bound}
 \max_{i\in U}|a_i|^2
 =\max_{i\in U}
       \left|\frac{\boldsymbol u^{\mathsf T}\boldsymbol v_{N,i}}
                       {\pi_i}\right|^2
 \leq\frac{\|\boldsymbol u\|^2}{c^2}
               \max_{i\in U}\|\boldsymbol v_{N,i}\|^2.
\end{equation}
Combining this bound with
\eqref{eq:appendix-residual-linear-variance} yields
\begin{equation}\label{eq:appendix-residual-negligibility}
\begin{aligned}
 \frac{\max_{i\in U}|a_i|^2}
      {V_d(\sum_{i\in U}a_i\delta_i)}
 &=\frac n{N^2}
     \frac{\max_{i\in U}|a_i|^2}
          {\boldsymbol u^{\mathsf T}\boldsymbol\Sigma_N(\boldsymbol v_N)
                         \boldsymbol u}\leq\frac nN
     \frac{\|\boldsymbol u\|^2}
          {c^2\boldsymbol u^{\mathsf T}\boldsymbol\Sigma_N(\boldsymbol v_N)
                         \boldsymbol u}
     \frac1N\max_{i\in U}\|\boldsymbol v_{N,i}\|^2
 \longrightarrow0.
\end{aligned}
\end{equation}
In the above, convergence to zero holds since (i) $n/N\to\lambda$, (ii) the quantity $c^2\boldsymbol u^{\mathsf T}\boldsymbol\Sigma_N(\boldsymbol v_N)
                         \boldsymbol u$ converges to a
strictly positive limit by \assumptionref{R2}, and (iii) $\frac1N\max_{i\in U}\|\boldsymbol v_{N,i}\|^2$ tends to
zero by \assumptionref{R1}. Thus, Theorem~\ref{thm:appendix-sr-clt} applies
to the coefficients $a_i$. In particular, by
\eqref{eq:appendix-residual-linear-form} and \eqref{eq:appendix-residual-linear-variance}, we have
\[
\frac{\sum_{i\in U}a_i(\delta_i-\pi_i)}{\sqrt{V_d(\sum_{i\in U}a_i(\delta_i-\pi_i))}} = \frac{\boldsymbol u^{\mathsf T}
            \sqrt n(P_N^\pi-P_N)\boldsymbol v_N}
      {\{\boldsymbol u^{\mathsf T}\boldsymbol\Sigma_N(\boldsymbol v_N)
                         \boldsymbol u\}^{1/2}}.
\]
Applying Theorem~\ref{thm:appendix-sr-clt} to the above together
with \assumptionref{R2} and Slutsky's theorem yields
\[
 \boldsymbol u^{\mathsf T}\sqrt n(P_N^\pi-P_N)\boldsymbol v_N
 \overset{d}{\longrightarrow}
 \mathcal N\!\left(0,
           \boldsymbol u^{\mathsf T}\boldsymbol\Sigma\boldsymbol u\right).
\]

Next, suppose instead that
$\boldsymbol u^{\mathsf T}\boldsymbol\Sigma\boldsymbol u=0$.
Since $\boldsymbol u^{\mathsf T}\sqrt n(P_N^\pi-P_N)
                                    \boldsymbol v_N$ has design mean zero, for every
$\epsilon>0$, Chebyshev's inequality yields
\[
\begin{aligned}
 &P_d\!\left\{
   |\boldsymbol u^{\mathsf T}\sqrt n(P_N^\pi-P_N)
                                    \boldsymbol v_N|>\epsilon\right\}\leq
   \frac{E_d[\{\boldsymbol u^{\mathsf T}\sqrt n(P_N^\pi-P_N)
                                    \boldsymbol v_N\}^2]}{\epsilon^2}
 =\frac{\boldsymbol u^{\mathsf T}\boldsymbol\Sigma_N(\boldsymbol v_N)
                         \boldsymbol u}{\epsilon^2}
 \longrightarrow0,
\end{aligned}
\]
where the last convergence is by \assumptionref{R2} and $\boldsymbol u^{\mathsf T}\boldsymbol\Sigma\boldsymbol u=0$. This proves convergence to the point mass at zero,
which coincides with the normal distribution with variance zero.
Thus, the normal limit holds for every
$\boldsymbol u\in\mathbb R^q$, and the Cram\'er--Wold device
proves \eqref{eq:appendix-fixed-residual-clt}.
\end{proof}

\subsection{Asymptotic linearity and normality of the generalized difference estimator}
\label{app:gd-linearity-and-normality}

We are now ready to prove the main asymptotic linearity and normality results for the generalized difference estimator.
In the proof below, we use
a convexity argument similar to that of \citet{hjort1993asymptotics} in order to
establish consistency. Then, we derive the asymptotic linear representation
of the estimator from a first-order expansion of the estimating equation; see, for instance, Chapter~5 in
\citet{vandervaart1998asymptotic}.

\begin{proof}[Asymptotic linearity in Theorem~\ref{thm:appendix-estimator-clt}]
\emph{Step 1: expansion of the estimating function at
$\boldsymbol\theta_N$.}
Using the definition of the estimating function, we obtain
\[
\begin{aligned}
 \widehat{\boldsymbol\Psi}_{\mathrm{GD}}
       (\boldsymbol\theta_N;\widehat{\boldsymbol f}_N)
 &=P_N^\pi\nabla\ell_{\boldsymbol\theta_N}
       +(P_N-P_N^\pi)\widehat{\boldsymbol f}_N\\
 &=P_N\nabla\ell_{\boldsymbol\theta_N}
       +(P_N^\pi-P_N)
           (\nabla\ell_{\boldsymbol\theta_N}-\widehat{\boldsymbol f}_N)\\
 &=(P_N^\pi-P_N)
           (\nabla\ell_{\boldsymbol\theta_N}-\boldsymbol f_N^\circ)
       -(P_N^\pi-P_N)
           (\widehat{\boldsymbol f}_N-\boldsymbol f_N^\circ).
 \qquad\text{\scriptsize (since $P_N\nabla\ell_{\boldsymbol\theta_N}
 =\boldsymbol\Psi_N(\boldsymbol\theta_N)=\boldsymbol0$)}
\end{aligned}
\]
Multiplying the preceding identity by $\sqrt n$ and applying
Lemma~\ref{lem:appendix-vep} yields
\begin{equation}\label{eq:appendix-estimating-function-at-target}
\begin{aligned}
 \sqrt n\,\widehat{\boldsymbol\Psi}_{\mathrm{GD}}
           (\boldsymbol\theta_N;\widehat{\boldsymbol f}_N)
 &=\sqrt n(P_N^\pi-P_N)\boldsymbol r(\boldsymbol f_N^\circ,\boldsymbol\theta_N)
     -\mathbb G_{d,N}
       (\widehat{\boldsymbol f}_N-\boldsymbol f_N^\circ)\\
 &=\sqrt n(P_N^\pi-P_N)\boldsymbol r(\boldsymbol f_N^\circ,\boldsymbol\theta_N)+o_{P_d}(1).
\end{aligned}
\end{equation}
Applying Corollary~\ref{lem:appendix-fixed-residual-clt} to
$\boldsymbol r(\boldsymbol f_N^\circ,\boldsymbol\theta_N)$ shows that the term $\sqrt n(P_N^\pi-P_N)\boldsymbol r(\boldsymbol f_N^\circ,\boldsymbol\theta_N)$ in the expression above is bounded in
probability. Thus,
\begin{equation}\label{eq:appendix-estimating-function-at-target-order}
 \bigl\|\widehat{\boldsymbol\Psi}_{\mathrm{GD}}
           (\boldsymbol\theta_N;\widehat{\boldsymbol f}_N)\bigr\|
 =O_{P_d}(n^{-1/2}).
\end{equation}

\emph{Step 2: existence, uniqueness, and consistency of the solution.}
Define $\widehat Q_N(\boldsymbol\theta)
 =P_N^\pi\ell_{\boldsymbol\theta}
  +\boldsymbol\theta^{\mathsf T}(P_N-P_N^\pi)\widehat{\boldsymbol f}_N$.
The first term is a weighted sum of the losses with nonnegative weights,
so it is convex and twice continuously differentiable on $\Theta$,
while the second term is linear in $\boldsymbol\theta$.
Thus, $\widehat Q_N$ is convex and twice continuously
differentiable on $\Theta$, with
$\nabla\widehat Q_N(\boldsymbol\theta)
 =P_N^\pi\nabla\ell_{\boldsymbol\theta}
        +(P_N-P_N^\pi)\widehat{\boldsymbol f}_N
 =\widehat{\boldsymbol\Psi}_{\mathrm{GD}}
        (\boldsymbol\theta;\widehat{\boldsymbol f}_N)$ and 
 $\nabla^2\widehat Q_N(\boldsymbol\theta)
 =P_N^\pi\nabla^2\ell_{\boldsymbol\theta}$.
Consequently, a point of $\Theta$ solves the estimating equation
if and only if it minimizes $\widehat Q_N$ over $\Theta$.
Indeed, $\nabla\widehat Q_N(\boldsymbol\theta)=\boldsymbol 0$ is sufficient for a global minimum by
convexity, and it is also necessary at a minimum because $\Theta$
is open.

Now let $r_N=n^{-1/4}$ and $\gamma=\lambda_{\min}(\boldsymbol H)>0$.
Then $r_N\to0$, so the closed ball of radius $r_N$ centered
at $\boldsymbol\theta_N$, say $\mathcal C_N
 =\{\boldsymbol\theta\in\mathbb R^q:
             \|\boldsymbol\theta-\boldsymbol\theta_N\|\leq r_N\}$, is contained in $\mathcal B_N$ for
all sufficiently large $N$. By Lemma~\ref{lem:appendix-hessian-convergence} we have $\sup_{\|\boldsymbol\theta-\boldsymbol\theta_N\|\leq r_N}
 \|P_N^\pi\nabla^2\ell_{\boldsymbol\theta}
                         -\boldsymbol H\|_F=o_{P_d}(1)$.
Also, by \eqref{eq:appendix-estimating-function-at-target-order}, $\frac{\|\widehat{\boldsymbol\Psi}_{\mathrm{GD}}
       (\boldsymbol\theta_N;\widehat{\boldsymbol f}_N)\|}{r_N}
 =O_{P_d}(n^{-1/4})=o_{P_d}(1).$
Consequently, the event
\[
 E_N=\left\{
 \begin{aligned}
 &\sup_{\|\boldsymbol\theta-\boldsymbol\theta_N\|\leq r_N}
   \|P_N^\pi\nabla^2\ell_{\boldsymbol\theta}
                         -\boldsymbol H\|_F<\frac\gamma2,\|\widehat{\boldsymbol\Psi}_{\mathrm{GD}}
       (\boldsymbol\theta_N;\widehat{\boldsymbol f}_N)\|
                         <\frac{\gamma r_N}{4}
 \end{aligned}\right\}
\]
satisfies $P_d(E_N)\to1$. On $E_N$, for every $\boldsymbol\theta\in\mathcal C_N$,
the definition of this event implies
\begin{equation}\label{eq:appendix-local-hessian-deviation}
\begin{aligned}
 \|P_N^\pi\nabla^2\ell_{\boldsymbol\theta}
                         -\boldsymbol H\|
 &\leq\|P_N^\pi\nabla^2\ell_{\boldsymbol\theta}
                         -\boldsymbol H\|_F\leq\sup_{\|\boldsymbol\vartheta-\boldsymbol\theta_N\|\leq r_N}
       \|P_N^\pi\nabla^2\ell_{\boldsymbol\vartheta}
                         -\boldsymbol H\|_F
 <\frac\gamma2,
\end{aligned}
\end{equation}
where the first inequality is due to the fact that the spectral norm is bounded by the Frobenius norm, and the second follows since
$\boldsymbol\theta$ belongs to the ball over which the
supremum is taken. We can now use this bound to show that
$P_N^\pi\nabla^2\ell_{\boldsymbol\theta}$ is positive definite uniformly over
$\mathcal C_N$. First, by \assumptionref{M2}, $\boldsymbol H$ is symmetric positive definite.
Thus, for every
nonzero $\boldsymbol v\in\mathbb R^q$,
\begin{equation}\label{eq:appendix-rayleigh-quotient-lower-bound}
 \frac{\boldsymbol v^{\mathsf T}\boldsymbol H\boldsymbol v}
      {\|\boldsymbol v\|^2}
 =\left(\frac{\boldsymbol v}{\|\boldsymbol v\|}\right)^{\mathsf T}
   \boldsymbol H
   \left(\frac{\boldsymbol v}{\|\boldsymbol v\|}\right)
 \geq\inf_{\|\boldsymbol u\|=1}
       \boldsymbol u^{\mathsf T}\boldsymbol H\boldsymbol u
 =\gamma,
\end{equation}
where the last equality follows by the characterization of the smallest eigenvalue as the minimum of the Rayleigh quotient. Moreover, by 
Cauchy--Schwarz and the definition of the spectral
norm,
\begin{equation}\label{eq:appendix-hessian-perturbation-bound}
 \left|\boldsymbol v^{\mathsf T}
       \bigl(P_N^\pi\nabla^2\ell_{\boldsymbol\theta}
                         -\boldsymbol H\bigr)
       \boldsymbol v\right|
 \leq\|\boldsymbol v\|
       \left\|\bigl(P_N^\pi\nabla^2\ell_{\boldsymbol\theta}
                         -\boldsymbol H\bigr)
       \boldsymbol v\right\|\leq\|P_N^\pi\nabla^2\ell_{\boldsymbol\theta}
                         -\boldsymbol H\|\,\|\boldsymbol v\|^2.
\end{equation}
We can now write
\begin{equation}\label{eq:appendix-positive-local-curvature}
\begin{aligned}
 \boldsymbol v^{\mathsf T}
       \bigl(P_N^\pi\nabla^2\ell_{\boldsymbol\theta}\bigr)
       \boldsymbol v
 &=\boldsymbol v^{\mathsf T}\boldsymbol H\boldsymbol v
   +\boldsymbol v^{\mathsf T}
       \bigl(P_N^\pi\nabla^2\ell_{\boldsymbol\theta}
                         -\boldsymbol H\bigr)\boldsymbol v\qquad\text{\scriptsize (add and subtract $\boldsymbol H$)}\\
 &\geq\gamma\|\boldsymbol v\|^2
   -\left|\boldsymbol v^{\mathsf T}
       \bigl(P_N^\pi\nabla^2\ell_{\boldsymbol\theta}
                         -\boldsymbol H\bigr)\boldsymbol v\right|\qquad\text{\scriptsize (by \eqref{eq:appendix-rayleigh-quotient-lower-bound})}\\
 &\geq\left(\gamma
       -\|P_N^\pi\nabla^2\ell_{\boldsymbol\theta}
                         -\boldsymbol H\|\right)\|\boldsymbol v\|^2\qquad\text{\scriptsize (by \eqref{eq:appendix-hessian-perturbation-bound})}\\
 &\geq\frac\gamma2\|\boldsymbol v\|^2. \qquad\text{\scriptsize (by \eqref{eq:appendix-local-hessian-deviation})}
\end{aligned}
\end{equation}
In particular, the lower bound above holds
simultaneously for every $\boldsymbol\theta\in\mathcal C_N$
and every $\boldsymbol v\in\mathbb R^q$, and it is strictly
positive whenever $\boldsymbol v\neq\boldsymbol0$.
Since $\nabla^2\widehat Q_N(\boldsymbol\theta)
 =P_N^\pi\nabla^2\ell_{\boldsymbol\theta}$, we then see that $\widehat Q_N$ is strictly convex on $\mathcal C_N$.  We next show that $\widehat Q_N$ has a minimizer in the interior of this
ball. For that purpose, fix a vector $\boldsymbol v$ with $\|\boldsymbol v\|\leq r_N$, so that the segment
$\boldsymbol\theta_N+t\boldsymbol v$, $0\leq t\leq1$, belongs
to $\mathcal C_N$. Applying the fundamental theorem of calculus
twice to $t\mapsto\widehat Q_N(\boldsymbol\theta_N+t\boldsymbol v)$
then yields
\begin{equation}\label{eq:appendix-boundary-inequality}
\begin{aligned}
 \widehat Q_N(\boldsymbol\theta_N+\boldsymbol v)
                    -\widehat Q_N(\boldsymbol\theta_N)&=\boldsymbol v^{\mathsf T}
       \widehat{\boldsymbol\Psi}_{\mathrm{GD}}
           (\boldsymbol\theta_N;\widehat{\boldsymbol f}_N)
   +\int_0^1(1-t)\boldsymbol v^{\mathsf T}
       \bigl(P_N^\pi\nabla^2\ell_{\boldsymbol\theta_N+t\boldsymbol v}\bigr)
       \boldsymbol v\,dt\\
 &\geq
 -\|\boldsymbol v\|\,
       \|\widehat{\boldsymbol\Psi}_{\mathrm{GD}}
           (\boldsymbol\theta_N;\widehat{\boldsymbol f}_N)\|
       +\frac\gamma4\|\boldsymbol v\|^2,
\end{aligned}
\end{equation}
where the last inequality follows by
\eqref{eq:appendix-positive-local-curvature} and
$\int_0^1(1-t)\,dt=1/2$. Now note that (i) since on the boundary we have
$\|\boldsymbol v\|=r_N$, for such $\boldsymbol v$ the inequality above implies that $ \widehat Q_N(\boldsymbol\theta_N+\boldsymbol v)
                    -\widehat Q_N(\boldsymbol\theta_N) >0$
on $E_N$, and (ii) since $\widehat Q_N$ is continuous, it attains a
minimum on the compact ball
$\{\boldsymbol\theta:\|\boldsymbol\theta-\boldsymbol\theta_N\|
\leq r_N\}$. The inequality in (i) shows that a minimizer,
say $\boldsymbol\theta^*$, which exists by (ii), lies in the interior (since the value at the boundary is always greater than the value at $\boldsymbol\theta_N$). Because $\boldsymbol\theta^*$ lies in the interior, the gradient of $\widehat Q_N$ at such a minimizer
is zero, so it solves the estimating equation, and it is a global
minimizer over $\Theta$ by convexity. Further, by strict convexity, the minimizer is unique within $\mathcal C_N$. To see that
the solution is unique over $\Theta$, suppose that there were
another global minimizer $\boldsymbol\theta'\neq\boldsymbol\theta^*$.
Since $\Theta$ is convex, the segment
$\boldsymbol\theta_t=(1-t)\boldsymbol\theta^*+t\boldsymbol\theta'$
belongs to $\Theta$. By convexity and the fact that $\boldsymbol\theta',\boldsymbol\theta^*$ are global minimizers we then have $\widehat Q_N(\boldsymbol\theta^*)
 \leq\widehat Q_N(\boldsymbol\theta_t)
 \leq(1-t)\widehat Q_N(\boldsymbol\theta^*)
       +t\widehat Q_N(\boldsymbol\theta')
 =\widehat Q_N(\boldsymbol\theta^*)$.
For sufficiently small $t>0$, the distinct point
$\boldsymbol\theta_t$ lies in the same ball $\mathcal C_N$, since
$\boldsymbol\theta^*$ is interior. This would give two
minimizers in $\mathcal C_N$, which would contradict strict convexity.
Thus, existence and uniqueness hold on $E_N$, and the probability of this event
tends to one. Further, the choice of the estimate is measurable since the sample space is finite
for each $N$. Thus, we have shown that, on $E_N$, the minimizer $\boldsymbol\theta^*$ constructed above lies
in the interior of $\mathcal C_N$ and is the unique solution of
\eqref{eq:gd-estimator}. Hence
$\widehat{\boldsymbol\theta}_{\mathrm{GD}}=\boldsymbol\theta^*$
on $E_N$, which yields
\begin{equation}\label{eq:appendix-estimator-localization}
 P_d\!\left\{
   \|\widehat{\boldsymbol\theta}_{\mathrm{GD}}-\boldsymbol\theta_N\|
   \leq r_N
 \right\}\geq P_d(E_N)\longrightarrow1.
\end{equation}
Since $r_N\to0$, the above also implies
$\widehat{\boldsymbol\theta}_{\mathrm{GD}}-\boldsymbol\theta_N=o_{P_d}(1)$.

\emph{Step 3: asymptotic linearity.} On $E_N$, define the quantity
$\overline{\boldsymbol H}_N
 =\int_0^1
   P_N^\pi\nabla^2\ell_{\boldsymbol\theta_N+t(\widehat{\boldsymbol\theta}_{\mathrm{GD}}-\boldsymbol\theta_N)}\,dt.$
On the complement of $E_N$, let
$\overline{\boldsymbol H}_N=\boldsymbol H$.
First note that, on $E_N$, the segment
$\boldsymbol\theta_N+t(\widehat{\boldsymbol\theta}_{\mathrm{GD}}-\boldsymbol\theta_N)$, $0\leq t\leq1$,
lies in $\mathcal C_N$, and, hence, in $\mathcal B_N$ for $N$ large enough. Applying the fundamental theorem
of calculus to each coordinate of the estimating function
along this segment yields
\begin{equation}\label{eq:appendix-estimating-function-integral-expansion}
\begin{aligned}
 \boldsymbol0
 &=\widehat{\boldsymbol\Psi}_{\mathrm{GD}}
          (\widehat{\boldsymbol\theta}_{\mathrm{GD}};\widehat{\boldsymbol f}_N)=\widehat{\boldsymbol\Psi}_{\mathrm{GD}}
          (\boldsymbol\theta_N;\widehat{\boldsymbol f}_N)
       +\overline{\boldsymbol H}_N(\widehat{\boldsymbol\theta}_{\mathrm{GD}}-\boldsymbol\theta_N).
\end{aligned}
\end{equation}
To establish asymptotic linearity from the above, we need to show convergence of $\overline{\boldsymbol H}_N^{-1}$. For that purpose, we first note that on $E_N$,
\[
\begin{aligned}
 \|\overline{\boldsymbol H}_N-\boldsymbol H\|_F
 &\leq\int_0^1
   \|P_N^\pi\nabla^2\ell_{\boldsymbol\theta_N+t(\widehat{\boldsymbol\theta}_{\mathrm{GD}}-\boldsymbol\theta_N)}
                         -\boldsymbol H\|_F\,dt\leq
 \sup_{\|\boldsymbol\theta-\boldsymbol\theta_N\|\leq r_N}
   \|P_N^\pi\nabla^2\ell_{\boldsymbol\theta}
                         -\boldsymbol H\|_F
 =o_{P_d}(1),
\end{aligned}
\]

where the $o_{P_d}(1)$ statement follows from Lemma~\ref{lem:appendix-hessian-convergence}.
Hence, we have established that $\overline{\boldsymbol H}_N\overset{P_d}{\longrightarrow}\boldsymbol H$.
By \assumptionref{M2}, $\boldsymbol H_{\boldsymbol\theta_N}\to\boldsymbol H$ with $\boldsymbol H$ positive definite.
Thus, by continuity of matrix inversion,
$\overline{\boldsymbol H}_N^{-1}\overset{P_d}{\longrightarrow}\boldsymbol H^{-1}$
and $\boldsymbol H_{\boldsymbol\theta_N}^{-1}\to\boldsymbol H^{-1}$.

Using the convergence results we have just established, we can solve \eqref{eq:appendix-estimating-function-integral-expansion} on $E_N$
and, multiplying by $\sqrt n$, we obtain
\[
\begin{aligned}
 \sqrt n(\widehat{\boldsymbol\theta}_{\mathrm{GD}}-\boldsymbol\theta_N)
 &=-\overline{\boldsymbol H}_N^{-1}
       \sqrt n\,\widehat{\boldsymbol\Psi}_{\mathrm{GD}}
          (\boldsymbol\theta_N;\widehat{\boldsymbol f}_N)=-\boldsymbol H_{\boldsymbol\theta_N}^{-1}
       \sqrt n\,\widehat{\boldsymbol\Psi}_{\mathrm{GD}}
          (\boldsymbol\theta_N;\widehat{\boldsymbol f}_N)
       +o_{P_d}(1),
\end{aligned}
\]
where the second equality follows since $\boldsymbol H_{\boldsymbol\theta_N}^{-1}\to\boldsymbol H^{-1}$ and $\overline{\boldsymbol H}_N^{-1}\overset{P_d}{\longrightarrow}\boldsymbol H^{-1}$
imply
$\|\overline{\boldsymbol H}_N^{-1}
       -\boldsymbol H_{\boldsymbol\theta_N}^{-1}\|=o_{P_d}(1)$,
together with the fact that $\sqrt n\,\widehat{\boldsymbol\Psi}_{\mathrm{GD}}
          (\boldsymbol\theta_N;\widehat{\boldsymbol f}_N)$ is $O_{P_d}(1)$ by
\eqref{eq:appendix-estimating-function-at-target-order}.
Finally, since $P_d(E_N)\to1$, the expansion above holds in probability under
the sampling design, and substituting \eqref{eq:appendix-estimating-function-at-target}
yields \eqref{eq:gd-linearization}.
\end{proof}

\begin{proof}[Asymptotic normality in Theorem~\ref{thm:appendix-estimator-clt}]
By \assumptionref{R1} and \assumptionref{R2}, Corollary~\ref{lem:appendix-fixed-residual-clt} applies
to $\boldsymbol r(\boldsymbol f_N^\circ,\boldsymbol\theta_N)$.
Thus, \assumptionref{M2} and Slutsky's theorem applied to
\eqref{eq:gd-linearization} imply
\eqref{eq:gd-clt}.
\end{proof}

\subsection{Estimation of the asymptotic covariance}
\label{app:gd-covariance-estimation}
\begin{proof}[Proof of Theorem~\ref{thm:appendix-covariance-consistency}]
To establish consistency of the ``sandwich'' covariance estimator, we first study convergence of $\widehat{\boldsymbol\Sigma}_{N}
     \{\boldsymbol r(\boldsymbol f_N^\circ,\boldsymbol\theta_N)\}$, then replace
the deterministic residuals by
$\boldsymbol r(\widehat{\boldsymbol f}_N,\widehat{\boldsymbol\theta}_{\mathrm{GD}})$,
and finally establish convergence of $P_N^\pi\nabla^2\ell_{\widehat{\boldsymbol\theta}_{\mathrm{GD}}}$ and its inverse. Throughout the proof below and the rest of the appendix, we omit the subscripts $\mathrm{HT}$ and
$\mathrm{SYG}$ from $\widehat{\boldsymbol\Sigma}_N$ and
$\widehat{\boldsymbol V}^{\mathrm{GD}}_N$ whenever a statement applies
to both estimators under their respective assumptions.

\emph{Step 1: convergence of $\widehat{\boldsymbol\Sigma}_{N}
     \{\boldsymbol r(\boldsymbol f_N^\circ,\boldsymbol\theta_N)\}$.}
Starting with $\widehat{\boldsymbol\Sigma}_{N,\mathrm{HT}}
     \{\boldsymbol r(\boldsymbol f_N^\circ,\boldsymbol\theta_N)\}$, Lemma~\ref{lem:appendix-covariance-variance} yields
\[
\begin{aligned}
 &E_d\left\|
   \widehat{\boldsymbol\Sigma}_{N,\mathrm{HT}}
     \{\boldsymbol r(\boldsymbol f_N^\circ,\boldsymbol\theta_N)\}
   -\boldsymbol\Sigma_N\{\boldsymbol r(\boldsymbol f_N^\circ,\boldsymbol\theta_N)\}
   \right\|_F^2\\
 &\leq\frac{8(1+c_2)^2}{c^4c_2^2}\left(\frac nN\right)^2
   \left\{\frac1N\max_{i\in U}
               \|\boldsymbol r_i(\boldsymbol f_N^\circ,\boldsymbol\theta_N)\|^2\right\}
   P_N\|\boldsymbol r(\boldsymbol f_N^\circ,\boldsymbol\theta_N)\|^2
   \longrightarrow0,
\end{aligned}
\]
where convergence is by \assumptionref{R1}, \assumptionref{R3}, and $n/N\to\lambda$.
For a fixed-size design, the same lemma applied to $\widehat{\boldsymbol\Sigma}_{N,\mathrm{SYG}}
     \{\boldsymbol r(\boldsymbol f_N^\circ,\boldsymbol\theta_N)\}$ implies
\[
\begin{aligned}
 &E_d\left\|
   \widehat{\boldsymbol\Sigma}_{N,\mathrm{SYG}}
     \{\boldsymbol r(\boldsymbol f_N^\circ,\boldsymbol\theta_N)\}
   -\boldsymbol\Sigma_N\{\boldsymbol r(\boldsymbol f_N^\circ,\boldsymbol\theta_N)\}
   \right\|_F^2\\
 &\leq\frac4{c^2c_2^2}\frac nN
   \left\{\frac1N\max_{i\in U}
               \|\boldsymbol r_i(\boldsymbol f_N^\circ,\boldsymbol\theta_N)\|^2\right\}
   \operatorname{tr}\left[
     \boldsymbol\Sigma_N\{\boldsymbol r(\boldsymbol f_N^\circ,\boldsymbol\theta_N)\}
   \right]
   \longrightarrow0,
\end{aligned}
\]
where convergence follows from \assumptionref{R1}, \assumptionref{R2}, and $n/N\to\lambda$.\footnote{We remark that \assumptionref{R3} is not needed for this convergence result, and, more generally, it is not invoked anywhere in the proof of consistency of $\widehat{\boldsymbol\Sigma}_{N,\mathrm{SYG}}.$} 

Thus, by Markov's inequality, for either estimator
$\widehat{\boldsymbol\Sigma}_N$, we have
\begin{equation}\label{eq:appendix-deterministic-residual-covariance-consistency}
 \left\|
   \widehat{\boldsymbol\Sigma}_N
      \{\boldsymbol r(\boldsymbol f_N^\circ,\boldsymbol\theta_N)\}
   -\boldsymbol\Sigma_N\{\boldsymbol r(\boldsymbol f_N^\circ,\boldsymbol\theta_N)\}
 \right\|_F=o_{P_d}(1).
\end{equation}

\emph{Step 2: convergence of $\boldsymbol r(\widehat{\boldsymbol f}_N,\widehat{\boldsymbol\theta}_{\mathrm{GD}})$.}
Let $r_N=n^{-1/4}$, and note that for all sufficiently large $N$, the ball
$\{\boldsymbol\theta\in\mathbb R^q:
  \|\boldsymbol\theta-\boldsymbol\theta_N\|\leq r_N\}$
is contained in $\Theta$ by \assumptionref{M1}.
First, we obtain the following preliminary convergence result
\begin{equation}\label{eq:appendix-local-hessian-squares}
\begin{aligned}
 \frac1N
   \sup_{\|\boldsymbol\theta-\boldsymbol\theta_N\|\leq r_N}
      P_N\|\nabla^2\ell_{\boldsymbol\theta}\|_F^2
 &\leq\frac2N P_N\|\nabla^2\ell_{\boldsymbol\theta_N}\|_F^2
   +\frac2N
   \sup_{\|\boldsymbol\theta-\boldsymbol\theta_N\|\leq r_N}
      P_N\|\nabla^2\ell_{\boldsymbol\theta}
              -\nabla^2\ell_{\boldsymbol\theta_N}\|_F^2\\
 &\leq2\left\{\frac1N\max_{i\in U}
        \|\nabla^2\ell_{\boldsymbol\theta_N}
                     (\widetilde{\boldsymbol x}_i,y_i)\|_F\right\}
        \operatorname{tr}(\boldsymbol H_{\boldsymbol\theta_N})\\
 &\quad+2\left\{
   \sup_{\|\boldsymbol\theta-\boldsymbol\theta_N\|\leq r_N}
      P_N\|\nabla^2\ell_{\boldsymbol\theta}
              -\nabla^2\ell_{\boldsymbol\theta_N}\|_F
       \right\}^2 \\
 &\longrightarrow0.
\end{aligned}
\end{equation}
The first inequality follows by adding and subtracting $\nabla^2\ell_{\boldsymbol\theta_N}$ and applying the triangle inequality;
the second inequality uses the fact that $P_N\|\nabla^2\ell_{\boldsymbol\theta_N}\|_F
 \leq P_N\operatorname{tr}(\nabla^2\ell_{\boldsymbol\theta_N})
 =\operatorname{tr}(\boldsymbol H_{\boldsymbol\theta_N})$, since the matrices $\nabla^2\ell_{\boldsymbol\theta_N}$ are positive semidefinite, together with the bound
$N^{-1}P_N a^2\leq(P_Na)^2$ for a collection of nonnegative scalars $a$; finally, convergence follows from \assumptionref{M2}, \assumptionref{M3} and \assumptionref{M4}. Next, on the event $\{\|\widehat{\boldsymbol\theta}_{\mathrm{GD}}
-\boldsymbol\theta_N\|\leq r_N\}$, we define
$\boldsymbol\theta_t=\boldsymbol\theta_N+
t(\widehat{\boldsymbol\theta}_{\mathrm{GD}}-\boldsymbol\theta_N)$,
and write

\begin{equation}\label{eq:appendix-gradient-difference-bound}
\setlength{\jot}{2pt}
\begin{aligned}
 &\bigl\|\nabla\ell_{\widehat{\boldsymbol\theta}_{\mathrm{GD}}}
        -\nabla\ell_{\boldsymbol\theta_N}\bigr\|_N^2 \\
 &= P_N\biggl\|\int_0^1
    \nabla^2\ell_{\boldsymbol\theta_t}
    (\widehat{\boldsymbol\theta}_{\mathrm{GD}}-\boldsymbol\theta_N)\,dt\biggr\|^2
 \qquad\text{\scriptsize (by the fundamental theorem of calculus)} \\
 &\leq P_N\int_0^1
    \bigl\|\nabla^2\ell_{\boldsymbol\theta_t}
    (\widehat{\boldsymbol\theta}_{\mathrm{GD}}-\boldsymbol\theta_N)\bigr\|^2\,dt
 \qquad\text{\scriptsize (by Jensen's inequality)} \\
 &\leq \bigl\|\widehat{\boldsymbol\theta}_{\mathrm{GD}}-\boldsymbol\theta_N\bigr\|^2
    \int_0^1 P_N\bigl\|\nabla^2\ell_{\boldsymbol\theta_t}\bigr\|_F^2\,dt
 \qquad\text{\scriptsize (by Cauchy--Schwarz)} \\
 &\leq \bigl\|\widehat{\boldsymbol\theta}_{\mathrm{GD}}-\boldsymbol\theta_N\bigr\|^2
    \sup_{\|\boldsymbol\theta-\boldsymbol\theta_N\|\leq r_N}
    P_N\bigl\|\nabla^2\ell_{\boldsymbol\theta}\bigr\|_F^2
 \qquad\text{\scriptsize (since $\|\boldsymbol\theta_t-\boldsymbol\theta_N\|\leq r_N$ on $\{\|\widehat{\boldsymbol\theta}_{\mathrm{GD}}
-\boldsymbol\theta_N\|\leq r_N\}$)} \\
 &= \bigl\{n\bigl\|\widehat{\boldsymbol\theta}_{\mathrm{GD}}-\boldsymbol\theta_N\bigr\|^2\bigr\}
    \frac{N}{n}
    \left\{\frac1N\sup_{\|\boldsymbol\theta-\boldsymbol\theta_N\|\leq r_N}
    P_N\bigl\|\nabla^2\ell_{\boldsymbol\theta}\bigr\|_F^2\right\} \\
 &\overset{P_d}{\longrightarrow} 0,
\end{aligned}
\end{equation}
where convergence follows since the first factor is $O_{P_d}(1)$ by
Theorem~\ref{thm:appendix-estimator-clt}, the second converges
to $\lambda^{-1}$, and the third tends to zero by
\eqref{eq:appendix-local-hessian-squares}.
Further, the event $\{\|\widehat{\boldsymbol\theta}_{\mathrm{GD}}
-\boldsymbol\theta_N\|\leq r_N\}$ has probability tending to one by
\eqref{eq:appendix-estimator-localization}. It follows that
\begin{equation}\label{eq:appendix-fitted-gradient-replacement}
 \bigl\|\nabla\ell_{\widehat{\boldsymbol\theta}_{\mathrm{GD}}}
                -\nabla\ell_{\boldsymbol\theta_N}\bigr\|_N
 =o_{P_d}(1).
\end{equation}
Thus, by the triangle inequality,
\begin{equation}\label{eq:appendix-residual-replacement-l2}
\begin{aligned}
 &\left\|
   \boldsymbol r(\widehat{\boldsymbol f}_N,\widehat{\boldsymbol\theta}_{\mathrm{GD}})
   -\boldsymbol r(\boldsymbol f_N^\circ,\boldsymbol\theta_N)
 \right\|_N\leq\bigl\|\nabla\ell_{\widehat{\boldsymbol\theta}_{\mathrm{GD}}}
                -\nabla\ell_{\boldsymbol\theta_N}\bigr\|_N
       +\|\widehat{\boldsymbol f}_N-\boldsymbol f_N^\circ\|_N
 =o_{P_d}(1),
\end{aligned}
\end{equation}
where the last equality is by \eqref{eq:appendix-fitted-gradient-replacement}
and \assumptionref{S}.

\emph{Step 3: convergence of $\widehat{\boldsymbol\Sigma}_N
   \{\boldsymbol r(\widehat{\boldsymbol f}_N,\widehat{\boldsymbol\theta}_{\mathrm{GD}})\}$.}
We now show that
\begin{equation}\label{eq:appendix-residual-covariance-replacement}
 \left\|
 \widehat{\boldsymbol\Sigma}_N
   \{\boldsymbol r(\widehat{\boldsymbol f}_N,\widehat{\boldsymbol\theta}_{\mathrm{GD}})\}
 -\widehat{\boldsymbol\Sigma}_N
   \{\boldsymbol r(\boldsymbol f_N^\circ,\boldsymbol\theta_N)\}
 \right\|_F=o_{P_d}(1)
\end{equation}
for either estimator.

Starting with $\widehat{\boldsymbol\Sigma}_{N,\mathrm{HT}}$,  we apply
Lemma~\ref{lem:appendix-loss-quadratic-continuity} to the fitted
residuals $\boldsymbol r(\widehat{\boldsymbol f}_N,
\widehat{\boldsymbol\theta}_{\mathrm{GD}})$ and the deterministic residuals
$\boldsymbol r(\boldsymbol f_N^\circ,\boldsymbol\theta_N)$ to obtain
\[
\begin{aligned}
 &\left\|
   \widehat{\boldsymbol\Sigma}_{N,\mathrm{HT}}
     \{\boldsymbol r(\widehat{\boldsymbol f}_N,
                     \widehat{\boldsymbol\theta}_{\mathrm{GD}})\}
   -\widehat{\boldsymbol\Sigma}_{N,\mathrm{HT}}
     \{\boldsymbol r(\boldsymbol f_N^\circ,\boldsymbol\theta_N)\}
 \right\|_F\\
 &\leq \frac{n(1+c_2)}{Nc^2c_2}
 \bigl\|\boldsymbol r(\widehat{\boldsymbol f}_N,
                      \widehat{\boldsymbol\theta}_{\mathrm{GD}})
       -\boldsymbol r(\boldsymbol f_N^\circ,\boldsymbol\theta_N)\bigr\|_N
 \left\{
   \bigl\|\boldsymbol r(\widehat{\boldsymbol f}_N,
                        \widehat{\boldsymbol\theta}_{\mathrm{GD}})\bigr\|_N
   +\bigl\|\boldsymbol r(\boldsymbol f_N^\circ,\boldsymbol\theta_N)\bigr\|_N
 \right\}\\
 &=o_{P_d}(1).
\end{aligned}
\]
In the above, the $o_{P_d}(1)$   statement follows from the following: (i) $\bigl\|\boldsymbol r(\widehat{\boldsymbol f}_N,
                      \widehat{\boldsymbol\theta}_{\mathrm{GD}})
       -\boldsymbol r(\boldsymbol f_N^\circ,\boldsymbol\theta_N)\bigr\|_N$ is $o_{P_d}(1)$
by \eqref{eq:appendix-residual-replacement-l2}, (ii) $\bigl\|\boldsymbol r(\boldsymbol f_N^\circ,\boldsymbol\theta_N)\bigr\|_N$ is $O(1)$ by \assumptionref{R3}, (iii) $\bigl\|\boldsymbol r(\widehat{\boldsymbol f}_N,
                        \widehat{\boldsymbol\theta}_{\mathrm{GD}})\bigr\|_N$ is
$O_{P_d}(1)$ by (i), (ii) and the triangle inequality, and (iv) $n/N\to\lambda$.

Next, we consider $\widehat{\boldsymbol\Sigma}_{N,\mathrm{SYG}}$.
Applying the trace bound \eqref{eq:appendix-syg-trace-bound} of
Lemma~\ref{lem:appendix-loss-quadratic-continuity} to the fitted and deterministic residuals yields
\[
\begin{aligned}
 &\left\|
   \widehat{\boldsymbol\Sigma}_{N,\mathrm{SYG}}
     \{\boldsymbol r(\widehat{\boldsymbol f}_N,
                     \widehat{\boldsymbol\theta}_{\mathrm{GD}})\}
   -\widehat{\boldsymbol\Sigma}_{N,\mathrm{SYG}}
     \{\boldsymbol r(\boldsymbol f_N^\circ,\boldsymbol\theta_N)\}
 \right\|_F\\
 &\leq
 \underbrace{
   \left[\operatorname{tr}\!\left\{
     \widehat{\boldsymbol\Sigma}_{N,\mathrm{SYG}}
     \bigl(\boldsymbol r(\widehat{\boldsymbol f}_N,
                         \widehat{\boldsymbol\theta}_{\mathrm{GD}})
          -\boldsymbol r(\boldsymbol f_N^\circ,\boldsymbol\theta_N)\bigr)
   \right\}\right]^{1/2}
 }_{A}\\
 &\quad\times\underbrace{
   \left(
     \left[\operatorname{tr}\!\left\{
       \widehat{\boldsymbol\Sigma}_{N,\mathrm{SYG}}
       \{\boldsymbol r(\widehat{\boldsymbol f}_N,
                       \widehat{\boldsymbol\theta}_{\mathrm{GD}})\}
     \right\}\right]^{1/2}
     +\left[\operatorname{tr}\!\left\{
       \widehat{\boldsymbol\Sigma}_{N,\mathrm{SYG}}
       \{\boldsymbol r(\boldsymbol f_N^\circ,\boldsymbol\theta_N)\}
     \right\}\right]^{1/2}
   \right)
 }_{B}.
\end{aligned}
\]
We now bound $A$ and $B$. For $A$, \eqref{eq:appendix-syg-quadratic-bound} applied to the difference of residuals yields
\[
\begin{aligned}
 &\left[\operatorname{tr}\!\left\{
   \widehat{\boldsymbol\Sigma}_{N,\mathrm{SYG}}
   \bigl(\boldsymbol r(\widehat{\boldsymbol f}_N,
                       \widehat{\boldsymbol\theta}_{\mathrm{GD}})
        -\boldsymbol r(\boldsymbol f_N^\circ,\boldsymbol\theta_N)\bigr)
 \right\}\right]^{1/2}\leq
 \left\{\frac{n(1+c_2)}{Nc^2c_2}\right\}^{1/2}
 \bigl\|\boldsymbol r(\widehat{\boldsymbol f}_N,
                      \widehat{\boldsymbol\theta}_{\mathrm{GD}})
       -\boldsymbol r(\boldsymbol f_N^\circ,\boldsymbol\theta_N)\bigr\|_N
 =o_{P_d}(1),
\end{aligned}
\]
where the $o_{P_d}(1)$ statement follows from
\eqref{eq:appendix-residual-replacement-l2} and $n/N\to\lambda$.
For the second summand in $B$, Step~1 and \assumptionref{R2}, together with continuity
of the square root, imply $\left[\operatorname{tr}\!\left\{
   \widehat{\boldsymbol\Sigma}_{N,\mathrm{SYG}}
   \{\boldsymbol r(\boldsymbol f_N^\circ,\boldsymbol\theta_N)\}
 \right\}\right]^{1/2}
 \overset{P_d}{\longrightarrow}\{\operatorname{tr}(\boldsymbol\Sigma)\}^{1/2}$.
To bound the first summand of $B$, recall from
\eqref{eq:appendix-syg-quadratic-bound} that, for any residual
collection $\boldsymbol r$, one can write
$\left[\operatorname{tr}\{
   \widehat{\boldsymbol\Sigma}_{N,\mathrm{SYG}}(\boldsymbol r)
 \}\right]^{1/2}
 =
 \left\|
   \left(
     \sqrt{\frac{n\,\delta_i\delta_j(-\Delta_{ij})}
                {2N^2\pi_{ij}}}
     \left(\frac{\boldsymbol r_i}{\pi_i}
          -\frac{\boldsymbol r_j}{\pi_j}\right)
   \right)_{\substack{i,j\in U\\i\ne j}}
 \right\|$. Thus, the triangle inequality can be applied to obtain
\[
\begin{aligned}
 &\left[\operatorname{tr}\!\left\{
   \widehat{\boldsymbol\Sigma}_{N,\mathrm{SYG}}
   \{\boldsymbol r(\widehat{\boldsymbol f}_N,
                   \widehat{\boldsymbol\theta}_{\mathrm{GD}})\}
 \right\}\right]^{1/2}\\ &\leq
 \left[\operatorname{tr}\!\left\{
   \widehat{\boldsymbol\Sigma}_{N,\mathrm{SYG}}
   \{\boldsymbol r(\boldsymbol f_N^\circ,\boldsymbol\theta_N)\}
 \right\}\right]^{1/2}
 +\left[\operatorname{tr}\!\left\{
   \widehat{\boldsymbol\Sigma}_{N,\mathrm{SYG}}
   \bigl(\boldsymbol r(\widehat{\boldsymbol f}_N,
                       \widehat{\boldsymbol\theta}_{\mathrm{GD}})
        -\boldsymbol r(\boldsymbol f_N^\circ,\boldsymbol\theta_N)\bigr)
 \right\}\right]^{1/2}\\
 &=O_{P_d}(1)+o_{P_d}(1)=O_{P_d}(1).
\end{aligned}
\]
Thus, $B$ is $O_{P_d}(1)$. Since $A$ is
$o_{P_d}(1)$, the product of the two is $o_{P_d}(1)$, which proves \eqref{eq:appendix-residual-covariance-replacement} for $\widehat{\boldsymbol\Sigma}_{N,\mathrm{SYG}}$.

\emph{Step 4: convergence of $(P_N^\pi\nabla^2\ell_{\widehat{\boldsymbol\theta}_{\mathrm{GD}}})^{-1}$.}
Note that, by the triangle inequality,
\[
\begin{aligned}
 &\left\|
   \widehat{\boldsymbol\Sigma}_N
   \{\boldsymbol r(\widehat{\boldsymbol f}_N,
                   \widehat{\boldsymbol\theta}_{\mathrm{GD}})\}
   -\boldsymbol\Sigma
 \right\|_F\\
 &\leq
 \left\|
   \widehat{\boldsymbol\Sigma}_N
   \{\boldsymbol r(\widehat{\boldsymbol f}_N,
                   \widehat{\boldsymbol\theta}_{\mathrm{GD}})\}
   -\widehat{\boldsymbol\Sigma}_N
   \{\boldsymbol r(\boldsymbol f_N^\circ,\boldsymbol\theta_N)\}
 \right\|_F+
 \left\|
   \widehat{\boldsymbol\Sigma}_N
   \{\boldsymbol r(\boldsymbol f_N^\circ,\boldsymbol\theta_N)\}
   -\boldsymbol\Sigma_N
   \{\boldsymbol r(\boldsymbol f_N^\circ,\boldsymbol\theta_N)\}
 \right\|_F\\
 &\quad +\left\|
   \boldsymbol\Sigma_N
   \{\boldsymbol r(\boldsymbol f_N^\circ,\boldsymbol\theta_N)\}
   -\boldsymbol\Sigma
 \right\|_F\\
 &=o_{P_d}(1) + o_{P_d}(1) + o(1) = o_{P_d}(1),
\end{aligned}
\]
where the first equality follows since the first term is $o_{P_d}(1)$ by \eqref{eq:appendix-residual-covariance-replacement},
the second is $o_{P_d}(1)$ by
\eqref{eq:appendix-deterministic-residual-covariance-consistency}, and the third
tends to zero by \assumptionref{R2}. Hence, for either estimator,
\begin{equation}\label{eq:appendix-fitted-residual-covariance-consistency}
 \widehat{\boldsymbol\Sigma}_N
 \{\boldsymbol r(\widehat{\boldsymbol f}_N,
                 \widehat{\boldsymbol\theta}_{\mathrm{GD}})\}
 \overset{P_d}{\longrightarrow}\boldsymbol\Sigma.
\end{equation}
We now turn to showing convergence of $(P_N^\pi\nabla^2\ell_{\widehat{\boldsymbol\theta}_{\mathrm{GD}}})^{-1}$.
By \eqref{eq:appendix-estimator-localization},
we have $P_d\!\left\{
   \|\widehat{\boldsymbol\theta}_{\mathrm{GD}}-\boldsymbol\theta_N\|
   \leq n^{-1/4}
 \right\}{\,\longrightarrow 1}$. Thus, by \eqref{eq:appendix-hessian-shrinking},
\begin{equation}\label{eq:appendix-fitted-hessian-convergence}
 P_N^\pi\nabla^2\ell_{\widehat{\boldsymbol\theta}_{\mathrm{GD}}}
 \overset{P_d}{\longrightarrow}\boldsymbol H.
\end{equation}
Since $\boldsymbol H$ is positive definite by assumption, $P_N^\pi\nabla^2\ell_{\widehat{\boldsymbol\theta}_{\mathrm{GD}}}$ is
nonsingular with probability tending to one. By continuity of matrix inversion
at $\boldsymbol H$, we then have\footnote{Note that W.L.O.G. we can set the inverse to be zero on the samples for which $P_N^\pi\nabla^2\ell_{\widehat{\boldsymbol\theta}_{\mathrm{GD}}}$ is
singular.}
\begin{equation}\label{eq:appendix-fitted-inverse-hessian-convergence}
 \left(P_N^\pi\nabla^2\ell_{\widehat{\boldsymbol\theta}_{\mathrm{GD}}}\right)^{-1}
 \overset{P_d}{\longrightarrow}\boldsymbol H^{-1}.
\end{equation}
Once again by continuity, combined with \eqref{eq:appendix-fitted-residual-covariance-consistency} and \eqref{eq:appendix-fitted-inverse-hessian-convergence}, we obtain
\[
 \widehat{\boldsymbol V}^{\mathrm{GD}}_N
 \overset{P_d}{\longrightarrow}
 \boldsymbol H^{-1}\boldsymbol\Sigma\boldsymbol H^{-1}.
\]
This proves \eqref{eq:gd-syg-covariance-consistency} and
\eqref{eq:gd-ht-covariance-consistency}.
\end{proof}

\subsection{Large sample results from design-optimal empirical risk minimization}
\label{app:design-optimal-erm-results}
Here, we prove Theorem~\ref{thm:erm-inference}. First, we establish
uniform convergence of the design-optimal empirical risks, as defined in
\eqref{eq:gd-design-optimal-empirical-risk}. We then characterize the kernel
of $\boldsymbol C_N$ defined in \eqref{eq:design-covariance-matrix}. To compare the fitted
working model with the population risk minimizer, we project the
predictions of both working models onto the orthogonal complement of this kernel, which aligns with the way we defined well-separation in \assumptionref{W}.
Then, using uniform convergence and our notion of well-separation,
we show that the distance between these projections converges to
zero in design probability. Finally, we show that this type of ``projected
stability'' suffices for asymptotic linearity, asymptotic normality,
and consistent covariance estimation. 

\subsubsection{Uniform convergence of the design-optimal empirical risks}
\label{app:uniform-design-optimal-empirical-risks}

We first establish an auxiliary result that we use in the uniform convergence proof.

\begin{lemma}
\label{lem:appendix-uniform-covariance}
Let $\boldsymbol v=(\boldsymbol v_i)_{i\in U}$ be a deterministic
collection of vectors in $\mathbb R^q$. Suppose \assumptionref{D1}--\assumptionref{D4*} hold and the deterministic classes
$\mathcal F_N$ have covering numbers satisfying the condition in \assumptionref{F1}.
Also assume that
\begin{equation} \label{eq:appendix-uniform-residual-bounds}
 \sup_{\boldsymbol f\in\mathcal F_N}
       \|\boldsymbol v-\boldsymbol f\|_N^2=O(1),
 \qquad
 \frac1N\sup_{\boldsymbol f\in\mathcal F_N}
       \max_{i\in U}
       \|\boldsymbol v_i-\boldsymbol f(\boldsymbol x_i)\|^2 = o(1).
\end{equation}
Then
\begin{equation}\label{eq:appendix-uniform-covariance}
 \sup_{\boldsymbol f\in\mathcal F_N}
 \left\|\widehat{\boldsymbol\Sigma}_N
                  \{\boldsymbol v-\boldsymbol f\}
        -\boldsymbol\Sigma_N\{\boldsymbol v-\boldsymbol f\}\right\|_F
 =o_{P_d}(1)
\end{equation}
for $\widehat{\boldsymbol\Sigma}_N=\widehat{\boldsymbol\Sigma}_{N,\mathrm{HT}}$.
If the sampling design has fixed size, \eqref{eq:appendix-uniform-covariance}
also holds for $\widehat{\boldsymbol\Sigma}_N=\widehat{\boldsymbol\Sigma}_{N,\mathrm{SYG}}$.
\end{lemma}

\begin{proof}
\emph{Step 1: convergence of the mean squared error of
$\widehat{\boldsymbol\Sigma}_N\{\boldsymbol v-\boldsymbol f\}$.}
We first show that
\begin{equation}\label{eq:appendix-uniform-covariance-mean-square}
 \sup_{\boldsymbol f\in\mathcal F_N}E_d
 \left\|\widehat{\boldsymbol\Sigma}_N\{\boldsymbol v-\boldsymbol f\}
       -\boldsymbol\Sigma_N\{\boldsymbol v-\boldsymbol f\}\right\|_F^2
 \longrightarrow0
\end{equation}
for either estimator.

Starting with $\widehat{\boldsymbol\Sigma}_{N,\mathrm{HT}}$, applying
\eqref{eq:appendix-ht-covariance-mse-bound} from Lemma~\ref{lem:appendix-covariance-variance} to the deterministic collection
$(\boldsymbol v_i-\boldsymbol f(\boldsymbol x_i))_{i\in U}$ and taking the
supremum over $\boldsymbol f\in\mathcal F_N$ yields
\[
\begin{aligned}
 &\sup_{\boldsymbol f\in\mathcal F_N}E_d
 \left\|\widehat{\boldsymbol\Sigma}_{N,\mathrm{HT}}\{\boldsymbol v-\boldsymbol f\}
        -\boldsymbol\Sigma_N\{\boldsymbol v-\boldsymbol f\}\right\|_F^2\\
 &\leq\frac{8(1+c_2)^2}{c^4c_2^2}\left(\frac nN\right)^2
       \left\{\frac1N\sup_{\boldsymbol f\in\mathcal F_N}
                   \max_{i\in U}\|\boldsymbol v_i-\boldsymbol f(\boldsymbol x_i)\|^2\right\}
       \sup_{\boldsymbol f\in\mathcal F_N}P_N\|\boldsymbol v-\boldsymbol f\|^2
 \longrightarrow0,
\end{aligned}
\]
where convergence follows from \eqref{eq:appendix-uniform-residual-bounds} and $n/N \rightarrow \lambda$.

For $\widehat{\boldsymbol\Sigma}_{N,\mathrm{SYG}}$ under a fixed-size design,
the bound \eqref{eq:appendix-syg-covariance-mse-bound} from Lemma~\ref{lem:appendix-covariance-variance} applied to $(\boldsymbol v_i-\boldsymbol f(\boldsymbol x_i))_{i\in U}$ depends on $\operatorname{tr}[\boldsymbol\Sigma_N\{\boldsymbol v-\boldsymbol f\}]$.
To bound this quantity, note that, for each $\boldsymbol f\in\mathcal F_N$, we have
\[
 \operatorname{tr}[\boldsymbol\Sigma_N\{\boldsymbol v-\boldsymbol f\}]
 =E_d\operatorname{tr}[\widehat{\boldsymbol\Sigma}_{N,\mathrm{SYG}}
                                    \{\boldsymbol v-\boldsymbol f\}]
\leq\frac{n(1+c_2)}{Nc^2c_2}P_N\|\boldsymbol v-\boldsymbol f\|^2,
\]
where the equality is by design unbiasedness of the estimator and the inequality is by \eqref{eq:appendix-syg-quadratic-bound}.
Substituting this inequality into \eqref{eq:appendix-syg-covariance-mse-bound}
yields
\[
\begin{aligned}
 &\sup_{\boldsymbol f\in\mathcal F_N}E_d
 \left\|\widehat{\boldsymbol\Sigma}_{N,\mathrm{SYG}}\{\boldsymbol v-\boldsymbol f\}
        -\boldsymbol\Sigma_N\{\boldsymbol v-\boldsymbol f\}\right\|_F^2\\
 &\leq\frac{4(1+c_2)}{c^4c_2^3}\left(\frac nN\right)^2
       \left\{\frac1N\sup_{\boldsymbol f\in\mathcal F_N}
                   \max_{i\in U}\|\boldsymbol v_i-\boldsymbol f(\boldsymbol x_i)\|^2\right\}
       \sup_{\boldsymbol f\in\mathcal F_N}P_N\|\boldsymbol v-\boldsymbol f\|^2
 \longrightarrow0,
\end{aligned}
\]
where convergence follows again from  \eqref{eq:appendix-uniform-residual-bounds} and $n/N \rightarrow \lambda$. This proves \eqref{eq:appendix-uniform-covariance-mean-square}
for $\widehat{\boldsymbol\Sigma}_{N,\mathrm{HT}}$ and, for fixed-size designs,
$\widehat{\boldsymbol\Sigma}_{N,\mathrm{SYG}}$.

\emph{Step 2: uniform convergence of $\widehat{\boldsymbol\Sigma}_N
\{\boldsymbol v-\boldsymbol f\}$ over $\mathcal F_N$.}
For any deterministic $\boldsymbol f,\boldsymbol g\in\mathcal F_N$,
we have
\[
\begin{aligned}
 &\left\|\boldsymbol\Sigma_N\{\boldsymbol v-\boldsymbol f\}
       -\boldsymbol\Sigma_N\{\boldsymbol v-\boldsymbol g\}\right\|_F\\
 &=\left\|E_d\!\left[
       \widehat{\boldsymbol\Sigma}_N\{\boldsymbol v-\boldsymbol f\}
       -\widehat{\boldsymbol\Sigma}_N\{\boldsymbol v-\boldsymbol g\}
       \right]\right\|_F
 \qquad\text{\scriptsize (by design unbiasedness)}\\
 &\leq E_d\!\left\|
       \widehat{\boldsymbol\Sigma}_N\{\boldsymbol v-\boldsymbol f\}
       -\widehat{\boldsymbol\Sigma}_N\{\boldsymbol v-\boldsymbol g\}
       \right\|_F
 \qquad\text{\scriptsize (by the triangle inequality)}\\
 &\leq\frac{n(1+c_2)}{Nc^2c_2}\|\boldsymbol f-\boldsymbol g\|_N
       \bigl(\|\boldsymbol v-\boldsymbol f\|_N
            +\|\boldsymbol v-\boldsymbol g\|_N\bigr)
 \qquad\text{\scriptsize (by \eqref{eq:appendix-covariance-estimator-continuity} in Lemma~\ref{lem:appendix-loss-quadratic-continuity})}\\
 &\leq\frac{2n(1+c_2)}{Nc^2c_2}
       \sup_{\boldsymbol h\in\mathcal F_N}
       \|\boldsymbol v-\boldsymbol h\|_N\,
       \|\boldsymbol f-\boldsymbol g\|_N.
\end{aligned}
\]
By the first assumption in \eqref{eq:appendix-uniform-residual-bounds} and $n/N \rightarrow \lambda$,
the last expression is at most $C\|\boldsymbol f-\boldsymbol g\|_N$
for some deterministic $C<\infty$ and all sufficiently large $N$.
Further, by \eqref{eq:appendix-covariance-estimator-continuity}, the last two inequalities above also apply to $\widehat{\boldsymbol\Sigma}_N\{\boldsymbol v-\boldsymbol f\}
       -\widehat{\boldsymbol\Sigma}_N\{\boldsymbol v-\boldsymbol g\}$. Hence, for the same $C<\infty$, for all sufficiently large $N$
and all $\boldsymbol f,\boldsymbol g\in\mathcal F_N$,
\begin{equation}\label{eq:appendix-covariance-lipschitz-bounds}
\begin{aligned}
 \left\|\boldsymbol\Sigma_N\{\boldsymbol v-\boldsymbol f\}
       -\boldsymbol\Sigma_N\{\boldsymbol v-\boldsymbol g\}\right\|_F
 &\leq C\|\boldsymbol f-\boldsymbol g\|_N,\\
 \left\|\widehat{\boldsymbol\Sigma}_N\{\boldsymbol v-\boldsymbol f\}
       -\widehat{\boldsymbol\Sigma}_N\{\boldsymbol v-\boldsymbol g\}\right\|_F
 &\leq C\|\boldsymbol f-\boldsymbol g\|_N,
\end{aligned}
\end{equation}
where the second inequality holds on every sample. Now fix $\epsilon>0$ and choose $s\in(0,1)$ such that $2Cs<\epsilon/2$.
By the condition on the covering number in \assumptionref{F1},
$M_s=\sup_N\mathcal N(\mathcal F_N,\|\cdot\|_N,s)<\infty$.  We can then fix a deterministic $s$-cover of
$\mathcal F_N$ with centers
$\boldsymbol f_{N,1},\ldots,\boldsymbol f_{N,m_N}\in\mathcal F_N$
and $m_N\leq M_s$. By definition of an $s$-cover, for every
$\boldsymbol f\in\mathcal F_N$ there exists an index
$k\in\{1,\ldots,m_N\}$ such that
$\|\boldsymbol f-\boldsymbol f_{N,k}\|_N\leq s$.
For such a $k$, the triangle inequality and \eqref{eq:appendix-covariance-lipschitz-bounds} yield, for sufficiently large $N$,
\[
\begin{aligned}
 &\left\|\widehat{\boldsymbol\Sigma}_N\{\boldsymbol v-\boldsymbol f\}
          -\boldsymbol\Sigma_N\{\boldsymbol v-\boldsymbol f\}\right\|_F\\
 &\leq\left\|\widehat{\boldsymbol\Sigma}_N\{\boldsymbol v-\boldsymbol f\}
          -\widehat{\boldsymbol\Sigma}_N\{\boldsymbol v-\boldsymbol f_{N,k}\}\right\|_F
      +\left\|\widehat{\boldsymbol\Sigma}_N\{\boldsymbol v-\boldsymbol f_{N,k}\}
          -\boldsymbol\Sigma_N\{\boldsymbol v-\boldsymbol f_{N,k}\}\right\|_F\\
 &\quad +\left\|\boldsymbol\Sigma_N\{\boldsymbol v-\boldsymbol f_{N,k}\}
          -\boldsymbol\Sigma_N\{\boldsymbol v-\boldsymbol f\}\right\|_F\\
 &\leq2Cs+\max_{1\leq k\leq m_N}
       \left\|\widehat{\boldsymbol\Sigma}_N\{\boldsymbol v-\boldsymbol f_{N,k}\}
          -\boldsymbol\Sigma_N\{\boldsymbol v-\boldsymbol f_{N,k}\}\right\|_F.
\end{aligned}
\]
Clearly, the last bound
is independent of $\boldsymbol f$, so it also holds for the supremum over
$\mathcal F_N$. Thus, 
\[
\begin{aligned}
 P_d\!\left\{\sup_{\boldsymbol f\in\mathcal F_N}
 \left\|\widehat{\boldsymbol\Sigma}_N\{\boldsymbol v-\boldsymbol f\}
          -\boldsymbol\Sigma_N\{\boldsymbol v-\boldsymbol f\}\right\|_F
                  >\epsilon\right\}
 &\leq\sum_{k=1}^{m_N}P_d\!\left\{
 \left\|\widehat{\boldsymbol\Sigma}_N\{\boldsymbol v-\boldsymbol f_{N,k}\}
          -\boldsymbol\Sigma_N\{\boldsymbol v-\boldsymbol f_{N,k}\}\right\|_F
                  >\epsilon/2\right\}\\
 &\leq\frac{4M_s}{\epsilon^2}
       \sup_{\boldsymbol f\in\mathcal F_N}E_d
 \left\|\widehat{\boldsymbol\Sigma}_N\{\boldsymbol v-\boldsymbol f\}
          -\boldsymbol\Sigma_N\{\boldsymbol v-\boldsymbol f\}\right\|_F^2
 \longrightarrow0.
\end{aligned}
\]
The first inequality above is by $2Cs<\epsilon/2$ and the union bound, and the
second is by Markov and $m_N\leq M_s$. Finally, the convergence statement follows from
\eqref{eq:appendix-uniform-covariance-mean-square}. We then have the desired result in
\eqref{eq:appendix-uniform-covariance}.
\end{proof}

\begin{theorem}
\label{thm:appendix-uniform-design-loss}
Suppose \assumptionref{D1}--\assumptionref{D4*}, \assumptionref{M1}--\assumptionref{M4}, \assumptionref{F1}, \assumptionref{U1}, \assumptionref{U2}, and \assumptionref{P}
hold. For a general sampling design,
\begin{equation}\label{eq:appendix-uniform-ht-risk}
 \sup_{\boldsymbol f\in\mathcal F_N}
 \bigl|\widehat R^{\mathrm{GD}}_{\mathrm{HT}}(\boldsymbol f)
                    -R^{\mathrm{GD}}(\boldsymbol f)\bigr|
 =o_{P_d}(1).
\end{equation}
If the design has fixed size, then
\begin{equation}\label{eq:appendix-uniform-syg-risk}
 \sup_{\boldsymbol f\in\mathcal F_N}
 \bigl|\widehat R^{\mathrm{GD}}_{\mathrm{SYG}}(\boldsymbol f)
                    -R^{\mathrm{GD}}(\boldsymbol f)\bigr|
 =o_{P_d}(1).
\end{equation}
\end{theorem}

\begin{proof}
\emph{Step 1: uniform convergence of
$\operatorname{tr}\!\left[
       \boldsymbol H_{\boldsymbol\theta_N}^{-1}
       \widehat{\boldsymbol\Sigma}_N\{\boldsymbol r(\boldsymbol f,\boldsymbol\theta_N)\}
       \boldsymbol H_{\boldsymbol\theta_N}^{-1}\right]$.}
We first apply Lemma~\ref{lem:appendix-uniform-covariance} to the collection
$\boldsymbol v_i=\nabla\ell_{\boldsymbol\theta_N}(\widetilde{\boldsymbol x}_i,y_i)$,
$i\in U$, noting that the two conditions in \eqref{eq:appendix-uniform-residual-bounds} hold by \assumptionref{U1} and \assumptionref{U2},
respectively. By doing so, we obtain
\begin{equation}\label{eq:appendix-uniform-residual-covariance-at-target}
 \sup_{\boldsymbol f\in\mathcal F_N}
 \left\|\widehat{\boldsymbol\Sigma}_N\{\boldsymbol r(\boldsymbol f,\boldsymbol\theta_N)\}
       -\boldsymbol\Sigma_N\{\boldsymbol r(\boldsymbol f,\boldsymbol\theta_N)\}
 \right\|_F=o_{P_d}(1).
\end{equation}
Using the definition in \eqref{eq:gd-design-optimal-risk}, we then have
\begin{equation}\label{eq:appendix-uniform-risk-at-target}
\begin{aligned}
 &\sup_{\boldsymbol f\in\mathcal F_N}
 \left|\operatorname{tr}\!\left[
       \boldsymbol H_{\boldsymbol\theta_N}^{-1}
       \widehat{\boldsymbol\Sigma}_N\{\boldsymbol r(\boldsymbol f,\boldsymbol\theta_N)\}
       \boldsymbol H_{\boldsymbol\theta_N}^{-1}\right]
       -R^{\mathrm{GD}}(\boldsymbol f)\right|\\
 &=\sup_{\boldsymbol f\in\mathcal F_N}
 \left|\operatorname{tr}\!\left[
       \boldsymbol H_{\boldsymbol\theta_N}^{-1}
       \left\{\widehat{\boldsymbol\Sigma}_N\{\boldsymbol r(\boldsymbol f,\boldsymbol\theta_N)\}
              -\boldsymbol\Sigma_N\{\boldsymbol r(\boldsymbol f,\boldsymbol\theta_N)\}\right\}
       \boldsymbol H_{\boldsymbol\theta_N}^{-1}\right]\right|\\
 &\leq \sqrt q\,\|\boldsymbol H_{\boldsymbol\theta_N}^{-1}\|^2
       \sup_{\boldsymbol f\in\mathcal F_N}
       \left\|\widehat{\boldsymbol\Sigma}_N\{\boldsymbol r(\boldsymbol f,\boldsymbol\theta_N)\}
             -\boldsymbol\Sigma_N\{\boldsymbol r(\boldsymbol f,\boldsymbol\theta_N)\}
       \right\|_F \\
 &=o_{P_d}(1),
\end{aligned}
\end{equation}
where the inequality uses $|\operatorname{tr}(\boldsymbol B)|\leq\sqrt q\|\boldsymbol B\|_F$
and $\|\boldsymbol A\boldsymbol B\boldsymbol A\|_F
\leq\|\boldsymbol A\|^2\|\boldsymbol B\|_F$, and the  $o_{P_d}(1)$ follows from
\eqref{eq:appendix-uniform-residual-covariance-at-target}, the fact that $q$ is fixed and
$\|\boldsymbol H_{\boldsymbol\theta_N}^{-1}\|=O(1)$ by \assumptionref{M2}.

\emph{Step 2: convergence of $\nabla\ell_{\widetilde{\boldsymbol\theta}}$
and $(P_N^\pi\nabla^2\ell_{\widetilde{\boldsymbol\theta}})^{-1}$.}
Let $r_N=n^{-1/4}$. Since $\sqrt n r_N=n^{1/4}\to\infty$ and
$\sqrt n\|\widetilde{\boldsymbol\theta}-\boldsymbol\theta_N\|=O_{P_d}(1)$ by \assumptionref{P},
\begin{equation}\label{eq:appendix-preliminary-estimate-localization}
 P_d\!\left\{\|\widetilde{\boldsymbol\theta}-\boldsymbol\theta_N\|>r_N\right\}
 \longrightarrow0.
\end{equation}
Due to the above, on the event
$\{\|\widetilde{\boldsymbol\theta}-\boldsymbol\theta_N\|\leq r_N\}$,
we can apply \eqref{eq:appendix-gradient-difference-bound} with $\widetilde{\boldsymbol\theta}$
in place of $\widehat{\boldsymbol\theta}_{\mathrm{GD}}$ to obtain
\begin{equation}\label{eq:appendix-preliminary-gradient-consistency}
 \|\nabla\ell_{\widetilde{\boldsymbol\theta}}-\nabla\ell_{\boldsymbol\theta_N}\|_N^2
 \leq
 \bigl\{n\|\widetilde{\boldsymbol\theta}-\boldsymbol\theta_N\|^2\bigr\}
 \frac Nn
 \left\{\frac1N\sup_{\|\boldsymbol\theta-\boldsymbol\theta_N\|\leq r_N}
                 P_N\|\nabla^2\ell_{\boldsymbol\theta}\|_F^2\right\}=o_{P_d}(1),
\end{equation}
where the $o_{P_d}(1)$ statement follows since the first factor is $O_{P_d}(1)$ by \assumptionref{P}, the second tends to $\lambda^{-1}$,
and the third tends to zero by \eqref{eq:appendix-local-hessian-squares}.
Likewise, \eqref{eq:appendix-preliminary-estimate-localization} and \eqref{eq:appendix-hessian-shrinking} imply that
$P_N^\pi\nabla^2\ell_{\widetilde{\boldsymbol\theta}}
 \overset{P_d}{\longrightarrow}\boldsymbol H$.
Since $\boldsymbol H$ is positive definite, the probability that
$P_N^\pi\nabla^2\ell_{\widetilde{\boldsymbol\theta}}$ is singular tends to zero.\footnote{As in the proof of Theorem~\ref{thm:appendix-covariance-consistency}, on
this event, we can set $(P_N^\pi\nabla^2\ell_{\widetilde{\boldsymbol\theta}})^{-1}$ equal to zero, which also sets the design-optimal empirical risk, as defined in \eqref{eq:gd-design-optimal-empirical-risk}, equal to zero.}
By \assumptionref{M2}, $\boldsymbol H_{\boldsymbol\theta_N}\to\boldsymbol H$ as well.
These last two convergence statements, together with continuity of matrix inversion at $\boldsymbol H$, imply 
\begin{equation}\label{eq:appendix-preliminary-inverse-hessian-consistency}
 \left\|\left(P_N^\pi\nabla^2\ell_{\widetilde{\boldsymbol\theta}}\right)^{-1}
          -\boldsymbol H_{\boldsymbol\theta_N}^{-1}\right\|=o_{P_d}(1).
\end{equation}

\emph{Step 3: uniform convergence of $\widehat R^{\mathrm{GD}}(\boldsymbol f)$.}
It now remains to bound the error from evaluating the design-optimal empirical risk at
$\widetilde{\boldsymbol\theta}$. First, note that
\[
\begin{aligned}
 &\sup_{\boldsymbol f\in\mathcal F_N}
 \left|\widehat R^{\mathrm{GD}}(\boldsymbol f)
       -\operatorname{tr}\!\left[
         \boldsymbol H_{\boldsymbol\theta_N}^{-1}
         \widehat{\boldsymbol\Sigma}_N
           \{\boldsymbol r(\boldsymbol f,\boldsymbol\theta_N)\}
         \boldsymbol H_{\boldsymbol\theta_N}^{-1}\right]\right|\\
 &=\sup_{\boldsymbol f\in\mathcal F_N}
   \Bigl|\operatorname{tr}\!\Bigl[
     \widehat{\boldsymbol\Sigma}_N
       \bigl\{(P_N^\pi\nabla^2\ell_{\widetilde{\boldsymbol\theta}})^{-1}
              \boldsymbol r(\boldsymbol f,\widetilde{\boldsymbol\theta})\bigr\}
     -\widehat{\boldsymbol\Sigma}_N
       \bigl\{\boldsymbol H_{\boldsymbol\theta_N}^{-1}
              \boldsymbol r(\boldsymbol f,\boldsymbol\theta_N)\bigr\}
   \Bigr]\Bigr|\\
 &\leq\sqrt q\,\sup_{\boldsymbol f\in\mathcal F_N}
   \Bigl\|
     \widehat{\boldsymbol\Sigma}_N
       \bigl\{(P_N^\pi\nabla^2\ell_{\widetilde{\boldsymbol\theta}})^{-1}
              \boldsymbol r(\boldsymbol f,\widetilde{\boldsymbol\theta})\bigr\}
     -\widehat{\boldsymbol\Sigma}_N
       \bigl\{\boldsymbol H_{\boldsymbol\theta_N}^{-1}
              \boldsymbol r(\boldsymbol f,\boldsymbol\theta_N)\bigr\}
   \Bigr\|_F
   \qquad\text{\scriptsize
   (by $|\operatorname{tr}(\boldsymbol B)|\leq\sqrt q\,\|\boldsymbol B\|_F$)}\\
 &\leq\frac{\sqrt q\,n(1+c_2)}{Nc^2c_2}
   \underbrace{\sup_{\boldsymbol f\in\mathcal F_N}
   \left\|(P_N^\pi\nabla^2\ell_{\widetilde{\boldsymbol\theta}})^{-1}
            \boldsymbol r(\boldsymbol f,\widetilde{\boldsymbol\theta})
         -\boldsymbol H_{\boldsymbol\theta_N}^{-1}
            \boldsymbol r(\boldsymbol f,\boldsymbol\theta_N)
   \right\|_N}_{A}\\
 &\;\times
   \underbrace{\left(
   \sup_{\boldsymbol f\in\mathcal F_N}
   \left\|(P_N^\pi\nabla^2\ell_{\widetilde{\boldsymbol\theta}})^{-1}
           \boldsymbol r(\boldsymbol f,\widetilde{\boldsymbol\theta})\right\|_N
   +\sup_{\boldsymbol f\in\mathcal F_N}
   \left\|\boldsymbol H_{\boldsymbol\theta_N}^{-1}
           \boldsymbol r(\boldsymbol f,\boldsymbol\theta_N)\right\|_N
   \right)}_{B}.
   \qquad\text{\scriptsize (by \eqref{eq:appendix-covariance-estimator-continuity} in Lemma~\ref{lem:appendix-loss-quadratic-continuity}, and
   taking suprema)}
\end{aligned}
\]
To bound $A$, we add and subtract
$(P_N^\pi\nabla^2\ell_{\widetilde{\boldsymbol\theta}})^{-1}
\boldsymbol r(\boldsymbol f,\boldsymbol\theta_N)$ to obtain
\begin{equation}\label{eq:appendix-uniform-transformed-residuals}
\begin{aligned}
 A
 &\leq
 \left\|\left(P_N^\pi\nabla^2\ell_{\widetilde{\boldsymbol\theta}}\right)^{-1}\right\|
 \|\nabla\ell_{\widetilde{\boldsymbol\theta}}-\nabla\ell_{\boldsymbol\theta_N}\|_N+
 \left\|\left(P_N^\pi\nabla^2\ell_{\widetilde{\boldsymbol\theta}}\right)^{-1}
                  -\boldsymbol H_{\boldsymbol\theta_N}^{-1}\right\|
 \sup_{\boldsymbol f\in\mathcal F_N}\|\boldsymbol r(\boldsymbol f,\boldsymbol\theta_N)\|_N\\
 &= O_{P_d}(1)o_{P_d}(1) +o_{P_d}(1)O(1)
 =o_{P_d}(1),
\end{aligned}
\end{equation}
where the inequality is by the triangle inequality and the first equality follows since, in the first summand, the two factors are $O_{P_d}(1)$ and $o_{P_d}(1)$
by Step~2, and, in the second summand, the first factor is $o_{P_d}(1)$ by
\eqref{eq:appendix-preliminary-inverse-hessian-consistency} and the second is $O(1)$ by \assumptionref{U1}.
To bound $B$, we add and subtract
$\boldsymbol H_{\boldsymbol\theta_N}^{-1}
 \boldsymbol r(\boldsymbol f,\boldsymbol\theta_N)$
inside $\left\|(P_N^\pi\nabla^2\ell_{\widetilde{\boldsymbol\theta}})^{-1}
           \boldsymbol r(\boldsymbol f,\widetilde{\boldsymbol\theta})\right\|_N$ to obtain
\[
\begin{aligned}
 B
 &\leq A+2\sup_{\boldsymbol f\in\mathcal F_N}
       \bigl\|\boldsymbol H_{\boldsymbol\theta_N}^{-1}
              \boldsymbol r(\boldsymbol f,\boldsymbol\theta_N)\bigr\|_N\\
 &\leq A+2\|\boldsymbol H_{\boldsymbol\theta_N}^{-1}\|
       \sup_{\boldsymbol f\in\mathcal F_N}
       \|\boldsymbol r(\boldsymbol f,\boldsymbol\theta_N)\|_N\\
 &=o_{P_d}(1)+O(1)O(1)
 =O_{P_d}(1).
\end{aligned}
\]
In the above, the first inequality follows by the triangle inequality and
the definition of $A$, the second by $\|\boldsymbol H_{\boldsymbol\theta_N}^{-1}\boldsymbol r\|_N\leq\|\boldsymbol H_{\boldsymbol\theta_N}^{-1}\|\,\|\boldsymbol r\|_N$, and the first equality
follows since $A=o_{P_d}(1)$ by
\eqref{eq:appendix-uniform-transformed-residuals},
$\|\boldsymbol H_{\boldsymbol\theta_N}^{-1}\|=O(1)$ by \assumptionref{M2}, and
$\sup_{\boldsymbol f\in\mathcal F_N}
 \|\boldsymbol r(\boldsymbol f,\boldsymbol\theta_N)\|_N=O(1)$ by \assumptionref{U1}.
Consequently,
\begin{equation}\label{eq:appendix-uniform-preliminary-risk-replacement}
\begin{aligned}
 \sup_{\boldsymbol f\in\mathcal F_N}
 \left|\widehat R^{\mathrm{GD}}(\boldsymbol f)
       -\operatorname{tr}\!\left[
        \boldsymbol H_{\boldsymbol\theta_N}^{-1}
        \widehat{\boldsymbol\Sigma}_N
              \{\boldsymbol r(\boldsymbol f,\boldsymbol\theta_N)\}
        \boldsymbol H_{\boldsymbol\theta_N}^{-1}\right]\right|
 &\leq\frac{\sqrt q\,n(1+c_2)}{Nc^2c_2}AB=o_{P_d}(1).
\end{aligned}
\end{equation}
 
Finally, we can use this result to obtain
\[
\begin{aligned}
 &\sup_{\boldsymbol f\in\mathcal F_N}
       |\widehat R^{\mathrm{GD}}(\boldsymbol f)-R^{\mathrm{GD}}(\boldsymbol f)|\\
 &\leq \sup_{\boldsymbol f\in\mathcal F_N}
 \left|\widehat R^{\mathrm{GD}}(\boldsymbol f)
       -\operatorname{tr}\!\left[\boldsymbol H_{\boldsymbol\theta_N}^{-1}
        \widehat{\boldsymbol\Sigma}_N\{\boldsymbol r(\boldsymbol f,\boldsymbol\theta_N)\}
        \boldsymbol H_{\boldsymbol\theta_N}^{-1}\right]\right|+\sup_{\boldsymbol f\in\mathcal F_N}
 \left|\operatorname{tr}\!\left[\boldsymbol H_{\boldsymbol\theta_N}^{-1}
        \widehat{\boldsymbol\Sigma}_N\{\boldsymbol r(\boldsymbol f,\boldsymbol\theta_N)\}
        \boldsymbol H_{\boldsymbol\theta_N}^{-1}\right]
       -R^{\mathrm{GD}}(\boldsymbol f)\right|\\
 &=o_{P_d}(1),
\end{aligned}
\]
where the first term is $o_{P_d}(1)$ by \eqref{eq:appendix-uniform-preliminary-risk-replacement} and
the second is $o_{P_d}(1)$ by \eqref{eq:appendix-uniform-risk-at-target}.
This proves \eqref{eq:appendix-uniform-ht-risk} for
$\widehat R^{\mathrm{GD}}_{\mathrm{HT}}$ and, under a fixed-size design,
\eqref{eq:appendix-uniform-syg-risk} for $\widehat R^{\mathrm{GD}}_{\mathrm{SYG}}$.
\end{proof}

\subsubsection{The null space of the design covariance matrix}\label{app:design-covariance-null-space}

We now characterize the vectors that leave the design-optimal risk (and, for fixed-size designs, its estimator $\widehat{R}^{\mathrm{GD}}_{\mathrm{SYG}}$) unchanged when added to a working model. We show that adding such vectors to a working model does not change the estimating equation either.
Below, $\boldsymbol C_N$, $\mathcal K_N$, and
$\boldsymbol Q_N$ coincide with the quantities defined in
Subsection~\ref{subsec:design-optimal-erm-inference}.

\begin{lemma}
\label{lem:appendix-design-null-invariance}
Suppose \assumptionref{D1} holds. Let $\boldsymbol k=(\boldsymbol k_i)_{i\in U}$ be a collection of
vectors in $\mathbb R^q$ such that $(k_{i\ell})_{i\in U}\in\mathcal K_N$
for each $\ell=1,\ldots,q$. Then,
\begin{resultparts}
\item for every sample $s\subseteq U$ with $p(s)>0$, we have
\begin{equation}\label{eq:appendix-null-space-ht-identity}
 (P_N-P_N^\pi)\boldsymbol k=\boldsymbol0,
\end{equation}
implying, for every working model
$\boldsymbol f$ and $\boldsymbol\theta\in\Theta$,
$\widehat{\boldsymbol\Psi}_{\mathrm{GD}}
       (\boldsymbol\theta;\boldsymbol f+\boldsymbol k)
 =\widehat{\boldsymbol\Psi}_{\mathrm{GD}}
       (\boldsymbol\theta;\boldsymbol f).$
\item for every collection $\boldsymbol v=(\boldsymbol v_i)_{i\in U}$,
the population covariance also satisfies
\begin{equation}\label{eq:appendix-null-population-covariance}
 \boldsymbol\Sigma_N(\boldsymbol v-\boldsymbol k)
 =\boldsymbol\Sigma_N(\boldsymbol v).
\end{equation}
Consequently, whenever $\boldsymbol H_{\boldsymbol\theta_N}$ is
nonsingular,
$R^{\mathrm{GD}}(\boldsymbol f+\boldsymbol k)=R^{\mathrm{GD}}(\boldsymbol f)$.
\item if the design has fixed size, $\pi_{ij}>0$, and \assumptionref{D4*} holds,
then, for every collection $\boldsymbol v = (\boldsymbol v_i)_{i\in U}$ and every sample $s\subseteq U$ with $p(s)>0$,
\begin{equation}\label{eq:appendix-null-syg-invariance}
 \widehat{\boldsymbol\Sigma}_{N,\mathrm{SYG}}
       (\boldsymbol v-\boldsymbol k)
 =\widehat{\boldsymbol\Sigma}_{N,\mathrm{SYG}}(\boldsymbol v),
\end{equation}
implying  $\widehat{R}^{\mathrm{GD}}_{\mathrm{SYG}}
       (\boldsymbol f+\boldsymbol k)
 =\widehat{R}^{\mathrm{GD}}_{\mathrm{SYG}}
       (\boldsymbol f)$.
\end{resultparts}
\end{lemma}

\begin{proof}
\leavevmode
\begin{resultparts}
\item Let $\boldsymbol w\in\mathcal K_N$. By the definition of
$\boldsymbol C_N$ in \eqref{eq:design-covariance-matrix},
\[
\begin{aligned}
 E_d\!\left[\left\{\sum_{i\in U}
        \left(\frac{\delta_i}{\pi_i}-1\right)w_i\right\}^2\right]
 &=V_d\!\left(\sum_{i\in U}\frac{\delta_i w_i}{\pi_i}\right)
 \\
 &=\sum_{i,j\in U}\frac{\Delta_{ij}}{\pi_i\pi_j}w_iw_j \\
 &=\boldsymbol w^{\mathsf T}\boldsymbol C_N\boldsymbol w \\
 &=0. 
 \qquad\text{\scriptsize (since $\boldsymbol w\in\mathcal K_N$)}
\end{aligned}
\]
Hence $\sum_{i\in U}(\delta_i/\pi_i-1)w_i=0$ on every
sample that has positive design probability. Applying this equality with $w_i=k_{i\ell}$ for each
$\ell=1,\ldots,q$ shows \eqref{eq:appendix-null-space-ht-identity}. By the definition of
the estimating function in \eqref{eq:gd-estimating-function}, it follows that $\widehat{\boldsymbol\Psi}_{\mathrm{GD}}
   (\boldsymbol\theta;\boldsymbol f+\boldsymbol k)
 -\widehat{\boldsymbol\Psi}_{\mathrm{GD}}
   (\boldsymbol\theta;\boldsymbol f)
 =(P_N-P_N^\pi)\boldsymbol k=\boldsymbol0$.

\item For deterministic collections $\boldsymbol v$ and $\boldsymbol k$ as in the statement of the lemma, we have
\[
\begin{aligned}
 \boldsymbol\Sigma_N(\boldsymbol v-\boldsymbol k)
 &=n\operatorname{Cov}_d(P_N^\pi\boldsymbol v-P_N^\pi\boldsymbol k)
 \qquad\text{\scriptsize (by the definition in \eqref{eq:scaled-ht-mean-covariance})}\\
 &=n\operatorname{Cov}_d(P_N^\pi\boldsymbol v-P_N\boldsymbol k)
 \qquad\text{\scriptsize (by \eqref{eq:appendix-null-space-ht-identity})}\\
 &=n\operatorname{Cov}_d(P_N^\pi\boldsymbol v) \qquad\text{\scriptsize (since $P_N\boldsymbol k$ is deterministic)}\\
 &=\boldsymbol\Sigma_N(\boldsymbol v) .\qquad\text{\scriptsize (again, by the definition in \eqref{eq:scaled-ht-mean-covariance})}
\end{aligned} 
\]
This proves \eqref{eq:appendix-null-population-covariance}. Clearly, taking
$\boldsymbol v=\boldsymbol r(\boldsymbol f,\boldsymbol\theta_N)$
and using
$\boldsymbol r(\boldsymbol f+\boldsymbol k,\boldsymbol\theta_N)
 =\boldsymbol r(\boldsymbol f,\boldsymbol\theta_N)-\boldsymbol k$
 implies
$R^{\mathrm{GD}}(\boldsymbol f+\boldsymbol k)=R^{\mathrm{GD}}(\boldsymbol f)$.

\item For a fixed-size design, we note that, for each $\boldsymbol w\in\mathcal K_N$, it holds that
\[
0=\boldsymbol w^{\mathsf T}\boldsymbol C_N\boldsymbol w
 =\sum_{i,j\in U}\frac{\Delta_{ij}}{\pi_i\pi_j}w_iw_j
 =\frac12\sum_{\substack{i,j\in U\\i\ne j}}
      - \Delta_{ij}\left(\frac{w_i}{\pi_i}-\frac{w_j}{\pi_j}\right)^2, \]
       where the last equality is by the identity in \eqref{eq:syg-matrix-identity} with $u_i=w_i/\pi_i$. By \assumptionref{D4*}, each term in the sum on the right-hand side is nonnegative. Thus, whenever $\Delta_{ij}<0$, we have
$w_i/\pi_i=w_j/\pi_j$.
Applying this equality with $w_i=k_{i\ell}$ implies
$k_{i\ell}/\pi_i=k_{j\ell}/\pi_j$ whenever $\Delta_{ij}<0$,
for each $\ell=1,\ldots,q$. Hence, for every such pair and each $\ell$, we have
$\frac{v_{i\ell}-k_{i\ell}}{\pi_i}
 -\frac{v_{j\ell}-k_{j\ell}}{\pi_j}
 =\frac{v_{i\ell}}{\pi_i}-\frac{v_{j\ell}}{\pi_j}$.
The remaining pairs, i.e., the ones for which $\Delta_{ij}=0$, clearly have zero weight
in $\widehat{\boldsymbol\Sigma}_{N,\mathrm{SYG}}$, so we have shown
\eqref{eq:appendix-null-syg-invariance}. Finally, taking
$\boldsymbol v=\boldsymbol r(\boldsymbol f,\widetilde{\boldsymbol\theta})$
and using
$\boldsymbol r(\boldsymbol f+\boldsymbol k,\widetilde{\boldsymbol\theta})
 =\boldsymbol r(\boldsymbol f,\widetilde{\boldsymbol\theta})-\boldsymbol k$
in the definition of the design-optimal empirical risk implies
$\widehat R^{\mathrm{GD}}_{\mathrm{SYG}}(\boldsymbol f+\boldsymbol k)
 =\widehat R^{\mathrm{GD}}_{\mathrm{SYG}}(\boldsymbol f)$.\qedhere
\end{resultparts}
\end{proof}

\begin{remark*}
The identities shown in Lemma~\ref{lem:appendix-design-null-invariance} are also present in earlier work related to survey calibration on auxiliary covariates. For instance,
analogous versions of the identities in parts~(a) and~(b) are given by Theorem~1 and its proof in
\citet{montanari2002asymptotically}.
Further, a special case of part~(c) appears in
\citet{sverchkov2004zero}. Here, the authors show that under a fixed-size design with
inclusion probabilities proportional to a size variable $x$, the Sen--Yates--Grundy variance estimator equals zero on every sample
when evaluated at $x$, a property they call zero-calibration.
\end{remark*}

We now take a brief detour to characterize $\mathcal K_N$ for some common sampling designs, including independent Poisson sampling and fixed-size designs satisfying \assumptionref{D4*}. First, under independent Poisson sampling, it is easy to see that
$\boldsymbol C_N=\operatorname{diag}\{(1-\pi_i)/\pi_i:i\in U\}$.
Then, by \assumptionref{D1}, each one of the diagonal entries is positive, so
$\mathcal K_N=\{\boldsymbol0\}$ and $\boldsymbol Q_N=\boldsymbol I_N$. Notably, in this case, the distance in the well-separation condition \assumptionref{W}
reduces to $\|\boldsymbol f-\boldsymbol f_N^*\|_N$. 

For a fixed-size design satisfying \assumptionref{D4*}, we provide an intuitive characterization of $\mathcal K_N$ in terms of connected components of a graph. In particular, consider the undirected graph
on the population $U$ with an edge connecting two distinct units $i$ and $j$ whenever
$\Delta_{ij}<0$. Let $G_1,\ldots,G_H$ be the connected components of such a graph.
By the proof of part~(c) of Lemma~\ref{lem:appendix-design-null-invariance}, we have that if $\boldsymbol v\in\mathcal K_N$, then
$v_i/\pi_i=v_j/\pi_j$ on every edge. Conversely, if $v_i/\pi_i=v_j/\pi_j$
holds on every edge, every term in the sum $\frac12\sum_{\substack{i,j\in U\\i\ne j}}
      - \Delta_{ij}\left(\frac{v_i}{\pi_i}-\frac{v_j}{\pi_j}\right)^2$, which is equal to
$\boldsymbol v^{\mathsf T}\boldsymbol C_N\boldsymbol v$, vanishes.
Since $\boldsymbol C_N$ is positive semidefinite, it follows that
$\boldsymbol v\in\mathcal K_N$. Thus, we have shown that $v_i/\pi_i$ is equal along every edge if and only if $\boldsymbol v \in \mathcal K_N$.
We note that $v_i/\pi_i$ being equal along every edge
is equivalent to $v_i/\pi_i$ being constant on each connected
component. Hence, this leads to the following equivalent characterization of $\mathcal K_N$
\[
 \mathcal K_N
 =\left\{\boldsymbol v\in\mathbb R^N:
       v_i=a_h\pi_i\text{ for }i\in G_h,\ h=1,\ldots,H,
       \ (a_1,\ldots,a_H)\in\mathbb R^H\right\}.
\]
Thus, a basis of $\mathcal K_N$ is given by $\boldsymbol b_1,\ldots,\boldsymbol b_H$
with $b_{h,i}=\pi_i\mathbf1\{i\in G_h\}$.\footnote{To see that this is a basis, first, our characterization of $\mathcal K_N$
implies $\boldsymbol v=\sum_{h=1}^H a_h\boldsymbol b_h$ for every
$\boldsymbol v\in\mathcal K_N$, and each $\boldsymbol b_h$ clearly belongs to
$\mathcal K_N$. To see linear independence, suppose that
$\sum_{h=1}^H a_h\boldsymbol b_h=\boldsymbol0$. For $i\in G_h$, the
$i$th entry of $a_h\boldsymbol b_h$ is $a_h\pi_i=0$. Since each component is nonempty and $\pi_i>0$,
we then have $a_h=0$ for every $h$.}
Now let $\boldsymbol B_N$ be the matrix with columns
$\boldsymbol b_1,\ldots,\boldsymbol b_H$. Since the connected components are
disjoint, we have that $\boldsymbol B_N^{\mathsf T}\boldsymbol B_N$ is diagonal
with the $h$th diagonal entry given by $\sum_{j\in G_h}\pi_j^2$. Thus, we can write the projection
onto $\mathcal K_N^\perp$ as
$\boldsymbol Q_N
 =\boldsymbol I_N-\boldsymbol B_N
   (\boldsymbol B_N^{\mathsf T}\boldsymbol B_N)^{-1}\boldsymbol B_N^{\mathsf T}
 =\boldsymbol I_N-\sum_{h=1}^H
       \frac{\boldsymbol b_h\boldsymbol b_h^{\mathsf T}}
            {\sum_{j\in G_h}\pi_j^2}$. More generally, for a vector-valued working model, applying this projection
coordinatewise yields
$(\boldsymbol Q_N\boldsymbol f)_i
 =\boldsymbol f(\boldsymbol x_i)
  -\pi_i
       \frac{\sum_{j\in G_h}\pi_j\boldsymbol f(\boldsymbol x_j)}
            {\sum_{j\in G_h}\pi_j^2}$ for $i\in G_h$. Thus, we see that the projection removes, within each connected component,
the part of the predictions proportional to the inclusion
probabilities. When such probabilities are equal within
a component, this simply reduces to subtracting the mean prediction
over that component. Let us see what the discussion above entails for some common fixed-size designs. First, under SRSWOR with
$0<n<N$, all inclusion probabilities equal $n/N$ and
$\Delta_{ij}<0$ for every pair of distinct units. Thus, the
graph is complete and has a single connected component.
Consequently, the kernel and projection are
$\mathcal K_N=\operatorname{span}\{\boldsymbol1_N\}$ and $(\boldsymbol Q_N\boldsymbol f)_i
 =\boldsymbol f(\boldsymbol x_i)-P_N\boldsymbol f$ for $i \in U$, respectively.
This shows that the projection simply subtracts the population mean prediction.
Second, under independent stratified SRSWOR, suppose that stratum
$G_h$ has sample size $n_h$ satisfying $0<n_h<|G_h|$.
We then have that distinct units within the same stratum have negative inclusion
covariance, while units in different strata have zero
inclusion covariance. It follows that the connected components
coincide with the strata. Further, since $\pi_i=n_h/|G_h|$ is constant
within $G_h$, the vectors in $\mathcal K_N$ coincide with the vectors
that are constant within each stratum, equivalently, $\mathcal K_N
 =\operatorname{span}\{
       \boldsymbol1_{G_1},\ldots,\boldsymbol1_{G_H}\}$, where $(\boldsymbol1_{G_h})_i=\mathbf1\{i\in G_h\}$, and so the projection is
 $(\boldsymbol Q_N\boldsymbol f)_i
 =\boldsymbol f(\boldsymbol x_i)
  -\frac1{|G_h|}\sum_{j\in G_h}\boldsymbol f(\boldsymbol x_j)$,
 for $i\in G_h$.
In words, the projection subtracts the corresponding stratum mean prediction. Finally, under conditional Poisson sampling with all underlying Bernoulli
probabilities in $(0,1)$ and $1\leq n<N$, we have $\Delta_{ij}<0$ for every pair
of distinct units. The graph is again complete, but this time the
inclusion probabilities need not be equal. Therefore, the kernel is given by
$\mathcal K_N=\operatorname{span}\{\boldsymbol\pi\}$,  where $\boldsymbol\pi=(\pi_i)_{i\in U}$, while the projection is
 $(\boldsymbol Q_N\boldsymbol f)_i
 =\boldsymbol f(\boldsymbol x_i)
  -\pi_i\frac{\sum_{j\in U}\pi_j\boldsymbol f(\boldsymbol x_j)}
                  {\sum_{j\in U}\pi_j^2}$
for $i \in U$.
In this case, the vectors in $\mathcal K_N$ are proportional to the
inclusion probabilities, and that component of the predictions is being removed by the projection $\boldsymbol Q_N$.

The characterization above provides intuition behind the result in Lemma~\ref{lem:appendix-design-null-invariance}. Although neither identifying the kernel nor computing
the projection is required by the fitting procedure, doing so can be useful when showing \assumptionref{W} for specific sampling designs and working model classes, as we illustrate at the end of Appendix~\ref{app:pasoh-application} with the help of Theorem~\ref{thm:appendix-separable-convex-well-separation}. 

\subsubsection{Inferential results from design-optimal empirical risk minimization}

We now apply condition \assumptionref{W} from
Subsection~\ref{subsec:design-optimal-erm-inference}, together with the uniform convergence of the design-optimal empirical risk just established, to obtain stability of the predictions in the projected space $\mathcal K_N^\perp$. 

\begin{theorem}
\label{thm:appendix-stability-from-minimization}
Suppose the assumptions of
Theorem~\ref{thm:appendix-uniform-design-loss} and \assumptionref{W} hold.
As before, take $\widehat R^{\mathrm{GD}}=\widehat R^{\mathrm{GD}}_{\mathrm{HT}}$ or,
if the sampling design has fixed size, $\widehat R^{\mathrm{GD}}=\widehat R^{\mathrm{GD}}_{\mathrm{SYG}}$. Suppose that,
for $\xi_N=o_{P_d}(1)$, on
$\{\widehat{\boldsymbol f}_N\in\mathcal F_N\}$,
\begin{equation}\label{eq:appendix-approximate-erm}
 \widehat R^{\mathrm{GD}}(\widehat{\boldsymbol f}_N)
 \leq\inf_{\boldsymbol f\in\mathcal F_N}
       \widehat R^{\mathrm{GD}}(\boldsymbol f)+\xi_N.
\end{equation}
Then
\begin{equation}\label{eq:appendix-projected-stability}
 \|\boldsymbol Q_N
       (\widehat{\boldsymbol f}_N-\boldsymbol f_N^*)\|_N
 =o_{P_d}(1).
\end{equation}
\end{theorem}

\begin{proof}
We first obtain an upper bound on the population excess risk, i.e., $R^{\mathrm{GD}}(\widehat{\boldsymbol f}_N)
             -R^{\mathrm{GD}}(\boldsymbol f_N^*)$.
First, note that on $\{\widehat{\boldsymbol f}_N\in\mathcal F_N\}$,
\eqref{eq:appendix-approximate-erm} implies
$\widehat R^{\mathrm{GD}}(\widehat{\boldsymbol f}_N)
 \leq\widehat R^{\mathrm{GD}}(\boldsymbol f_N^*)+\xi_N$,
since $\boldsymbol f_N^*\in\mathcal F_N$. Below, on the same event, we use this result after adding and subtracting $\widehat R^{\mathrm{GD}}(\widehat{\boldsymbol f}_N)$ and $\widehat R^{\mathrm{GD}}(\boldsymbol f_N^*)$, to obtain
\[
\begin{aligned}
 R^{\mathrm{GD}}(\widehat{\boldsymbol f}_N)
             -R^{\mathrm{GD}}(\boldsymbol f_N^*) 
 &=\{R^{\mathrm{GD}}(\widehat{\boldsymbol f}_N)
                  -\widehat R^{\mathrm{GD}}(\widehat{\boldsymbol f}_N)\}
   +\{\widehat R^{\mathrm{GD}}(\widehat{\boldsymbol f}_N)
                  -\widehat R^{\mathrm{GD}}(\boldsymbol f_N^*)\}
   +\{\widehat R^{\mathrm{GD}}(\boldsymbol f_N^*)-R^{\mathrm{GD}}(\boldsymbol f_N^*)\}\\
 &\leq 2\sup_{\boldsymbol f\in\mathcal F_N}
         |\widehat R^{\mathrm{GD}}(\boldsymbol f)-R^{\mathrm{GD}}(\boldsymbol f)|
         +\xi_N .
\end{aligned}
\]

Now fix $\epsilon>0$ and take $\eta_\epsilon$ and $N_\epsilon$ as in \assumptionref{W}.
For $N\geq N_\epsilon$, if $\widehat{\boldsymbol f}_N\in\mathcal F_N$
and $\|\boldsymbol Q_N(\widehat{\boldsymbol f}_N-\boldsymbol f_N^*)\|_N
 \geq\epsilon$, we have that $R^{\mathrm{GD}}(\widehat{\boldsymbol f}_N)
             -R^{\mathrm{GD}}(\boldsymbol f_N^*)$ is at least $\eta_\epsilon$.
Combining this with the previous upper bound we obtain
\[
\begin{aligned}
 &P_d\!\left\{\|\boldsymbol Q_N(\widehat{\boldsymbol f}_N-
                              \boldsymbol f_N^*)\|_N\geq\epsilon\right\}\leq P_d(\widehat{\boldsymbol f}_N\notin\mathcal F_N)
       +P_d\!\left\{2\sup_{\boldsymbol f\in\mathcal F_N}
        |\widehat R^{\mathrm{GD}}(\boldsymbol f)-R^{\mathrm{GD}}(\boldsymbol f)|
                         +\xi_N\geq\eta_\epsilon\right\}
 \longrightarrow0,
\end{aligned}
\]
where the convergence statement follows since the first probability tends to zero by \assumptionref{F1}, while, for the second, the supremum
is $o_{P_d}(1)$ by \eqref{eq:appendix-uniform-ht-risk} for
$\widehat R^{\mathrm{GD}}_{\mathrm{HT}}$ and by
\eqref{eq:appendix-uniform-syg-risk} for
$\widehat R^{\mathrm{GD}}_{\mathrm{SYG}}$, and $\xi_N=o_{P_d}(1)$.
This concludes the proof of \eqref{eq:appendix-projected-stability}.
\end{proof}

Having established the result above, we are now ready to prove Theorem~\ref{thm:erm-inference}.

\begin{proof}[Proof of Theorem~\ref{thm:erm-inference}]

\emph{Step 1: asymptotic linearity and normality of
$\widehat{\boldsymbol\theta}_{\mathrm{GD}}$.}
To apply Theorem~\ref{thm:appendix-estimator-clt} with the design-optimal risk minimizer $\boldsymbol f_N^*$ in \assumptionref{W}, it is convenient to define\footnote{Here, since units with the same $\boldsymbol x_i$ can lead to different projected predictions, we treat the $i$th row of $\widehat{\boldsymbol f}_N^\dagger$ as the value of a working model at $(\boldsymbol x_i,i)$ when applying Theorem~\ref{thm:appendix-estimator-clt}. 
This is without loss of generality, since the theorem depends on the working model only through its predictions over the finite population.}
\begin{equation}\label{eq:appendix-working-model-dagger}
 \widehat{\boldsymbol f}_N^\dagger
 =\boldsymbol f_N^*+
   \boldsymbol Q_N(\widehat{\boldsymbol f}_N-\boldsymbol f_N^*).
\end{equation}
Then, for this quantity, \assumptionref{S} follows directly from \eqref{eq:appendix-projected-stability} in Theorem~\ref{thm:appendix-stability-from-minimization}, since $\|\widehat{\boldsymbol f}_N^\dagger-\boldsymbol f_N^*\|_N
 =\|\boldsymbol Q_N(\widehat{\boldsymbol f}_N-\boldsymbol f_N^*)\|_N
 =o_{P_d}(1)$.
To verify \assumptionref{F1} for $\widehat{\boldsymbol f}_N^\dagger$, define the class $\mathcal F_N^\dagger
 =\bigl\{\boldsymbol f_N^*+
    \boldsymbol Q_N(\boldsymbol f-\boldsymbol f_N^*):
    \boldsymbol f\in\mathcal F_N\bigr\}$. First, by construction,
$P_d(\widehat{\boldsymbol f}_N^\dagger\in\mathcal F_N^\dagger)
\geq P_d(\widehat{\boldsymbol f}_N\in\mathcal F_N)\to1$.
Moreover, since $\boldsymbol Q_N$ is an orthogonal projection, it holds that
$\|\boldsymbol Q_N(\boldsymbol f-\boldsymbol g)\|_N
\leq\|\boldsymbol f-\boldsymbol g\|_N$. Hence, if $\boldsymbol f_{N,1},\ldots,\boldsymbol f_{N,m}$ are the
centers of an $s$-cover of $\mathcal F_N$, then the points
$\boldsymbol f_N^*+\boldsymbol Q_N(\boldsymbol f_{N,k}-\boldsymbol f_N^*)$, $k=1,\ldots,m$,
are the centers of an $s$-cover of $\mathcal F_N^\dagger$. This implies the integral entropy bound in \assumptionref{F1} for $\mathcal F_N^\dagger$.

We now relate the estimating equation for
$\widehat{\boldsymbol f}_N^\dagger$ to the one solved by
$\widehat{\boldsymbol\theta}_{\mathrm{GD}}$. To this end, by definition, we can write
$\widehat{\boldsymbol f}_N^\dagger-\widehat{\boldsymbol f}_N
 =-(\boldsymbol I_N-\boldsymbol Q_N)
                  (\widehat{\boldsymbol f}_N-\boldsymbol f_N^*)$.
Since $\boldsymbol I_N-\boldsymbol Q_N$ projects onto $\mathcal K_N$,
the difference on the left belongs to $\mathcal K_N$ in each coordinate.
Hence, by Lemma~\ref{lem:appendix-design-null-invariance}(a), on
every sample of positive design probability, for every $\boldsymbol\theta\in\Theta$, we have $ \widehat{\boldsymbol\Psi}_{\mathrm{GD}}
        (\boldsymbol\theta;\widehat{\boldsymbol f}_N)
 =\widehat{\boldsymbol\Psi}_{\mathrm{GD}}
        (\boldsymbol\theta;\widehat{\boldsymbol f}_N^\dagger)$.
Consequently, the two estimating equations have the same solutions. It then remains to apply Theorem~\ref{thm:appendix-estimator-clt} with $\widehat{\boldsymbol f}_N^\dagger$ as the fitted working model. For that purpose, note that, since $\boldsymbol f_N^*\in\mathcal F_N$, \assumptionref{U2} implies \assumptionref{R1} for
$\boldsymbol r(\boldsymbol f_N^*,\boldsymbol\theta_N)$, and \assumptionref{R2}
holds by assumption. All of the assumptions of
Theorem~\ref{thm:appendix-estimator-clt} with
$\widehat{\boldsymbol f}_N^\dagger$ and $\boldsymbol f_N^*$ in place of $\widehat{\boldsymbol f}_N$ and $\boldsymbol f_N^{\circ}$, respectively, hold, so the theorem implies the existence of a solution with probability tending to one, together with the expansion
$\sqrt n(\widehat{\boldsymbol\theta}_{\mathrm{GD}}-\boldsymbol\theta_N)
 =-\boldsymbol H_{\boldsymbol\theta_N}^{-1}
    \sqrt n(P_N^\pi-P_N)\boldsymbol r(\boldsymbol f_N^*,\boldsymbol\theta_N)
    +o_{P_d}(1)$, and with \eqref{eq:gd-clt}.

\emph{Step 2: convergence of $\widehat{\boldsymbol V}^{\mathrm{GD}}_{N,\mathrm{SYG}}$.} This case is particularly easy due to the property we proved for $\widehat{\boldsymbol\Sigma}_{N,\mathrm{SYG}}$ in Lemma~\ref{lem:appendix-design-null-invariance}. First,
for a fixed-size design, at the solution from Step~1 we have $\boldsymbol r(\widehat{\boldsymbol f}_N,
               \widehat{\boldsymbol\theta}_{\mathrm{GD}})
 -\boldsymbol r(\widehat{\boldsymbol f}_N^\dagger,
               \widehat{\boldsymbol\theta}_{\mathrm{GD}})
 =\widehat{\boldsymbol f}_N^\dagger-\widehat{\boldsymbol f}_N$.
As we have seen in Step~1, each column of this difference belongs to $\mathcal K_N$, so
by Lemma~\ref{lem:appendix-design-null-invariance}(c), we have $\widehat{\boldsymbol\Sigma}_{N,\mathrm{SYG}}
    \{\boldsymbol r(\widehat{\boldsymbol f}_N,\widehat{\boldsymbol\theta}_{\mathrm{GD}})\}
 =\widehat{\boldsymbol\Sigma}_{N,\mathrm{SYG}}
    \{\boldsymbol r(\widehat{\boldsymbol f}_N^\dagger,\widehat{\boldsymbol\theta}_{\mathrm{GD}})\}$.
Clearly, the matrix $P_N^\pi\nabla^2\ell_{\widehat{\boldsymbol\theta}_{\mathrm{GD}}}$ is also unchanged for the two
working models since it is evaluated at the same parameter. Therefore,
Theorem~\ref{thm:appendix-covariance-consistency} applied with
$\widehat{\boldsymbol f}_N^\dagger$ yields the desired consistency result for
$\widehat{\boldsymbol V}^{\mathrm{GD}}_{N,\mathrm{SYG}}$ computed
with $\widehat{\boldsymbol f}_N$.

\emph{Step 3: convergence of $\widehat{\boldsymbol V}^{\mathrm{GD}}_{N,\mathrm{HT}}$.}
For $\widehat{\boldsymbol\Sigma}_{N,\mathrm{HT}}$, we do not generally have the nice invariance property that characterizes $\widehat{\boldsymbol\Sigma}_{N,\mathrm{SYG}}$, so we need a few additional steps in the proof. 
We start by showing that
$\widehat{\boldsymbol\Sigma}_{N,\mathrm{HT}}
 \{\boldsymbol r(\widehat{\boldsymbol f}_N,
                 \widehat{\boldsymbol\theta}_{\mathrm{GD}})\}$
converges to $\boldsymbol\Sigma$. By the triangle inequality,
\begin{equation}\label{eq:appendix-ht-covariance-error-decomposition}
\begin{aligned}
 &\left\|\widehat{\boldsymbol\Sigma}_{N,\mathrm{HT}}
          \{\boldsymbol r(\widehat{\boldsymbol f}_N,\widehat{\boldsymbol\theta}_{\mathrm{GD}})\}
       -\boldsymbol\Sigma_N\{\boldsymbol r(\boldsymbol f_N^*,\boldsymbol\theta_N)\}
  \right\|_F\\
 &\leq\underbrace{\left\|\widehat{\boldsymbol\Sigma}_{N,\mathrm{HT}}
          \{\boldsymbol r(\widehat{\boldsymbol f}_N,\widehat{\boldsymbol\theta}_{\mathrm{GD}})\}
       -\widehat{\boldsymbol\Sigma}_{N,\mathrm{HT}}
          \{\boldsymbol r(\widehat{\boldsymbol f}_N,\boldsymbol\theta_N)\}
  \right\|_F}_{A}\\
 &\quad+\underbrace{\left\|\widehat{\boldsymbol\Sigma}_{N,\mathrm{HT}}
          \{\boldsymbol r(\widehat{\boldsymbol f}_N,\boldsymbol\theta_N)\}
       -\boldsymbol\Sigma_N\{\boldsymbol r(\widehat{\boldsymbol f}_N,\boldsymbol\theta_N)\}
  \right\|_F}_{B}
 +\underbrace{\left\|\boldsymbol\Sigma_N
          \{\boldsymbol r(\widehat{\boldsymbol f}_N,\boldsymbol\theta_N)\}
       -\boldsymbol\Sigma_N\{\boldsymbol r(\boldsymbol f_N^*,\boldsymbol\theta_N)\}
  \right\|_F}_{C}.
\end{aligned}
\end{equation}
Let us start with $A$. First, Step~1 implies
$\sqrt n\|\widehat{\boldsymbol\theta}_{\mathrm{GD}}-\boldsymbol\theta_N\|=O_{P_d}(1)$, so applying the same argument as in Step~2 of the proof of
Theorem~\ref{thm:appendix-covariance-consistency} up to
\eqref{eq:appendix-fitted-gradient-replacement} yields
$\bigl\|\boldsymbol r(\widehat{\boldsymbol f}_N,\widehat{\boldsymbol\theta}_{\mathrm{GD}})
       -\boldsymbol r(\widehat{\boldsymbol f}_N,\boldsymbol\theta_N)\bigr\|_N
 =\|\nabla\ell_{\widehat{\boldsymbol\theta}_{\mathrm{GD}}}
               -\nabla\ell_{\boldsymbol\theta_N}\|_N=o_{P_d}(1)$.
Further, $\|\boldsymbol r(\widehat{\boldsymbol f}_N,\boldsymbol\theta_N)\|_N
=O_{P_d}(1)$ by \assumptionref{U1} and $P_d(\widehat{\boldsymbol f}_N\in\mathcal F_N)\to1$.
The same clearly holds for
$\|\boldsymbol r(\widehat{\boldsymbol f}_N,\widehat{\boldsymbol\theta}_{\mathrm{GD}})\|_N$.
Using these results after applying Lemma~\ref{lem:appendix-loss-quadratic-continuity} yields
\[
\begin{aligned}
 A&\leq \frac{n(1+c_2)}{Nc^2c_2}
    \|\nabla\ell_{\widehat{\boldsymbol\theta}_{\mathrm{GD}}}
                 -\nabla\ell_{\boldsymbol\theta_N}\|_N
    \left\{\|\boldsymbol r(\widehat{\boldsymbol f}_N,\widehat{\boldsymbol\theta}_{\mathrm{GD}})\|_N
          +\|\boldsymbol r(\widehat{\boldsymbol f}_N,\boldsymbol\theta_N)\|_N\right\}=o_{P_d}(1).
\end{aligned}
\]

For $B$, on $\{\widehat{\boldsymbol f}_N\in\mathcal F_N\}$ the term
is bounded by the supremum in \eqref{eq:appendix-uniform-residual-covariance-at-target} with
$\widehat{\boldsymbol\Sigma}_N=\widehat{\boldsymbol\Sigma}_{N,\mathrm{HT}}$.
Since that supremum is $o_{P_d}(1)$, and the event $\{\widehat{\boldsymbol f}_N\in\mathcal F_N\}$ has probability tending
to one by \assumptionref{F1}, $B$ is also $o_{P_d}(1)$.

For $C$, taking expectations in \eqref{eq:appendix-covariance-estimator-continuity} for any two collections of fixed residuals yields the same inequality for $\boldsymbol\Sigma_N$, by design unbiasedness and the triangle inequality. Then, applying this bound to the collections of realized residuals yields
\[
\begin{aligned}
 C
 &=\left\|
   \boldsymbol\Sigma_N\{\boldsymbol r(\widehat{\boldsymbol f}_N^\dagger,\boldsymbol\theta_N)\}
   -\boldsymbol\Sigma_N\{\boldsymbol r(\boldsymbol f_N^*,\boldsymbol\theta_N)\}
   \right\|_F
 \qquad\text{\scriptsize (by Lemma~\ref{lem:appendix-design-null-invariance}(b))}\\
 &\leq\frac{n(1+c_2)}{Nc^2c_2}
   \bigl\|\boldsymbol r(\widehat{\boldsymbol f}_N^\dagger,\boldsymbol\theta_N)
         -\boldsymbol r(\boldsymbol f_N^*,\boldsymbol\theta_N)\bigr\|_N
   \bigl\{\|\boldsymbol r(\widehat{\boldsymbol f}_N^\dagger,\boldsymbol\theta_N)\|_N
         +\|\boldsymbol r(\boldsymbol f_N^*,\boldsymbol\theta_N)\|_N\bigr\}
 \qquad\text{\scriptsize (by the population bound)}\\
 &=\frac{n(1+c_2)}{Nc^2c_2}
   \|\boldsymbol Q_N(\widehat{\boldsymbol f}_N-\boldsymbol f_N^*)\|_N 
   \bigl\{\|\boldsymbol r(\boldsymbol f_N^*,\boldsymbol\theta_N)
            -\boldsymbol Q_N(\widehat{\boldsymbol f}_N-\boldsymbol f_N^*)\|_N
         +\|\boldsymbol r(\boldsymbol f_N^*,\boldsymbol\theta_N)\|_N\bigr\}
 \\
 &\leq\frac{n(1+c_2)}{Nc^2c_2}
   \|\boldsymbol Q_N(\widehat{\boldsymbol f}_N-\boldsymbol f_N^*)\|_N
   \bigl\{2\|\boldsymbol r(\boldsymbol f_N^*,\boldsymbol\theta_N)\|_N
         +\|\boldsymbol Q_N(\widehat{\boldsymbol f}_N-\boldsymbol f_N^*)\|_N\bigr\}
 \qquad\text{\scriptsize (by the triangle inequality)}\\
 &=o_{P_d}(1).
 \qquad\text{\scriptsize (by \eqref{eq:appendix-projected-stability}, \assumptionref{U1} at $\boldsymbol f_N^*\in\mathcal F_N$, and $n/N \rightarrow \lambda$)}
\end{aligned}
\]

Combining the convergence statements for $A$, $B$, and $C$ with \assumptionref{R2} yields
$\widehat{\boldsymbol\Sigma}_{N,\mathrm{HT}}
 \{\boldsymbol r(\widehat{\boldsymbol f}_N,\widehat{\boldsymbol\theta}_{\mathrm{GD}})\}
 \overset{P_d}{\longrightarrow}\boldsymbol\Sigma$.
Finally, by Step~1,
$P_d(\|\widehat{\boldsymbol\theta}_{\mathrm{GD}}-\boldsymbol\theta_N\|
 \leq n^{-1/4})\to1$, so Step~4 of the proof of
Theorem~\ref{thm:appendix-covariance-consistency} implies
\eqref{eq:appendix-fitted-inverse-hessian-convergence}. We conclude by applying continuity of
matrix multiplication to obtain the desired limit for $\widehat{\boldsymbol V}^{\mathrm{GD}}_{N,\mathrm{HT}}$.
\end{proof}

\begin{proof}[Proof of Corollary~\ref{cor:erm-no-harm}]
\leavevmode
\begin{resultparts}
\item By \assumptionref{M2}, we may fix some sufficiently large $N$ such that $\boldsymbol H_{\boldsymbol\theta_N}$ is nonsingular.
Since $\inf_{\boldsymbol f\in\mathcal F_N}\|\boldsymbol f-\boldsymbol f_N^\circ\|_N=0$,
for each $k\geq1$ we may choose $\boldsymbol f_{N,k}\in\mathcal F_N$
such that $\|\boldsymbol f_{N,k}-\boldsymbol f_N^\circ\|_N<1/k$. Further, since $N$ is fixed, $R^{\mathrm{GD}}$ is a quadratic polynomial in the
$N$ population predictions and, thus, it is continuous in $\|\cdot\|_N$.
Combining this with the fact that $\boldsymbol f_N^*$ minimizes $R^{\mathrm{GD}}$ over $\mathcal F_N$ by \assumptionref{W}, we obtain $R^{\mathrm{GD}}(\boldsymbol f_N^*)
  \leq R^{\mathrm{GD}}(\boldsymbol f_{N,k})
  \xrightarrow{k\to\infty}R^{\mathrm{GD}}(\boldsymbol f_N^\circ)$.
\eqref{eq:erm-optimality} then follows by taking the limit as $N \to \infty$ on both sides of $R^{\mathrm{GD}}(\boldsymbol f_N^*)\leq R^{\mathrm{GD}}(\boldsymbol f_N^\circ)$, and applying \assumptionref{M2} and \assumptionref{R2}.

To identify the two sides of \eqref{eq:erm-optimality} as the traces of the corresponding asymptotic covariance matrices, first note that
$$
  \|\boldsymbol r(\boldsymbol f_N^\circ,\boldsymbol\theta_N)\|_N^2
  =\lim_{k\to\infty}\|\boldsymbol r(\boldsymbol f_{N,k},\boldsymbol\theta_N)\|_N^2\leq\sup_{\boldsymbol f\in\mathcal F_N}\|\boldsymbol r(\boldsymbol f,\boldsymbol\theta_N)\|_N^2=O(1)$$
  by \assumptionref{U1}, and
  $$
  \frac1N\max_{i\in U}\|\boldsymbol r_i(\boldsymbol f_N^\circ,\boldsymbol\theta_N)\|^2
  =\lim_{k\to\infty}\frac1N\max_{i\in U}
    \|\boldsymbol r_i(\boldsymbol f_{N,k},\boldsymbol\theta_N)\|^2\leq\frac1N\sup_{\boldsymbol f\in\mathcal F_N}\max_{i\in U}
    \|\boldsymbol r_i(\boldsymbol f,\boldsymbol\theta_N)\|^2\xrightarrow{N\to\infty}0
$$
by \assumptionref{U2}.
Thus \assumptionref{U1} and \assumptionref{U2} hold on $\{\boldsymbol f_N^\circ\}$. On this singleton, \assumptionref{F1} and \assumptionref{W} clearly hold, and the approximate minimization condition trivially holds with $\xi_N=0$. Thus, we may apply Theorem~\ref{thm:erm-inference} to $\mathcal F_N$ and to $\{\boldsymbol f_N^\circ\}$ to obtain the desired conclusion.
\item Taking $\boldsymbol f_N^\circ=\boldsymbol 0$ in \eqref{eq:erm-optimality} from part~(a) yields \eqref{eq:erm-ht-comparison}, since
$\widehat{\boldsymbol\Psi}_{\mathrm{GD}}(\boldsymbol\theta;\boldsymbol 0)
=\widehat{\boldsymbol\Psi}_{\mathrm{HT}}(\boldsymbol\theta)$.\qedhere
\end{resultparts}
\end{proof}

\subsubsection{Well-separation for convex classes of working models}\label{app:convex-well-separation}

We now provide sufficient conditions for \assumptionref{W} to hold when the class to which the working model belongs is convex. 

\begin{theorem}\label{thm:appendix-convex-well-separation}
Suppose \assumptionref{D1} and \assumptionref{M2} hold and that the set of projected predictions $\{\boldsymbol Q_N\boldsymbol f:\boldsymbol f\in\mathcal F_N\}$ is nonempty, closed and convex\footnote{Note that the convexity condition here follows if the working
model class $\mathcal F_N$ itself is convex. Indeed, for any
$\boldsymbol f,\boldsymbol g\in\mathcal F_N$ and $t\in[0,1]$,
the model $t\boldsymbol f+(1-t)\boldsymbol g$ belongs to $\mathcal F_N$,
and the projected predictions of this model are
$\boldsymbol Q_N\{t\boldsymbol f+(1-t)\boldsymbol g\}
=t\boldsymbol Q_N\boldsymbol f+(1-t)\boldsymbol Q_N\boldsymbol g$.} in $\mathbb R^{N\times q}$. Suppose also that there exists $a>0$ such that, for all sufficiently large $N$, the following bound holds\footnote{Equivalently, for all sufficiently large $N$, every eigenvalue $\lambda_j$ of $\boldsymbol C_N$ is such that either $\lambda_j =0$ or $\lambda_j \geq a$.}
\begin{equation}\label{eq:appendix-design-covariance-lower-bound}
  \boldsymbol v^{\mathsf T}\boldsymbol C_N\boldsymbol v
  \geq a\|\boldsymbol Q_N\boldsymbol v\|^2
  \qquad\text{for every }\boldsymbol v\in\mathbb R^N.
\end{equation}
Then there exist $\kappa>0$ and $N_0$ such that, for every $N\geq N_0$,
$R^{\mathrm{GD}}$ attains its minimum over $\mathcal F_N$ and every
minimizer $\boldsymbol f_N^*$ satisfies the following bound for all
$\boldsymbol f\in\mathcal F_N$
\begin{equation}\label{eq:appendix-convex-well-separation}
\begin{aligned}
 R^{\mathrm{GD}}(\boldsymbol f)-R^{\mathrm{GD}}(\boldsymbol f_N^*)
\geq \kappa\|\boldsymbol Q_N(\boldsymbol f-\boldsymbol f_N^*)\|_N^2.
\end{aligned}
\end{equation}
In particular, \assumptionref{W} holds with $\eta_\epsilon=\kappa\epsilon^2$.
\end{theorem}

\begin{proof}
We first show the existence of a minimizer of $R^{\mathrm{GD}}$.
Fix $N$ sufficiently large that \eqref{eq:appendix-design-covariance-lower-bound} holds and such that $\boldsymbol H_{\boldsymbol\theta_N}$ is positive definite, which is possible by \assumptionref{M2}.
For a collection $\boldsymbol v=(\boldsymbol v_i)_{i\in U}$, let $\boldsymbol V$ be the matrix with $i$th row $\boldsymbol v_i^{\mathsf T}$. First, we have
\begin{equation}\label{eq:appendix-projected-trace-lower-bound}
\begin{aligned}
 \operatorname{tr}\!\left[
 \boldsymbol H_{\boldsymbol\theta_N}^{-1}\boldsymbol\Sigma_N(\boldsymbol v)
 \boldsymbol H_{\boldsymbol\theta_N}^{-1}\right]
 &=\frac n{N^2}\left\|\boldsymbol C_N^{1/2}\boldsymbol V
                   \boldsymbol H_{\boldsymbol\theta_N}^{-1}\right\|_F^2
 \qquad\text{\scriptsize (by definition)}\\
 &\geq\frac{na}{N^2}\left\|\boldsymbol Q_N\boldsymbol V
                    \boldsymbol H_{\boldsymbol\theta_N}^{-1}\right\|_F^2
 \qquad\text{\scriptsize (by \eqref{eq:appendix-design-covariance-lower-bound} applied to each column)}\\
 &\geq\frac{na}{N^2\|\boldsymbol H_{\boldsymbol\theta_N}\|^2}
                   \|\boldsymbol Q_N\boldsymbol V\|_F^2.  \qquad\text{\scriptsize (since $\|\boldsymbol Q_N\boldsymbol V\|_F
\leq\|\boldsymbol Q_N\boldsymbol V\boldsymbol H_{\boldsymbol\theta_N}^{-1}\|_F
     \|\boldsymbol H_{\boldsymbol\theta_N}\|$)}
\end{aligned}
\end{equation}
Now let $\boldsymbol Z$ and $\boldsymbol F$ be matrices having $i$th rows equal to
$\nabla\ell_{\boldsymbol\theta_N}(\widetilde{\boldsymbol x}_i,y_i)^{\mathsf T}$ and
$\boldsymbol f(\boldsymbol x_i)^{\mathsf T}$, respectively. Since
$\boldsymbol C_N^{1/2}\boldsymbol Q_N=\boldsymbol C_N^{1/2}$, we have
$R^{\mathrm{GD}}(\boldsymbol f)
 =\frac{n}{N^2}
   \left\|\boldsymbol C_N^{1/2}
   (\boldsymbol Q_N\boldsymbol Z-\boldsymbol Q_N\boldsymbol F)
   \boldsymbol H_{\boldsymbol\theta_N}^{-1}\right\|_F^2$,
which shows that the risk is a continuous function of $\boldsymbol Q_N\boldsymbol F$. Then, taking
$\boldsymbol V=\boldsymbol Z-\boldsymbol F$ in \eqref{eq:appendix-projected-trace-lower-bound} gives
$R^{\mathrm{GD}}(\boldsymbol f)$ on the left-hand side by definition, and the lower bound yields
$R^{\mathrm{GD}}(\boldsymbol f)
 \geq \frac{na}{N^2\|\boldsymbol H_{\boldsymbol\theta_N}\|^2}
       \|\boldsymbol Q_N\boldsymbol Z-\boldsymbol Q_N\boldsymbol F\|_F^2$.
Since $\boldsymbol Q_N\boldsymbol Z$ is fixed, the risk tends to infinity
as $\|\boldsymbol Q_N\boldsymbol F\|_F\to\infty$. As a consequence, taking any
$\boldsymbol f_0\in\mathcal F_N$, the set of projected predictions with
risk at most $R^{\mathrm{GD}}(\boldsymbol f_0)$ is bounded. This set is
also nonempty and closed, so it is compact. By continuity, the risk
attains its minimum on this set, and hence over $\mathcal F_N$.

Next, we show well-separation. To this end, fix any minimizer $\boldsymbol f_N^*$ and any $\boldsymbol f\in\mathcal F_N$. By convexity of the set of projected predictions, for each $0<t<1$ there exists a $\boldsymbol f_t\in\mathcal F_N$ such that $\boldsymbol Q_N\boldsymbol f_t
 =(1-t)\boldsymbol Q_N\boldsymbol f_N^*+t\boldsymbol Q_N\boldsymbol f$.
Then, note that
\[
\begin{aligned}
 0 \leq R^{\mathrm{GD}}(\boldsymbol f_t)-R^{\mathrm{GD}}(\boldsymbol f_N^*)
 =t\{R^{\mathrm{GD}}(\boldsymbol f)-R^{\mathrm{GD}}(\boldsymbol f_N^*)\}
 -t(1-t)\operatorname{tr}\!\left[
 \boldsymbol H_{\boldsymbol\theta_N}^{-1}
 \boldsymbol\Sigma_N(\boldsymbol f-\boldsymbol f_N^*)
 \boldsymbol H_{\boldsymbol\theta_N}^{-1}\right],
\end{aligned}
\]
where the inequality holds since $\boldsymbol f_N^*$ minimizes $R^{\mathrm{GD}}$,
and the equality follows by substituting
$\boldsymbol Q_N\boldsymbol f_t
=(1-t)\boldsymbol Q_N\boldsymbol f_N^*+t\boldsymbol Q_N\boldsymbol f$
into the definition of the risk and expanding the squared Frobenius norm.
Then, after rearranging, dividing by $t$ and letting $t\downarrow0$ in the above, we obtain
\[
\begin{aligned}
 R^{\mathrm{GD}}(\boldsymbol f)-R^{\mathrm{GD}}(\boldsymbol f_N^*)
 &\geq\operatorname{tr}\!\left[
 \boldsymbol H_{\boldsymbol\theta_N}^{-1}
 \boldsymbol\Sigma_N(\boldsymbol f-\boldsymbol f_N^*)
 \boldsymbol H_{\boldsymbol\theta_N}^{-1}\right]\geq\frac{na}{N\|\boldsymbol H_{\boldsymbol\theta_N}\|^2}
       \|\boldsymbol Q_N(\boldsymbol f-\boldsymbol f_N^*)\|_N^2 ,
\end{aligned}
\]
where the second inequality applies \eqref{eq:appendix-projected-trace-lower-bound} with $\boldsymbol v=\boldsymbol f-\boldsymbol f_N^*$ and uses $\|\boldsymbol Q_N\boldsymbol V\|_F^2=N\|\boldsymbol Q_N\boldsymbol v\|_N^2$. To conclude, recall that $n/N=N^{-1}\sum_{i\in U}\pi_i\geq c$ by \assumptionref{D1} and $\|\boldsymbol H_{\boldsymbol\theta_N}\|\to\|\boldsymbol H\|$ by \assumptionref{M2}. Thus, the coefficient in the last inequality is bounded below by some $\kappa>0$ for all sufficiently large $N$. This proves \eqref{eq:appendix-convex-well-separation} and yields \assumptionref{W} with $\eta_\epsilon=\kappa\epsilon^2$.
\end{proof}

\subsection{Inference for separable estimating functions}
\label{app:separable-estimating-functions}

In this section, we consider the decomposition of the gradient in
\eqref{eq:separable-gradient-decomposition} and the corresponding estimating equation in
\eqref{eq:separable-gd-estimator}, which yields the separable generalized difference estimator. Throughout, we use \assumptionref{F1} and \assumptionref{S} with the class
$\mathcal G_N$, the measurable fitted working model
$\widehat{\boldsymbol g}_N$, and the deterministic
$\boldsymbol g_N^\circ$ in place of $\mathcal F_N$,
$\widehat{\boldsymbol f}_N$, and $\boldsymbol f_N^\circ$,
respectively. For $i\in U$, we define the residuals
$\boldsymbol r_i(\boldsymbol g)
 =\boldsymbol b(\widetilde{\boldsymbol x}_i,y_i)-\boldsymbol g(\boldsymbol x_i)$, and let $\boldsymbol r(\boldsymbol g)
=(\boldsymbol r_i(\boldsymbol g))_{i\in U}$. In \assumptionref{R1}--\assumptionref{R3}, we use $\boldsymbol r(\boldsymbol g_N^\circ)$ in place of
$\boldsymbol r(\boldsymbol f_N^\circ,\boldsymbol\theta_N)$, unless specified otherwise. We note that, as opposed to the general case, these residuals do not depend on the finite population parameter. 

\subsubsection{Asymptotic linearity and normality}
The theorem below establishes the same results as Theorem~\ref{thm:appendix-estimator-clt} for the separable case. The proof also closely mirrors that of Theorem~\ref{thm:appendix-estimator-clt}, with the main difference being that now the derivative of the separable estimating function coincides with the
population Hessian by \eqref{eq:separable-gd-hessian}, which allows us to dispense with assumption \assumptionref{M3}.

\begin{theorem}
\label{thm:appendix-separable-estimator-clt}
Suppose \assumptionref{D1}, \assumptionref{D3}, \assumptionref{M1}, \assumptionref{M2}, \assumptionref{M4}, \assumptionref{F1}, \assumptionref{S}, \assumptionref{R1}, and \assumptionref{R2}
hold.
The estimating equation \eqref{eq:separable-gd-estimator} with
$\widehat{\boldsymbol g}_N$ has a unique solution with probability
tending to one.\footnote{Once again, we may take a measurable choice of solution whenever one exists and
use any fixed point of $\Theta$ otherwise.} Its solution $\widehat{\boldsymbol\theta}_{\mathrm{GD,sep}}
\coloneqq\widehat{\boldsymbol\theta}_{\mathrm{GD,sep}}(\widehat{\boldsymbol g}_N)$
satisfies
\begin{equation}\label{eq:appendix-separable-linearization}
 \sqrt n(\widehat{\boldsymbol\theta}_{\mathrm{GD,sep}}-\boldsymbol\theta_N)
 =\boldsymbol H_{\boldsymbol\theta_N}^{-1}
    \sqrt n(P_N^\pi-P_N)\boldsymbol r(\boldsymbol g_N^\circ)
    +o_{P_d}(1).
\end{equation}
In particular,
\begin{equation}\label{eq:appendix-separable-clt}
 \sqrt n(\widehat{\boldsymbol\theta}_{\mathrm{GD,sep}}-\boldsymbol\theta_N)
 \overset{d}{\longrightarrow}\mathcal N_q\!\left(\boldsymbol0,
                      \boldsymbol H^{-1}\boldsymbol\Sigma\boldsymbol H^{-1}\right).
\end{equation}
\end{theorem}

\begin{proof}[Asymptotic linearity in Theorem~\ref{thm:appendix-separable-estimator-clt}]
\emph{Step 1: expansion of the estimating function at
$\boldsymbol\theta_N$.}
Using the definition of the estimating function, we obtain
\begin{equation}\label{eq:appendix-separable-estimating-function-expansion}
\begin{aligned}
 \widehat{\boldsymbol\Psi}_{\mathrm{GD,sep}}
       (\boldsymbol\theta_N;\widehat{\boldsymbol g}_N)
 &=P_N\boldsymbol a_{\boldsymbol\theta_N}-P_N\widehat{\boldsymbol g}_N
       -P_N^\pi(\boldsymbol b-\widehat{\boldsymbol g}_N)\\
 &=P_N\nabla\ell_{\boldsymbol\theta_N}
       -(P_N^\pi-P_N)(\boldsymbol b-\widehat{\boldsymbol g}_N)
 \qquad\text{\scriptsize (by the definition in \eqref{eq:separable-gradient-decomposition})}\\
 &=-(P_N^\pi-P_N)(\boldsymbol b-\boldsymbol g_N^\circ)
       +(P_N^\pi-P_N)(\widehat{\boldsymbol g}_N-\boldsymbol g_N^\circ).
 \qquad\text{\scriptsize (since $P_N\nabla\ell_{\boldsymbol\theta_N}
 =\boldsymbol\Psi_N(\boldsymbol\theta_N)=\boldsymbol0$)}
\end{aligned}
\end{equation}
Multiplying \eqref{eq:appendix-separable-estimating-function-expansion} by $\sqrt n$
and applying Lemma~\ref{lem:appendix-vep} yields
\begin{equation}\label{eq:appendix-separable-estimating-function-at-target}
\begin{aligned}
 \sqrt n\,\widehat{\boldsymbol\Psi}_{\mathrm{GD,sep}}
       (\boldsymbol\theta_N;\widehat{\boldsymbol g}_N)
 &=-\sqrt n(P_N^\pi-P_N)\boldsymbol r(\boldsymbol g_N^\circ)
       +\mathbb G_{d,N}(\widehat{\boldsymbol g}_N-\boldsymbol g_N^\circ)\\
 &=-\sqrt n(P_N^\pi-P_N)\boldsymbol r(\boldsymbol g_N^\circ)+o_{P_d}(1).
\end{aligned}
\end{equation}
Applying Corollary~\ref{lem:appendix-fixed-residual-clt} to $\boldsymbol r(\boldsymbol g_N^\circ)$
shows that $\sqrt n(P_N^\pi-P_N)\boldsymbol r(\boldsymbol g_N^\circ)$
is bounded in probability. Thus, we also have
\begin{equation}\label{eq:appendix-separable-estimating-function-at-target-order}
 \bigl\|\widehat{\boldsymbol\Psi}_{\mathrm{GD,sep}}
       (\boldsymbol\theta_N;\widehat{\boldsymbol g}_N)\bigr\|
 =O_{P_d}(n^{-1/2}).
\end{equation}

\emph{Step 2: existence, uniqueness, and consistency of the solution.}
Define $\widehat Q_{N,\mathrm{sep}}(\boldsymbol\theta)
 =P_N\ell_{\boldsymbol\theta}
  -\boldsymbol\theta^{\mathsf T}(P_N^\pi-P_N)\boldsymbol r(\widehat{\boldsymbol g}_N)$.
The first term is the population average of the losses,
so it is convex and twice continuously differentiable on $\Theta$,
while the second term is linear in $\boldsymbol\theta$. Moreover, for
every $\boldsymbol\theta\in\Theta$, we have
$\nabla\widehat Q_{N,\mathrm{sep}}(\boldsymbol\theta)
 =P_N\nabla\ell_{\boldsymbol\theta}
    -(P_N^\pi-P_N)\boldsymbol r(\widehat{\boldsymbol g}_N)
 =\widehat{\boldsymbol\Psi}_{\mathrm{GD,sep}}
       (\boldsymbol\theta;\widehat{\boldsymbol g}_N)$. Consequently, a point of the
open convex set $\Theta$ solves \eqref{eq:separable-gd-estimator} if and
only if it minimizes $\widehat Q_{N,\mathrm{sep}}$ over $\Theta$. Next, we show that such a minimizer exists and is unique. First, note that by \eqref{eq:separable-gd-hessian} the Hessian of $\widehat Q_{N,\mathrm{sep}}$
at $\boldsymbol\theta$ is $\boldsymbol H_{\boldsymbol\theta}$.
Further, for every deterministic positive sequence $r_N\to0$, we have
\begin{equation}\label{eq:appendix-separable-local-hessian}
\begin{aligned}
 &\sup_{\substack{\boldsymbol\theta\in\Theta\\
       \|\boldsymbol\theta-\boldsymbol\theta_N\|\leq r_N}}
       \|\boldsymbol H_{\boldsymbol\theta}-\boldsymbol H\|_F\\
 &\leq\sup_{\substack{\boldsymbol\theta\in\Theta\\
       \|\boldsymbol\theta-\boldsymbol\theta_N\|\leq r_N}}
       \|\boldsymbol H_{\boldsymbol\theta}-\boldsymbol H_{\boldsymbol\theta_N}\|_F
       +\|\boldsymbol H_{\boldsymbol\theta_N}-\boldsymbol H\|_F
 \qquad\text{\scriptsize (by adding and subtracting $\boldsymbol H_{\boldsymbol\theta_N}$ and the triangle inequality)}\\
 &\leq\sup_{\substack{\boldsymbol\theta\in\Theta\\
       \|\boldsymbol\theta-\boldsymbol\theta_N\|\leq r_N}}
       P_N\|\nabla^2\ell_{\boldsymbol\theta}-\nabla^2\ell_{\boldsymbol\theta_N}\|_F
       +\|\boldsymbol H_{\boldsymbol\theta_N}-\boldsymbol H\|_F
 \qquad\text{\scriptsize (by the triangle inequality)}\\
 &\longrightarrow0.
 \qquad\text{\scriptsize (by \assumptionref{M2} and \assumptionref{M4})}
\end{aligned}
\end{equation}

Now let $r_N=n^{-1/4}$ and $\gamma=\lambda_{\min}(\boldsymbol H)>0$.
Then $r_N\to0$, so $\mathcal C_N=\{\boldsymbol\theta\in\mathbb R^q:\|\boldsymbol\theta-\boldsymbol\theta_N\|\leq r_N\}\subseteq\mathcal B_N$ for all sufficiently large $N$ by \assumptionref{M1}.
By \eqref{eq:appendix-separable-local-hessian}, we have $\sup_{\boldsymbol\theta\in\mathcal C_N}\|\boldsymbol H_{\boldsymbol\theta}-\boldsymbol H\|\leq\sup_{\boldsymbol\theta\in\mathcal C_N}\|\boldsymbol H_{\boldsymbol\theta}-\boldsymbol H\|_F<\gamma/2$ for all sufficiently large $N$.
Thus, as in \eqref{eq:appendix-positive-local-curvature}, $\boldsymbol v^{\mathsf T}\boldsymbol H_{\boldsymbol\theta}\boldsymbol v\geq(\gamma/2)\|\boldsymbol v\|^2$ for every $\boldsymbol\theta\in\mathcal C_N$ and $\boldsymbol v\in\mathbb R^q$.
Hence $\widehat Q_{N,\mathrm{sep}}$ is strictly convex on $\mathcal C_N$.
Further, by \eqref{eq:appendix-separable-estimating-function-at-target-order}, $\|\widehat{\boldsymbol\Psi}_{\mathrm{GD,sep}}(\boldsymbol\theta_N;\widehat{\boldsymbol g}_N)\|/r_N=O_{P_d}(n^{-1/4})=o_{P_d}(1)$, so the event
\[
 E_N=\left\{\|\widehat{\boldsymbol\Psi}_{\mathrm{GD,sep}}(\boldsymbol\theta_N;\widehat{\boldsymbol g}_N)\|<\frac{\gamma r_N}{4}\right\}
\]
satisfies $P_d(E_N)\to1$. On $E_N$, the inequality \eqref{eq:appendix-boundary-inequality} in Step~2 of the proof of Theorem~\ref{thm:appendix-estimator-clt} yields, for every $\|\boldsymbol v\|=r_N$,
\[
 \widehat Q_{N,\mathrm{sep}}(\boldsymbol\theta_N+\boldsymbol v)-\widehat Q_{N,\mathrm{sep}}(\boldsymbol\theta_N)
 \geq-r_N\|\widehat{\boldsymbol\Psi}_{\mathrm{GD,sep}}(\boldsymbol\theta_N;\widehat{\boldsymbol g}_N)\|+\frac{\gamma}{4}r_N^2>0.
\]
Since $\widehat Q_{N,\mathrm{sep}}$ is continuous, it attains a minimum on $\mathcal C_N$. The inequality above shows that a minimizer, say $\boldsymbol\theta^*$, satisfies $\|\boldsymbol\theta^*-\boldsymbol\theta_N\|<r_N$ on $E_N$.
By strict convexity on $\mathcal C_N$ and convexity on $\Theta$, the same argument as in Step~2 of that proof shows that $\boldsymbol\theta^*$ is the unique minimizer over $\Theta$. Hence $\widehat{\boldsymbol\theta}_{\mathrm{GD,sep}}=\boldsymbol\theta^*$ on $E_N$, which yields
\begin{equation}\label{eq:appendix-separable-localization}
 P_d\!\left\{\|\widehat{\boldsymbol\theta}_{\mathrm{GD,sep}}-\boldsymbol\theta_N\|\leq r_N\right\}\geq P_d(E_N)\longrightarrow1.
\end{equation}
Since $r_N\to0$, this also implies $\widehat{\boldsymbol\theta}_{\mathrm{GD,sep}}-\boldsymbol\theta_N=o_{P_d}(1)$.

\emph{Step 3: asymptotic linearity.} On $E_N$, let $\overline{\boldsymbol H}_N=\int_0^1\boldsymbol H_{\boldsymbol\theta_N+t(\widehat{\boldsymbol\theta}_{\mathrm{GD,sep}}-\boldsymbol\theta_N)}\,dt$, and set $\overline{\boldsymbol H}_N=\boldsymbol H$ on $E_N^c$.
On $E_N$, $\boldsymbol\theta_N+t(\widehat{\boldsymbol\theta}_{\mathrm{GD,sep}}-\boldsymbol\theta_N)\in\mathcal C_N$ for every $0\leq t\leq1$. Applying the fundamental theorem of calculus to each coordinate of the estimating function along this segment and using \eqref{eq:separable-gd-hessian} yields
\begin{equation}\label{eq:appendix-separable-estimating-function-integral-expansion}
\boldsymbol0=\widehat{\boldsymbol\Psi}_{\mathrm{GD,sep}}(\widehat{\boldsymbol\theta}_{\mathrm{GD,sep}};\widehat{\boldsymbol g}_N)
 =\widehat{\boldsymbol\Psi}_{\mathrm{GD,sep}}(\boldsymbol\theta_N;\widehat{\boldsymbol g}_N)+\overline{\boldsymbol H}_N(\widehat{\boldsymbol\theta}_{\mathrm{GD,sep}}-\boldsymbol\theta_N).
\end{equation}
On $E_N$, we also have $\|\overline{\boldsymbol H}_N-\boldsymbol H\|_F\leq\sup_{\boldsymbol\theta\in\mathcal C_N}\|\boldsymbol H_{\boldsymbol\theta}-\boldsymbol H\|_F\to0$ by \eqref{eq:appendix-separable-local-hessian}. Thus, $\overline{\boldsymbol H}_N\overset{P_d}{\longrightarrow}\boldsymbol H$.
Integrating the bound $\boldsymbol v^{\mathsf T}\boldsymbol H_{\boldsymbol\theta}\boldsymbol v\geq(\gamma/2)\|\boldsymbol v\|^2$ from Step~2 yields $\boldsymbol v^{\mathsf T}\overline{\boldsymbol H}_N\boldsymbol v\geq(\gamma/2)\|\boldsymbol v\|^2$ for every $\boldsymbol v\in\mathbb R^q$ on $E_N$. Thus $\overline{\boldsymbol H}_N^{-1}\overset{P_d}{\longrightarrow}\boldsymbol H^{-1}$ by continuity of matrix inversion. By \assumptionref{M2}, $\boldsymbol H_{\boldsymbol\theta_N}^{-1}\to\boldsymbol H^{-1}$ as well. It then follows that $\|\overline{\boldsymbol H}_N^{-1}-\boldsymbol H_{\boldsymbol\theta_N}^{-1}\|=o_{P_d}(1)$.

Next, solving \eqref{eq:appendix-separable-estimating-function-integral-expansion} on $E_N$ and multiplying by $\sqrt n$, we obtain
\begin{equation}\label{eq:appendix-separable-root-expansion}
 \sqrt n(\widehat{\boldsymbol\theta}_{\mathrm{GD,sep}}-\boldsymbol\theta_N)
 =-\overline{\boldsymbol H}_N^{-1}\sqrt n\,\widehat{\boldsymbol\Psi}_{\mathrm{GD,sep}}(\boldsymbol\theta_N;\widehat{\boldsymbol g}_N)
 =-\boldsymbol H_{\boldsymbol\theta_N}^{-1}\sqrt n\,\widehat{\boldsymbol\Psi}_{\mathrm{GD,sep}}(\boldsymbol\theta_N;\widehat{\boldsymbol g}_N)+o_{P_d}(1),
\end{equation}
where the second equality follows since, as established above, $\|\overline{\boldsymbol H}_N^{-1}-\boldsymbol H_{\boldsymbol\theta_N}^{-1}\|=o_{P_d}(1)$ and $\sqrt n\,\widehat{\boldsymbol\Psi}_{\mathrm{GD,sep}}(\boldsymbol\theta_N;\widehat{\boldsymbol g}_N)\allowbreak=O_{P_d}(1)$ by \eqref{eq:appendix-separable-estimating-function-at-target-order}.
Finally, since $P_d(E_N)\to1$, substituting \eqref{eq:appendix-separable-estimating-function-at-target} into \eqref{eq:appendix-separable-root-expansion} yields \eqref{eq:appendix-separable-linearization}.
\end{proof}

\begin{proof}[Asymptotic normality in Theorem~\ref{thm:appendix-separable-estimator-clt}]
By assumptions \assumptionref{R1} and \assumptionref{R2} with $\boldsymbol r(\boldsymbol g_N^\circ)$, Corollary~\ref{lem:appendix-fixed-residual-clt} applies to $\boldsymbol r(\boldsymbol g_N^\circ)$. Thus, \assumptionref{M2} and Slutsky's theorem applied to \eqref{eq:appendix-separable-linearization} imply \eqref{eq:appendix-separable-clt}.
\end{proof}

\subsubsection{Estimation of the asymptotic covariance}
\label{app:separable-covariance-estimation}

To estimate the limiting covariance in \eqref{eq:appendix-separable-clt}, we use a ``sandwich'' estimator, as we did in the general case. In particular, we consider
\begin{equation}\label{eq:appendix-separable-covariance-estimator}
 \widehat{\boldsymbol V}^{\mathrm{sep}}_N
 =\boldsymbol H_{\widehat{\boldsymbol\theta}_{\mathrm{GD,sep}}}^{-1}
   \widehat{\boldsymbol\Sigma}_N
       \{\boldsymbol r(\widehat{\boldsymbol g}_N)\}
   \boldsymbol H_{\widehat{\boldsymbol\theta}_{\mathrm{GD,sep}}}^{-1}.
\end{equation}
In the above, we let $\widehat{\boldsymbol V}^{\mathrm{sep}}_{N,\mathrm{HT}}$ and $\widehat{\boldsymbol V}^{\mathrm{sep}}_{N,\mathrm{SYG}}$ denote the estimators obtained by substituting $\widehat{\boldsymbol\Sigma}_{N,\mathrm{HT}}$ and $\widehat{\boldsymbol\Sigma}_{N,\mathrm{SYG}}$, respectively, into \eqref{eq:appendix-separable-covariance-estimator}.

\begin{theorem}
\label{thm:appendix-separable-covariance-consistency}
Suppose \assumptionref{D2} and the assumptions of Theorem~\ref{thm:appendix-separable-estimator-clt} hold.
For fixed-size designs,
\begin{equation}\label{eq:appendix-separable-syg-covariance-consistency}
 \widehat{\boldsymbol V}^{\mathrm{sep}}_{N,\mathrm{SYG}}
 \overset{P_d}{\longrightarrow}\boldsymbol H^{-1}\boldsymbol\Sigma\boldsymbol H^{-1}.
\end{equation}
For a general sampling design, possibly of random size, if \assumptionref{R3} also holds, then
\begin{equation}\label{eq:appendix-separable-ht-covariance-consistency}
 \widehat{\boldsymbol V}^{\mathrm{sep}}_{N,\mathrm{HT}}
 \overset{P_d}{\longrightarrow}\boldsymbol H^{-1}\boldsymbol\Sigma\boldsymbol H^{-1}.
\end{equation}
\end{theorem}

\begin{proof}[Proof of Theorem~\ref{thm:appendix-separable-covariance-consistency}]
We start with the convergence of $\widehat{\boldsymbol\Sigma}_N\{\boldsymbol r(\widehat{\boldsymbol g}_N)\}$, which is easy to show by following the proof of Theorem~\ref{thm:appendix-covariance-consistency}.
First, Step~1 of the proof of Theorem~\ref{thm:appendix-covariance-consistency}, applied to the deterministic residuals $\boldsymbol r(\boldsymbol g_N^\circ)$, yields $\|\widehat{\boldsymbol\Sigma}_N\{\boldsymbol r(\boldsymbol g_N^\circ)\}-\boldsymbol\Sigma_N\{\boldsymbol r(\boldsymbol g_N^\circ)\}\|_F=o_{P_d}(1)$ for $\widehat{\boldsymbol\Sigma}_{N,\mathrm{HT}}$ under \assumptionref{R3} and for $\widehat{\boldsymbol\Sigma}_{N,\mathrm{SYG}}$ under fixed-size sampling designs.
Further, since $\boldsymbol r(\boldsymbol g)=\boldsymbol b-\boldsymbol g$, assumption \assumptionref{S} implies
$\|\boldsymbol r(\widehat{\boldsymbol g}_N)-\boldsymbol r(\boldsymbol g_N^\circ)\|_N
 =\|\widehat{\boldsymbol g}_N-\boldsymbol g_N^\circ\|_N=o_{P_d}(1).$
Thus, by the argument in Step~3 of the same proof, replacing $\boldsymbol r(\boldsymbol g_N^\circ)$ by $\boldsymbol r(\widehat{\boldsymbol g}_N)$ in $\widehat{\boldsymbol\Sigma}_N$ changes the estimate by $o_{P_d}(1)$ in Frobenius norm. Together with \assumptionref{R2}, this implies $\widehat{\boldsymbol\Sigma}_N\{\boldsymbol r(\widehat{\boldsymbol g}_N)\}\overset{P_d}{\longrightarrow}\boldsymbol\Sigma$.

Next, we turn to establishing convergence of $\boldsymbol H_{\widehat{\boldsymbol\theta}_{\mathrm{GD,sep}}}$. 
By \eqref{eq:appendix-separable-localization}, $P_d\{\|\widehat{\boldsymbol\theta}_{\mathrm{GD,sep}}-\boldsymbol\theta_N\|\leq n^{-1/4}\}\to1$. Thus, \eqref{eq:appendix-separable-local-hessian} implies $\boldsymbol H_{\widehat{\boldsymbol\theta}_{\mathrm{GD,sep}}}\overset{P_d}{\longrightarrow}\boldsymbol H$.
Since $\boldsymbol H$ is positive definite by \assumptionref{M2}, $\boldsymbol H_{\widehat{\boldsymbol\theta}_{\mathrm{GD,sep}}}$ is nonsingular with probability tending to one, and, by continuity of matrix inversion\footnote{To be precise, we can set the inverse equal to zero on samples for which $\boldsymbol H_{\widehat{\boldsymbol\theta}_{\mathrm{GD,sep}}}$ is singular.},
\begin{equation}\label{eq:appendix-separable-fitted-hessian}
 \boldsymbol H_{\widehat{\boldsymbol\theta}_{\mathrm{GD,sep}}}^{-1}
 \overset{P_d}{\longrightarrow}\boldsymbol H^{-1}.
\end{equation}
By continuity of matrix multiplication in \eqref{eq:appendix-separable-covariance-estimator}, we obtain \eqref{eq:appendix-separable-syg-covariance-consistency} and \eqref{eq:appendix-separable-ht-covariance-consistency}.
\end{proof}

\subsubsection{Design-optimal risk and estimation procedure}

To obtain the fitting criterion in the separable case, we take the trace of the design covariance of the leading term in \eqref{eq:appendix-separable-linearization}, with $\boldsymbol g$ in place of $\boldsymbol g_N^\circ$. This yields the design-optimal risk
\begin{equation}\label{eq:appendix-separable-design-optimal-risk}
 R^{\mathrm{sep}}(\boldsymbol g)
 =\operatorname{tr}\!\left[
   \boldsymbol H_{\boldsymbol\theta_N}^{-1}
   \boldsymbol\Sigma_N\{\boldsymbol r(\boldsymbol g)\}
   \boldsymbol H_{\boldsymbol\theta_N}^{-1}\right].
\end{equation}

As in the general case, we let the corresponding design-optimal empirical risk be
\begin{equation}\label{eq:appendix-separable-design-optimal-empirical-risk}
 \widehat R^{\mathrm{sep}}(\boldsymbol g)
 =\operatorname{tr}\!\left[
   \boldsymbol H_{\widetilde{\boldsymbol\theta}_{\mathrm{sep}}}^{-1}
   \widehat{\boldsymbol\Sigma}_N\{\boldsymbol r(\boldsymbol g)\}
   \boldsymbol H_{\widetilde{\boldsymbol\theta}_{\mathrm{sep}}}^{-1}\right].
\end{equation}
Once again, we write $\widehat R^{\mathrm{sep}}_{\mathrm{HT}}$ when using $\widehat{\boldsymbol\Sigma}_{N,\mathrm{HT}}$ and $\widehat R^{\mathrm{sep}}_{\mathrm{SYG}}$ when using $\widehat{\boldsymbol\Sigma}_{N,\mathrm{SYG}}$ for a fixed-size design.

We impose the following condition on the preliminary estimate, which replaces \assumptionref{P} in the separable case:
\begin{description}
\item[\assumptionlabel{P-sep}] The preliminary estimate $\widetilde{\boldsymbol\theta}_{\mathrm{sep}}$ takes values in $\Theta$ and satisfies
\begin{equation}\label{eq:appendix-separable-preliminary-estimate-consistency}
 \|\widetilde{\boldsymbol\theta}_{\mathrm{sep}}-\boldsymbol\theta_N\|=o_{P_d}(1).
\end{equation}
\end{description}
We remark that in the assumption above, unlike in \assumptionref{P}, we only require consistency of $\widetilde{\boldsymbol\theta}_{\mathrm{sep}}$ since the residuals $\boldsymbol r(\boldsymbol g)$ do not depend on $\boldsymbol\theta$ and the preliminary estimate enters the empirical risk only through the population Hessian, whose local convergence is instead established using assumptions \assumptionref{M2} and \assumptionref{M4}.
Clearly, when \assumptionref{R1} and \assumptionref{R2} hold for $(\boldsymbol b(\widetilde{\boldsymbol x}_i,y_i))_{i\in U}$, one may take $\widetilde{\boldsymbol\theta}_{\mathrm{sep}}=\widehat{\boldsymbol\theta}_{\mathrm{HT,sep}}$, since, in that case, consistency follows by Theorem~\ref{thm:appendix-separable-estimator-clt} with $\boldsymbol g=\boldsymbol 0$.

\begin{algorithm}[H]
\caption{$M$-estimation with design-optimal fitting for separable estimating functions}
\label{alg:separable-risk-fitting}
\begin{enumerate}
 \item Compute a preliminary estimate $\widetilde{\boldsymbol\theta}_{\mathrm{sep}}$ satisfying \assumptionref{P-sep}, for instance by taking $\widetilde{\boldsymbol\theta}_{\mathrm{sep}}=\widehat{\boldsymbol\theta}_{\mathrm{HT,sep}}$.
 \item Using
 $\widetilde{\boldsymbol\theta}_{\mathrm{sep}}$, fit $\widehat{\boldsymbol g}_N$
 by minimizing $\widehat R^{\mathrm{sep}}(\boldsymbol g)$ in
 \eqref{eq:appendix-separable-design-optimal-empirical-risk} over $\mathcal G_N$.
 \item Holding $\widehat{\boldsymbol g}_N$ fixed, solve
 \eqref{eq:separable-gd-estimator} to obtain $\widehat{\boldsymbol\theta}_{\mathrm{GD,sep}}$.
 \item Compute $\widehat{\boldsymbol V}^{\mathrm{sep}}_{N,\mathrm{HT}}$ and $\widehat{\boldsymbol V}^{\mathrm{sep}}_{N,\mathrm{SYG}}$ using
 \eqref{eq:appendix-separable-covariance-estimator} for random-size and fixed-size designs, respectively.
 For $0<\alpha<1$, let $z_{1-\alpha/2}$ be the $1-\alpha/2$ quantile of the standard normal
 distribution, and, for each coordinate $k=1,\ldots,q$, report the marginal Wald confidence interval at nominal level $100(1-\alpha)\%$
 \[
 \left[
   (\widehat{\boldsymbol\theta}_{\mathrm{GD,sep}})_k
   -z_{1-\alpha/2}\sqrt{\frac{(\widehat{\boldsymbol V}^{\mathrm{sep}}_{N,\mathrm{HT}})_{kk}}{n}},
   \;(\widehat{\boldsymbol\theta}_{\mathrm{GD,sep}})_k
   +z_{1-\alpha/2}\sqrt{\frac{(\widehat{\boldsymbol V}^{\mathrm{sep}}_{N,\mathrm{HT}})_{kk}}{n}}
 \right]
 \]
 for random-size designs (whenever $(\widehat{\boldsymbol V}^{\mathrm{sep}}_{N,\mathrm{HT}})_{kk}$ is nonnegative), or
 \[
 \left[
   (\widehat{\boldsymbol\theta}_{\mathrm{GD,sep}})_k
   -z_{1-\alpha/2}\sqrt{\frac{(\widehat{\boldsymbol V}^{\mathrm{sep}}_{N,\mathrm{SYG}})_{kk}}{n}},
   \;(\widehat{\boldsymbol\theta}_{\mathrm{GD,sep}})_k
   +z_{1-\alpha/2}\sqrt{\frac{(\widehat{\boldsymbol V}^{\mathrm{sep}}_{N,\mathrm{SYG}})_{kk}}{n}}
 \right]
 \]
 for fixed-size designs. For each coordinate $k$ such that $(\boldsymbol H^{-1}\boldsymbol\Sigma\boldsymbol H^{-1})_{kk}>0$, the interval has asymptotic design coverage $1-\alpha$.
\end{enumerate}
\end{algorithm}
In several cases $\boldsymbol H_{\boldsymbol\theta}$ is constant in $\boldsymbol\theta$, so we can use its known value in \eqref{eq:appendix-separable-design-optimal-empirical-risk}. In this case, one may omit the preliminary estimation step in Procedure~\ref{alg:separable-risk-fitting}, and \assumptionref{P-sep} becomes unnecessary for the results below. For instance, for the finite population mean in Example~\ref{ex:population-mean}, $H_\theta=1$. The Hessian is also known and constant in $\boldsymbol\theta$ for the finite population least squares regression of $y_i$ on $\boldsymbol x_i$. In particular, with the squared error loss $\ell_{\boldsymbol\theta}(\widetilde{\boldsymbol x},y)=(y-\boldsymbol x^{\mathsf T}\boldsymbol\theta)^2/2$, the Hessian is $\boldsymbol H_{\boldsymbol\theta}=N^{-1}\sum_{i\in U}\boldsymbol x_i\boldsymbol x_i^{\mathsf T}$, which need not be estimated since the auxiliary variables $\boldsymbol x_i$ are observed for every unit in $U$.

\subsubsection{Uniform convergence of the design-optimal empirical risks}
\label{app:separable-uniform-design-optimal-empirical-risks}

\begin{theorem}
\label{thm:appendix-separable-uniform-risk}
Suppose \assumptionref{D1}--\assumptionref{D4*}, \assumptionref{M1}, \assumptionref{M2}, \assumptionref{M4}, \assumptionref{F1}, \assumptionref{U1}, \assumptionref{U2}, and \assumptionref{P-sep} hold, with \assumptionref{U1} and \assumptionref{U2} imposed on $\boldsymbol r(\boldsymbol g)$ over $\mathcal G_N$.
For a general sampling design,
\begin{equation}\label{eq:appendix-separable-uniform-ht-risk}
 \sup_{\boldsymbol g\in\mathcal G_N}
 \bigl|\widehat R^{\mathrm{sep}}_{\mathrm{HT}}(\boldsymbol g)
             -R^{\mathrm{sep}}(\boldsymbol g)\bigr|=o_{P_d}(1).
\end{equation}
If the design has fixed size, then
\begin{equation}\label{eq:appendix-separable-uniform-syg-risk}
 \sup_{\boldsymbol g\in\mathcal G_N}
 \bigl|\widehat R^{\mathrm{sep}}_{\mathrm{SYG}}(\boldsymbol g)
             -R^{\mathrm{sep}}(\boldsymbol g)\bigr|=o_{P_d}(1).
\end{equation}
\end{theorem}

\begin{proof}
Since the two bounds in \eqref{eq:appendix-uniform-residual-bounds} follow from \assumptionref{U1} and \assumptionref{U2}, we can apply Lemma~\ref{lem:appendix-uniform-covariance} with $\boldsymbol v_i=\boldsymbol b(\widetilde{\boldsymbol x}_i,y_i)$ and $\mathcal G_N$ in place of $\mathcal F_N$ to obtain
\begin{equation}\label{eq:appendix-separable-uniform-covariance}
 \sup_{\boldsymbol g\in\mathcal G_N}
 \left\|\widehat{\boldsymbol\Sigma}_N\{\boldsymbol r(\boldsymbol g)\}
       -\boldsymbol\Sigma_N\{\boldsymbol r(\boldsymbol g)\}\right\|_F=o_{P_d}(1)
\end{equation}

for $\widehat{\boldsymbol\Sigma}_{N,\mathrm{HT}}$ and, under fixed-size sampling, for $\widehat{\boldsymbol\Sigma}_{N,\mathrm{SYG}}$.
By the trace bound in \eqref{eq:appendix-uniform-risk-at-target}, we then have uniform convergence to $R^{\mathrm{sep}}(\boldsymbol g)$ when the empirical risk is evaluated with $\boldsymbol H_{\boldsymbol\theta_N}^{-1}$.

By \assumptionref{P-sep}, we can then choose a deterministic $\rho_N\downarrow0$ such that $P_d\{\|\widetilde{\boldsymbol\theta}_{\mathrm{sep}}-\boldsymbol\theta_N\|\leq\rho_N\}\to1$. Applying \eqref{eq:appendix-separable-local-hessian} with $r_N=\rho_N$ implies $\boldsymbol H_{\widetilde{\boldsymbol\theta}_{\mathrm{sep}}}\overset{P_d}{\longrightarrow}\boldsymbol H$. Thus, by \assumptionref{M2} and continuity of matrix inversion, we have $\|\boldsymbol H_{\widetilde{\boldsymbol\theta}_{\mathrm{sep}}}^{-1}-\boldsymbol H_{\boldsymbol\theta_N}^{-1}\|=o_{P_d}(1)$.
For each $\boldsymbol g\in\mathcal G_N$, we then compare
$\operatorname{tr}\!\left[\boldsymbol H_{\boldsymbol\theta_N}^{-1}\widehat{\boldsymbol\Sigma}_N\{\boldsymbol r(\boldsymbol g)\}\boldsymbol H_{\boldsymbol\theta_N}^{-1}\right]$
with $\widehat R^{\mathrm{sep}}(\boldsymbol g)=\operatorname{tr}\!\left[\boldsymbol H_{\widetilde{\boldsymbol\theta}_{\mathrm{sep}}}^{-1}\widehat{\boldsymbol\Sigma}_N\{\boldsymbol r(\boldsymbol g)\}\boldsymbol H_{\widetilde{\boldsymbol\theta}_{\mathrm{sep}}}^{-1}\right]$.
However, since $\boldsymbol r(\boldsymbol g)=\boldsymbol b-\boldsymbol g$ does not depend on $\boldsymbol\theta$, only the factors $\boldsymbol H_{\boldsymbol\theta_N}^{-1}$ and $\boldsymbol H_{\widetilde{\boldsymbol\theta}_{\mathrm{sep}}}^{-1}$ differ. Thus, the bound in \eqref{eq:appendix-uniform-preliminary-risk-replacement} implies
\[
\begin{aligned}
 &\sup_{\boldsymbol g\in\mathcal G_N}
 \left|\widehat R^{\mathrm{sep}}(\boldsymbol g)
       -\operatorname{tr}\!\left[\boldsymbol H_{\boldsymbol\theta_N}^{-1}
       \widehat{\boldsymbol\Sigma}_N\{\boldsymbol r(\boldsymbol g)\}
       \boldsymbol H_{\boldsymbol\theta_N}^{-1}\right]\right|\\
 &\leq\frac{\sqrt q\,n(1+c_2)}{Nc^2c_2}
       \|\boldsymbol H_{\widetilde{\boldsymbol\theta}_{\mathrm{sep}}}^{-1}-\boldsymbol H_{\boldsymbol\theta_N}^{-1}\|
       \bigl(\|\boldsymbol H_{\widetilde{\boldsymbol\theta}_{\mathrm{sep}}}^{-1}\|+\|\boldsymbol H_{\boldsymbol\theta_N}^{-1}\|\bigr)
       \sup_{\boldsymbol g\in\mathcal G_N}P_N\|\boldsymbol r(\boldsymbol g)\|^2
 =o_{P_d}(1),
\end{aligned}
\]
where the last equality follows from $\|\boldsymbol H_{\widetilde{\boldsymbol\theta}_{\mathrm{sep}}}^{-1}-\boldsymbol H_{\boldsymbol\theta_N}^{-1}\|=o_{P_d}(1)$, \assumptionref{U1}, and $n/N\to\lambda$. Combining this bound with the uniform convergence established in \eqref{eq:appendix-separable-uniform-covariance} shows \eqref{eq:appendix-separable-uniform-ht-risk} and \eqref{eq:appendix-separable-uniform-syg-risk}.
\end{proof}
\par

\subsubsection{Inferential results from design-optimal empirical risk minimization}
\label{app:separable-erm-inference}

Below, we use condition \assumptionref{W} of Subsection~\ref{subsec:design-optimal-erm-inference} with $R^{\mathrm{sep}}$, $\mathcal G_N$, and $\boldsymbol g_N^*$ in place of $R^{\mathrm{GD}}$, $\mathcal F_N$, and $\boldsymbol f_N^*$, respectively.

\begin{theorem}
\label{thm:appendix-separable-stability}
Suppose the assumptions of Theorem~\ref{thm:appendix-separable-uniform-risk} and \assumptionref{W} hold. Suppose also that, for some nonnegative $\xi_N=o_{P_d}(1)$, on $\{\widehat{\boldsymbol g}_N\in\mathcal G_N\}$,
\begin{equation}\label{eq:appendix-separable-approximate-erm}
 \widehat R^{\mathrm{sep}}(\widehat{\boldsymbol g}_N)
 \leq\inf_{\boldsymbol g\in\mathcal G_N}\widehat R^{\mathrm{sep}}(\boldsymbol g)+\xi_N.
\end{equation}
Then
\begin{equation}\label{eq:appendix-separable-projected-stability}
 \|\boldsymbol Q_N(\widehat{\boldsymbol g}_N-\boldsymbol g_N^*)\|_N=o_{P_d}(1).
\end{equation}
\end{theorem}

\begin{proof}
By Theorem~\ref{thm:appendix-separable-uniform-risk}, $\widehat R^{\mathrm{sep}}$ converges uniformly to $R^{\mathrm{sep}}$ over $\mathcal G_N$. Since $P_d(\widehat{\boldsymbol g}_N\in\mathcal G_N)\to1$ by \assumptionref{F1}, the proof of Theorem~\ref{thm:appendix-stability-from-minimization} applies with \eqref{eq:appendix-separable-approximate-erm} and \assumptionref{W}, implying \eqref{eq:appendix-separable-projected-stability}.
\end{proof}

\begin{theorem}
\label{thm:appendix-separable-erm-inference}
Suppose the assumptions of Theorem~\ref{thm:appendix-separable-stability} hold and \assumptionref{R2} holds with $\boldsymbol r(\boldsymbol g_N^*)$ in place of $\boldsymbol r(\boldsymbol g_N^\circ)$. With this substitution throughout, the estimator from Procedure~\ref{alg:separable-risk-fitting} satisfies the asymptotic linearity and normality conclusions of Theorem~\ref{thm:appendix-separable-estimator-clt}. The covariance consistency conclusions of Theorem~\ref{thm:appendix-separable-covariance-consistency} also hold.
\end{theorem}

\begin{proof}[Proof of Theorem~\ref{thm:appendix-separable-erm-inference}]
\emph{Step 1: asymptotic linearity and normality of $\widehat{\boldsymbol\theta}_{\mathrm{GD,sep}}$.}
Let $\widehat{\boldsymbol g}_N^\dagger=\boldsymbol g_N^*+\boldsymbol Q_N(\widehat{\boldsymbol g}_N-\boldsymbol g_N^*)$. With \eqref{eq:appendix-separable-projected-stability} and the estimating function in \eqref{eq:separable-gd-estimating-function}, the argument in Step~1 of the proof of Theorem~\ref{thm:erm-inference} applies in exactly the same way. Thus, applying Theorem~\ref{thm:appendix-separable-estimator-clt} with $\widehat{\boldsymbol g}_N^\dagger$ and $\boldsymbol g_N^*$ yields $\sqrt n(\widehat{\boldsymbol\theta}_{\mathrm{GD,sep}}-\boldsymbol\theta_N)
 =\boldsymbol H_{\boldsymbol\theta_N}^{-1}
  \sqrt n(P_N^\pi-P_N)\boldsymbol r(\boldsymbol g_N^*)+o_{P_d}(1)$,
and the normal limit in \eqref{eq:appendix-separable-clt} follows as well.

\emph{Step 2: convergence of $\widehat{\boldsymbol V}^{\mathrm{sep}}_N$.}
We first show that $\left\|\widehat{\boldsymbol\Sigma}_N\{\boldsymbol r(\widehat{\boldsymbol g}_N)\}
       -\boldsymbol\Sigma_N\{\boldsymbol r(\boldsymbol g_N^*)\}\right\|_F
 =o_{P_d}(1)$
for $\widehat{\boldsymbol\Sigma}_{N,\mathrm{HT}}$ and, under fixed-size sampling, for $\widehat{\boldsymbol\Sigma}_{N,\mathrm{SYG}}$.
Applying the decomposition in \eqref{eq:appendix-ht-covariance-error-decomposition} to the separable residuals, we find that term $A$ is zero since $\boldsymbol r(\boldsymbol g)=\boldsymbol b-\boldsymbol g$ does not depend on $\boldsymbol\theta$. Term $B$ is $o_{P_d}(1)$ by \eqref{eq:appendix-separable-uniform-covariance} and \assumptionref{F1}. For term $C$, the same bound as in the proof of Theorem~\ref{thm:erm-inference} applies by \eqref{eq:appendix-separable-projected-stability} and \assumptionref{U1}. This shows that $\left\|\widehat{\boldsymbol\Sigma}_N\{\boldsymbol r(\widehat{\boldsymbol g}_N)\}
       -\boldsymbol\Sigma_N\{\boldsymbol r(\boldsymbol g_N^*)\}\right\|_F
 =o_{P_d}(1)$, and \assumptionref{R2} then implies $\widehat{\boldsymbol\Sigma}_N\{\boldsymbol r(\widehat{\boldsymbol g}_N)\}\overset{P_d}{\longrightarrow}\boldsymbol\Sigma$.

Finally, Step~1 yields $\sqrt n\|\widehat{\boldsymbol\theta}_{\mathrm{GD,sep}}-\boldsymbol\theta_N\|=O_{P_d}(1)$, so the same argument we used in the proof of Theorem~\ref{thm:appendix-separable-covariance-consistency} implies \eqref{eq:appendix-separable-fitted-hessian}. By continuity of matrix multiplication, we then obtain \eqref{eq:appendix-separable-ht-covariance-consistency} and \eqref{eq:appendix-separable-syg-covariance-consistency}.
\end{proof}

\begin{corollary}[Asymptotic optimality within the working model class for separable estimating functions]
\label{cor:appendix-separable-erm-no-harm}
\leavevmode
\begin{resultparts}
\item Suppose the assumptions of Theorem~\ref{thm:appendix-separable-erm-inference} hold. Let $\boldsymbol g_N^\circ$ be any deterministic sequence of working models such that
$\inf_{\boldsymbol g\in\mathcal G_N}\|\boldsymbol g-\boldsymbol g_N^\circ\|_N=0$
for each $N$.
Suppose further that \assumptionref{R2} holds for this sequence, with
$\boldsymbol\Sigma_N\{\boldsymbol r(\boldsymbol g_N^\circ)\}\to\boldsymbol\Sigma^\circ$. Then the trace of the asymptotic covariance
of our estimator is no larger than that of
$\widehat{\boldsymbol\theta}_{\mathrm{GD,sep}}(\boldsymbol g_N^\circ)$, that is,
\begin{equation}\label{eq:appendix-separable-erm-optimality}
  \operatorname{tr}(\boldsymbol H^{-1}\boldsymbol\Sigma\boldsymbol H^{-1})
  \leq
  \operatorname{tr}(\boldsymbol H^{-1}\boldsymbol\Sigma^\circ\boldsymbol H^{-1}).
\end{equation}

\item In particular, if $\inf_{\boldsymbol g\in\mathcal G_N}\|\boldsymbol g\|_N=0$ for each $N$ and \assumptionref{R2} holds for the zero working model, with
$\boldsymbol\Sigma_N(\boldsymbol b)\to\boldsymbol\Sigma_{\mathrm{HT,sep}}$,
then the trace of the asymptotic covariance of our estimator is no larger than
that of the unadjusted separable Horvitz--Thompson estimator defined by
$\widehat{\boldsymbol\Psi}_{\mathrm{HT,sep}}
(\widehat{\boldsymbol\theta}_{\mathrm{HT,sep}})=\boldsymbol 0$, that is,
\begin{equation}\label{eq:appendix-separable-erm-ht-comparison}
  \operatorname{tr}(\boldsymbol H^{-1}\boldsymbol\Sigma\boldsymbol H^{-1})
  \leq
  \operatorname{tr}(\boldsymbol H^{-1}\boldsymbol\Sigma_{\mathrm{HT,sep}}\boldsymbol H^{-1}).
\end{equation}
\end{resultparts}
\end{corollary}

\begin{proof}
The proof mirrors that of Corollary~\ref{cor:erm-no-harm}, using Theorem~\ref{thm:appendix-separable-erm-inference} in place of Theorem~\ref{thm:erm-inference}.
\end{proof}

Finally, for separable estimating functions, we obtain the following counterpart of Theorem~\ref{thm:appendix-convex-well-separation}.

\begin{theorem}\label{thm:appendix-separable-convex-well-separation}
Suppose \assumptionref{D1} and \assumptionref{M2} hold and that the set of projected predictions $\{\boldsymbol Q_N\boldsymbol g:\boldsymbol g\in\mathcal G_N\}$ is nonempty, closed and convex in $\mathbb R^{N\times q}$. Suppose also that there exists $a>0$ such that \eqref{eq:appendix-design-covariance-lower-bound} holds for all sufficiently large $N$.
Then there exist $\kappa>0$ and $N_0$ such that, for every $N\geq N_0$,
$R^{\mathrm{sep}}$ attains its minimum over $\mathcal G_N$ and every
minimizer $\boldsymbol g_N^*$ satisfies the following bound for all
$\boldsymbol g\in\mathcal G_N$
\begin{equation}\label{eq:appendix-separable-convex-well-separation}
 R^{\mathrm{sep}}(\boldsymbol g)-R^{\mathrm{sep}}(\boldsymbol g_N^*)
 \geq \kappa\|\boldsymbol Q_N(\boldsymbol g-\boldsymbol g_N^*)\|_N^2.
\end{equation}
In particular, \assumptionref{W} holds with $\eta_\epsilon=\kappa\epsilon^2$.
\end{theorem}

\begin{proof}
By \eqref{eq:appendix-separable-design-optimal-risk}, the same proof as that of Theorem~\ref{thm:appendix-convex-well-separation} applies with $\boldsymbol b(\widetilde{\boldsymbol x}_i,y_i)^{\mathsf T}$ in place of $\nabla\ell_{\boldsymbol\theta_N}(\widetilde{\boldsymbol x}_i,y_i)^{\mathsf T}$ in the $i$th row of $\boldsymbol Z$, and $\boldsymbol g(\boldsymbol x_i)^{\mathsf T}$ in place of $\boldsymbol f(\boldsymbol x_i)^{\mathsf T}$ in the $i$th row of $\boldsymbol F$.
\end{proof}

\section{Additional experiment details}\label{app:additional-experiment-details}

\subsection{Finite population mean estimation}
\label{app:sim-mean}

\paragraph{Fitting the logistic working model.}
The algorithm we use to fit $\widehat g_N$ depends on the fitting criterion.
Starting with LGREG, we maximize the inverse-probability-weighted Bernoulli
log-likelihood using L-BFGS-B starting at
$\boldsymbol\beta=\boldsymbol 0$.
Then, for both the ordinary nonlinear least squares and the design-optimal fits, we use the
Levenberg--Marquardt algorithm, with at most $1000$ function evaluations per starting point.
In particular, we initialize the algorithm once at the value obtained by LGREG and once at each of the eight pairs
$(\beta_0,\beta_1)=(-ba,b)$ with $a\in\{0.15,0.85\}$ and
$b\in\{-15,-5,5,15\}$. 

\paragraph{Mean squared errors.}
In Table~\ref{tab:sim-mean-mse}, we report the MSE of each estimator, as well as the percentage reductions shown in Figure~\ref{fig:loss-matters-efficiency}.

\begin{figure}[H]
\centering
\includegraphics[width=.94\textwidth]{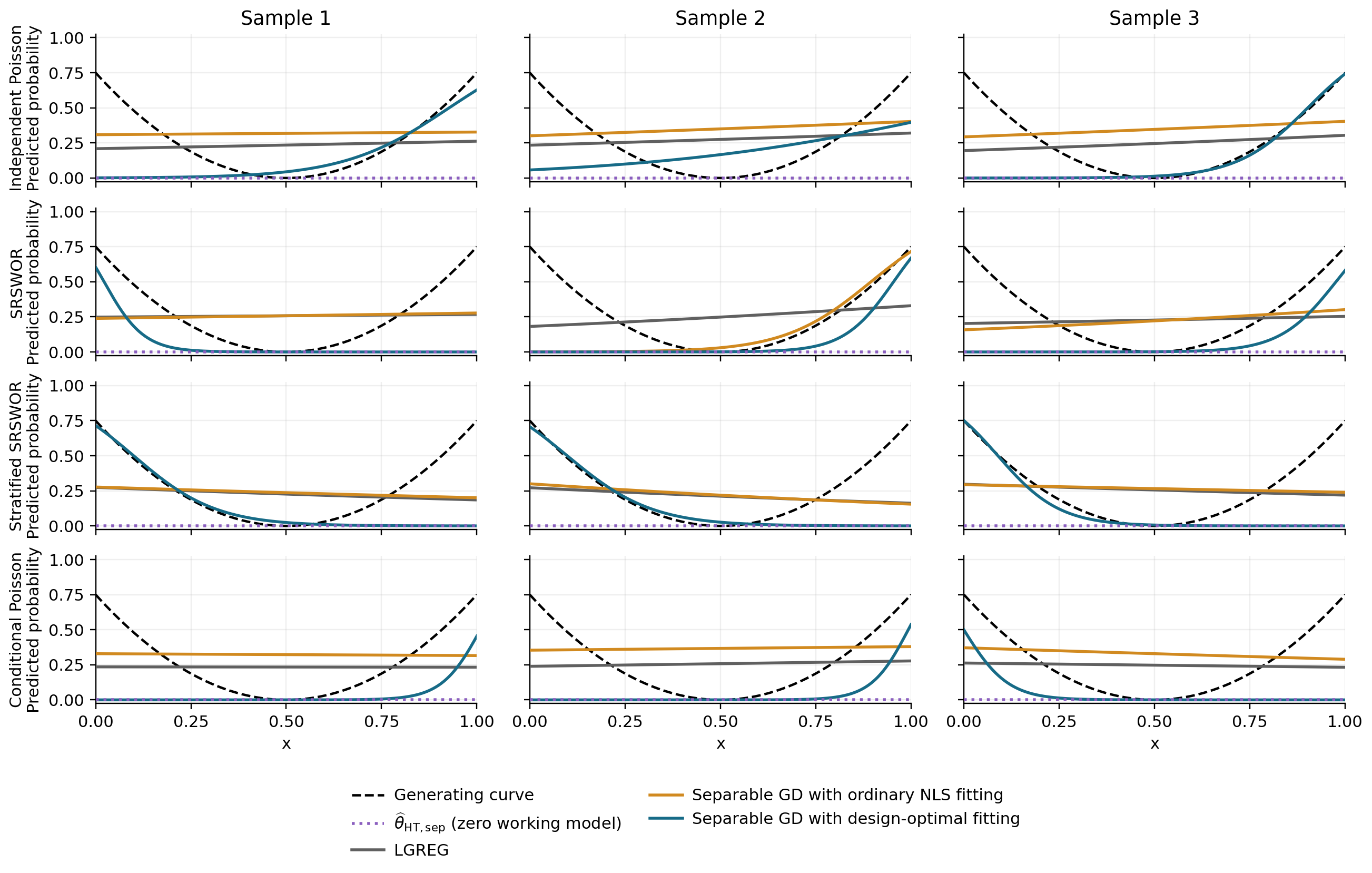}
\caption{Fitted logistic working models $\widehat g_N$ for the first three samples drawn under each design at the expected sample size of $n=400$.}
\label{fig:loss-matters-fitted-curves}
\end{figure}

\paragraph{Examples of fitted curves.}
Figure~\ref{fig:loss-matters-fitted-curves} compares the logistic working models fitted by inverse-probability-weighted likelihood (LGREG), ordinary NLS, and design-optimal empirical risk on the first three samples drawn under each of the four designs at $n=400$. We note that the LGREG curves are all relatively flat, which is consistent with the constant $1/4$ that weighted likelihood targets under the superpopulation model.

\begin{figure}[H]
\centering
\includegraphics[width=.89\textwidth]{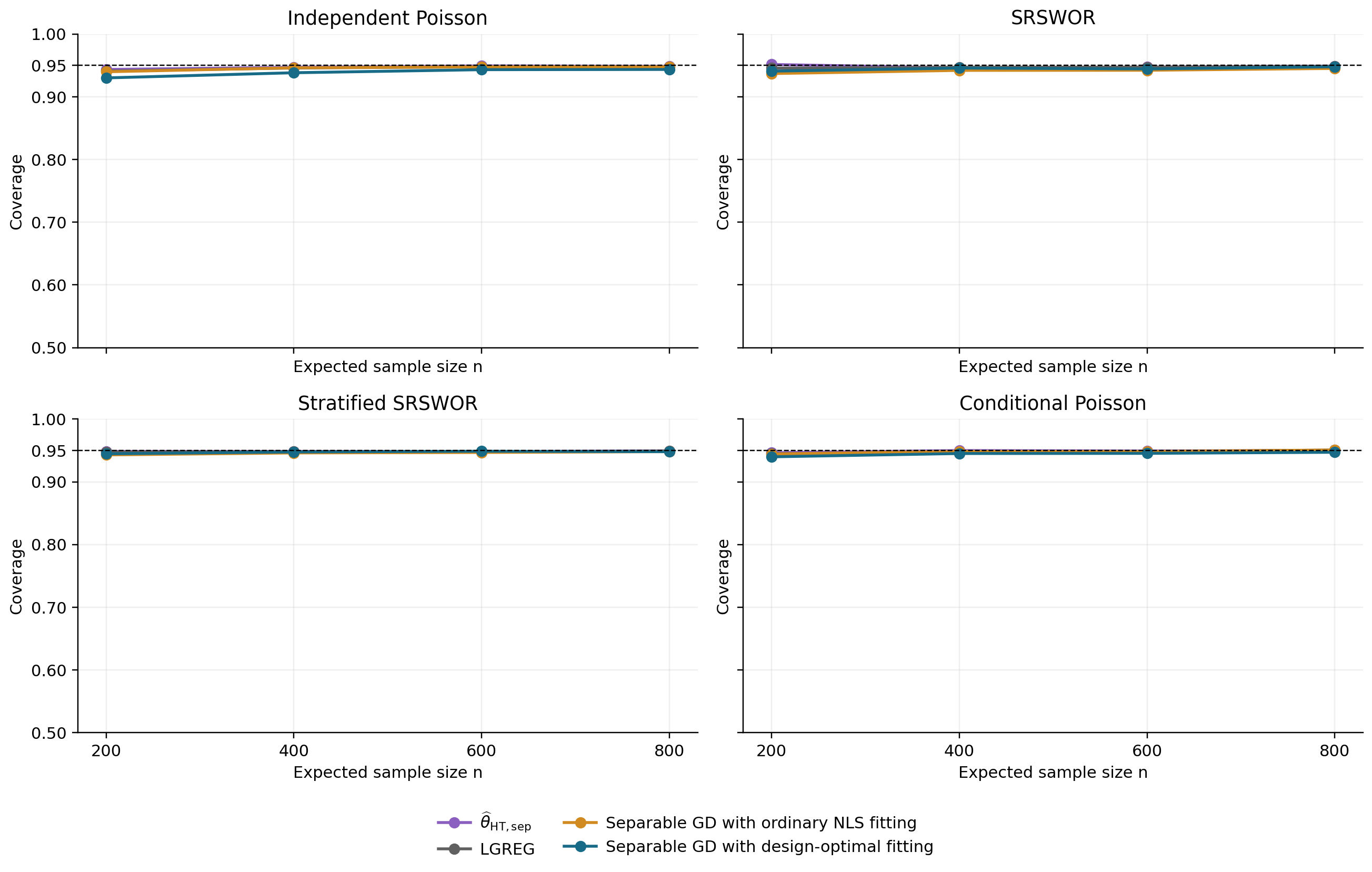}
\caption{Empirical coverage of nominal $95\%$ Wald confidence intervals for
$\theta_N$ over $50{,}000$ repeated samples from the same finite population
using $\widehat\theta_{\mathrm{HT,sep}}$, LGREG, separable GD with ordinary NLS fitting, and separable GD with design-optimal fitting for each design and sample size.}
\label{fig:loss-matters-coverage}
\end{figure}

\paragraph{Coverage.}
For each estimate, we construct the $95\%$ Wald interval for $\theta_N$ as in Step~4 of Procedure~\ref{alg:separable-risk-fitting}, taking $\widehat g_N\equiv0$ for $\widehat\theta_{\mathrm{HT,sep}}$.
Figure~\ref{fig:loss-matters-coverage} shows the proportion of intervals
including the finite population mean. We note that coverage is generally close to the nominal $95\%$ level with some undercoverage at smaller sample sizes. In particular, for design-optimal fitting, the most noticeable undercoverage occurs under independent Poisson sampling at $n=200$, where the
coverage is $93.0\%$.

\subsection{Estimation of finite population logistic regression coefficients}
\label{app:sim-logistic}

\paragraph{Fitting the boosted tree working model.}
We use XGBoost \citep{chen2016xgboost} to fit $\widehat{\boldsymbol f}_N$ under both ordinary MSE and design-optimal empirical risk. Below, let $\widetilde{\boldsymbol\theta}=\widehat{\boldsymbol\theta}_{\mathrm{HT}}$, as in Subsection~\ref{subsec:sim-logistic}.
Starting with ordinary MSE, we regress the gradient $\nabla\ell_{\widetilde{\boldsymbol\theta}}(\widetilde{\boldsymbol x}_i,y_i)$ on $(C_i,X_i)$, so that each unit on which we fit the working model has the same weight.
For design-optimal fitting, we use the same covariates and the design-optimal empirical risk specified in Step~2 of Procedure~\ref{alg:gd-risk-fitting}.
At each boosting round, our custom objective computes the gradient of the
empirical risk with respect to the transformed fitted values
$(P_N^\pi\nabla^2\ell_{\widetilde{\boldsymbol\theta}})^{-1}
\boldsymbol f(\boldsymbol x_i)$ for each $i$ in the sample.\footnote{We work with the transformed fitted values for computational convenience.}
For the Hessian of the empirical risk, it is useful to distinguish between independent
Poisson sampling and the three fixed-size designs.
Under the fixed-size designs, the pairwise differences of
inverse-probability-weighted residuals give rise to mixed second
derivatives between sampled units. Since XGBoost cannot use these off-diagonal entries directly, we follow
an approach suggested in its documentation and exploit a diagonal upper bound on the Hessian.\footnote{See \href{https://xgboost.readthedocs.io/en/release_3.1.0/tutorials/advanced_custom_obj.html}{\emph{Advanced Usage of Custom Objectives}}
for an example of this approach for a multi-output objective.} Under independent Poisson sampling, we use the diagonal entries of the Hessian itself, since the transformed fitted values enter the risk separately.\footnote{In both cases, before passing the gradient and the diagonal entries described above to XGBoost, we rescale both by the same factor so that the diagonal entries average to one over the sample, as in ordinary MSE fitting. This allows us to put the minimum child weight parameter on the same average scale for both fits. Further, we apply the quadratic penalty on the leaf weights on the original scale of $\nabla\ell_{\widetilde{\boldsymbol\theta}}$ in the case of ordinary MSE and on the corresponding transformed scale for design-optimal fitting.} Since the design-optimal empirical risk is quadratic in the transformed
fitted values, the diagonal bound and the exact gradient provide an
upper bound on the change in risk. Now, for a given tree partition, XGBoost
selects the leaf weights by minimizing this upper bound (plus
a nonnegative quadratic penalty, as specified below) on the leaf weights. Clearly, since setting all
the leaf weights to zero does not modify the fitted values and makes both
the upper bound and the penalty equal to zero, the upper bound evaluated
at the selected leaf weights must be nonpositive. Thus, the resulting
tree update is guaranteed not to increase the design-optimal empirical
risk.
After fitting, we multiply the predictions by $P_N^\pi\nabla^2\ell_{\widetilde{\boldsymbol\theta}}$ to obtain $\widehat{\boldsymbol f}_N$ on the original scale of $\nabla\ell_{\widetilde{\boldsymbol\theta}}$.
Finally, for both ordinary MSE fitting and design-optimal fitting, we initialize each response component at the corresponding unweighted
sample mean, and fit $50$ trees with a learning rate of $0.05$, considering maximum depths equal to one and two.
Further, we allow at most $32$ bins per feature when choosing splits, set the minimum child weight to $10$, and use a quadratic penalty of $20$ on the leaf weights.

\paragraph{Mean squared errors.}
In Table~\ref{tab:sim-logistic-mse}, we report the sum of the MSEs for the three coefficient estimators at each maximum tree depth, as well as the percentage reductions shown in Figures~\ref{fig:logistic-boost-efficiency} and~\ref{fig:logistic-boost-efficiency-depth2}.

\begin{figure}[H]
\centering
\includegraphics[width=\textwidth]{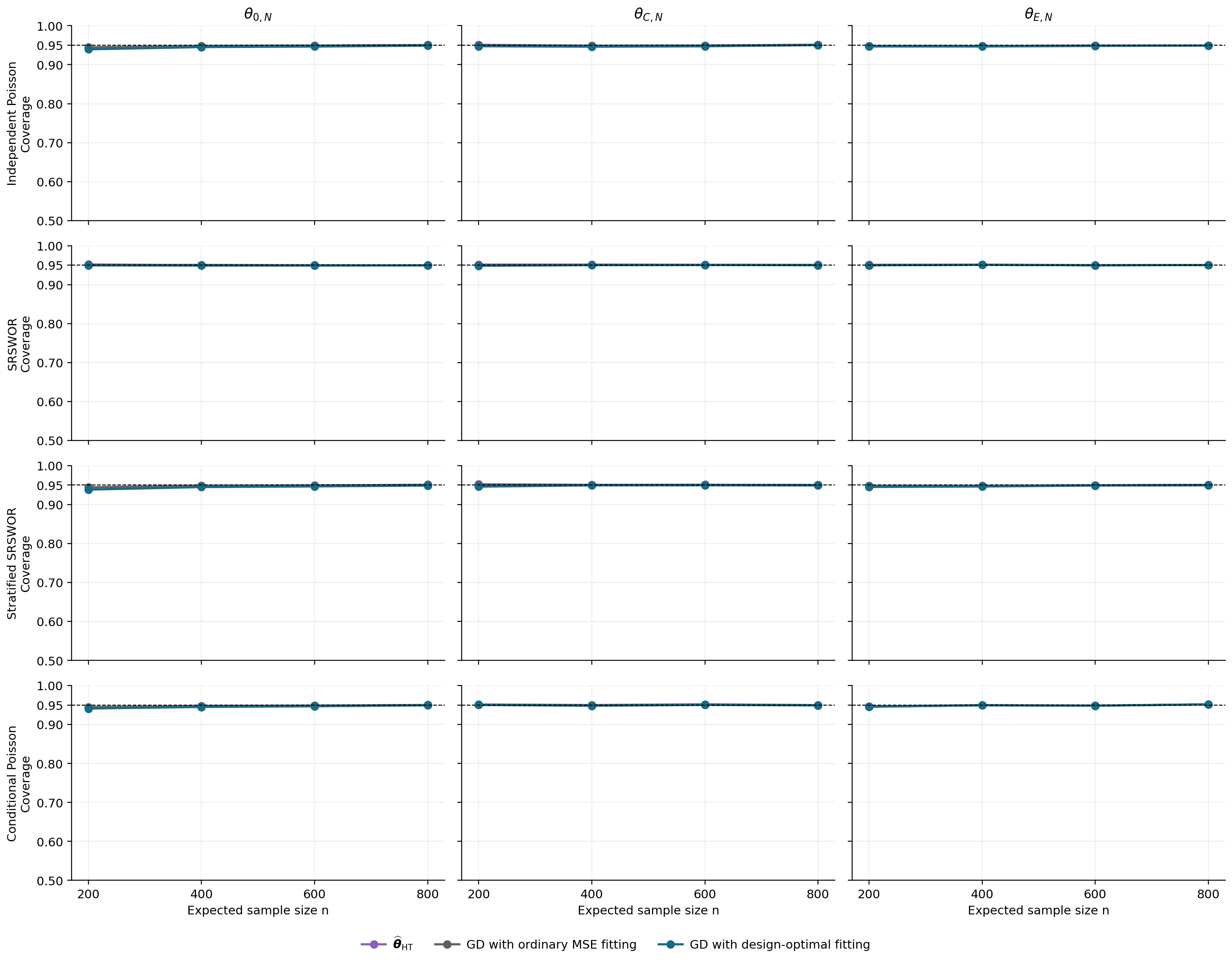}
\caption{Empirical coverage of marginal $95\%$ Wald intervals for the three coefficients in $\boldsymbol\theta_N$ over $50{,}000$ repeated samples from the same finite population
for $\widehat{\boldsymbol\theta}_{\mathrm{HT}}$, the GD estimator with ordinary MSE fitting, and the GD estimator with design-optimal fitting, with maximum tree depth equal to 1.}
\label{fig:logistic-boost-coverage}
\end{figure}

\begin{figure}[H]
\centering
\includegraphics[width=\textwidth]{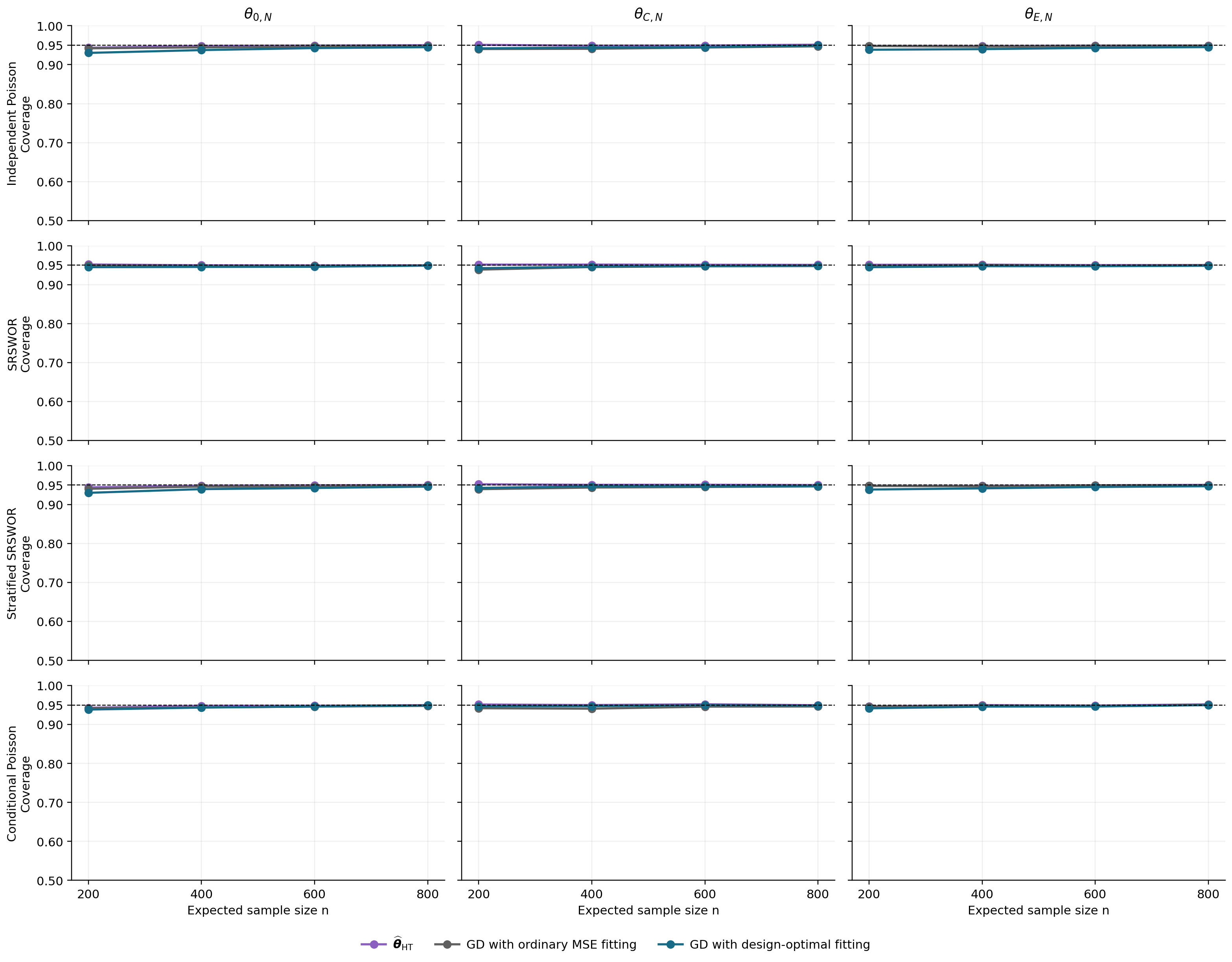}
\caption{Empirical coverage of marginal $95\%$ Wald intervals for the three coefficients in $\boldsymbol\theta_N$ over $50{,}000$ repeated samples from the same finite population
for $\widehat{\boldsymbol\theta}_{\mathrm{HT}}$, the GD estimator with ordinary MSE fitting, and the GD estimator with design-optimal fitting, with maximum tree depth equal to 2.}
\label{fig:logistic-boost-coverage-depth2}
\end{figure}

\paragraph{Coverage.}
For each coordinate $k$, we construct the marginal $95\%$ Wald interval for $(\boldsymbol\theta_N)_k$ as in Step~4 of Procedure~\ref{alg:gd-risk-fitting}, taking $\widehat{\boldsymbol f}_N=\boldsymbol 0$ for $\widehat{\boldsymbol\theta}_{\mathrm{HT}}$.
Figures~\ref{fig:logistic-boost-coverage} and~\ref{fig:logistic-boost-coverage-depth2} show the proportion of intervals
including the finite population coefficients for trees of maximum depths equal to one and two, respectively. 
The coverage is generally close to the nominal $95\%$ level. The lowest coverage for the generalized difference estimator with design-optimal fitting is $93.01\%$ for the intercept under stratified SRSWOR at $n=200$ and maximum tree depth equal to two.

\subsection{Estimating a proportion of California schools}\label{app:schools-application}

\paragraph{Fitting the logistic working model.}
As in the mean estimation simulation, for LGREG we maximize the inverse-probability-weighted Bernoulli
log-likelihood using L-BFGS-B starting at $\boldsymbol\beta=\boldsymbol 0$.
Then, for both the ordinary nonlinear least squares and the design-optimal fits,
we use the Levenberg--Marquardt algorithm, with at most $1000$ function
evaluations per starting point. In particular, we start once at the value
obtained by LGREG, once at $\boldsymbol\beta=\boldsymbol 0$, and once at
each of the sixteen triples defined by
$(\beta_0,\beta_1,\beta_2)=(-ba,bu_1,bu_2)$ for $b\in\{-5,5\}$ and
 $(u_1,u_2)\in
 \left\{(1,0),(0,1),\frac{(1,1)}{\sqrt 2},\frac{(1,-1)}{\sqrt 2}\right\}$,
where, for each $(u_1,u_2)$, we take $a$ to be the $20$th or $80$th
percentile of $\{u_1x_{i1}+u_2x_{i2}:i\in U\}$.

\paragraph{Mean squared errors.}
In Table~\ref{tab:schools-mse}, we report the MSE of each estimator and its percentage reduction relative to $\widehat\theta_{\mathrm{HT,sep}}$. 

\begin{figure}[H]
\centering
\includegraphics[width=.89\textwidth]{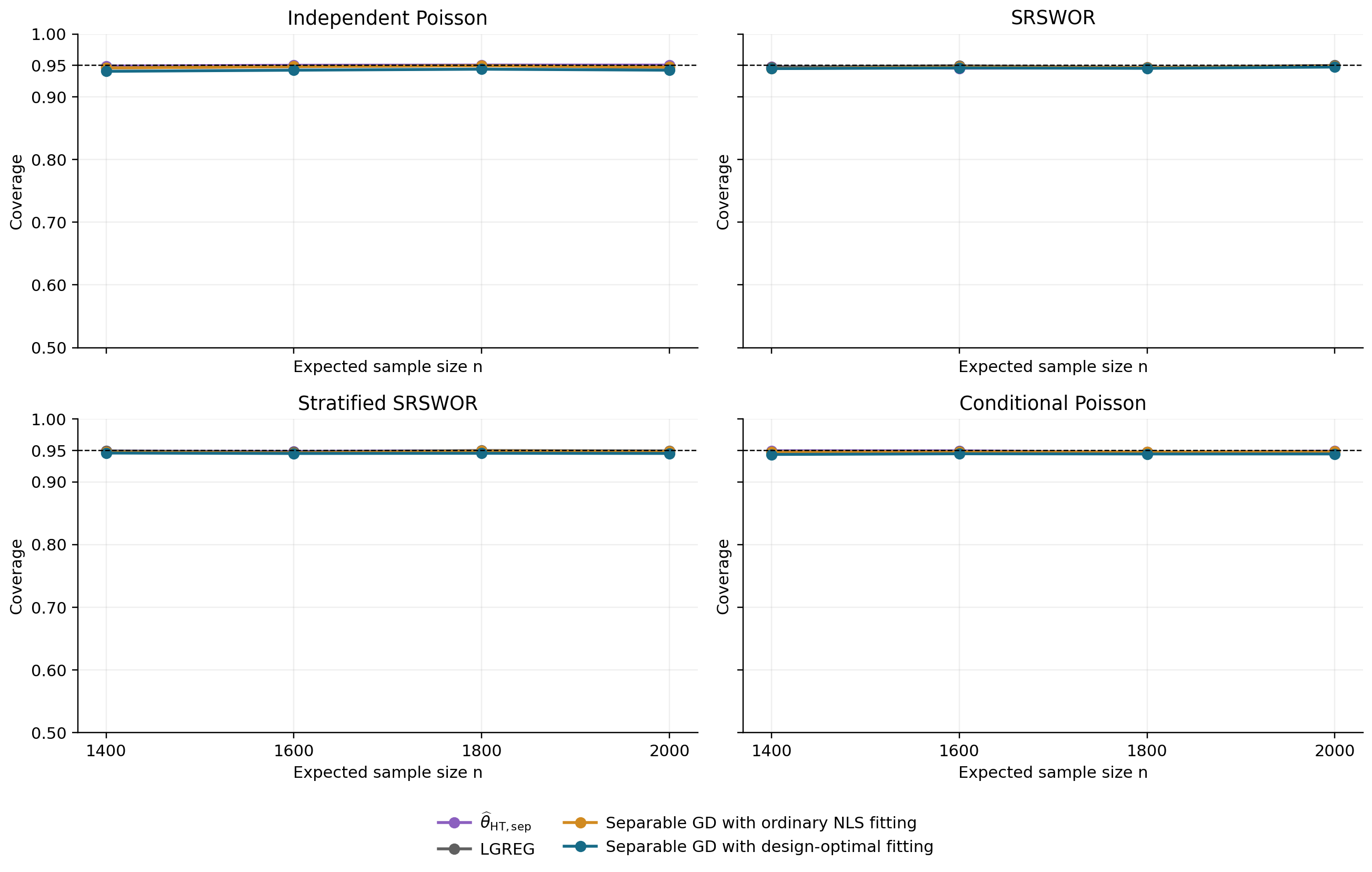}
\caption{Empirical coverage of nominal $95\%$ Wald confidence intervals for $\theta_N$ over $50{,}000$ repeated samples from the 2012 school population using $\widehat\theta_{\mathrm{HT,sep}}$, LGREG, the separable GD estimator with ordinary NLS fitting, and the separable GD estimator with design-optimal fitting for each design and sample size.}
\label{fig:schools-coverage}
\end{figure}

\paragraph{Coverage.}
For each estimate, we construct the $95\%$ Wald interval for $\theta_N$ as in Step~4 of Procedure~\ref{alg:separable-risk-fitting}, taking $\widehat g_N\equiv0$ for $\widehat\theta_{\mathrm{HT,sep}}$. Figure~\ref{fig:schools-coverage} shows the proportion of intervals that include the known school proportion. For all four estimators, coverage is close to the nominal $95\%$ level.

\subsection{Estimating the linear height-diameter relationship for Pasoh Forest Reserve trees}\label{app:pasoh-application}

\paragraph{Fitting the linear working model.}
As in Subsection~\ref{subsec:pasoh-application}, we let $y_i$ denote the height of tree $i$ and let $\boldsymbol x_i=(1,\log d_i)^{\mathsf T}$. For survey-weighted least squares and ordinary least squares (OLS), we obtain $\widehat{\boldsymbol\gamma}$ by minimizing
$\sum_{i\in S}w_i(y_i-\boldsymbol x_i^{\mathsf T}\boldsymbol\gamma)^2$
over $\boldsymbol\gamma\in\mathbb R^2$
with $w_i=1/\pi_i$ for survey-weighted least squares and $w_i=1$ for OLS. In both cases, we take $\widehat{\boldsymbol g}_N=\boldsymbol g_{\widehat{\boldsymbol\gamma}}$, where $\boldsymbol g_{\boldsymbol\gamma}(\boldsymbol x_i)=\boldsymbol x_i(\boldsymbol x_i^{\mathsf T}\boldsymbol\gamma)$, and compute $\widehat{\boldsymbol\theta}_{\mathrm{GD,sep}}(\widehat{\boldsymbol g}_N)$ as in Subsection~\ref{subsec:pasoh-application}. For survey-weighted least squares, the normal equations yield $\sum_{i\in S}(\boldsymbol x_i/\pi_i)(y_i-\boldsymbol x_i^{\mathsf T}\widehat{\boldsymbol\gamma})=\boldsymbol 0$, so we have the simplification $\widehat{\boldsymbol\theta}_{\mathrm{GD,sep}}(\widehat{\boldsymbol g}_N)=\widehat{\boldsymbol\gamma}$.
For design-optimal fitting, we instead minimize the empirical risk in Step~2 of Procedure~\ref{alg:separable-risk-fitting} over $\boldsymbol\gamma\in\mathbb R^2$, with $\boldsymbol r_i(\boldsymbol g_{\boldsymbol\gamma})=\boldsymbol x_i(y_i-\boldsymbol x_i^{\mathsf T}\boldsymbol\gamma)$. In particular, under independent Poisson sampling, we have $\widehat R^{\mathrm{sep}}_{\mathrm{HT}}(\boldsymbol g_{\boldsymbol\gamma})=\frac{n}{N^2}\sum_{i\in S}\frac{1-\pi_i}{\pi_i^2}\left\|\left(\frac{1}{N}\sum_{k\in U}\boldsymbol x_k\boldsymbol x_k^{\mathsf T}\right)^{-1}\boldsymbol r_i(\boldsymbol g_{\boldsymbol\gamma})\right\|^2$, while under the three fixed-size designs, we have $\widehat R^{\mathrm{sep}}_{\mathrm{SYG}}(\boldsymbol g_{\boldsymbol\gamma})=\frac{n}{2N^2}\sum_{\substack{i,j\in S\\ i\ne j}}\frac{-\Delta_{ij}}{\pi_{ij}}\left\|\left(\frac{1}{N}\sum_{k\in U}\boldsymbol x_k\boldsymbol x_k^{\mathsf T}\right)^{-1}\left\{\frac{\boldsymbol r_i(\boldsymbol g_{\boldsymbol\gamma})}{\pi_i}-\frac{\boldsymbol r_j(\boldsymbol g_{\boldsymbol\gamma})}{\pi_j}\right\}\right\|^2$. In both cases, the residuals are affine in $\boldsymbol\gamma$, so we obtain $\widehat{\boldsymbol\gamma}$ by solving a linear least squares problem.

\paragraph{Mean squared errors.}
In Table~\ref{tab:pasoh-mse}, we report the sum of the MSEs for $\theta_{0,N}$ and $\theta_{1,N}$, as well as the percentage reductions shown in Figure~\ref{fig:pasoh-efficiency}.

\begin{figure}[H]
\centering
\includegraphics[width=.89\textwidth,height=.68\textheight,keepaspectratio]{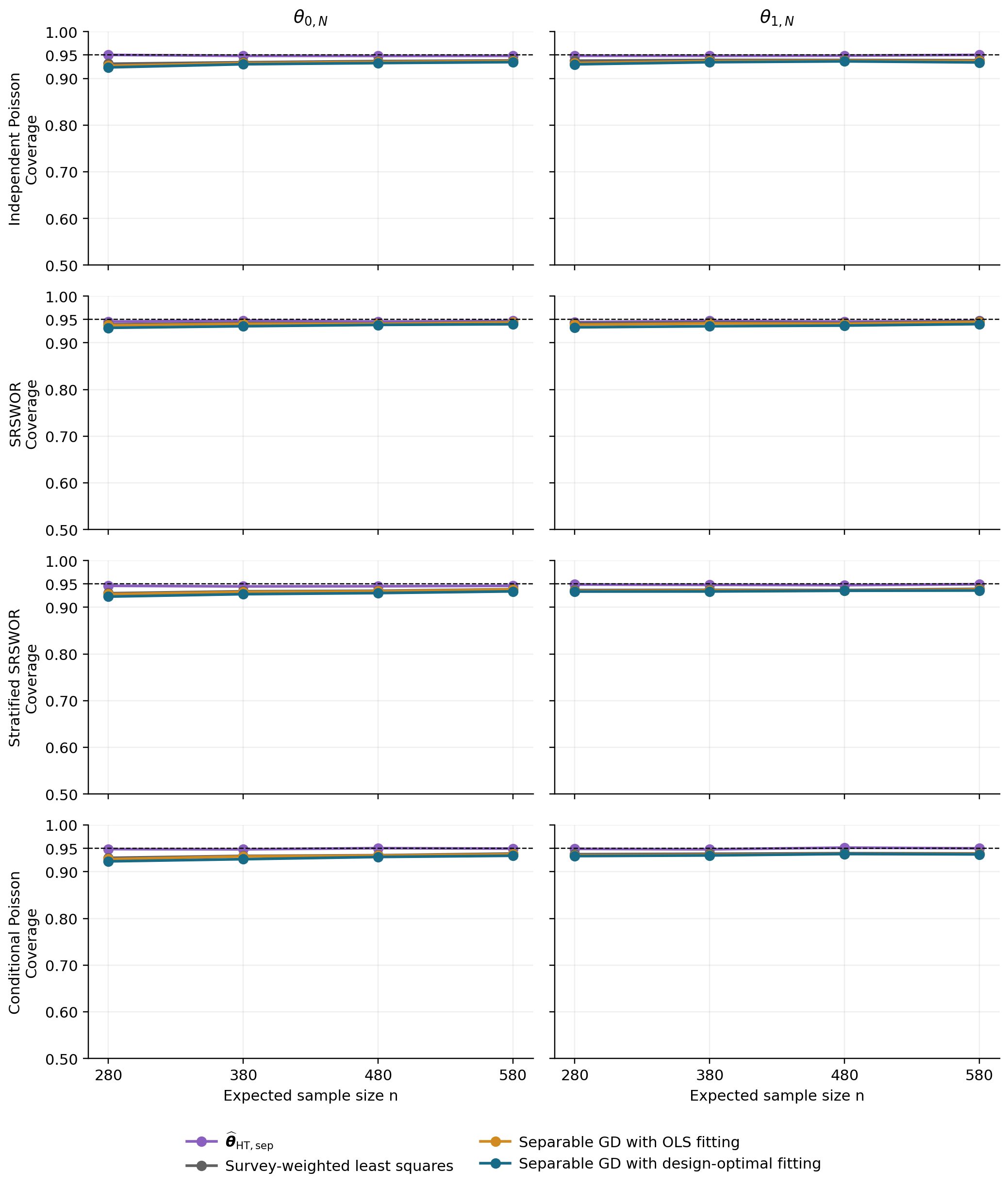}
\caption{Empirical coverage of marginal $95\%$ Wald confidence intervals for the intercept $\theta_{0,N}$ and the slope $\theta_{1,N}$ over $50{,}000$ repeated samples from the Pasoh tree population using $\widehat{\boldsymbol\theta}_{\mathrm{HT,sep}}$, survey-weighted least squares, the separable GD estimator with OLS fitting, and the separable GD estimator with design-optimal fitting for each design and sample size.}
\label{fig:pasoh-coverage}
\end{figure}

\paragraph{Coverage.}
For OLS and design-optimal fitting, we use the $95\%$ Wald interval in Step~4 of Procedure~\ref{alg:separable-risk-fitting} for each coefficient. For $\widehat{\boldsymbol\theta}_{\mathrm{HT,sep}}$, we take $\widehat{\boldsymbol g}_N\equiv\boldsymbol 0$. Finally, for survey-weighted least squares, we use $\widehat{\boldsymbol\Sigma}_N\{\boldsymbol r(\widehat{\boldsymbol g}_N)\}$ and replace $\boldsymbol H_{\boldsymbol\theta_N}=N^{-1}\sum_{i\in U}\boldsymbol x_i\boldsymbol x_i^{\mathsf T}$ by $N^{-1}\sum_{i\in S}\boldsymbol x_i\boldsymbol x_i^{\mathsf T}/\pi_i$. Indeed, the survey-weighted least squares coefficient vector $\widehat{\boldsymbol\gamma}$ solves $N^{-1}\sum_{i\in S}\boldsymbol x_i(\boldsymbol x_i^{\mathsf T}\boldsymbol\gamma-y_i)/\pi_i=\boldsymbol 0$. The derivative of the left-hand side with respect to $\boldsymbol\gamma$ is the latter matrix, which is why its inverse appears on both sides of $\widehat{\boldsymbol\Sigma}_N\{\boldsymbol r(\widehat{\boldsymbol g}_N)\}$ in the sandwich covariance estimate. Thus, the interval for the survey-weighted least squares estimator can differ from that of the separable GD estimator with OLS fitting under SRSWOR even
though their point estimates coincide.
In Figure~\ref{fig:pasoh-coverage}, we show the coverage with these covariance estimators. Although coverage is close to the nominal $95\%$ level, all the estimators show some undercoverage, especially at the smallest sample size. The lowest coverage under design-optimal fitting is $92.22\%$ for the intercept under conditional Poisson sampling at $n=280$.

\paragraph{Well-separation for the Pasoh Forest Reserve experiment.}
For an illustration of how the sufficient conditions for \assumptionref{W} in
Theorem~\ref{thm:appendix-separable-convex-well-separation} can be
verified in a concrete application, we show that, under \assumptionref{D1} and \assumptionref{M2},
they hold for the linear working model and all four sampling designs
considered in the Pasoh Forest Reserve experiment. In particular, take the working model of Subsection~\ref{subsec:pasoh-application},
$\boldsymbol g_{\boldsymbol\gamma}(\boldsymbol x_i)=\boldsymbol x_i(\boldsymbol x_i^{\mathsf T}\boldsymbol\gamma)$, with $\boldsymbol x_i,\boldsymbol\gamma\in\mathbb R^q$, and $q=2$ here. Since the projected predictions are linear in $\boldsymbol\gamma$, the set of such predictions forms a linear subspace of $\mathbb R^{N\times q}$ and, thus, it is closed and convex. Once we establish that \assumptionref{D1} implies \eqref{eq:appendix-design-covariance-lower-bound} under each of the four sampling designs, it then follows from Theorem~\ref{thm:appendix-separable-convex-well-separation} that \assumptionref{W} holds for this working model whenever $N^{-1}\sum_{i\in U}\boldsymbol x_i\boldsymbol x_i^{\mathsf T}\to\boldsymbol H$ with $\boldsymbol H$ positive definite, as required by \assumptionref{M2}. We show \eqref{eq:appendix-design-covariance-lower-bound} holds under the four sampling designs considered in this experiment below. Here, $\boldsymbol C_N$ and $\boldsymbol Q_N$ are defined as in Subsection~\ref{subsec:design-optimal-erm-inference}.

\emph{Independent Poisson sampling.}
In this case, as stated in Appendix~\ref{app:design-covariance-null-space}, we have $\boldsymbol Q_N=\boldsymbol I_N$. Thus by \assumptionref{D1}, for every $\boldsymbol v\in\mathbb R^N$, it easily follows that
\[
 \boldsymbol v^{\mathsf T}\boldsymbol C_N\boldsymbol v
 =\sum_{i\in U}\frac{1-\pi_i}{\pi_i}v_i^2
 \geq\frac{c}{1-c}\|\boldsymbol Q_N\boldsymbol v\|^2,
\]
as desired. 

\emph{SRSWOR and stratified SRSWOR.}
Let $G_h$ be a stratum of size $N_h$, from which $n_h$ units are drawn by SRSWOR, independently across strata. Let $\pi^{(h)}=n_h/N_h$ and $\bar v_h=N_h^{-1}\sum_{i\in G_h}v_i$. For distinct units in $G_h$, we have $\pi_{ij}=n_h(n_h-1)/\{N_h(N_h-1)\}$, while $\Delta_{ij}=0$ for units in different strata. We can then write
\[
 \boldsymbol v^{\mathsf T}\boldsymbol C_N\boldsymbol v
 =\sum_h\frac{N_h}{N_h-1}\frac{1-\pi^{(h)}}{\pi^{(h)}}
       \sum_{i\in G_h}(v_i-\bar v_h)^2
 \geq\frac{c}{1-c}\|\boldsymbol Q_N\boldsymbol v\|^2,
\]
where the inequality follows from \assumptionref{D1} and, as we have seen in Appendix~\ref{app:design-covariance-null-space}, $(\boldsymbol Q_N\boldsymbol v)_i=v_i-\bar v_h$ for $i\in G_h$. The conclusion for SRSWOR easily follows by taking the number of strata to be equal to one.

\emph{Conditional Poisson sampling.}
In this case, we use the lower bound on
$\operatorname{Cov}_d(\boldsymbol\delta)$ under rejective sampling
provided in Theorem~1.1 of \citet{cesari2026sharp}.
In particular, for every $\boldsymbol v\in\mathbb R^N$, we apply their
bound to the vector $(v_i/\pi_i)_{i\in U}$ to obtain
\[
\begin{aligned}
 \boldsymbol v^{\mathsf T}\boldsymbol C_N\boldsymbol v
 &=V_d\!\left(\sum_{i\in S}\frac{v_i}{\pi_i}\right)\\
 &\geq\sum_{i\in U}\frac{1-\pi_i}{\pi_i}v_i^2
   -\frac{\left\{\sum_{i\in U}(1-\pi_i)v_i\right\}^2}
          {\sum_{i\in U}\pi_i(1-\pi_i)}\\
 &=\min_{b\in\mathbb R}\sum_{i\in U}
       \frac{1-\pi_i}{\pi_i}(v_i-b\pi_i)^2\\
 &\geq\frac{c}{1-c}\min_{b\in\mathbb R}\sum_{i\in U}(v_i-b\pi_i)^2 \\
 &=\frac{c}{1-c}\|\boldsymbol Q_N\boldsymbol v\|^2,
\end{aligned}
\]
where the first inequality follows from the aforementioned theorem, the second equality follows by completing the square in $b$,
the second inequality follows from \assumptionref{D1}, and the last
equality follows from $\mathcal K_N=\operatorname{span}\{\boldsymbol\pi\}$,
as shown in Appendix~\ref{app:design-covariance-null-space}.

Thus, we have shown that \eqref{eq:appendix-design-covariance-lower-bound}
holds with $a=c/(1-c)$ for all four designs considered here.

\clearpage
\begin{table}[H]
\centering
\captionsetup{justification=raggedright,singlelinecheck=false}
\caption{Mean squared error (MSE) for estimation of the finite population mean using $\widehat\theta_{\mathrm{HT,sep}}$, LGREG, separable GD with ordinary NLS fitting, and separable GD with design-optimal fitting over $50{,}000$ samples for each design and expected sample size $n$. In parentheses, we report the percentage reduction in MSE relative to $\widehat\theta_{\mathrm{HT,sep}}$, computed as $100\{1-\operatorname{MSE}(\text{method})/\operatorname{MSE}(\widehat\theta_{\mathrm{HT,sep}})\}$. A negative value indicates a larger MSE than that of $\widehat\theta_{\mathrm{HT,sep}}$.} 
\label{tab:sim-mean-mse}
\small
\setlength{\tabcolsep}{4pt}
\setlength{\aboverulesep}{.34ex}
\setlength{\belowrulesep}{.70ex}
\begin{tabular*}{\textwidth}{@{\extracolsep{\fill}}lcc *{2}{W{l}{9.3em}} W{l}{9.8em}@{}}
\toprule
& & &
  & \multicolumn{1}{c}{Separable GD with}
  & \multicolumn{1}{c@{}}{Separable GD with} \\
Design & $n$ & $\widehat\theta_{\mathrm{HT,sep}}$
  & \multicolumn{1}{c}{LGREG}
  & \multicolumn{1}{c}{ordinary NLS fitting}
  & \multicolumn{1}{c@{}}{design-optimal fitting} \\[.35ex]
\midrule
Independent Poisson & 200 & $0.0010126$ & $0.0009230\;(8.85\%)$ & $0.0010849\;(-7.13\%)$ & {\bfseries\boldmath$0.0008315\;(17.89\%)$} \\
 & 400 & $0.0004721$ & $0.0004370\;(7.44\%)$ & $0.0005226\;(-10.69\%)$ & {\bfseries\boldmath$0.0003883\;(17.75\%)$} \\
 & 600 & $0.0002970$ & $0.0002746\;(7.52\%)$ & $0.0003307\;(-11.36\%)$ & {\bfseries\boldmath$0.0002426\;(18.30\%)$} \\
 & 800 & $0.0002112$ & $0.0001992\;(5.68\%)$ & $0.0002415\;(-14.36\%)$ & {\bfseries\boldmath$0.0001733\;(17.92\%)$} \\
\addlinespace[.45em]
SRSWOR & 200 & $0.0009050$ & $0.0009070\;(-0.22\%)$ & $0.0009048\;(0.03\%)$ & {\bfseries\boldmath$0.0008241\;(8.95\%)$} \\
 & 400 & $0.0004293$ & $0.0004302\;(-0.21\%)$ & $0.0004336\;(-1.01\%)$ & {\bfseries\boldmath$0.0003925\;(8.57\%)$} \\
 & 600 & $0.0002785$ & $0.0002788\;(-0.13\%)$ & $0.0002813\;(-1.02\%)$ & {\bfseries\boldmath$0.0002542\;(8.73\%)$} \\
 & 800 & $0.0001975$ & $0.0001977\;(-0.06\%)$ & $0.0001995\;(-1.01\%)$ & {\bfseries\boldmath$0.0001796\;(9.09\%)$} \\
\addlinespace[.45em]
Stratified SRSWOR & 200 & $0.0008423$ & $0.0008353\;(0.83\%)$ & $0.0008294\;(1.54\%)$ & {\bfseries\boldmath$0.0006947\;(17.52\%)$} \\
 & 400 & $0.0004057$ & $0.0004023\;(0.85\%)$ & $0.0004043\;(0.35\%)$ & {\bfseries\boldmath$0.0003324\;(18.08\%)$} \\
 & 600 & $0.0002592$ & $0.0002568\;(0.91\%)$ & $0.0002599\;(-0.27\%)$ & {\bfseries\boldmath$0.0002101\;(18.92\%)$} \\
 & 800 & $0.0001855$ & $0.0001840\;(0.80\%)$ & $0.0001873\;(-0.97\%)$ & {\bfseries\boldmath$0.0001513\;(18.42\%)$} \\
\addlinespace[.45em]
Conditional Poisson & 200 & $0.0007072$ & $0.0009100\;(-28.67\%)$ & $0.0010219\;(-44.49\%)$ & {\bfseries\boldmath$0.0006949\;(1.75\%)$} \\
 & 400 & $0.0003336$ & $0.0004327\;(-29.71\%)$ & $0.0004931\;(-47.82\%)$ & {\bfseries\boldmath$0.0003266\;(2.09\%)$} \\
 & 600 & $0.0002147$ & $0.0002792\;(-30.08\%)$ & $0.0003188\;(-48.51\%)$ & {\bfseries\boldmath$0.0002097\;(2.32\%)$} \\
 & 800 & $0.0001504$ & $0.0001964\;(-30.59\%)$ & $0.0002249\;(-49.51\%)$ & {\bfseries\boldmath$0.0001470\;(2.25\%)$} \\
\bottomrule
\end{tabular*}
\end{table}

\begin{table}[H]
\centering
\captionsetup{justification=raggedright,singlelinecheck=false}
\caption{Sum of the mean squared errors (MSEs) for the three finite population logistic regression coefficients using $\widehat{\boldsymbol\theta}_{\mathrm{HT}}$, the GD estimator with ordinary MSE fitting, and the GD estimator with design-optimal fitting over $50{,}000$ samples for each design and expected sample size $n$, at each tree depth. In parentheses, we report the percentage reduction in the sum of the MSEs relative to $\widehat{\boldsymbol\theta}_{\mathrm{HT}}$.}
\label{tab:sim-logistic-mse}
\footnotesize
\setlength{\tabcolsep}{2.6pt}
\setlength{\aboverulesep}{.34ex}
\setlength{\belowrulesep}{.74ex}
\begin{tabular*}{\textwidth}{@{\extracolsep{\fill}}lcc *{3}{W{l}{7.45em}} W{l}{8.65em}@{}}
\toprule
& & & \multicolumn{2}{c}{Maximum tree depth equal to one}
      & \multicolumn{2}{c@{}}{Maximum tree depth equal to two} \\
\cmidrule(lr){4-5}\cmidrule(lr){6-7}
& &
  & \multicolumn{1}{c}{GD estimator with}
  & \multicolumn{1}{c}{GD estimator with}
  & \multicolumn{1}{c}{GD estimator with}
  & \multicolumn{1}{c@{}}{GD estimator with} \\
Design & $n$ & $\widehat{\boldsymbol\theta}_{\mathrm{HT}}$
  & \multicolumn{1}{c}{ordinary MSE fitting}
  & \multicolumn{1}{c}{design-optimal fitting}
  & \multicolumn{1}{c}{ordinary MSE fitting}
  & \multicolumn{1}{c@{}}{design-optimal fitting} \\[.35ex]
\midrule
Independent Poisson & 200 & $0.40047$ & $0.38942\;(2.76\%)$ & $0.35226\;(12.04\%)$ & $0.35662\;(10.95\%)$ & {\bfseries\boldmath$0.31717\;(20.80\%)$} \\
 & 400 & $0.18354$ & $0.17656\;(3.80\%)$ & $0.15660\;(14.68\%)$ & $0.14937\;(18.62\%)$ & {\bfseries\boldmath$0.13889\;(24.33\%)$} \\
 & 600 & $0.11532$ & $0.11021\;(4.43\%)$ & $0.09687\;(16.00\%)$ & $0.09114\;(20.96\%)$ & {\bfseries\boldmath$0.08507\;(26.23\%)$} \\
 & 800 & $0.08076$ & $0.07684\;(4.86\%)$ & $0.06726\;(16.72\%)$ & $0.06319\;(21.76\%)$ & {\bfseries\boldmath$0.05923\;(26.65\%)$} \\
\addlinespace[.45em]
SRSWOR & 200 & $0.37663$ & $0.35938\;(4.58\%)$ & $0.34680\;(7.92\%)$ & $0.32554\;(13.57\%)$ & {\bfseries\boldmath$0.31214\;(17.12\%)$} \\
 & 400 & $0.16929$ & $0.15919\;(5.97\%)$ & $0.15337\;(9.41\%)$ & $0.13892\;(17.94\%)$ & {\bfseries\boldmath$0.13420\;(20.73\%)$} \\
 & 600 & $0.10655$ & $0.09952\;(6.60\%)$ & $0.09596\;(9.94\%)$ & $0.08577\;(19.50\%)$ & {\bfseries\boldmath$0.08317\;(21.95\%)$} \\
 & 800 & $0.07558$ & $0.07033\;(6.94\%)$ & $0.06791\;(10.15\%)$ & $0.06039\;(20.10\%)$ & {\bfseries\boldmath$0.05864\;(22.42\%)$} \\
\addlinespace[.45em]
Stratified SRSWOR & 200 & $0.39982$ & $0.38925\;(2.65\%)$ & $0.32136\;(19.63\%)$ & $0.35053\;(12.33\%)$ & {\bfseries\boldmath$0.31288\;(21.75\%)$} \\
 & 400 & $0.18138$ & $0.17412\;(4.00\%)$ & $0.14049\;(22.54\%)$ & $0.14615\;(19.42\%)$ & {\bfseries\boldmath$0.13582\;(25.12\%)$} \\
 & 600 & $0.11424$ & $0.10894\;(4.64\%)$ & $0.08736\;(23.53\%)$ & $0.09001\;(21.21\%)$ & {\bfseries\boldmath$0.08438\;(26.14\%)$} \\
 & 800 & $0.08107$ & $0.07693\;(5.11\%)$ & $0.06126\;(24.44\%)$ & $0.06295\;(22.35\%)$ & {\bfseries\boldmath$0.05911\;(27.08\%)$} \\
\addlinespace[.45em]
Conditional Poisson & 200 & $0.39977$ & $0.38906\;(2.68\%)$ & $0.36048\;(9.83\%)$ & $0.35363\;(11.54\%)$ & {\bfseries\boldmath$0.32827\;(17.88\%)$} \\
 & 400 & $0.18191$ & $0.17487\;(3.87\%)$ & $0.16056\;(11.74\%)$ & $0.14728\;(19.04\%)$ & {\bfseries\boldmath$0.14212\;(21.88\%)$} \\
 & 600 & $0.11399$ & $0.10889\;(4.48\%)$ & $0.09962\;(12.61\%)$ & $0.09011\;(20.95\%)$ & {\bfseries\boldmath$0.08740\;(23.32\%)$} \\
 & 800 & $0.08114$ & $0.07716\;(4.91\%)$ & $0.07024\;(13.44\%)$ & $0.06319\;(22.12\%)$ & {\bfseries\boldmath$0.06156\;(24.13\%)$} \\
\bottomrule
\end{tabular*}
\end{table}

\begin{table}[H]
\centering
\captionsetup{justification=raggedright,singlelinecheck=false}
\caption{Mean squared error (MSE) for estimation of the school proportion using $\widehat\theta_{\mathrm{HT,sep}}$, LGREG, the separable GD estimator with ordinary NLS fitting, and the separable GD estimator with design-optimal fitting over $50{,}000$ samples for each design and expected sample size $n$. MSEs are shown in units of $10^{-5}$. In parentheses, we report the percentage reduction relative to $\widehat\theta_{\mathrm{HT,sep}}$, computed as $100\{1-\operatorname{MSE}(\text{method})/\operatorname{MSE}(\widehat\theta_{\mathrm{HT,sep}})\}$.}
\label{tab:schools-mse}
\small
\setlength{\tabcolsep}{3.3pt}
\setlength{\aboverulesep}{.34ex}
\setlength{\belowrulesep}{.70ex}
\begin{tabular*}{\textwidth}{@{\extracolsep{\fill}}lcrc *{2}{W{l}{8em}}@{}}
\toprule
& & &
  & \multicolumn{1}{c}{Separable GD estimator}
  & \multicolumn{1}{c@{}}{Separable GD estimator} \\
Design & $n$ & \multicolumn{1}{c}{$\widehat\theta_{\mathrm{HT,sep}}$}
  & LGREG
  & \multicolumn{1}{c}{with ordinary NLS fitting}
  & \multicolumn{1}{c@{}}{with design-optimal fitting} \\[.35ex]
\midrule
Independent Poisson & 1400 & $66.5889$ & $8.5923\;(87.10\%)$ & $8.6507\;(87.01\%)$ & {\bfseries\boldmath$7.7906\;(88.30\%)$} \\
 & 1600 & $56.7029$ & $7.3261\;(87.08\%)$ & $7.3817\;(86.98\%)$ & {\bfseries\boldmath$6.6368\;(88.30\%)$} \\
 & 1800 & $49.0629$ & $6.3260\;(87.11\%)$ & $6.3684\;(87.02\%)$ & {\bfseries\boldmath$5.7349\;(88.31\%)$} \\
 & 2000 & $43.6606$ & $5.7121\;(86.92\%)$ & $5.7549\;(86.82\%)$ & {\bfseries\boldmath$5.1180\;(88.28\%)$} \\
\addlinespace[.45em]
SRSWOR & 1400 & $9.7371$ & $5.8199\;(40.23\%)$ & {\bfseries\boldmath$5.7346\;(41.11\%)$} & $5.7578\;(40.87\%)$ \\
 & 1600 & $8.2368$ & $4.8915\;(40.61\%)$ & {\bfseries\boldmath$4.8309\;(41.35\%)$} & $4.8569\;(41.03\%)$ \\
 & 1800 & $7.1608$ & $4.2784\;(40.25\%)$ & {\bfseries\boldmath$4.2201\;(41.07\%)$} & $4.2437\;(40.74\%)$ \\
 & 2000 & $6.2443$ & $3.7083\;(40.61\%)$ & {\bfseries\boldmath$3.6339\;(41.80\%)$} & $3.6405\;(41.70\%)$ \\
\addlinespace[.45em]
Stratified SRSWOR & 1400 & $6.0720$ & $4.1039\;(32.41\%)$ & $4.0634\;(33.08\%)$ & {\bfseries\boldmath$2.6212\;(56.83\%)$} \\
 & 1600 & $5.1676$ & $3.5556\;(31.20\%)$ & $3.5316\;(31.66\%)$ & {\bfseries\boldmath$2.2540\;(56.38\%)$} \\
 & 1800 & $4.4950$ & $3.0234\;(32.74\%)$ & $2.9970\;(33.33\%)$ & {\bfseries\boldmath$1.9448\;(56.73\%)$} \\
 & 2000 & $3.9511$ & $2.6628\;(32.61\%)$ & $2.6304\;(33.42\%)$ & {\bfseries\boldmath$1.6975\;(57.04\%)$} \\
\addlinespace[.45em]
Conditional Poisson & 1400 & $25.8907$ & $8.5071\;(67.14\%)$ & $8.5637\;(66.92\%)$ & {\bfseries\boldmath$7.3310\;(71.68\%)$} \\
 & 1600 & $22.3445$ & $7.3942\;(66.91\%)$ & $7.4445\;(66.68\%)$ & {\bfseries\boldmath$6.2965\;(71.82\%)$} \\
 & 1800 & $19.6113$ & $6.4530\;(67.10\%)$ & $6.4979\;(66.87\%)$ & {\bfseries\boldmath$5.4942\;(71.98\%)$} \\
 & 2000 & $17.2127$ & $5.6929\;(66.93\%)$ & $5.7304\;(66.71\%)$ & {\bfseries\boldmath$4.8335\;(71.92\%)$} \\
\bottomrule
\end{tabular*}
\end{table}

\begin{table}[H]
\centering
\captionsetup{justification=raggedright,singlelinecheck=false}
\caption{Sum of the MSEs for the two finite population linear regression coefficients $\theta_{0,N}$ and $\theta_{1,N}$ using $\widehat{\boldsymbol\theta}_{\mathrm{HT,sep}}$, survey-weighted least squares, the separable GD estimator with OLS fitting, and the separable GD estimator with design-optimal fitting over $50{,}000$ samples for each design and expected sample size $n$. In parentheses, we report the percentage reduction in the sum of the MSEs relative to $\widehat{\boldsymbol\theta}_{\mathrm{HT,sep}}$.}
\label{tab:pasoh-mse}
\small
\setlength{\tabcolsep}{3pt}
\setlength{\aboverulesep}{.34ex}
\setlength{\belowrulesep}{.70ex}
\begin{tabular*}{\textwidth}{@{\extracolsep{\fill}}lccccc@{}}
\toprule
& & & Survey-weighted & Separable GD estimator & Separable GD estimator \\
Design & $n$ & $\widehat{\boldsymbol\theta}_{\mathrm{HT,sep}}$ & least squares & with OLS fitting & with design-optimal fitting \\[.35ex]
\midrule
Independent Poisson & 280 & $3.3585$ & $0.9002\;(73.20\%)$ & $0.9249\;(72.46\%)$ & {\bfseries\boldmath$0.8416\;(74.94\%)$} \\
 & 380 & $2.0427$ & $0.5819\;(71.51\%)$ & $0.6002\;(70.62\%)$ & {\bfseries\boldmath$0.5398\;(73.57\%)$} \\
 & 480 & $1.2297$ & $0.3968\;(67.73\%)$ & $0.4125\;(66.45\%)$ & {\bfseries\boldmath$0.3652\;(70.30\%)$} \\
 & 580 & $0.6988$ & $0.2768\;(60.40\%)$ & $0.2905\;(58.43\%)$ & {\bfseries\boldmath$0.2501\;(64.21\%)$} \\
\addlinespace[.45em]
SRSWOR & 280 & $5.4937$ & $0.9557\;(82.60\%)$ & $0.9557\;(82.60\%)$ & {\bfseries\boldmath$0.8544\;(84.45\%)$} \\
 & 380 & $3.5740$ & $0.6263\;(82.48\%)$ & $0.6263\;(82.48\%)$ & {\bfseries\boldmath$0.5590\;(84.36\%)$} \\
 & 480 & $2.5125$ & $0.4343\;(82.71\%)$ & $0.4343\;(82.71\%)$ & {\bfseries\boldmath$0.3847\;(84.69\%)$} \\
 & 580 & $1.7530$ & $0.3037\;(82.68\%)$ & $0.3037\;(82.68\%)$ & {\bfseries\boldmath$0.2714\;(84.52\%)$} \\
\addlinespace[.45em]
Stratified SRSWOR & 280 & $1.5175$ & $0.8696\;(42.70\%)$ & $0.9004\;(40.67\%)$ & {\bfseries\boldmath$0.8022\;(47.14\%)$} \\
 & 380 & $0.9531$ & $0.5685\;(40.36\%)$ & $0.5901\;(38.09\%)$ & {\bfseries\boldmath$0.5205\;(45.39\%)$} \\
 & 480 & $0.6212$ & $0.3896\;(37.28\%)$ & $0.4060\;(34.64\%)$ & {\bfseries\boldmath$0.3486\;(43.88\%)$} \\
 & 580 & $0.3995$ & $0.2704\;(32.32\%)$ & $0.2832\;(29.12\%)$ & {\bfseries\boldmath$0.2351\;(41.16\%)$} \\
\addlinespace[.45em]
Conditional Poisson & 280 & $3.2744$ & $0.9043\;(72.38\%)$ & $0.9241\;(71.78\%)$ & {\bfseries\boldmath$0.8116\;(75.21\%)$} \\
 & 380 & $1.9701$ & $0.5862\;(70.24\%)$ & $0.6006\;(69.51\%)$ & {\bfseries\boldmath$0.5272\;(73.24\%)$} \\
 & 480 & $1.1694$ & $0.3961\;(66.13\%)$ & $0.4089\;(65.03\%)$ & {\bfseries\boldmath$0.3538\;(69.74\%)$} \\
 & 580 & $0.6375$ & $0.2745\;(56.94\%)$ & $0.2857\;(55.18\%)$ & {\bfseries\boldmath$0.2422\;(62.01\%)$} \\
\bottomrule
\end{tabular*}
\end{table}

\end{document}